\documentclass[11pt, a4paper]{article}
\pdfoutput=1
\usepackage{silence}
\usepackage{jheppub} 
\usepackage{amsmath}
\usepackage{amsfonts}
\usepackage{amssymb}
\usepackage{scalerel}
\usepackage{ytableau}
\usepackage{mathtools}
\usepackage{verbatim}
\ytableausetup{centertableaux}

\definecolor{ink}{HTML}{24384B}
\definecolor{corefill}{HTML}{F3E5D0}
\definecolor{coreline}{HTML}{987346}
\definecolor{sgfill}{HTML}{E5F1F0}
\definecolor{sgline}{HTML}{237C79}
\definecolor{stringfill}{HTML}{FBF0EB}
\definecolor{stringline}{HTML}{B76951}

\oddsidemargin=\dimexpr(\paperwidth-\textwidth)/2\relax
\evensidemargin=\oddsidemargin
\def\a{\alpha}
\def\b{\beta}
\def\g{\gamma}
\def\d{\delta}
\def\e{\epsilon}
\def\s{\sigma}
\def\l{\lambda}

\def\th{\theta}
\def\p{\partial}
\def\r{\rightarrow}
\def\O{\mathcal{O}}
\def\D{\Delta}
\def\G{\Gamma}

\def\N{\mathcal{N}}

\def\L{\mathcal{L}}

\newcommand{\dd}{\mathrm d}

\usepackage{physics}
\usepackage[dvipsnames]{xcolor}
\definecolor{myblue}{RGB}{0, 150, 200}
\definecolor{mygreen}{RGB}{0, 150, 20}

\newcommand{\ML}[1]{{\color{orange}[ML: #1]\color{red}}}

\usepackage{amsmath}
\numberwithin{equation}{section}

\usepackage{amsmath}
\usepackage{mathrsfs}  
\usepackage{amsfonts}
\usepackage{xcolor}
\usepackage{amssymb}
\usepackage{graphicx, rotating}
\usepackage{epstopdf}
\usepackage{epsfig}
\usepackage{latexsym}
\usepackage{color}
\usepackage{multirow}
\usepackage{xr}
\usepackage{booktabs}
\usepackage{xcolor,colortbl}
\usepackage{float}

\usepackage{amsmath}
\usepackage{graphicx}
\usepackage[font=small,labelfont=bf,labelsep=period]{caption}
\usepackage{subcaption}
\usepackage{tikz}
\usetikzlibrary{
  decorations.pathreplacing,
  arrows.meta,
  patterns
}

\definecolor{blockgreen}{HTML}{008568}
\definecolor{blockblue}{HTML}{087FFF}

\usetikzlibrary{patterns.meta,arrows.meta}

\newcommand{\bi}{\begin{itemize}}
\newcommand{\ei}{\end{itemize}}

\newcommand{\be}{\begin{equation}}
\newcommand{\ee}{\end{equation}}

\newcommand{\bea}{\begin{eqnarray}}
\newcommand{\eea}{\end{eqnarray}}

\numberwithin{equation}{section}
\makeatletter
\gdef\@fpheader{\phantom{Prepared for submission to JHEP}}
\makeatother

\title{Precision (p)IKKT holography}

\author[a, b, c]{Monica Guica,}
\author[c]{Michele Ligorio}
\author[c]{and Adrien Martina} 
\affiliation[a]{CERN, Theoretical Physics Department, Geneva, Switzerland}

\affiliation[b]{Universit\'e Paris-Saclay, CNRS, CEA, Institut de Physique Th\'eorique, 91191 Gif-sur-Yvette, France}

\affiliation[c]{Fields and Strings Laboratory, Institute of Physics,
\'Ecole Polytechnique F\'ed\'erale de Lausanne (EPFL), Route de la Sorge, CH-1015 Lausanne, Switzerland}

\emailAdd{michele.ligorio@epfl.ch}
\emailAdd{adrien.martina@epfl.ch}

\abstract{
\vskip 2mm

\noindent In this article, we construct the holographic dictionary  for asymptotically D-instanton backgrounds, which are conjecturally dual to the (polarised) IKKT matrix model. We confirm that, to a large extent,  these setups fit  within the  framework of  holography for non-conformal branes  with $p<3$. We perform the Kaluza--Klein reduction of the supergravity modes up to quadratic order and set up the bases of the holographic dictionary using an auxiliary AdS construction, which organises these modes according to their scaling similarity dimension and determines 
the structure of the counterterms used in holographic renormalisation. We encounter  many of the subtleties familiar from  top-down examples of AdS/CFT, including operator mixing and finite counterterm ambiguities. 
We then  test our predictions in the pIKKT model, finding agreement between the holographic and matrix model expectation values at leading order, and obtain supergravity predictions for the IKKT three-point correlators from the first subleading order. Finally, we carry out holographic renormalisation in two fully controlled truncations, recovering the expected results, including the holographic Ward identities.
}

\begin{document}

\maketitle
\raggedbottom

\section{Introduction}

One of the most compelling ideas that arose in theoretical physics in the last few decades is that gravity should be emergent from a lower-dimensional quantum-mechanical system without gravity \cite{tHooft:1993dmi,Susskind:1994vu}. The quantum system in question should have  a large number of degrees of freedom and be strongly coupled. 
The AdS/CFT correspondence \cite{Maldacena:1997re,Witten:1998qj,Gubser:1998bc,Aharony:1999ti} has provided a very concrete way to formulate this idea and to perform innumerous precision tests. Its central strength is that it relates quantum gravity to the most controlled type of QFT: a conformal field theory, whose dynamics, including at strong coupling, is heavily constrained by conformal symmetry. Moreover, the asymptotic structure of AdS spacetimes  is such that the bulk and CFT Hilbert spaces can be identified under the correspondence. 

Despite this impressive progress, it seems fair to say that `the' fundamental mechanism leading to the emergence of additional spacetime  dimensions and gravity is still not understood, see e.g. \cite{Heemskerk:2009pn,VanRaamsdonk:2010pw,El-Showk:2011yvt,Berenstein:2005aa} for some of the ideas that have been proposed. Much of the difficulty lies in
the strongly coupled nature of the problem, which even conformal symmetry does not suffice to
render tractable.


Given this, one may naturally turn to lower-dimensional models of holography, for which  the dual is not a QFT, but rather a large $N$ quantum mechanics or a matrix integral, which are more amenable to direct analytical and numerical study. Examples  in which a conventional gravitational description emerges can be obtained from explicit D-brane constructions, in the controlled setting of holography for non-conformal D$p$-branes \cite{Itzhaki:1998dd}: $p=0$, corresponding to  the BFSS matrix quantum mechanics \cite{Banks:1996vh}, and $p=-1$, corresponding to  the zero-dimensional IKKT matrix integral \cite{Ishibashi:1996xs}. Their simplicity, however, comes with conceptual challenges, especially in the D-instanton case. As the worldvolume is reduced to a point, there are no local operators, no energy scale and no time: the observables are just the moments of the integral, which are numbers. Standard ingredients of the holographic dictionary, such as the position dependence of correlators, the relation between the radial direction and the energy scale, or the Hilbert space of the boundary theory, thus have no obvious counterpart.

The goal of this article is to establish the holographic dictionary for asymptotically D-instanton backgrounds. The pure IKKT model is not a convenient starting point: its potential has flat directions, so that moments of high enough degree diverge \cite{Austing:2001pk}, it has no free parameter, and in the dual D-instanton background the dilaton diverges in the interior. We therefore concentrate on its supersymmetric mass deformation, the polarised IKKT model \cite{Bonelli:2002mb}, which cures these problems at once. The mass lifts the flat directions, leaving isolated `fuzzy sphere' minima, and renders the moments finite. It also introduces a dimensionless 't Hooft coupling. Supersymmetric observables can be computed exactly using localisation \cite{Komatsu:2024ydh,Hartnoll:2024csr}. Finally, the dual geometries are known explicitly and are smooth in the interior \cite{Komatsu:2024bop}.
Previous work has already found a precise map, built using localisation, between the minima of the pIKKT model and non-trivial supersymmetric solutions of Euclidean type IIB supergravity. Our goal herein is to complete this analysis, showing the holographic data (sources and expectation values), computed using supergravity, precisely match the corresponding data on the matrix model side.

We do this by showing  that  this duality  fits to a large
extent within the familiar framework of holography for non-conformal  branes \cite{Wiseman:2008qa,Kanitscheider:2008kd,Kanitscheider:2009as}, as  anticipated in \cite{Wiseman:2008qa}. 
Even though conformal symmetry is now absent,  a weaker but still very useful organising principle, 
 termed `scaling similarity' in \cite{Biggs:2023sqw} (see \cite{Jevicki:1998yr,Jevicki:1998ub,Smilga:2008bt,Wiseman:2013cda,Morita:2013wfa,Kanitscheider:2008kd} for previous works) appears to  emerge at strong coupling. 
For $p\geq 0$, it acts on the D$p$-brane
worldvolume by a rescaling of the coordinates, under which the action and the various BPS
operators scale with definite powers. In the bulk, the corresponding rescaling acts on both the
boundary and radial coordinates. The associated scaling dimensions organise the supergravity
spectrum, though string modes do not appear in general to correspond to scaling operators.
 

While the D-instanton background, just like its higher $p$ cousins, exhibits scaling similarity, its meaning from the boundary perspective is much harder to grasp. In the pure
D-instanton solution, the only coordinate one can rescale is the radial one.  The meaning of this rescaling 
is nonetheless completely opaque  from the boundary perspective, given that standard notions of RG scale that usually map to the radial position do not exist in the matrix model. 
 While the supergravity analysis in the asymptotic D-instanton background clearly indicates a hierarchy of scaling dimensions for the supergravity fields, i) their meaning cannot be explained from a matrix model perspective, as we just observed, and ii) it is   difficult to see how to
   make any non-trivial holographic predictions,  as in the undeformed vacuum the one-point
functions of interest vanish, while computing higher-point functions requires control over the
interior of the geometry, where the supergravity approximation breaks down.



Thus, to actually be able to compute and compare observables we introduce a scale - as proposed in \cite{Biggs:2023sqw} - in the form of the pIKKT mass deformation advertised above. From a matrix model perspective one can now show, using a spurion-type analysis, that the
expectation value of an operator  of scaling similarity dimension  $\D$ 
scales as $\mu^\D$.  For observables
computable via localisation, this behaviour can be seen almost directly in the matrix model upon
holding fixed a certain parameter `$\xi$' whose fixing  was argued in \cite{Komatsu:2024bop} to characterise the gravity limit.
%
Thus, from the boundary side, the advantage of this setup is that it renders visible the effects of scaling similarity, while  from the bulk side, its appeal is that now the geometries are capped off in the interior, so one can have non-trivial and well-defined gravitational observables, including correlators.  Moreover, asymptotic scaling similarity is preserved, since the deformed background behaves just as a relevant deformation of the pure D-instanton one. 




In this article, we concentrate on computing and comparing holographic expectation values, leaving the higher-point correlators to future work. 
Scaling similarity allows us to organise the asymptotic
expansion of the supergravity fields in terms of an auxiliary AdS problem. We use this construction to constrain the counterterms that render the on-shell action finite and to extract the
renormalised expectation values by varying the action with respect to the sources. The problem is
rendered challenging by the fact that, due to the special, regular spacing  of the supergravity spectrum, there is extensive mixing between single- and multitrace operators. Using the  electrostatic problem \cite{Komatsu:2024bop} as an auxiliary tool for organising the matching into leading and subleading orders, we show the supergravity results match perfectly the matrix model ones at leading order.   At the first subleading (quadratic) order, we obtain predictions for the mixing
coefficients and discuss how to test them in the matrix model.



To gain control over the full non-linearity of the problem, we also develop holographic renormalisation in two  truncations, one for IKKT, and one for pIKKT. Even though the IKKT setup is expected to be ill-defined due to the irreparable divergence of the dilaton in the interior, our asymptotic analysis of the smeared D-instanton solutions within this truncation is consistent with a Coulomb branch interpretation, and the solutions are shown to often satisfy Gubser's criterion, much as in higher dimensions. This raises the possibility that the
difficulties with the gravitational description of IKKT are confined to the infrared, though it is far
from clear how to isolate such a regime in the matrix integral. The second truncation captures
the pIKKT mass deformation.   After fixing certain ambiguities due to the appearance of finite counterterms,  we
find the holographic data fit nicely with the expected holographic interpretation, including the holographic Ward identities. 


This article is organised as follows. In section \ref{sec:section_2}, we briefly review the D-instanton background, the IKKT matrix model and their polarised counterparts. In section \ref{sec:section_3}, we discuss
scaling similarity and the auxiliary AdS construction, and explain the  setup for  pIKKT holography. We also  review the basics of Kaluza--Klein reductions and overview the various subtleties of holographic renormalisation that arise in this setting. In section \ref{linearized_dictionary}, we present
the holographic dictionary and compare the one-point functions with the matrix model results.
Sections \ref{sec: TrX2 truncation} and \ref{sec: polarisation truncation} are devoted to the two consistent truncations. We conclude in section \ref{sec:discussion} with a discussion of our results and possible directions for future research.

\section{Brief review of previous literature}
\label{sec:section_2}

As mentioned, holography for D-instanton backgrounds - at least na\"{i}vely -  falls along the same lines as holography for general  non-conformal branes.  The latter were analysed in \cite{Itzhaki:1998dd} for all $p \geq 0$. Let us start by briefly reviewing the  general decoupling argument for these holographic correspondences for $p\leq 3$. People familiar with the subject may skip directly to the next subsection.

\subsection{General D\texorpdfstring{$p$}{p}-brane decoupling limits}

 One considers $N$ coincident D$p$-branes in  type II string theory in flat space. This system contains both closed string modes in the bulk and open string modes on the branes, which interact with each other. However, at   energies well below the string scale, the two types of modes decouple, and 
   the system  consists of free massless closed strings propagating in flat space on the one hand and maximally supersymmetric Yang--Mills theory in $p+1$ dimensions on the other. 
   
     A convenient way to formalise this decoupling is to keep instead the energies fixed and send the string scale to zero ($\a'\r 0$), with the strength of the interactions between the modes living along the brane kept fixed
\begin{equation}
\alpha'\rightarrow0,
\qquad
g_{\mathrm{YM}}^2=(2\pi)^{p-2}g_s(\alpha')^{\frac{p-3}{2}}
\quad\text{fixed} \ . \label{declim}
\end{equation}
In addition, one would like to be able to give Higgs expectation values  ($U$) to the scalars in the YM theory - obtained by separating the branes in a transverse direction - and keep them finite in the decoupling limit. This implies that the transverse brane separation $r$ scales so that $U=r/\alpha'$ remains finite. The energy scale $U$ can be used to build a dimensionless 't Hooft coupling $g_{\mathrm{eff}}^2 = N g_{\mathrm{YM}}^2 U^{p-3}$. Note that for $p<3$, the theory is weakly coupled in the UV, and strongly coupled in the IR. Gravity decouples for all $p <6$, since  Newton's constant goes to zero in the above limit.  

One may alternatively  describe the branes through their backreaction. The resulting supergravity solution has the string-frame metric

\begin{equation}
    ds_{\mathrm{str}}^2
=
H_p(r)^{-1/2}\left(-dt^2+\sum_{i=1}^{p}dx_i^2\right)
+
H_p(r)^{1/2}\left(dr^2+r^2d\Omega_{8-p}^2\right),
\qquad
H_p(r)=1+\frac{r_S^{7-p}}{r^{7-p}}, 
\label{eq:dpbrgeom}
\end{equation}
together with a nontrivial dilaton $e^\Phi = g_s H_p^{\frac{3-p}{4}}$ and Ramond-Ramond $p+1$ - form flux. Here

\[
r_S^{7-p}=c_p\,g_{\mathrm{YM}}^2N(\alpha')^{5-p},
\]
where $c_p$ is a positive numerical constant depending only on $p$. The geometry close to $r \approx 0$ is conformal to $AdS_{p+2} \times S^{8-p}$, which exhibits a long throat. Intuitively it is clear that, when considering low energies from the asymptotic point of view, one again has two decoupled sets of modes: free low-energy gravitons in asymptotically flat space, and modes localised deep inside the throat. They are entirely decoupled because the latter cannot climb out of the throat, whereas the former have vanishing scattering cross section off this region in the low-energy limit.

One may also like to rephrase this decoupling in terms of fixed energies and $\a' \r 0$. One then requires that
the finite-energy limit  retain both asymptotic massless modes and a near-horizon sector containing the full string spectrum.
It is easy to show  \cite{Aharony:1999ti} that, in order for the energy of string modes inside the throat $E_{\mathrm{local}}\sim1/\sqrt{\alpha'}$  to appear finite from the asymptotic point of view
, then $r$ must scale proportionally to $\a'$ in the $\a' \r 0$ limit. This is exactly the same requirement that we imposed previously from a field theory perspective. 


Matching the decoupled sectors in the open and closed string descriptions motivates the identification of string theory on the decoupled geometry (i.e. \eqref{eq:dpbrgeom} with $\a' \r 0$) with maximal SYM theory. On the geometric side, the near-horizon limit removes the constant term in $H_p$ while keeping $U$ fixed \cite{Itzhaki:1998dd}. 
For $p=3$, the resulting background is $\mathrm{AdS}_5\times S^5$ and the DBI action reduces to $\mathcal{N} = 4$ SYM; for $p<3$, it gives the corresponding nonconformal D$p$-brane backgrounds \cite{Itzhaki:1998dd}.
Since, for $p \neq 3$, the decoupled dilaton and curvature invariants vary with the radial distance, the supergravity approximation is only valid in certain regions of space-time. For example, for $p<3$, the curvature becomes stringy at large $U$, whereas the dilaton diverges near $U\approx 0$. In this case, one should instead change to an appropriate, weakly-coupled duality frame via M-theory uplift or S-duality. See \cite{Itzhaki:1998dd} for more details.  

The argument above is valid for any $p \geq 0$, where a notion of time, and thus of energy, exists. However, in this article we will consider the case $p=-1$, for which the argument for decoupling becomes much more subtle, as we now discuss. 


\subsection{The D-instanton background and the IKKT model}
\label{D-instanton background}

The analysis above can be formally adapted to the case $p=-1$, namely a pointlike   brane solution  in Euclidean type IIB string theory that couples to the type IIB axion. 

\subsubsection*{The IKKT matrix model}

One may take the limit \eqref{declim} with $p=-1$ in the Dirac--Born--Infeld (DBI) description of the $N$ D-instanton system. The non-abelian DBI action of $N$ $D$-instantons in empty flat space reads \cite{Myers:1999ps} 
\begin{equation}
    S  = \frac{2\pi}{g_s} \mathrm{Tr} \,\sqrt{ \det Q^I_J}  \;, \;\;\;\;\;  Q^I_J = \delta^I_J + 2\pi i \alpha'  \, \left[X^I, X_J\right] \ , 
\end{equation}
where the $X^I$, $I =\{1,\ldots, 10\}$ are traceless $N\times N$ Hermitean matrices encoding the relative positions of the D$(-1)$ branes. The
 $\a'$ expansion of the above  takes the form 
\begin{equation}
    \mathrm{Tr}\sqrt{\det Q^I_J} = \mathrm{Tr}\left[ 1 -\frac{(2\pi \alpha')^2 }{4} \left[ X^I , X^J\right]\left[ X^I , X^J\right] + \mathcal O\left( \alpha'^4[X, X]^4\right) \  \right] \ .
\end{equation}
Note that the would-be Yang-Mills kinetic term is absent, as there is no space, nor time that the matrices can depend on. 

As written, the matrices $X^I$ formally have dimensions of mass, but this means little in a theory without either space or time. We may thus formally rescale them by the `Yang-Mills coupling' (which normally measures the strength of the Yang-Mills interactions with respect to the kinetic term, but here the latter is absent) given by     \eqref{declim} with $p=-1$, 

\be
X^I = \sqrt{g_{\mathrm{YM}}}\,  \hat X^I \;, \;\;\;\;  g_{\mathrm{YM}}^2  = \frac{g_s}{(2\pi)^3\alpha'^2} \ .
\ee
In these new variables, the expansion organizes itself in powers of $\alpha' [X,X] \sim g_s^{1/2} [\hat X,\hat X]$. The extrapolation of the decoupling limit \eqref{declim} to $p =-1$ then keeps $\hat X$ fixed as $g_s \r 0$, and it is easy to see that only the first term in the expansion above survives.
%
The interaction terms between the branes and the bulk also vanish, since Newton's constant $G \sim g_s^2 \a'^4 \r 0$ in this limit. Including also the fermions,
which are 16-component  Majorana-Weyl spinors\footnote{Note that Majorana-Weyl spinors do not exist for $SO(10)$. In fact, IKKT would not be supersymmetric if we used proper $SO(10)$ Majorana or Weyl spinors; the MW spinors $\psi$ below should instead be thought of as a  Wick-rotation of $SO(9,1)$. 
 The gamma matrices $\Gamma^I$ are 32 $\times$ 32 Hermitian matrices satisfying the $SO(10)$ Clifford algebra. The  conjugate of $\psi$ is defined as $\bar \psi = \psi^\top C$, where $C$ is the conjugation matrix. See e.g. \cite{Komatsu:2024ydh} for the conventions we used.},
the full decoupled action reads  

%
\begin{equation}
    S_{\mbox{\tiny{IKKT}} } = -\frac{1}{4 g_{\mathrm{YM}}^2} \mathrm{Tr}\sum_{I,J} \left[X^I, X^J \right] ^ 2 -\frac{i}{2 g_{\mathrm{YM}}^2} \mathrm{Tr}\sum_I \bar \psi\,  \Gamma^I  \left[ X^I, \psi \right] \ .  
    \label{eq:IKKT_action}
\end{equation}
This model has been put forth in \cite{Ishibashi:1996xs}, from a perspective closer in spirit to that of the BFSS conjecture \cite{Banks:1996vh}.  Since $g_{\mathrm{YM}}$ can be absorbed into a rescaling of the $X$'s, this model does not - unlike its $p\geq 0$ counterparts -  have a notion of (scale-dependent) coupling; instead, it is  inherently strongly coupled. 
Its partition function 
%
\cite{Krauth:1998yu, Green:1997tn} displays a
curious erratic behaviour at large $N$. 
Another unpleasant feature of this model is \cite{Austing:2001bd, Austing:2001pk} 
that integrals involving an insertion of $X^k$ only converge  if the degree $ k< 2(D-3) =14$, where $D=10$ is the number of matrices. This is analogous to the behaviour of expectation values in the BFSS ground state. In this  case, it is related to the power-law-only  decay of the ground state wavefunction \cite{Lin:2014wka}.  In BFSS one can of course concentrate on other observables, such as scattering amplitudes, and the thermal ensemble; the relative disadvantage of IKKT is that correlation functions (most of which diverge) appear to be the only available observable.


\subsubsection*{The D-instanton background}

Let us now turn to the closed string picture. The background corresponding to $N$ coincident D-instantons  was built in \cite{Gibbons:1995vg} and only has the metric and the axi-dilaton turned on.  The Einstein frame action for these non-vanishing fields reads 
\begin{equation}
    S = \frac 1{2\kappa^2}\int d^{10}x \sqrt{g} \left( R - \frac 1 2 \left( \partial\Phi\right)^2 + \frac 1 2 e^{2\Phi }\left( \partial \chi \right)^2  \right) \;, \;\;\;\;\;\;\; \kappa^2 = \frac{1}{2} (2\pi)^7 g_s^2 \a'^4 \ ,
    \label{eq:axion_IIB_Lagrangian}
\end{equation}
where $\Phi$ is the dilaton, and $\chi$  the Wick-rotated axion. Requiring that the solution preserve half of the maximal number of supersymmetries \cite{Gibbons:1995vg} sets the Einstein-frame metric to be simply flat $\mathbb{R}^{10}$ 
\be
ds_E^2 = dr^2 + r^2 d \Omega_9^2 \ , \label{dinstmet}
\ee
and 
relates the axion and the dilaton through $\partial_\mu\Phi = \pm \, e^{\Phi}\, \partial_\mu \chi $. In this article, we select the lower sign. The equations of motion then imply that $e^\Phi$ is harmonic

\be
\Box e^\Phi =0 \;, \;\;\mbox{while} \;\;\;\;\; \chi=  e^{-\Phi} + \mathrm{const} \ .
\ee
Letting
\be
\tau^\pm = \chi \pm e^{-\Phi} \ ,
\ee
we find that $\tau^-$ is constant ($\tau^-=   \chi_\infty -1 $), while $\tau^+$ is 
 non-trivial.  Imposing spherical symmetry, the solution for $\Phi$ is simply  
\be
e^\Phi = H(r) = 1 + \frac{r_S^8}{r^8} \ . \label{dinstdil}
\ee
The constant $r_S$ is related to the total, integer-quantised D-instanton charge as 

\be
 N = \frac{g_s}{4\pi \kappa^2} \int_{S^9} e^{2\Phi} \star d \chi = \frac{ 8 g_s r_S^8 \mathrm{vol}(S^9)}{4\pi \kappa^2} \;\;\; \Rightarrow \;\;\;  r_S^8 =
 3 \cdot 2^7 \pi^3 g_s \a'^4 N \ . \label{valrs}
\ee
%
As can be seen from above, the dilaton goes to a constant asymptotically, while blowing up in the interior.  In order for the supergravity approximation to be valid, one would like the dilaton to be small. In type IIB, one usually employs S-duality to arrive at a weakly-coupled description that may be trusted. 
However, due to the particular form of the D-instanton solution, it turns out that no S-duality transformation can make the dilaton small in the interior\footnote{Under $SL(2,\mathbb{R})$ transformations, the axi-dilaton $ \tau^\pm = \chi \pm e^{-\Phi}$ transforms as $\tau^\pm \r \frac{a \tau^\pm +b}{c \tau^\pm +d}$, with $ad-bc=1$. The dilaton transforms as $e^{\Phi} \r e^\Phi [(c\chi+d)^2-c^2 e^{-2\Phi}]= e^\Phi (c\tau^-_\infty +d)^2 +2 c\,    (c\tau^-_\infty +d)$, so it still diverges as $r\r 0$.}. 

\subsubsection*{The `decoupling' limit}

As discussed above, in the open string picture the limit \eqref{declim} does appear sensible, yielding the IKKT matrix model on the D-instanton `worldvolume', which is entirely decoupled from closed string modes in the bulk. 

From a closed string perspective, since the type IIB solution is parametrised by both $g_s$ and $\a'$, one may formally take a `decoupling' limit  similar to that for other D$p$-branes 
\be
\a' \r 0\;, \;\;\;\; \mbox{with} \;\;\; \;\;\frac{g_s}{\a'^2}, \; \frac{r}{\a'} \;\;\;\;\mbox{ fixed} \ , 
\ee
which is the $p=-1$ particularisation of the general case. In this limit, one may drop the one from the harmonic function and  the dilaton becomes $r_S^8/r^8$, so it vanishes asymptotically, while the axion blows up. The string-frame metric, $ds_{\mathrm{str}}^2 = e^{\Phi/2} ds_E^2$ is also flat, as can be checked explicitly. However, the gradient  \eqref{graddil} of the dilaton  does become large in the asymptotic region, so stringy effects are important, as for all $p<3$ models.

Note that  the above is neither a near-horizon, nor a decoupling  limit from a bulk point of view, as there is no notion of  energy in the bulk (and thus not of low-energy excitations),  no horizon, close to which massive string states could become localised (as spacelike geodesics in the throat behave rather differently from timelike ones), and indeed no way of making sense of the solution in the deep interior.  Nonetheless, since from the open string point of view there is decoupling from the closed string modes, and  the higher commutator terms are tuned  to zero coefficient in the $g_s \r 0$ limit involved, it seems reasonable to conclude that the decoupling does happen, but it is simply not visible with the usual tools  from the closed string point of view. The scaling $r \propto \a'$ as $\a' \r 0$ simply corresponds to translating the matrix model requirement  that $X^I$ be held fixed into a brane separation picture, recalling that the relation between the worldvolume fields $X^I$ and the collective coordinates of a D-brane is $r^I = 2 \pi \a' X^I$. 
  
One may therefore conjecture a holographic  duality between these two descriptions, namely string theory on the D-instanton background and the IKKT matrix model. In a certain sense, this represents a  continuation in $p$ of the standard D$p$-brane results \cite{Itzhaki:1998dd}, to $p=-1$. 
There are, however, important subtleties, not present in the higher-dimensional cases. On the bulk side, 
 the local string coupling, $g_s e^{\phi}$, diverges as $r\to 0$, so that the supergravity approximation breaks down; however, unlike in the higher-dimensional examples, one cannot regain a controlled description by going to a different duality frame.  The boundary matrix model  - while particularly tractable \cite{Krauth:1998yu, Green:1997tn, Moore:1998et} -  has a peculiar behaviour at large $N$ and flat directions that lead to divergences in most correlation functions; this is certainly an unwelcome feature.  
  
  These issues can be circumvented by considering a supersymmetric mass deformation of the IKKT model, which  on the one hand renders the matrix model calculations finite, and caps off the bulk geometry - so that the dilaton does not diverge - on the other. We now turn to discussing this deformation.

\subsection{Polarized IKKT and its dual backgrounds}
\label{pIKKT}

A modification of IKKT that appears to deal with some of the above problems is the polarized IKKT matrix model, first introduced in \cite{Bonelli:2002mb}, and recently studied in \cite{Komatsu:2024bop,Komatsu:2024ydh,Hartnoll:2024csr}. As proven in \cite{Martina:2025kwc}, it is the unique massive deformation of IKKT that preserves  sixteen supersymmetries. Its action reads 
\begin{align}
\begin{split}
    S_\mathrm{pIKKT} & = S_\mathrm{IKKT} + \frac{\mu}{g_\mathrm{YM}^2} \ \mathrm{Tr} \left(\frac{i}{3} \sum_{i,j,k=1}^3\epsilon_{ijk} X_i X_j X_k - \frac{1}{8} \bar \psi \Gamma^{123} \psi \right) \\ & \qquad
    +\frac{\mu^2}{g_\mathrm{YM}^2} \frac{21}{320} \mathrm{Tr} \left( \frac{1}{3} \sum_{i=1}^3 X_i^2 - \frac{1}{7} \sum_{p=4}^{10} X_p^2  \right)  +\frac{\mu^2}{g_\mathrm{YM}^2}\frac{1}{40} \sum_{I=1}^{10} \mathrm{Tr} X_I^2 \ ,
    \label{eq: pIKKT in massive coordinates}
\end{split}
\end{align}
where the indices $i,j,k,\dots = 1,2,3$ while $p,q,r,\dots = 4,5,\dots, 10$. The original $SO(10)$ symmetry is explicitly broken down to $SO(3) \times SO(7)$, and the supersymmetry transformations acquire new, $\mu$-dependent terms, forming the $F_4$ superalgebra.
The term `polarized' refers to the Myers term $i \frac{\mu}{3} \epsilon_{ijk} \mathrm{Tr} (X_i X_j X_k)$ which describes the coupling of the $N$ D-instantons to a background RR 3-form flux, $F_3 = - i \mu dx^1 \wedge dx^2 \wedge dx^3$ \cite{Myers:1999ps}. As it will turn out useful in the following sections, the polarized IKKT action can be interpreted as a deformation of IKKT by two of its BPS operators (the first and second single-trace operators in \eqref{eq: pIKKT in massive coordinates} \cite{Ciceri:2025maa}), together with a `Konishi' term $\sum_I \mathrm{Tr} X_I^2$, the latter being required by supersymmetry \cite{Bena:2015fev, Martina:2025kwc}.




The advantage of the polarized IKKT model over the undeformed one is that it introduces a dimensionless 't Hooft coupling,
\begin{equation}
    \lambda = \frac{N g_\mathrm{YM}^2}{\mu^4} \ .
\end{equation}
Indeed, by rescaling \eqref{eq: pIKKT in massive coordinates} with $X = \mu X'$ and $\psi = \mu^{3/2} \psi'$, one obtains 
\begin{equation}
    S = \frac{N}{\lambda} \mathrm{Tr} \left( - \frac{1}{4} \sum_{I,J} [ X'_I,  X'_J]^2 - \frac{i}{2} \sum_I \bar  \psi' \Gamma^I [X'_I, \psi'] + \dots\right) \ , \label{eq: S_pIKKT in 't Hooft units}
\end{equation}
with no explicit $\lambda$ or $N$-dependence inside the trace. The planar 't Hooft limit corresponds to infinite $N$ and fixed $\lambda$. While in IKKT the dependence on the 't Hooft coupling factors out,
 the presence of the mass-deformation  renders the dependence on $\l$  non-trivial.



Polarized IKKT is a matrix integral, whose classical local minima are given by configurations satisfying
\begin{equation}
    \psi = 0, \qquad X_p = 0 \,, \qquad X_i = \frac{3 \mu}{8} L_i \,, \;\;\mbox{with} \qquad [L_i, L_j] =  i \epsilon_{ijk}L_k \ .  \label{eq: local minima of pikkt}
\end{equation}
The last condition implies that $L_i$ have to form a representation of $SU(2)$, which may be reducible. A generic representation contains several different irreducible  representations labeled by their spin $s$,  which have dimension $N_s$ and appear $n_s$ times. The number of such inequivalent representations is the number of ways to write  $N$ as a sum of integers,  $N = \sum_s n_s N_s$, and is thus given by $p(N)$, the number of partitions of $N$.  
The so-called `trivial vacuum'  corresponds to the minimum with $N_s=1, n_s=N$.

 Interestingly, the same $SU(2)$ structure that governs the minima of the pIKKT potential also appears%
\footnote{Note that the large $N$, fixed $\lambda$ limit of the polarized IKKT integral cannot be directly studied using the saddle-point analysis discussed above. Indeed, the entropic effect due to the large number of variables could completely change the saddle. As a simple example, the large $d$ integral $\int d^d x  f(|x|)e^{-d x^2}$ cannot be directly studied using the saddle-point approximation around $x = 0$, since the entropy from the measure $d^d x = |x|^{d-1}d|x|$ shifts the saddle-point to $|x| = 1/\sqrt{2}$.} in the computation of protected observables of the matrix model using localisation. Consider the protected operator
\begin{equation}
    \phi = X_3 -  i X_{10} \ , 
\end{equation}
which is invariant under half the supersymmetries.\footnote{This operator is the analog of the chiral primary operators in super-conformal field theories formed from the letters $Z = z^I X_I$ where $z^I$ is a null vector transforming under the $R$-symmetry group. Here, we choose one specific combination which has a non-zero overlap with the $SO(3) \times SO(7)$ singlet representation.}
Computing the expectation value of any gauge-invariant function of this variable
using supersymmetric localization \cite{Komatsu:2024ydh}, the end result takes the form
\begin{equation}
    \langle f(\phi) \rangle = \frac{1}{Z} \sum_\mathcal{R} \int [dM]_\mathcal{R} f\left(\frac{3 \mu}{8} L_3 - i \mu M\right) \ e^{- S_\mathrm{loc}(M)} \ , \label{eq: localization result}
\end{equation}
where the partition function $Z$ is given by the same expression, but without the $f$ insertion, and  the sum over $\mathcal R$ runs over all possible representations of $SU(2)$. Note that the localization locus is given by a shift of the minima \eqref{eq: local minima of pikkt} of the pIKKT potential by a diagonal matrix $M$, which  is constrained to commute with the $SU(2)$ generators and parametrizes the moduli space of supersymmetric configurations that contribute.  $S_\mathrm{loc}$ is a known function of $M$, which includes a complicated one-loop determinant factor. We refer the reader to \cite{Komatsu:2024ydh} for explicit expressions.

From the point of view of supersymmetric localization, it is very natural to break up this sum and consider individual saddle contributions, by defining
\begin{equation}
    \langle f(\phi)\rangle_\mathcal{R} \equiv \frac{1}{Z_\mathcal{R}} \int [dM]_\mathcal{R} f\left(\frac{3 \mu}{8} L_3 - i \mu M\right) e^{- S_\mathrm{loc}(M)} \ , \label{eq: protected observables}
\end{equation}
where $Z_\mathcal{R}$ is the same expression without the insertion. In the large $n_s$ limit, where we restrict for simplicity to a single irrep $s$ \eqref{eq: regime of validity}, this one-matrix integral involves infinitely many variables, and it can be described by a continuous density $\rho_s(x)$ that solves a saddle-point equation. When $\rho_s$ is found, \eqref{eq: protected observables} reduces to a simple integral involving this density. In particular, for single-trace expectation values, the expression simplifies at large $n_s$ and $N_s$ to 
\begin{equation}
    \left\langle \operatorname{Tr}\phi^{2k}\right\rangle_{\mathcal R} \to \frac{16\mu^{2k}}{3 (2k+1)} \int dx \ \mathrm{Re} \left( \frac{3N_s}{16} + i x \right)^{2k+1}  \rho_s(x) \ . \label{eq: Trphi2k holo regime}
\end{equation}
Please consult the appendix \ref{app: polarized ikkt multipoles} for details. 

Thus, we see that the sum over the saddles $\mathcal{R}$ makes an appearance in the matrix model localization calculation. Below, we show that this structure persists at the level of the gravity dual, in the sense that one can assign a  supersymmetric dual gravity solution to each local minimum. 


\subsubsection*{Backreacted geometries dual to polarized IKKT}

As shown in \cite{Komatsu:2024bop}, it is possible to find all Euclidean type IIB supergravity solutions that have the same number of supersymmetries as the pIKKT minima, have $SO(3) \times SO(7)$ isometry, asymptote to the expected 3-form flux and  are smooth in the interior. These geometries (cf. appendix \ref{app: polarized ikkt solution}) can be written as
\begin{equation}
    ds^2 = f(\rho,z)^2 (d \rho^2 + dz^2) +  R_2(\rho, z)^2 d\Omega_2^2 + R_6(\rho,z)^2 d \Omega_6^2 \ , \label{eq: geometry easily written}
\end{equation}
where $f,R_2$ and $R_6$ can all be expressed in terms of a single function $V(\rho,z)$  - henceforth called `the potential' - that solves a simple partial differential equation
\begin{equation}
    \partial_z^2 V + \frac{2}{\rho} \partial_\rho V + \partial_\rho^2 V = 0 \ . \label{eq: electrostatic problem}
\end{equation}
This equation can be interpreted as a Laplace equation written in cylindrical coordinates for $\mathbb R^4$, where $z$ plays the role of the `height' and $\rho$ is the radial coordinate in $\mathbb R^3$. The potential $V$ is then fully determined by the electrostatic boundary conditions. As shown in \cite{Komatsu:2024bop}, positivity of the metric components, smoothness and the requirement that $F_3 \to - i \mu d x^1 \wedge dx^2 \wedge dx^3$ asymptotically completely fix the allowed boundary conditions for $V$, which turn out to be in one-to-one correspondence with  classical local minima of the matrix integral. These boundary conditions can be simply expressed via an electrostatics analogy: the tangential components of the electric field derived from the potential $V$ should vanish on a set of conducting 3-dimensional balls, placed at arbitrary heights on the $z$-axis, while the jump in the normal component equals the charge density of the respective ball. Each ball of charge $Q_s$ and placed at height $z_s$ in the electrostatic problem is mapped to an irreducible representation of size $N_s \propto z_s$ appearing $n_s \propto Q_s$ times in the local minimum, as shown in the diagram below.

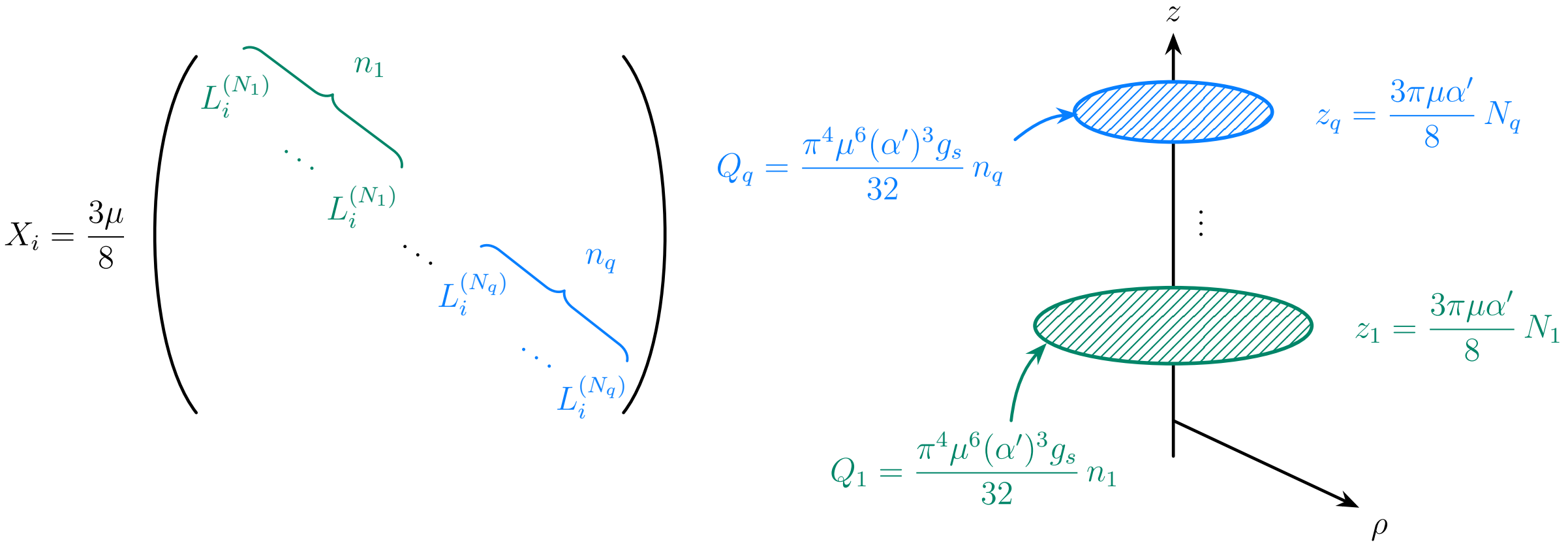
\begin{figure}[ht]
\centering
\resizebox{\textwidth}{!}{%
\begin{tikzpicture}[
  line cap=round,
  line join=round,
  >=Stealth,
  every node/.style={font=\large},
  group brace/.style={
    decorate,
    decoration={brace,amplitude=6pt},
    line width=0.9pt
  }
]


\node at (0,2.8)
  {$X_i=\dfrac{3\mu}{8}$};

\draw[line width=1.1pt]
  (1.65,5.05)
  .. controls (0.95,4.15) and (0.95,1.45) ..
  (1.65,0.55);

\draw[line width=1.1pt]
  (7.05,5.05)
  .. controls (7.75,4.15) and (7.75,1.45) ..
  (7.05,0.55);

\node[text=blockgreen] at (2.15,4.55)
  {$L_i^{(N_1)}$};

\node[text=blockgreen] at (2.95,3.85)
  {$\ddots$};

\node[text=blockgreen] at (3.75,3.15)
  {$L_i^{(N_1)}$};

\node at (4.45,2.65) {$\ddots$};

\node[text=blockblue] at (5.15,2.05)
  {$L_i^{(N_q)}$};

\node[text=blockblue] at (5.95,1.35)
  {$\ddots$};

\node[text=blockblue] at (6.65,0.75)
  {$L_i^{(N_q)}$};

\draw[group brace,blockgreen]
  (2.25,5.15) -- (4.25,3.65)
  node[midway,above right=7pt,text=blockgreen] {$n_1$};

\draw[group brace,blockblue]
  (5.25,2.65) -- (7.10,1.20)
  node[midway,above right=7pt,text=blockblue] {$n_q$};


\begin{scope}[xshift=14cm]

\draw[->,line width=1.1pt]
  (0,0) -- (0,5.35)
  node[above] {$z$};

\draw[->,line width=1.1pt]
  (0,0.45) -- (2.35,-0.65)
  node[below right] {$\rho$};

\path[fill=white,draw=none]
  (0,1.65) ellipse[x radius=1.75,y radius=0.48];

\path[
  pattern=north east lines,
  pattern color=blockgreen
]
  (0,1.65) ellipse[x radius=1.75,y radius=0.48];

\draw[blockgreen,line width=1.3pt]
  (0,1.65) ellipse[x radius=1.75,y radius=0.48];

\path[fill=white,draw=none]
  (0,4.35) ellipse[x radius=1.25,y radius=0.38];

\path[
  pattern=north east lines,
  pattern color=blockblue
]
  (0,4.35) ellipse[x radius=1.25,y radius=0.38];

\draw[blockblue,line width=1.3pt]
  (0,4.35) ellipse[x radius=1.25,y radius=0.38];

\node at (0.35,3.05) {$\vdots$};

\node[anchor=west,text=blockgreen] at (2.15,1.65)
  {$z_1=\dfrac{3\pi\mu\alpha'}{8}\,N_1$};

\node[anchor=west,text=blockblue] at (1.65,4.35)
  {$z_q=\dfrac{3\pi\mu\alpha'}{8}\,N_q$};

\node[anchor=east,text=blockgreen] at (-0.55,-0.15)
  {$Q_1=\dfrac{\pi^4\mu^6(\alpha')^3g_s}{32}\,n_1$};

\draw[->,blockgreen,line width=1.1pt]
  (-2.05,0.45)
  to[bend left=18] (-1.60,1.43);

\node[anchor=east,text=blockblue] at (-2.00,3.70)
  {$Q_q=\dfrac{\pi^4\mu^6(\alpha')^3g_s}{32}\,n_q$};

\draw[->,blockblue,line width=1.1pt]
  (-2.00,4.00)
  to[bend left=18] (-1.20,4.32);

\end{scope}

\end{tikzpicture}%
}
\caption{Map between local minima of the matrix integral and boundary conditions for the electrostatics problem derived from  gravity}
\label{eq: saddle-geometry map}
\end{figure}

Asymptotically, the solution for the potential $V$ can then be organized in a multipole expansion (see appendix \ref{app: polarized ikkt multipoles}),
\begin{equation}
    V(\rho,z) = V_\mathrm{bg}(\rho,z) + \frac{1}{4 \pi^2} \sum_{k=0}^\infty \frac{U_{2k+1}(\cos \theta)}{r^{2k+3}} q_{2k+1} \ ,
\end{equation}
where $V_\mathrm{bg}$ is a chosen background potential that accounts for the mass deformation and sources the appropriate 3-form background flux, 
while  $U_{2k+1}$ are spherical harmonics on the $S^3$.  Plugging this expansion into the metric and the other fields, one finds these  geometries approach the D-instanton background (given by \eqref{dinstmet} and \eqref{dinstdil} with the $1$ dropped) at large radial distance, suggesting that the mass term acts effectively as a relevant deformation. The on-shell action of these solutions was recently computed in \cite{Guglielmetti:2026esc}.

The multipole coefficients $q_{2k+1}$ are fixed dynamically, after solving the electrostatics problem with the specified boundary conditions (see figure \ref{eq: saddle-geometry map}). More precisely, let us denote by $f_s(\rho)$, the charge density of ball $s$ along the $\rho$-axis, appropriately integrated over a two-dimensional transverse planar slice (see appendix \ref{app: polarized ikkt multipoles}). It can then be shown that the multipoles are related to these densities $f_s$ as
\begin{equation}
    q_{2k+1} = 4 \sum_s \int_0^{\rho_s} d \rho  \ \mathrm{Re} [(z_s + i \rho)^{2k+1}] f_s(\rho) \ . \label{eq: multipoles}
\end{equation}
The above map between supergravity solutions and the electrostatics problem assumed that the gravity approximation was valid near the conducting balls, a condition that needs to be checked separately. Before discussing it, we would like to review a very interesting and simple relation between the density of eigenvalues in the large $N$ matrix models and the charge density in the gravitational electrostatics problem uncovered in \cite{Najafian:2026wld}.


\subsubsection*{A holographic relation}

In \cite{Komatsu:2024ydh}, it was shown that the density of eigenvalues $\rho_s$ and the charge density of the electrostatic problem $f_s$ satisfy the same equation and constraints. Namely the large $N$ saddle-point of the localization result for $\rho_s$ leads to the same integral equation as the constancy of the potential on the conducting balls constraining $f_s$. Relating the prefactors appearing in both equations, one is led to identify
\begin{equation}
    \rho (x) = \frac{64}{\pi^3 \mu^5 \alpha'^2 g_s} f(r) \,, \qquad x = \frac{r}{2 \pi \mu \alpha'} \ . 
\end{equation}
Using this identification of parameters and comparing \eqref{eq: protected observables} with \eqref{eq: multipoles} one obtains an identity \cite{Najafian:2026wld}
\begin{equation}
\left\langle \operatorname{Tr}\phi^{2k}\right\rangle_{\mathcal R}
    =
    \frac{2^8}
    {3g_s\pi^4\alpha'^3\mu^7}
    \frac{q_{2k+1}}
    {(2k+1)(2\pi\alpha')^{2k+1}} \ . \label{eq: matching multipoles and loc}
\end{equation}
This equation relates the coefficients of the asymptotic expansion of $V$, which determine the asymptotic behaviour of the supergravity solution, to the expectation values of single-trace operators in the matrix model. As we will show in section \ref{holographic_vevs}, these coefficients enter the asymptotic expansion of the supergravity fields precisely as the holographic dictionary predicts for the expectation values of the dual operators.



\subsubsection*{Regime of validity} 

As we already mentioned, in order for the electrostatics problem to describe the classical gravitational solutions it was derived from, one needs to additionally check that the supergravity approximation is valid in the deep interior of the polarised solutions, in the vicinity of the `conducting balls'. 
%
The classical supergravity solution is reliable if both the quantum gravity  and the string corrections are small. This amounts to checking that the dilaton is everywhere small and that the curvature and gradients are much smaller than the string scale. 

To discuss the regime of validity, following \cite{Komatsu:2024bop}, we restrict to a single ball of charge $Q_s$, placed at height $z_s$  and introduce the parameter $\xi$, defined as 
\begin{equation}
    \xi \equiv \frac{\lambda}{N_s^6} \ . \label{eq: xi definition}
\end{equation}
The reason for defining this parameter is that it naturally appears in the supersymmetric localization result. More precisely, as shown in \cite{Komatsu:2024ydh}, the saddle-point equation for the eigenvalue density can be written in a way that depends non-trivially only on this precise combination $\xi$. On the other hand, as shown in \cite{Komatsu:2024bop}, it parametrizes the ratio $z_s / \rho_s$ in the electrostatic problem, where $\rho_s$ is the radius of ball $s$. This implies that $\xi$ is invariant under scaling, a fact that will be useful in our analysis (section \ref{sec:scaling_similarity_D_instanton_background}). 

The previous work \cite{Komatsu:2024bop,Komatsu:2024ydh} discusses in detail the conditions needed on the matrix model parameters ${N,\lambda, \xi}$ to obtain a trustworthy supergravity solution. In particular, one needs a large degeneracy of the representations, $n_s \gg 1$, in addition to the expected strong 't Hooft coupling. At least two interesting regimes have a classical supergravity dual\footnote{In fact, the trivial vacuum can be thought of as the limiting case of the fixed $\xi$ limit where $\xi \to \lambda$. This is the perspective we will use most of the time.}, 
\begin{equation}
\begin{tabular}{r@{: }l}
The fixed $\xi$ limit & $N \to \infty, \ \ \lambda \gg 1, \ \ \xi \sim \mathcal{O}(1)$ \\[5pt]
The trivial vacuum    & $N \to \infty, \ \ \lambda \gg 1, \ \ \xi = \lambda$
\end{tabular}
\label{eq: regime of validity}
\end{equation}
The above conditions ensure that the curvature and the dilaton do not become large in the interior of the solution. As we already mentioned, asymptotically the metric, the axion and the dilaton of the polarized IKKT supergravity solutions \eqref{eq: geometry easily written} precisely agree with those of the decoupled D-instanton background,
%
which leads one to expect stringy effects at large radii. To see why supergravity breaks down there, it is not sufficient to look at the geometrical invariants built from the string frame metric, as they accidentally vanish. 
Instead, we need to require that the dilaton gradients are much smaller than the string scale
\begin{equation}
    \alpha' g_{(s)}^{\mu \nu} \partial_\mu \Phi \partial_\nu \Phi \ll  1  \;\;\;\;\;\;\Rightarrow\;\; \;\;\;\; r \ll \frac{r_S^2}{\sqrt{\a'}} \sim \lambda^{1/4} \mu \alpha' \ .
    \label{graddil}
\end{equation}
%
%
Thus, as expected one cannot trust the supergravity approximation too close to the boundary. 

On the other hand,  the interior of the geometry, where the mass deformation takes over,  is very different from the D-instanton one. It is interesting to ask at what values of $r$ do the effects of the mass deformation become important. The geometry is insensitive to the mass when $r$ is far from the disk $r \gg \rho_s$. This can be seen directly $r \gg \mu \alpha' \lambda^{1/6}$ for $\xi$ held fixed, or $r \gg \mu \alpha' \lambda^{1/5}$ for the trivial vacuum. However, the solution is not reliable in the far asymptotics. 

\begin{figure}[!ht]
\centering
\begin{tikzpicture}[
    x=1cm,
    y=1cm,
    font=\small,
    text=ink,
    >=Latex,
    boundary/.style={
        line width=0.85pt,
        dash pattern=on 3pt off 2pt
    },
    region/.style={
        align=center,
        inner sep=2pt
    },
    scale label/.style={
        font=\normalsize,
        fill=white,
        rounded corners=1.5pt,
        inner xsep=4pt,
        inner ysep=2pt
    }
]

\def\cutoff{2.40}
\def\displayradius{2.90}

\foreach \shift/\inner/\power/\heading in {
    0/0.95/6/{(a) Fixed $\xi$},
    7.2/1.50/5/{(b) Trivial vacuum}
}{
    \begin{scope}[shift={(\shift,0)}]

        \node[font=\bfseries] at (0,3.45) {\heading};

        \fill[stringfill]
            (0,0) circle (\displayradius);

        \path[
            pattern=north east lines,
            pattern color=stringline!25
        ]
            (0,0) circle (\displayradius);

        \fill[sgfill]
            (0,0) circle (\cutoff);

        \fill[corefill]
            (0,0) circle (\inner);

        \draw[boundary,sgline]
            (0,0) circle (\cutoff);

        \draw[boundary,coreline]
            (0,0) circle (\inner);

        \node[region,text=coreline!80!black] at (0,0)
            {pIKKT\\interior};

        \pgfmathsetmacro{\midradius}{(\inner+\cutoff)/2}

        \node[region,text=sgline!85!black]
            at (0,\midradius)
            {IKKT\\supergravity};

        \node[
            region,
            text=stringline!85!black,
            fill=stringfill
        ] at (0,2.66)
            {Stringy region};

        \draw[->,line width=0.8pt,ink]
            (15:2.72) -- (15:3.45)
            node[right] {$\dfrac{r}{\mu\alpha'}$};

        \node[
            scale label,
            text=coreline!80!black
        ] at (270:\inner)
            {$\lambda^{1/\power}$};

        \node[
            scale label,
            text=sgline!85!black
        ] at (270:\cutoff)
            {$\lambda^{1/4}$};

    \end{scope}
}

\end{tikzpicture}
\caption{Radial regimes at fixed $\xi$ (left) and in the trivial vacuum
(right). The IKKT supergravity window lies between the pIKKT interior
and the stringy region. Boundary labels indicate the corresponding
scales of $r/(\mu\alpha')$.}
\label{fig: pikkt sugra regions}
\end{figure}
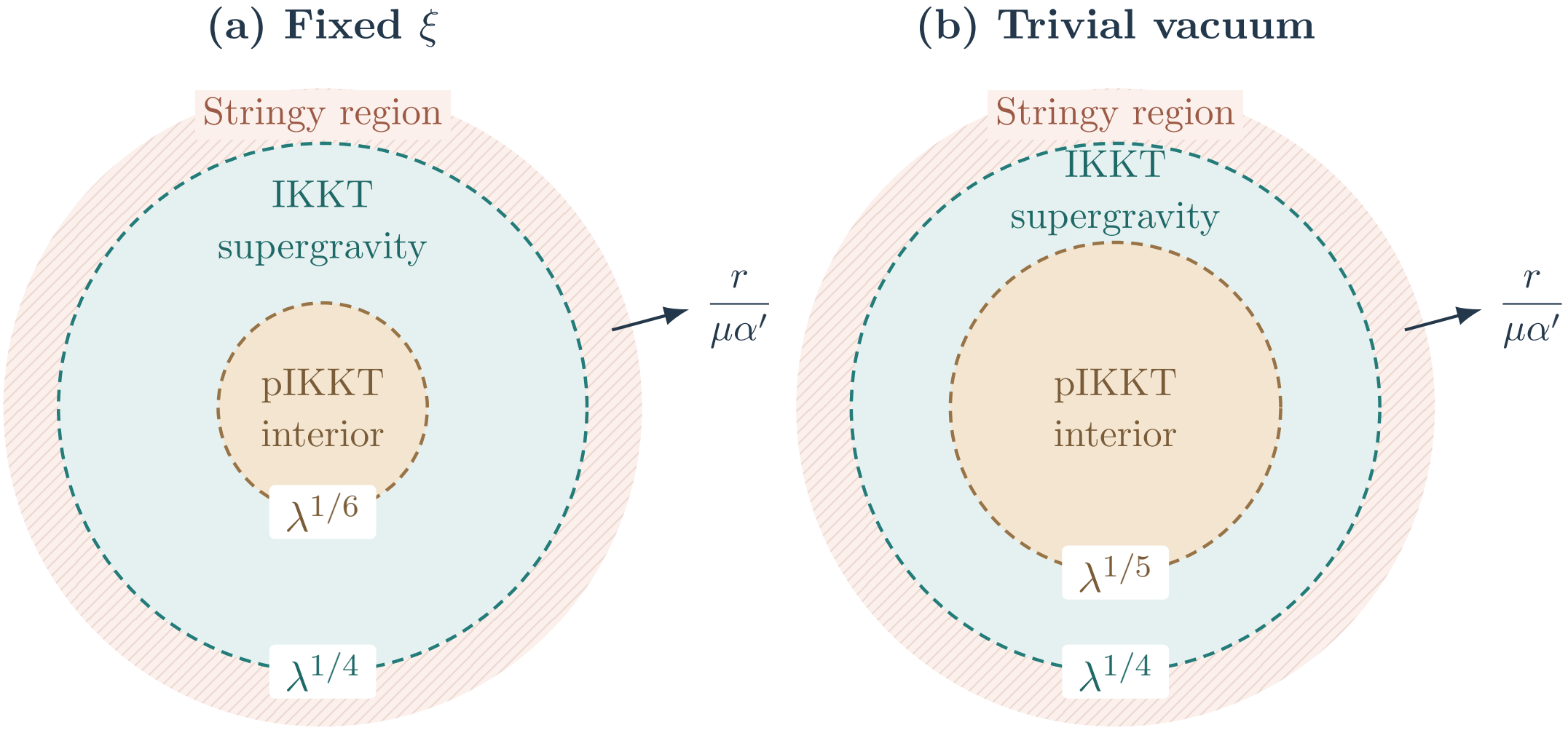

Thus, we find a large region  where supergravity is reliable and the solution is well described by the pure D-instanton background 
\begin{equation}
  \l^{\frac{1}{5} \, \mbox{\tiny{or}} \, \frac{1}{6}} \ll  r \ll \lambda^{1/4} \mu \alpha' \ , \label{eq: non-stringy condition}
\end{equation}
while it becomes stringy in the far asymptotics. This will be important for the holographic analysis in the next section, and is all summarized in figure \ref{fig: pikkt sugra regions}.


\section{Holographic renormalisation of (p)IKKT: generalities}
\label{sec:section_3}

The backgrounds sourced by D$p$-branes for $p<3$ are non-conformal, and thus there is no \emph{a priori} notion of conformal dimension one may use  to classify perturbations around them. Nonetheless, as emphasized in \cite{Biggs:2023sqw}, these backgrounds possess a so-called \emph{scaling similarity}:  a rescaling of the coordinates that changes the supergravity action by an overall factor, leaving the classical equations of motion invariant. This scaling behaviour, which is emergent in the large $N$, strong coupling regime  only (in particular, it is broken by $\a'$ effects) can be used to associate a notion of scaling dimension to the supergravity fields. 

It is important to emphasize that seeing the emergence of this scaling  from the boundary perspective is rather non-trivial \cite{Biggs:2023sqw,Smilga:2008bt,Wiseman:2013cda,Morita:2013wfa}; what is more easily achieved is to derive the scaling exponents, having assumed the existence of a scaling similarity. Also note that only supergravity fields are supposed to correspond to scaling operators under this transformation - providing a natural interpretation of the power-law behaviour of correlation functions obtained in early studies of D0-brane holography \cite{Sekino:1999av,Sekino:2000mg} -  while stringy modes do not: instead, they exhibit exponentially-decaying correlation functions\footnote{See   section~\ref{sec:discussion} for further comments.} \cite{Asano:2003xp,Asano:2004jd}. Interestingly, both behaviours were confirmed  \cite{Hanada:2009ne,Hanada:2011fq}  via numerical tests in the BFSS matrix model.

At the level of the supergravity background, the scaling similarity can be made manifest by using a
mathematical trick. Namely, it was observed in \cite{Boonstra:1997dy,Boonstra:1998mp,Kanitscheider:2008kd} that all  decoupled
non-conformal brane solutions with $p < 3$  are conformal to $\mathrm{AdS}_{p+2} \times S^{8-p}$, with a non-trivial,
dilaton-dependent factor\footnote{This result also holds for D$4$-branes.}. In this so-called `dual' frame, the metric is invariant under  AdS dilatations, while the dilaton shifts by a constant, accounting for the overall rescaling of the action. One may also go a step further and absorb the non-trivial dilaton  into the metric of an auxiliary, higher-dimensional spacetime. More precisely,  \cite{Kanitscheider:2009as} showed that the sector of the ten-dimensional supergravity action containing the metric, the dilaton and the $(8-p)$-form field strength can be obtained from the dimensional reduction of Einstein gravity coupled to an $(8-p)$-form field strength in $10+\bar\theta$ dimensions, where the number of additional dimensions is fixed by requiring that the reduction reproduce the dilaton couplings of the ten-dimensional action. In this higher-dimensional description, the background becomes $\mathrm{AdS}_{p+2+\bar\theta}\times S^{8-p}$, supported by $(8-p)$-form flux through the sphere, and the scaling similarity is simply realized as an isometry of the auxiliary AdS spacetime.



This mathematical trick of uplifting to an auxiliary higher-dimensional AdS$_{d+1}\times S^q$    spacetime is rather useful for constructing the holographic dictionary\footnote{Though it is by no means necessary \cite{Kanitscheider:2008kd,Wiseman:2008qa}.}. First, it  turns the analysis of the supergravity fluctuations around the corresponding D$p$-brane backgrounds into an effective AdS/CFT problem, allowing one to simply borrow results from the extensive AdS/CFT literature.   For example, the relation between the dimension of an operator and that of its corresponding source  implied by scaling similarity simply becomes the standard CFT source-vev relation for an effective boundary dimension $d=p+1+\bar \th$, and can be read off as usual from the asymptotic behaviour of the supergravity fields. Second, as noted in \cite{Kanitscheider:2009as},   the uplift makes the analysis of possible counterterms in holographic renormalization very transparent, and these counterterms naturally satisfy the expected locality, covariance and analyticity  properties.  Last but not least, the fact that the supergravity action can be uplifted in this way shows that there is more structure to the subsector described by supergravity than just scaling similarity: for example, scaling similarity alone would not imply that two-point functions of supergravity fluctuations  vanish unless the scaling dimensions are equal, or the very special structure of three-point functions found in \cite{Bobev:2025idz}.   It may thus be more appropriate to talk about a `generalised conformal structure' valid in the supergravity regime, the Ward identities for which have been written down in \cite{Kanitscheider:2008kd} from a ten-dimensional perspective, and in \cite{Kanitscheider:2009as} from an auxiliary AdS one.  

Despite its usefulness, we emphasize that the dimensional uplift is just a trick for organising the supergravity perturbations, which is unlikely to have a deep physical meaning. In particular, for $p=\{0,-1, 2\}$   the necessary value of $\bar \th$ resulting from the analysis is fractional. Also, as already mentioned, the dimensional uplift does not simplify the analysis of massive string modes in these backgrounds. 

The scaling similarity of the extremal decoupled D$p$-brane backgrounds can be easily seen from \eqref{eq:dpbrgeom}, upon dropping the 1 from the harmonic function: it simply follows from requiring that the metric scale by an overall factor under a rescaling of the  $Dp$ - brane coordinates. 
One readily finds that the radial coordinate should scale as 
\begin{equation}
   ( t, x_i )\mapsto \gamma \, (t, x_i)\, ,\qquad r\mapsto \gamma^{-\frac 2{5-p}} r \ . 
\end{equation}
Plugging this into the action, one finds it transforms as
\be
 S\mapsto \gamma^{-\bar \theta}S \ , \;\;\;\; \bar \theta = \frac{(3-p)^2}{5-p} \ .
 \label{eq:bar_theta}
\ee
 As mentioned, the D$p$ - brane geometries are conformal to AdS$_{p+2} \times S^{8-p}$, where  the quotient of the radii is 
\begin{equation}
\label{sphadsratio}
    \frac{R_{\mathrm{AdS}_{d+1}}}{R_{{S}^{8-p}}} = \frac{2}{5-p} \ .
\end{equation}
This ratio will remain the same upon dimensional uplift, whereby the AdS factor becomes $d+1 =p+2+\bar \th$ - dimensional. 

We will be interested in the case $p=-1$, which has usually been omitted from the previous analyses in the literature. The scaling similarity argument above is harder to run in this case, as there are no D-brane coordinates to scale, and no curvature radius  to associate to AdS$_1$. In this case, one has two options: either to analytically continue the results  for $p\geq 0$ to $p=-1$, or to perform the dimensional uplift and  derive the value of $\bar \theta$ from this. The two methods give the same result; we present the latter - which is an actual derivation - later in this section. 



The discussion so far concerns the scaling similarities of the pure D-instanton background.  While for $p \geq 0$, the scaling similarity of the $Dp$ - brane backgrounds is expected to manifest itself in the dual quantum theory as a non-trivial scaling of the action and the operators under boundary coordinate rescalings, for $p=-1$ it is not  clear what operation one should perform on the dual IKKT matrix model in order to see its effects\footnote{ This question is likely  related to  understanding the matrix model interpretation of the radial bulk direction.  
}. Moreover, as extensively discussed in the previous section, the pure D-instanton background does not provide a  good setup for holography; instead, one would like to develop the holographic dictionary for pIKKT, which appears to be on a much firmer footing.  It also has the advantage that  the mass deformation $\mu$ gives a matrix model probe for scaling similarity \cite{Biggs:2023sqw}. Nonetheless,  the supergravity solutions dual to pIKKT break the scaling similarity of the pure D-instanton background, so one needs an argument for why this (quasi)symmetry is still a useful organising principle for pIKKT, despite the breaking.


In this section, we set up the bases for the (p)IKKT holographic dictionary. We start in \ref{sec:scaling_similarity_D_instanton_background}, 
 by exhibiting the scaling similarity of the pure D-instanton background. In \ref{calculational setup}, we explain in what sense the scaling similarity survives in the polarised backgrounds, and argue that the asymptotic analysis of the D-instanton background is sufficient also for pIKKT holography. We then review the basics of constructing the holographic dictionary,  closely following the steps used in higher-dimensional examples of AdS/CFT: the (non)linear Kaluza-Klein reduction on the compact space, which we discuss in \ref{sec:KK_reduction_overview}, and various  technical and conceptual issues arising in  the holographic analysis, overviewed in \ref{sec: holo vevs}. In this section,  the level of the discussion is slightly more conceptual, focusing  on  the general structure of the calculations and on the holographic subtleties that arise, leaving the detailed calculations and results to the subsequent sections.

\subsection{Scaling similarity of the D-instanton background and the \texorpdfstring{$\mathrm{AdS}_{\bar \theta+1}$}{AdS} uplift}
\label{sec:scaling_similarity_D_instanton_background}

In this subsection, we  present the dimensional uplift to the auxiliary AdS in the case of  $p=-1$ branes, adapting the calculation of \cite{Biggs:2023sqw}. While one can trivially see that the D-instanton metric \eqref{dinstmet}  has a scaling similarity, it is not possible to determine the value of the  exponent solely via a $10d$ analysis. The uplift to Einstein gravity in $10+\bar\th$ dimensions does allow one to fix it, by providing a set of natural scaling coordinates.

We start by discussing the uplift in the gravity - axidilaton sector, which fixes the scaling similarity exponent, and then  discuss briefly how to add the form fields.


\subsubsection*{Uplifting the gravity - axidilaton sector}

We start from the type IIB Einstein frame action \eqref{eq:axion_IIB_Lagrangian}, restricted to the axidilaton sector. It is natural to dualize the axion to a nine-form, $F_9 = e^{2\Phi} \star d\chi$, as it is the number of D$(-1)$ - branes that is being held fixed.  In terms of the nine-form field strength, the ten-dimensional Einstein-frame action reads \cite{Gibbons:1995vg,Duff:1989ah}

\be
S = \frac{1}{2\kappa_{10}^2}
\int d^{10}x\,\sqrt{g_E}
\left(
    R - \frac{1}{2}(\p\Phi)^2
    - \frac{1}{2\cdot 9!}e^{-2\Phi}F_9^2
\right) \ .
\ee
In the decoupling limit, the background sourced by $N$ coincident D-instantons is given by

\begin{equation}
    d\bar s_E^2 = dr^2 + r^2 d\Omega_9^2 \ , \qquad
    e^{\bar\Phi} = \frac{r_S^8}{r^8} \ , \qquad
    \bar F_9 = 8 r_S^8\, \omega_9 \ ,
    \label{eq:Dinstanton_background}
\end{equation}
where barred quantities refer to the background, $\omega_9$ denotes the volume form of the unit nine-sphere, and $r_S$ is given in \eqref{valrs}.
Equivalently, in terms of the Wick-rotated axion, we have $\bar\chi = e^{-\bar\Phi} = r^8/r_S^8$, up to an additive constant.

Following \cite{Biggs:2023sqw}, we would like to obtain the ten-dimensional action above by dimensional reduction of Einstein gravity in $10+\bar\theta$ dimensions coupled to a nine-form field strength,

\be
S_{10+\bar\theta} =
\frac{1}{2\hat\kappa^2}
\int d^{10}x\,d^{\bar\theta}\eta\,\sqrt{\hat g}
\left(
    \hat R - \frac{1}{2\cdot 9!}\hat F_9^2
\right) \ ,
\label{eq:FR}
\ee
where hats denote $(10+\bar\theta)$-dimensional quantities, and $\hat \kappa^2  = V_\eta \, \kappa_{10}^2$, where $V_\eta$ is the volume of the auxiliary $\bar \theta$ directions. We then  use the reduction Ansatz
\be
d\hat s^2 = e^{-\frac{\bar \th}{4} \s} ds_{E}^2 + e^{2\s} \sum_{a=1}^{\bar \th} d\eta_a^2 \ ,
\ee
where nothing depends on the auxiliary $\eta_a$ coordinates, and the coefficient of the first term has been fixed by requiring the reduction is from higher-dimensional to lower-dimensional  Einstein frame. The number of auxiliary $\eta$ directions is $\bar \th$, \emph{a priori}  unknown, and the nine-form field strengths (with all lower indices) are identified. Matching the coefficient of the gauge kinetic term 
relates $\Phi = -\bar  \th \s $. Finally, matching all the coefficients in the dimensionally reduced action\footnote{For this, it is useful to note that the reduction of the higher-dimensional Ricci scalar is  \be \hat R = 
e^{\frac{\bar\theta}{4}\sigma}
\left[
R_E
+\frac{\bar\theta}{4}\Box\sigma
-\frac{\bar\theta(\bar\theta+8)}{8}
(\partial\sigma)^2\right] \ .\ee }, one finds that $\bar \th= \frac{8}{3}$, which precisely agrees with the $p=-1$ limit of the general formula \eqref{eq:bar_theta}. 

Thus,  the uplift from $10d$ to the auxiliary $10+\bar \th$ - dimensional spacetime  is given by 

\be
d\hat s^2 = e^{\Phi/4} ds_E^2 + e^{-2\Phi/\bar \th} \sum_a d\eta_a^2 \ , \label{fadsuplift}
\ee
where we now wrote the formula in terms  of the $10d$ dilaton. The first term is nothing but the  \emph{dual frame} metric introduced in  \cite{Boonstra:1998mp}, defined as the conformal frame in which the coefficient of the $F_9^2$ term in the action equals that of the Ricci scalar.  In this frame the $10d$ D$p$ - brane background metric is simply AdS$_{p+2} \times S^{8-p}$. 

The dimensional uplift of the D-instanton solution is obtained by plugging \eqref{dinstmet} and \eqref{dinstdil} into \eqref{fadsuplift} and is simply AdS$_{\bar \th+1} \times S^9$

\be
d\hat s^2_{\mathrm{D-inst.}} = 
r_S^2\left( \frac{dr^2}{r^2} + d\Omega^2 _9\right) + \left(\frac{r}{r_S} \right)^6 \sum_a d\eta_a^2 \ . \label{fadsbck}
\end{equation}
Letting $r = r_S\, \left(\frac{r_S}{3\, z} \right)^{1/3}$, or $z= \frac{r_S^4}{3 r^3}$, the metric takes the standard Poincar\'e AdS form
\begin{equation}
    d\hat s^2 \, = \, \frac{r_S^2}{9}\, \frac{dz^2\, +\,\sum_a d\eta_a^2}{z^2} \, + r_S^2\, d\Omega_9^2 \ ,  
    \label{eq:uplifted_solution}
\end{equation}
with precisely the previously-deduced ratio \eqref{sphadsratio} of the sphere and of the AdS radii.

Since the background is effectively AdS$_{\bar \th+1}\times S^9$, fluctuations around it will be labeled by their AdS$_{11/3}$ scaling dimensions and the $S^9$ quantum numbers. The effective `boundary CFT' dimension is $\bar \th = 8/3$. We re-emphasize this is just a book-keeping tool for the scaling similarity of the supergravity modes (only), and there is no dynamical CFT along these dimensions.  



\subsubsection*{Uplifting the remaining forms}

One may also formally extend the uplift to the three- and five-form field strengths of type IIB supergravity. The relevant terms in the Einstein-frame pseudo-action read
\begin{equation}
    S_{F_3,H_3,F_5} =
    \frac{1}{2\kappa_{10}^2}
    \int d^{10}x\,\sqrt{g_E}
    \left(
        \frac{1}{12}e^{-\Phi} H_3^2
        -\frac{1}{12}e^\Phi F_3^2
        -\frac{1}{480} F_5^2
    \right) \ ,
    \label{einstfrforma}
\end{equation}
where
\begin{equation}
    H_3 = dB_2 \ , \qquad  F_3 = dC_2 + \chi dB_2 \ , \qquad
     F_5 = dC_4 + \frac{1}{2} B_2 \wedge dC_2
    - \frac{1}{2} C_2 \wedge H_3 \ .
    \label{axishift}
\end{equation}
Here we have adopted the Euclidean continuation $\chi \mapsto i\chi$ and $B_2 \mapsto iB_2$, which accounts for the relative sign between the kinetic terms of the two three-forms.

Setting aside the shifts in Eq.~\eqref{axishift} for the moment, we can absorb the dilaton dependence of the kinetic terms into the higher-dimensional metric \eqref{fadsuplift} by taking
\begin{equation*}
    \hat H_{3+\alpha} = H_3 \wedge d\eta^1 \wedge \dots \wedge d\eta^\alpha \;, \;\;\;\;\;\;
    \hat F_{3+\beta} = F_3 \wedge d\eta^1 \wedge \dots \wedge d\eta^\beta \ , 
    \end{equation*}
    \be
    \hat F_{5+\gamma} = F_5 \wedge d\eta^1 \wedge \dots \wedge d\eta^\gamma \ . 
\ee
The values of $\alpha$, $\beta$ and $\gamma$ are fixed by requiring that the factors of the  dilaton arising from the higher-dimensional volume element and the contraction of the form indices reproduce those in \eqref{einstfrforma}. We find
\begin{equation}
    \alpha = -\frac{2}{3} \ , \qquad
    \beta = 2 \ , \qquad
    \gamma = \frac{4}{3} \ .
    \label{eq:two_form_fractional_uplift}
\end{equation}
As in \cite{Biggs:2023sqw}, these expressions are understood formally by analytic continuation. The axion, which is Hodge dual to the nine-form, uplifts to a $\bar\theta$-form.  The shifts in \eqref{axishift} can be also taken into account, noting they
are formally compatible with these degree assignments. Moreover, the degree of the uplifted five-form is precisely half the dimension of the auxiliary spacetime.

In what follows, we will use the auxiliary AdS description to construct the counterterms needed for holographic renormalisation and to apply the results of \cite{Bastianelli:1999vm} on non-linear Kaluza--Klein reduction by analytically continuing in the AdS dimension. The form-field perturbations will be studied directly in ten dimensions.

\subsection{Setup for pIKKT holography }
\label{calculational setup}

The above remarks concerning scaling similarity apply to the pure IKKT background and suggest a possible starting point for quantitative tests of holography, through comparisons between gravity predictions and matrix-model calculations. In the absence of dimensionful quantities on the matrix-model side, however, it is not clear how to probe this scaling behaviour directly, even for observables with finite expectation values. For example,  correlators of single-trace `operators' in the matrix model are just a set of numbers, so it is not clear how to see their scaling similarity properties  from this. 


One therefore needs to introduce a scale in the matrix model. One option would be to consider the holographic duals to  `Coulomb branch' configurations of D-instantons, such as the solutions described in \cite{Ciceri:2025wpb} and further studied in section \ref{sec: CB solutions}. 
However, to describe a particular Coulomb branch configuration in the matrix model, one would need the analogue of choosing a state in a field theory. How to implement such a choice in a zero-dimensional matrix
integral remains unclear. 

The way  that \cite{Komatsu:2024bop, Komatsu:2024ydh, Hartnoll:2024csr}  proposed to make sense of matrix model observables is to turn on the mass deformation. Not only do the observables become finite, now it is straightforward to extract the scaling dimensions in the matrix model in terms of their dependence on the mass parameter. To see this, 
define the generating functional
\begin{equation}
    e^{-W[\mu, J]} = \int [dX_I] e^{- (S_\mathrm{pIKKT}[\mu,X] + J O_\Delta)} \ , \label{eq: scaling similarity in pikkt}
\end{equation}
where $\mathcal{O}_\Delta$ is an operator  built from the matrices $X,\psi$ (for example $\mathrm{Tr}[X^\ell]$) of generalized scaling dimension $\Delta$, which we now define. As discussed above, before the  mass deformation, it is not clear what quantity to scale in IKKT in order to see the scaling similarity from the matrix model perspective. After the deformation, one can scale the mass parameter $\mu$ which, according to the gravity analysis, breaks the mysterious quasisymmetry of the IKKT model. As is standard in spurion analysis, one may restore the symmetry by assigning the mass term an appropriate scaling under it. The `dilatation' isometry in the fictitious uplift \eqref{fadsbck} acts as $\eta \to \gamma \eta$, $r \to \gamma^{-1/3}r$. Inspecting the gravity solution, we find that sending $r \to \gamma^{-1/3} r$ sends a solution with mass $\mu$ to the one with mass $\gamma^{-1} \mu$, which implies that $\mu$ scales as a  quantity of mass dimension one with respect to the scaling of the fictitious quantities $\eta$, the only available `boundary' dimensions. Alternatively, one may simply choose the quantity that defines the scaling to be $\mu$ \cite{Biggs:2023sqw}.

A scaling similarity transformation with parameter $\gamma$ thus sends  

\be
\mu \to \gamma^{-1} \mu \;, \;\;\;\;\; \mathcal O_\Delta \to \gamma^{-\Delta} \mathcal O_\Delta\;, \;\;\;\;  J \to \gamma^{\Delta-\bar \theta} J \ . \label{eq: scaling similar transf}
\ee
The first transformation follows from the discussion above, the second defines the scaling similarity dimension of the operator $\O_\D$, while the last term is simply a consequence of the fact that the action transforms as $S \r \g^{-\bar \th} S$ under a similarity transformation. In equations, the generating functional associated to a scaling similar operator thus satisfies

\begin{equation}
    W[\gamma^{-1} \mu, \gamma^{\Delta-\bar \theta} J] = \gamma^{-\bar \theta} W[\mu, J] \ . \label{eq: scaling similar gen functional}
\end{equation}
In particular, this implies
\begin{equation}
    \langle \mathcal O_\Delta \rangle \propto \mu^\Delta \ . \label{eq: spurious vev}
\end{equation}
The spectrum of operators $\mathcal O_\Delta$ of definite scaling dimension $\Delta$ are the (possibly $\mu$-deformed) operators belonging to the BPS multiplets of IKKT. We discuss them and derive their scaling dimensions from supergravity in section \ref{linearized_dictionary}. In the meantime, let us note that the localisation computation of the expectation values of Tr$[\phi^{\ell}]$ discussed in appendix \ref{app: polarized ikkt multipoles} already exhibits the correct scaling similarity dimensions $\D=\ell/3$ that we will later find from a gravity analysis. This is a direct consequence of keeping the parameter $\xi$ \eqref{eq: xi definition} fixed in the saddle point equation of the eigenvalue density.
As explained in section \ref{pIKKT}, fixing $\xi$ is very natural from a gravitational perspective, as it parametrizes a geometric ratio in the bulk, and is thus invariant under scaling $r \to \gamma^{-1/3}r$. It would be interesting to also have a matrix model understanding of this choice. 


\medskip

Let us now discuss the gravitational side. While the breaking of a symmetry by a dimensionful parameter always imposes constraints on the deformed observables, it is important to understand how strong this breaking is in the region where the holographic analysis will be performed, namely at the closest points to the boundary where the supergravity analysis starts to apply,  given by \eqref{graddil}.  We will be denoting this region as the `UV' of the gravitational background, following standard holographic terminology.

The structure of the polarised gravitational backgrounds suggests that the mass deformation behaves as a relevant deformation of pure IKKT, at least in the strong coupling region. We currently do not have a matrix model explanation for this hierarchy, and indeed no  precise notion of UV/IR on the matrix model side\footnote{See, however, \cite{Guan:2026sjw} for a recent proposal of a matrix renormalization group flow, and the discussion of `timeless' holography in \cite{Hartnoll:2024csr}.}. Thus, analogously to  CFTs deformed by a relevant operator, the scaling properties of the UV theory are not washed away by the mass deformations, while scaling operators acquire expectation values that depend on the mass  in a way that reveals their scaling dimension\footnote{Note that the fact that the deformation behaves as a relevant operator is extremely important for this conclusion; had it behaved as an irrelevant one, as is the case for e.g. the holographic duals  to non-commutative SYM \cite{Maldacena:1999mh} or little string theory \cite{Aharony:1998ub}, there would have been an entire reorganisation of the basis of operators \cite{Gross:2000ba} and important changes to their scaling properties. }. 


To make this precise, it is useful to remember that the supergravity background  dual to a relevant deformation of a UV-complete theory (usually taken to be a CFT) captures the entire RG flow, including the UV fixed point.
Thanks to the standard identification between the RG scale and the holographic radial direction, the $r\r \infty$ region - where the holographic dictionary is usually built - corresponds to the UV region of the flow, where the CFT description is valid. In particular, the basis of operators that the asymptotic gravity analysis sees is the basis of operators in the UV CFT. The holographic dictionary is therefore developed for them, and the effects of the relevant deformation can be seen as usual in the asymptotic behaviour of the corresponding fields in the gravity solution. 

This picture, familiar from the study of holographic RG flows, appears to apply perfectly to pIKKT, as indicated by the structure of the  corresponding gravity solutions discussed in section \ref{pIKKT}. The main takeaway of that discussion was that the pIKKT deformation becomes important when approaching the positions of the conducting balls. This happens at $r\sim \mu \alpha' \lambda^{1/6}$ in the fixed $\xi$ regime. Thus, requiring that stringy corrections are also small,  we can use the IKKT supergravity background in the window
\begin{equation}
    \lambda^{1/6}
    \ll \frac{r}{\mu\alpha'}
    \ll \lambda^{1/4} \,, \qquad \xi \ \text{fixed} \ , \label{eq: region of ikkt sugra fixed xi}
\end{equation} 
where the upper limit is simply the requirement to be outside of the asymptotic stringy region.

Since $\l$ is taken to be very large, this  ensures there exists a large region of the space where  the scaling similarity properties of the background are valid and the pure IKKT analysis applies. It is in this region that our analysis in the next section applies. 
As is standard in holography, this purely asymptotic analysis will allow us to identify the coefficients of the supergravity fields that encode the expectation values of the dual matrix model operators; the actual values thereof are fixed via intricate regularity conditions in the interior\footnote{As we will discuss in section \ref{sec: ward id in ikkt}, this is true of most operators, except those whose expectation values are fixed by a Ward identity, which in holography is implemented via a purely asymptotic analysis. }, worked out in \cite{Komatsu:2024bop}. 

In the following sections, we therefore proceed to building the holographic dictionary for \emph{pure} IKKT.   We will be  classifying the various supergravity perturbations according to their $SO(10)$ representation and scaling similarity dimension, which is well-defined in the pure D-instanton background. 
As just explained, these labels will also be valid in the deformed backgrounds, since  scaling similarity is still valid in the asymptotic region defined by \eqref{eq: region of ikkt sugra fixed xi}.

At a concrete, computational level,  the $SO(10)$ and scaling similarity  labels of the fields will be acceded to via a KK reduction on $S^9$ and solving the resulting lower-dimensional equations of motion, as is standard in holography and is reviewed in the next section.  We will then use the $SO(10)$ representation to identify operators in pure IKKT that correspond to these supergravity modes, and use the supergravity analysis to assign to them scaling similarity dimensions.

\subsection{Kaluza--Klein reduction of the supergravity fluctuations}
\label{sec:KK_reduction_overview}

As is standard in top-down models of holography, in order to  build the holographic dictionary one needs to first reduce the higher-dimensional theory of gravity on the compact space, which in our case is a nine-sphere, $S^9$. In this subsection, we review the general procedure for the  KK reduction, particularised to our case, and explain the general structure of the results, leaving the detailed analysis of the spectrum  and the match to the matrix model results to section \ref{linearized_dictionary}. 

We perform the general perturbative analysis by expanding the metric in a frame in which the background metric takes the form $\mathrm{AdS}_{d+1} \times S^9$, which can either be the dual frame in ten dimensions (for $d=0$) or the auxiliary  AdS metric with $d=8/3$.  In the former case, the action is the dual frame action \eqref{eq:10d_action}, which is slightly different from the standard AdS$_{d+1}\times S^q$ one; in the latter,  one deals with the standard AdS$_{d+1} \times S^q$ action -  intensely studied in the literature -  but for a rather peculiar value of $d$. More details will be given in the corresponding section, the goal of this one being to  simply review the general  strategy for the dimensional reduction. We start by discussing the KK reduction to linear order, and then indicate the procedure at quadratic  and higher ones.

\subsubsection*{Linearised analysis}

The various fields are expanded into their background value (here denoted by a bar) and fluctuations around it. For example, in the case of the metric, we write

\be
g_{\mu\nu} = \bar g_{\mu\nu} + h_{\mu\nu} \ ,
\ee
where $\mu,\nu$ are ten-dimensional (or, $10+\bar \theta$ - dimensional) indices.

The fields with spin are then divided into components that are along the AdS direction(s) - in our case,  $r$ - and ones that are along the sphere directions $(i, j, \ldots)$. For example, in the case of the metric, one splits it into scalar ($h^r_r$), vector ($h_{ri}$) and tensor $(h_{ij})$ components with respect to the sphere directions.  Each component is then expanded into the appropriate spherical harmonics: scalar ($Y^{(\ell)}$), vector ($Y^{(\ell)}_i$), tensor ($Y^{(\ell)}_{(ij)}$), etc., reviewed in appendix \ref{spherical-harmonics}. Since the vector and tensor harmonics are transverse and, if applicable, traceless\footnote{Since the background metric takes the form $\mathrm{AdS}_{d+1} \times S^q$, the background covariant derivative restricted to indices `$i$' is the same as the sphere covariant derivative. 
}

\be
\bar \nabla^i Y_{(ij)}^{(\ell)} =0 \;, \;\;\;\;\; \bar g^{ij}  Y_{(ij)}^{(\ell)} =0 \;, \;\;\;\;\; \bar \nabla^i Y_{i}^{(\ell)} =0 \ , 
\ee
it is  useful to first perform a TT decomposition of the various metric components 
 with respect to the sphere. For example, in the case of the metric perturbation along the compact directions, $h_{ij} (r,x^i)$, one can decompose it as

\be
h_{ij} = h^{TT}_{ij} + \nabla_i A_j^T + \nabla_j A^T_i + \left(\nabla_i \nabla_j - \frac{1}{9} \bar g_{ij} \Box \right) B +  \frac{1}{9} \bar g_{ij} h^k_k \ , \label{sphmet}
\ee
where $h^{TT}$ is transverse $(\bar \nabla^i h_{ij}^{TT} =0 )$ and traceless, $A_i^T$ is a transverse vector, while $B$ and $h^k_{\ k}$ are scalars. Each of them can be decomposed into spherical harmonics of the corresponding kind. 
Their $\mathrm{SO}(10)$ representation content is captured by the Young diagrams  

\medskip

\begin{figure}[!ht]
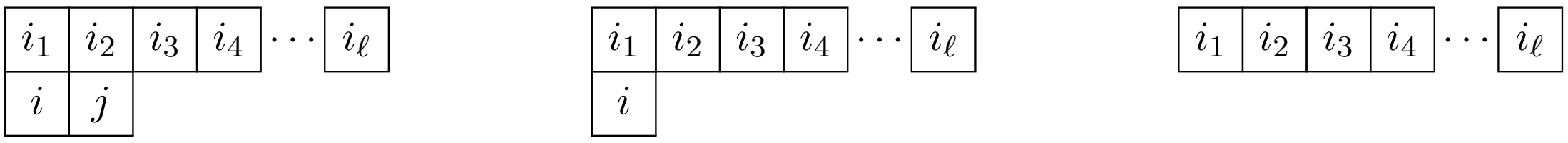

\centering
\ytableausetup{boxsize=1.5em,centertableaux}

\begin{subfigure}[b]{0.32\linewidth}
    \centering
    \begin{ytableau}
        i_1 & i_2 & i_3 & i_4 & \none[\cdots] & i_\ell \\
        i & j
    \end{ytableau}
    \caption{Tensor harmonics}
    \label{young:tensor}
\end{subfigure}
\hfill
\begin{subfigure}[b]{0.32\linewidth}
    \centering
    \begin{ytableau}
        i_1 & i_2 & i_3 & i_4 & \none[\cdots] & i_\ell \\
        i
    \end{ytableau}
    \caption{Vector harmonics}
    \label{young:vector}
\end{subfigure}
\hfill
\begin{subfigure}[b]{0.32\linewidth}
    \centering
    \begin{ytableau}
        i_1 & i_2 & i_3 & i_4 & \none[\cdots] & i_\ell \\
        \none
    \end{ytableau}
    \caption{Scalar harmonics}
    \label{young:symmetric_traceless}
\end{subfigure}

\caption{Young diagrams for the $\mathrm{SO}(10)$ representations
of tensor, vector and scalar harmonics on $S^9$. The first row
of each diagram contains $\ell$ boxes.}
\label{young:harmonics}
\end{figure}

\noindent and their eigenvalues are given in appendix \ref{spherical-harmonics}, together with other properties.  All fields in type IIB supergravity can be similarly decomposed into TT modes on the sphere, which are in turn expanded in terms of the corresponding spherical harmonics.

Of course, not all modes that follow from the above decomposition are physical, due to gauge redundancies. For example, in the TT decomposition \eqref{sphmet}  of the  metric along the sphere, $A^T$ and $B$ can be shifted by diffeomorphisms. One may choose to either work in terms of gauge-invariant variables, as \cite{Skenderis:2006uy} did\footnote{The advantage of doing so is that most gravity solutions one would like to interpret holographically are not usually in a gauge that is convenient for performing the linearised analysis, such as  the de Donder one we use.  }, or fix a gauge.  
Note that  the gauge condition

\be
\bar \nabla^i h_{ij}^{ST} =0 \;, \;\;\;\;\;\; h_{ij}^{ST} \equiv h_{ij} - \frac{1}{9}\, \bar g_{ij} h
\label{eq:gauge_condition_1}
\ee
sets both of these modes to zero, and thus the corresponding harmonics drop out of the metric expansion, leading to important simplifications. We will henceforth adopt this gauge condition - sometimes known as de Donder gauge -  for the metric perturbation. Similar gauges  are adopted for the $(ir)$ components of the metric perturbation
\begin{equation}
    \bar \nabla^i h_{ir} = 0  \ ,
    \label{eq:gauge_condition_2}
\end{equation}
and for the $p$-form gauge fields
\be
\bar \nabla^i B_{r i} = \bar \nabla^i C_{r i}= \bar \nabla^i C_{rijk} = 0 \ , 
\ee
\be
\bar \nabla^i B_{ij} = \bar \nabla^i C_{ij}= \bar \nabla^i C_{ijkl}  = 0 \ . 
\ee
%
An important question is whether the gauge-fixing conditions presented above fully fix the gauge, i.e. whether the only solution to \eqref{eq:gauge_condition_1} is zero. The answer is mostly yes, except for some low angular momentum  modes, such as
 $Y_i^{(\ell=1)}$. The latter are nothing but the 45 Killing vectors of the $S^9$, so such residual transformations need to be kept track of. We discuss this in detail in section \ref{residual_diffeos}.

The analysis then proceeds by writing down the linearised equations of motion around the background \eqref{eq:Dinstanton_background} and splitting them, too, first into sphere and AdS components, and subsequently   into TT, T and scalar components. Given the orthogonality properties of the spherical harmonics, each such component needs to vanish separately. This results in some constraints and some second order (in $r$) equations of motion, with power law solutions.  One needs to diagonalize these equations. The structure of the linearized equations of motion becomes particularly transparent upon uplifting to $\mathrm{AdS}_{\bar\theta+1}\times S^9$, where the dilaton profile is reabsorbed into the higher-dimensional metric. As discussed above, the metric and axidilaton sector is then described by Einstein gravity in $10+\bar\theta$ dimensions coupled to an eight-form potential, with action given in Eq.~\eqref{eq:FR}. The Kaluza--Klein reduction of this system was carried out in general dimensions, up to second order in the fluctuations, in \cite{Bastianelli:1999vm}.

In the scalar sector, the AdS isometries constrain the derivative terms to appear through the auxiliary AdS Laplacian, reducing the problem to the diagonalization of a constant mass matrix for each $\ell$. In the scalar sector, each of the resulting fields satisfies a massive Klein--Gordon equation in $\mathrm{AdS}_{1+\bar\theta}$, subject to the restriction that the fields are independent of the auxiliary boundary coordinates. In terms of the Poincar\'e radial coordinate $z\propto r^{-3}$, we thus recover the familiar asymptotic behavior
\begin{equation}
    z^\Delta \ , \qquad z^{\bar\theta-\Delta} \ ,
\end{equation}
where $\bar\theta=8/3$ and $\Delta$ is the scaling similarity dimension of the corresponding matrix-model operator. For example, as we will see in Sec.~\ref{Linearized_Analysis}, the four radial powers of the dilaton fluctuation in Eq.~\eqref{eq:KK_dilaton} can be grouped into two pairs, $(r^{-\ell},r^{\ell-8})$ and $(r^{-\ell-16},r^{\ell+8})$. Using $z\propto r^{-3}$, we recognize two scalar towers of scaling similarity dimensions $\ell/3$ and $(\ell+16)/3$, respectively.

Massive $p$-forms in $\mathrm{AdS}_{1+\bar\theta}$ behave asymptotically as $z^{\Delta-p}$ and $z^{\bar\theta-\Delta-p}$. This structure can also be understood directly in ten dimensions through scaling similarity. Consider, for instance, the two-form fields $B_2$ and $C_2$ in the dual-frame action in Eq.~\eqref{eq:10d_action}. Under the rescaling $r\mapsto\gamma^{-1/3}r$, the dual-frame metric is invariant, while $e^{\bar\Phi}\mapsto\gamma^{8/3}e^{\bar\Phi}$. Requiring that the action transform as $S\mapsto\gamma^{-8/3}S$ then fixes

\begin{equation}
    B_2\mapsto\gamma^{2/3}B_2 \ , \qquad
    C_2\mapsto\gamma^{-2}C_2 \ . 
    \label{eq:B2_C2_scaling}
\end{equation}
Recalling that an operator of scaling similarity dimension $\Delta$ and its source scale as $\gamma^{-\Delta}$ and $\gamma^{-(\bar\theta-\Delta)}$, respectively, we can deduce the corresponding radial behavior of the Kaluza--Klein modes of $B_{ij}$ and $C_{ij}$,
\be
    B_{ij}\sim r^{-2-3\Delta} \, , \;
    r^{-2-3(\bar\theta-\Delta)} \;;\;\;\;\;\;\;
    C_{ij}\sim r^{6-3\Delta} \, ,\;
    r^{6-3(\bar\theta-\Delta)} \ . 
\ee
Using $z\propto r^{-3}$, we see that these radial powers are precisely of the form $z^{\Delta-p}$ and $z^{\bar\theta-\Delta-p}$, with $p=-2/3$ for $B_{ij}$ and $p=2$ for $C_{ij}$, in agreement with the formal uplift discussed in Eq.~\eqref{eq:two_form_fractional_uplift}. As we will see in Sec.~\ref{Linearized_Analysis}, this allows us to read off the scaling similarity dimensions of the dual operators directly from the ten-dimensional analysis.

Although the uplift is not strictly necessary for diagonalizing the linearized equations of motion, it considerably simplifies the analysis. A further advantage of working in $\mathrm{AdS}_{1+\bar\theta}$ is that we can directly apply the general procedure for holographic renormalization developed in \cite{Skenderis:2002wp, Bianchi:2001kw, deHaro:2000vlm}.

\subsubsection*{Quadratic order}

The linearised analysis described above is sufficient for reading off the spectrum of operator dimensions, computing two-point functions and determining operator expectation values, as long as the latter are not affected by mixing with multi-trace operators. However, if one is interested in computing higher-point functions or expectation values in the presence of such mixing, one needs to work out the
Kaluza--Klein reduction to non-linear order.

This is in principle a straightforward, if tedious, exercise, explained for example in \cite{Lee:1998bxa,Skenderis:2006uy}. One considers the higher-order contributions to the equations of motion\footnote{In this article, we restrict ourselves to quadratic order in the equations of motion, corresponding to cubic interactions in the action. The analysis has been extended to quartic interactions for type IIB supergravity on $\mathrm{AdS}_5\times S^5$ in \cite{Arutyunov:1999fb,Arutyunov:2017dti}.}. Re-expanding these contributions in spherical harmonics, one obtains non-linear corrections to the equations of motion for the fields that diagonalise the linearised system. At quadratic order, these corrections arise from cubic couplings in the reduced action \cite{Bastianelli:1999vm}, such as those in  equation \eqref{eq:cubic_action} and, more generally, \eqref{eq:generic_cubic_lagrangian}.

The resulting Kaluza--Klein fields are not, in general, minimally coupled. In particular, their kinetic terms are field-dependent. In order to work with the minimally coupled fields  (denoted $\hat s_\ell$ below) in terms of which the standard holographic dictionary is written, one performs a non-linear field redefinition \cite{Lee:1998bxa,Skenderis:2006uy,Bastianelli:1999vm}, of the form

\begin{equation}
  \hat  s_{\ell} =  s_{\ell} +  \l_{\ell m n} s^m  s^n +\mu_{\ell m n } \bar \nabla^\mu  s^m \bar \nabla_\mu  s^n \ , \label{defshat}
\end{equation}
where $s_\ell$ are the fields appearing in the harmonic decomposition of the $10d$ ones. 
For the scalar fields considered here, this redefinition leaves only non-derivative cubic interactions
in the lower-dimensional bulk action.  As it turns out, in  top-down examples of holography with maximal supersymmetry, the extremal three-point couplings (i.e., when $\Delta_\ell = \Delta_m + \Delta_n$)  for the redefined fields  $\hat s_\ell$ vanish; the same is true for the IKKT reduction, as we explicitly check. 




Note that the on-shell values of the original reduced action and of the action written in terms of the redefined fields can differ by boundary terms\footnote{For an explicit example of the boundary terms arising upon integrating by parts and imposing the linearised equations of motion, see Eqs.~(3.27) and~(3.36) of \cite{DHoker:1999jke}.}. As discussed in \cite{Arutyunov:2000ima}, these terms may affect certain observables, such as extremal correlators.  While keeping this fact in mind,
in the following we discuss holographic renormalisation for 
 the dimensionally reduced, minimally coupled action without such terms.



\subsection{Computing   holographic expectation values}
\label{sec: holo vevs}

The main goal of this article is to work out the holographic dictionary for asymptotically D-instanton backgrounds.  The most basic holographic observables to compute are the holographic one-point functions for the dual operators: in standard holographic setups, these characterise the state of the dual theory; computed in the presence of arbitrary sources, they also encode the correlation functions of the dual theory via differentiation with respect to the sources. 

These holographic one-point functions can be obtained, starting from the gravitational action, via a procedure known as holographic renormalisation \cite{deHaro:2000vlm,Bianchi:2001kw,Skenderis:2002wp}. The `renormalisation' is needed because the variation of the gravitational action with respect to the non-normalisable modes of the fields, identified with the sources for the dual operators, is generally infinite due to the non-compactness of the spacetime under consideration. Holographic renormalisation is an algorithmic procedure for producing answers that are finite, well-defined and that respect the variational principle; it  also yields the correct normalisation of the operators. For this, it is important that the counterterms used to cancel the divergences that arise in the evaluation of the on-shell action be constructed according to a set of well-defined rules, as these counterterms do in general possess also finite pieces that affect the final answer for the holographic one-point functions. In AdS/CFT, these rules are that the counterterms should be local and covariant functions of the induced fields on a cutoff surface placed near the boundary of AdS, which are  analytic in the momenta and respect the variational principle. 

In this section, we briefly overview the general procedure of holographic renormalisation, as applied to the backgrounds of interest, emphasizing the various technicalities and subtleties that one needs to address. As is standard in top-down models of holography, where the spacetime always contains a compact factor, the holographic renormalisation procedure will be applied after having performed the KK reduction on the $S^9$, reviewed in the previous subsection.  We remind the reader  that the decomposition of the ten-dimensional fields in terms of eigenmodes of the sphere Laplacian  (labelled by $\ell$ in the previous subsection) is necessary \cite{Papadimitriou:2010as} whenever the asymptotic falloffs of the fields depend on its eigenvalues.  A direct consequence of these different falloffs is that each KK mode will need a different set of counterterms in holographic renormalisation,  to subtract its divergent contributions to the on-shell action.  

Given the dimensionally reduced action for the KK modes, derived following the procedure outlined in the previous subsection, which contains arbitrarily high interaction vertices for the perturbations, holographic  renormalisation proceeds following a series of standard steps 
\cite{Skenderis:2002wp
}: 

\begin{enumerate}
\item  find the most general solution to the equations of motion to the relevant perturbative order 
\item compute the (variation of the) on-shell action
\item regulate the generally divergent answer by placing a cutoff surface close to the boundary 
\item renormalise the action variation by adding boundary counterterms that are local and covariant functions of the induced fields  and respect the variational principle
\item once the action variation is finite, take the cutoff to zero and extract the one-point functions
\end{enumerate}
In addition to these rules, applicable to fields dual to operators of generic dimension (e.g. irrelevant ones), one needs to pay special attention in the case of very low-dimension operators, or when the dimensions take special values 
\bi
\item  alternate quantisation: if $\D < \frac{d}{2}$, then the dual field should be quantised with Neumann, rather than Dirichlet, boundary conditions \cite{Klebanov:1999tb}
\item for special low dimensions, there is the possibility of adding finite counterterms to the action, which represent scheme dependence in the renormalisation procedure   \cite{Bianchi:2001kw,Skenderis:2002wp,Bianchi:2001de} for fields with Dirichlet boundary conditions, or an ambiguity in determining the source for fields in alternate quantisation \cite{Papadimitriou:2007sj}
\item if the dimensions  of the various operators are integer multiples of the same unit, one should watch out for the possibility of mixing between single- and multi-trace operators \cite{DHoker:1999jke,Arutyunov:1999en} 
\ei
We now discuss these issues in turn.  Since, using the dimensional uplift,  we have reduced the problem to an effective AdS/CFT one,  most of the discussion will be an overview of well-known technical subtleties that are usually encountered in top-down examples of AdS/CFT. As we will see, these
%
  are  sometimes rendered even more subtle by the low dimensionality of the problem and the mass deformation. This section is dedicated to a general discussion of the various issues that arise, with concrete applications in the following ones.

\subsubsection*{Holographic renormalisation } 

Holographic renormalization proceeds as usual. One starts from the dimensionally reduced action, given in a perturbative expansion in the fields, and builds the holographic dictionary order by order, following the steps above. The main question is how to fix the form of  counterterms needed to absorb the divergences of the on-shell action. Given that the $10d$ action simply uplifts to a $10+\bar \th$ - dimensional one - which after KK reduction, amounts to an uplift from a one-dimensional theory to an AdS$_{\bar \th+1}$ - dimensional one, it appears natural that the counterterms should be identical to those used in holographic renormalisation in AdS. For example, for a scalar field one would use the standard mass counterterms

\be
S_{ct}  \propto \int d^{\bar \th} \eta   \sqrt{\gamma} \, \phi^2 \ , \label{linct}
\ee
where $\gamma$ is the boundary metric of the auxiliary AdS, obtained from \eqref{fadsuplift} after KK reduction (thus, only keeping the $\ell=0$ mode of the metric). At leading order around the unperturbed background \eqref{eq:uplifted_solution}, we have $\sqrt{\gamma} = e^{-\Phi}$. Note that this factor could have also been determined from scaling similarity, as 
$ e^{-\Phi} \propto \g^{-\frac{8}{3}}$. 
Nonetheless, if one proceeds to non-linear order, the uplifted AdS picture may be  more convenient for exhibiting the structure of the counterterms. 

Note that, unlike in AdS, where one generically has a series of counterterms of the form $\int d^d x \sqrt{\g}\,  \phi \Box^n \phi$, for all $n \leq \D - \frac{d}{2}$, here the independence of the fields of the auxiliary boundary coordinates implies that \eqref{linct} will be the only counterterms to be added at leading order. As usual, the end result of holographic renormalisation at this order is that the one-point function is simply proportional to the normalisable mode.  
Higher polynomial counterterms will be necessary when going to higher orders in the fields.  



\subsubsection*{Operator normalisation}

If one works at linear level only,  then the operator expectation values are simply proportional to the normalisable mode of the dual field, as follows from the holographic renormalisation procedure above.  

The only data left to determine in order to match bulk and boundary expectation values is the normalisation of the operator. This is rather important, given that correlators in the matrix model are just  numbers. In higher-dimensional examples of AdS/CFT, the relative normalisation can be easily determined by computing vacuum two-point functions from a bulk perspective, and comparing with the CFT result. In IKKT, however, this calculation cannot be performed because of lack of control over the interior of the spacetime, and corresponding divergences in the moments of the matrix integral. 

We therefore need a different way of fixing the normalisation. Given the standard holographic relation \cite{Gubser:1998bc,Witten:1998qj} between the  renormalized on-shell action $S_\mathrm{ren}$ for a supergravity fluctuation with   boundary condition  parametrised by   $J_\Delta$  and   the matrix model action deformed by the corresponding    dual  operator, $\mathcal{O}_\Delta$

\begin{equation}
    e^{S_\mathrm{ren}[J_\Delta]} = \int [DX_I]\, e^{-(S_\mathrm{IKKT} + \mathcal N_\mathcal{O} J_\Delta  \mathcal O_\Delta)} \ . \label{eq: GKPW holo dico}
\end{equation}
%
this amounts to fixing the proportionality constant between the matrix model source and the non-normalisable mode of the dual supergravity field.  This appears in the holographic expectation value of the matrix model operator as 
\begin{equation}
    \langle \mathcal{O}_\Delta \rangle = - \frac{1}{\mathcal N_\mathcal O} \frac{\partial S_\mathrm{ren}}{\partial J_\Delta} \ .
\end{equation}
%
%
We determine $\mathcal{N}_\O$ by probing the perturbed background with a D-instanton: the term in its DBI action that is linear in the non-normalisable mode must reproduce the deformation $\mathcal N_\mathcal{O} J_\Delta \mathcal O_\Delta$ of the matrix model action, with the position of the probe identified with the matrix components. This is carried out in section \ref{holographic_vevs}, see \eqref{eq: normalization of source}. With this normalisation, the holographic one-point functions agree with the matrix model results at linear order, including all numerical factors.

\subsubsection*{Mixing between single- and multitrace operators}

If the dimension of a (supersymmetry-protected) operator happens to equal the sum of the dimensions of two (or more) other operators, and if the other quantum numbers - e.g., the $SO(10)$ representation - allow it%
, then there will in general be mixing between  single- and multitrace operators. 
This happens quite generically in maximally supersymmetric top-down examples of  AdS/CFT, where operator dimensions are integer multiples of the same unit\footnote{See also the nice discussion in \cite{Rawash:2021pik}.}.  

Let us denote the single-trace operators schematically as Tr$[X^\ell]$ (though in principle they can be more generic), where the operator dimension is proportional to $\ell$.  In principle, the bulk field of the corresponding dimension can be dual to an arbitrary linear combination of the form
\begin{align}
\O^\ell_\mathrm{sugra} = \ & \mathrm{Tr} [X^\ell] + \frac{1}{N} \sum_{k+m=\ell} a_{k,m} : \mathrm{Tr} [X^k] \, \mathrm{Tr}[X^{m}] : + \nonumber \\
& \hspace{7mm} + \; \frac{1}{N^2} \!\!\sum_{k+m+n=\ell}\!\! a_{k,m,n}  :\mathrm{Tr} [X^k] \, \mathrm{Tr}[X^m] \, \mathrm{Tr}[X^{n}] :+ \ldots \ .
\end{align}
The multitrace terms are suppressed in general $n$-point correlators, whose connected part is proportional to $N^{2-n}$. However, they are of the same order as the first term inside  extremal correlation functions, which receive contributions from the disconnected part, as well as in holographic one-point functions, where all terms on the right-hand side contribute at leading order in  $1/N$.   Consequently, the  coefficients of this mixing need to be understood in order to 
match operator expectation values holographically. 
Note that the number of possible multitrace contributions grows with $\ell$ - the dimension of the operator of interest.

Let us start by considering the double-trace contribution. 
If the supergravity field is dual to a combination of the form above, then its extremal three-point function is given by the single-trace three-point function $\langle  \mathrm{Tr}[ X^\ell] \mathrm{Tr}[\bar X^k] \mathrm{Tr}[\bar X^{\ell-k}] \rangle $, plus the coefficient $a_{k, \ell-k}$ times the two-point functions of the two lower-dimension operators.  The fact that the extremal bulk couplings for the redefined fields vanish identically suggests \cite{Arutyunov:1999en} that the supergravity fields in the reduced spacetime are holographically dual to the so-called `single-particle operators'\footnote{Also denoted as `extended chiral primary operators' in the early literature. } in the dual theory 

\be
\O^\ell_\mathrm{sugra} \;\leftrightarrow\;
\O_\mathrm{s.p.}^\ell =  \mathrm{Tr}[X^\ell] - \frac{1}{N} \sum_{k+m=\ell}  C^{\ell}{}_{ k m} :\mathrm{Tr}[X^k] \mathrm{Tr}[X^{m}]: + \ldots \ ,
\ee
where the coefficient has been chosen so that this operator has vanishing extremal correlator at leading order in $1/N$, more precisely 

\be \label{eq: C extremal}
C^{\ell}{}_{ k m} = \frac{N}{1 + \delta_{km}} \frac{\, \langle  \mathrm{Tr}[ X^\ell] \mathrm{Tr}[\bar X^k] \mathrm{Tr}[\bar X^{m}] \rangle}{\langle \mathrm{Tr} [X^k] \mathrm{Tr}[\bar X^k]\rangle \langle \mathrm{Tr} [X^m] \mathrm{Tr}[\bar X^m]\rangle  } \;, \;\;\;\;\;\; \ell=k+m \ .
\ee
It has the property that the state created by it\footnote{Here we are assuming that the boundary theory is a CFT and we are using the state-operator correspondence.} is orthogonal to the two-particle state created by $\mathrm{Tr}[X^k]$ and $\mathrm{Tr}[X^{\ell-k}]$, thus reproducing the bulk notion of single particle.  More recent precision studies of four-point functions in AdS/CFT 
\cite{Aprile:2018efk,Aprile:2019rep,Aprile:2020uxk} have ascertained this  assignment to be correct.   This definition can be generalised to an operator orthogonal to all possible multiparticle states in the bulk, which  takes the form  
\begin{align}
\label{spo}
\O^\ell_\mathrm{s.p.} = \ & \mathrm{Tr} [X^\ell] - \frac{1}{N} \sum_{k+m=\ell} C^\ell{}_{km} : \mathrm{Tr} [X^k] \, \mathrm{Tr}[X^{m}] : \nonumber \\
&  - \frac{1}{N^2} \!\!\sum_{k+m+n=\ell}\!\! C^\ell{}_{k,m,n}  :\mathrm{Tr} [X^k] \, \mathrm{Tr}[X^m] \, \mathrm{Tr}[X^{n}] :+ \ldots \ ,
\end{align}
where  $C^\ell{}_{k,m,n}$, with $\ell=k+m+n$, are higher mixing coefficients. Imposing orthogonality allows one to express $C^\ell{}_{k,m,n}$ in terms of 4-point extremal correlators, but it also involves products of 3-point extremal correlators (see \eqref{eq: MC estimators of C}). 


According to this map, the dimensionally reduced bulk field  does not have access to the individual single-trace operators in the dual theory, but only to the linear combinations above. This is a  consequence of the existence of several boundary operators of the same dimension and a single bulk field
\footnote{It has been previously asserted in the literature \cite{Skenderis:2006uy,Taylor:2007hs} that the expectation values of the single-trace  operators can be recovered by adding a boundary term to the answer computed from the dimensionally reduced gravitational action. This expectation was based on the results of \cite{DHoker:1999jke}, who were able to recover the extremal three-point function of single-trace operators from a boundary term that arose in the manipulation of the $10d$ action reduced on a sphere. It is currently unclear to us  how such a boundary term is constructed in general, from first principles. Working solely with the reduced, minimally-coupled  action, the only operator whose expectation value can be computed from the bulk perspective appears to be the single-particle one.}.


To match the expectation value of the bulk and boundary operators, one  simply computes the expectation value of the operator dual to the bulk field using the standard rules of holographic renormalisation, 
and then compares it to the expectation value of the boundary single-particle operator \eqref{spo}. 
The latter can be computed by plugging in the values of the individual ingredients on the right-hand side of \eqref{spo}, which are in principle known from a boundary perspective. 
%
In standard supersymmetric instances of AdS/CFT one can, for example,  use the known non-renormalisation theorems for the extremal correlators to compute the extremal three- and higher-point coefficients in the free theory, and then simply import the results to the strongly-coupled holographic calculation \cite{Rawash:2021pik,Turton:2025svk}.

As we already mentioned,  since all  the terms in the expansion \eqref{spo} contribute  to the expectation value of the single-particle operator at  leading order  in  the $1/N$ expansion, one needs to have 
%
access to all the extremal coefficients that enter the expansion in order to compute it. There is an increasing number of such coefficients as the dimension of the operator of interest is increased: roughly speaking, any combination of operators whose dimensions sum to the right number and for which the $SO(10)$ representation theory works out can contribute. Thus, the complexity of the boundary calculation grows with the operator dimension, though it remains manageable \cite{Aprile:2020uxk}.

The gravitational counterpart of this laboriousness is that supergravity fields of high dimension (i.e., mass)  can receive many more non-linear contributions to the holographic one-point functions 
than low-dimension ones. In brief, the holographic one-point function of a field $\hat s^\ell$ is given by the coefficient of $z^{\Delta_\ell}$ in its asymptotic expansion, where we take $\Delta_\ell \propto \ell$. This receives contributions from the harmonic expansion of the original $10d$ field, but also from field redefinitions of the form \eqref{defshat}, whenever $\Delta_k+\Delta_m=\Delta_\ell$.  Clearly, for each way of writing $\Delta_\ell$ as a sum of dimensions of lower-dimensional operators, there will be a non-linear contribution to the expectation value originating from the corresponding field redefinition.  Thus, to compute the full expectation value of the single-particle operator from the bulk perspective requires going to the corresponding order in perturbation theory, which is high for high-dimension operators. As should be clear from our treatment of second-order perturbations in appendix \ref{app:non_linear}, such calculations become unwieldy rather quickly.

One may therefore  wonder whether one could only partially match the bulk and the boundary expectation values in some controlled expansion. In fact, from the boundary perspective, the single-particle operator has a clear hierarchy: given the expectation values of the single-trace operators  (assumed to be independent numbers), the double-trace contributions are second order in this data, the triple-trace ones are cubic, and so on. 

On the gravitational side, this hierarchy also exists, but is slightly less clear: the ten-dimensional fields will always contain a contribution from the single-trace operator, which the non-linear redefinitions of the form \eqref{defshat} cannot affect. One may thus be tempted to associate the  harmonic components of the $10d$ fields with the single-trace operators, as suggested by \cite{DHoker:1999jke}; however, one immediately notes that such a proposal suffers from polynomial field redefinition ambiguities in $10d$; by contrast, the holographic expectation values of the dimensionally reduced fields are invariant under such (non-derivative) field  redefinitions. 
What appears reasonable to  expect is that,  by working up to a prescribed order in bulk perturbation theory, one  should  be able to match the expansion of the boundary single-particle operator up to the same number of multi-trace contributions. 

The above statement comes with an important caveat, which regards the  parameter of the perturbative expansion: if there is a way to identify, from the bulk perspective, the boundary expansion parameters - i.e.,  the expectation values of the single-trace operators - then, indeed, the partial match of the bulk and boundary expectation values up to a fixed order in perturbation theory can be defined\footnote{One can organise the bulk perturbative expansion in a particularly nice way by choosing a particular basis of `linear' 10d bulk fields, so that the coefficient of $z^{\Delta_\ell}$  in the particular harmonic component corresponding to the field $s_\ell$ is precisely the expectation value of the boundary single-trace operator. In this case, the bulk perturbative expansion (for  this choice only) maps precisely to the perturbative expansion in the expectation values of single-trace operators. Examples of such $10d$ fields we encounter are $e^\Phi, \chi^{-1}$ etc.}. Note, however, that the bulk does not, \emph{a priori}, have access to this information, which needs to be provided independently; if this is not the case,  then seemingly the only option is to match the full expression for the single-particle operator, up to whatever order it takes (determined by the dimension of the operator).


Luckily, in the case studied in this article, the bulk does have independent access to the single-trace expectation values identified - as pointed out in section \ref{pIKKT} - with the coefficients $q_{\ell+1}$ in the multipole expansion of the auxiliary electrostatic potential, $V$. Since we will be working with the reduced action up to cubic order, this implies we can predict the expansion of the single-particle operator from the bulk side up to quadratic order in the $q$'s.  The expressions we find in \eqref{eq:SPO_quadratic_main_text_multipole} schematically take the form 

\be
\langle \O^\ell_\mathrm{s.p.}\rangle = \alpha_\ell \ q_{\ell+1} + \sum_{k \leq \ell } \beta_{k,\ell} \ q_{k+1} \ q_{\ell - k + 1} + \ldots \ ,
\ee
where $\alpha_\ell$ are prefactors computed by comparison with the DBI action,  while the $\beta_{k,\ell}$ follow from the field redefinitions needed to obtain a minimally coupled dimensionally reduced action. They are worked out in appendix \ref{app:non_linear}.

\subsubsection*{Single-particle operators in (p)IKKT}

Above, we have explained how to compute the expectation value of the single-particle operator from the bulk perspective, up to second order in the single-trace expectation values. Now, we would like to discuss the corresponding boundary computation. 

As we already mentioned, in standard supersymmetric examples of AdS/CFT,  the boundary calculation is the most straightforward, since: i)  the bulk orthonormality picture can easily be translated into a correlation function calculation, using the state-operator correspondence and ii) the extremal correlators are subject to non-renormalisation theorems, implying they can simply be evaluated at the free CFT point.

Note, however, that  from the point of view of (p)IKKT, on which this article is focused, determining the single-particle operators dual to bulk fields from a purely boundary perspective encounters  several challenges: i) the theory does not possess a Hilbert space,  so the requirement of state orthonormality needs to be rethought
; ii) if one tries instead to define the single-particle operators via their correlators, in the unpolarised model  one generally encounters divergences in their computation. 
%
%
While correlators in pIKKT are better defined, our discussion in section \ref{calculational setup} advocated that the ingredients of the holographic dictionary should pertain to the UV theory\footnote{ A simple analogy is to consider $\N=4$ SYM on the Coulomb branch: the orthogonality conditions that determine the single-particle operator are all defined in the vacuum state, even though one is interested in the expectation values in a very different set of states. The same holds in the presence of a mass deformation: since the holographic dictionary is defined in terms of the  UV CFT, the orthogonality conditions that determine the single-particle operator are derived using the vacuum of the  UV CFT, having turned off the mass deformation.}, which appears to be pure IKKT, setting aside subtleties related to the zero mass limit. 

The analogy with higher-dimensional mass-deformed CFT setups indicates that the criterion most likely to determine the single-particle operators is that their extremal correlation functions vanish in pure IKKT. However, as reviewed in section \ref{D-instanton background}, moments of high enough degree diverge in IKKT \cite{Austing:2001pk}. Indeed, the extremal correlator in the numerator of \eqref{eq: C extremal} has total degree $2\ell$ and diverges for $\ell \geq 7$, so it is not clear how to treat this formula in IKKT. Moreover, since IKKT is not simply the zero-mass limit of pIKKT \cite{Komatsu:2024ydh}, one may need to regulate the model and take the zero-mass limit carefully in order to actually define these numbers.

Nevertheless, for low enough dimensions the extremal correlators are finite, and can be compared with the supergravity prediction \eqref{eq:Cikj}. Since the IKKT model is inherently strongly coupled, they can only be computed numerically. In section \ref{sec: matrix model tests}, we look at numerical simulations of phase-quenched IKKT and find, surprisingly, that the value of the lowest coefficient, $\mathcal C_{422}$, is remarkably close to the supergravity prediction, as shown in figure \ref{fig: C coefficients}. For higher dimensions, our results should be regarded as supergravity predictions for a matrix model calculation that is not yet clearly well defined.


On the other hand, we also find a curious matching between the coefficients $C_{ijk}$ predicted from supergravity, and the localization result for SYM on $S^d$, analytically continued down to $d \to 0$. This is also explained in section \ref{sec: matrix model tests}.

\subsubsection*{Extremal correlators from consistent truncations}

By the very definition of a consistent truncation, the expectation values of operators dual to bulk fields that lie outside the truncation should vanish, since they cannot be sourced by the fields inside it. Relatedly,   correlation functions involving one operator from outside the truncation and all others from within it should be zero  \cite{Arutyunov:2000ima}. 

In this subsection, we would like to  point out that having a consistent truncation may help determine -  or at least constrain -   certain extremal correlators rather simply, from a purely bulk perspective.

Suppose there exists a consistent truncation that contains the operator Tr$[X^2]$ only.  The vanishing of the expectation values of the single-particle operators $\O_4$ and higher imposes the constraints 
%
\be
\langle \O_4 \rangle = \langle \mathrm{Tr} X^4 \rangle - \frac{1}{N}C_{422} \langle \mathrm{Tr}  X^2\rangle^2 =0 \ ,
\ee

\be
\langle \O_6 \rangle = \langle \mathrm{Tr}  X^6 \rangle - \frac{1}{N^2} C_{6222} \langle \mathrm{Tr}  X^2\rangle^3 - \frac{1}{N} C_{642}  \langle \mathrm{Tr}  X^4 \rangle \langle \mathrm{Tr}  X^2 \rangle   =0 \ ,
\ee
\begin{equation*}\ldots \ .
\end{equation*}
If the extremal correlators are known, this can be used to determine the expectation values of the higher single-trace operators. However, in our case, it is  the single-trace expectation values that are known -  since they are encoded in the electrostatic potential that determines the gravity solutions - while the coupling coefficients are not. Consequently, the conditions above can be used to determine or constrain many of the coefficients that would be rather cumbersome to recover from a perturbative gravity calculation such as the one in appendix \ref{app:non_linear}.  It would be interesting to test these predictions numerically in IKKT.

\subsubsection*{Finite counterterms}

Another holographic technicality that we will encounter is the possibility of finite counterterms. 

In holographic renormalisation, the coefficients of most counterterms are fixed by the requirement that they cancel a particular divergence in the on-shell action. However, if the leading near-boundary growth of a field is very slow (which can happen only for very low dimension operators), one may have counterterms whose leading term is finite  as one takes the cutoff surface to the boundary. 

For fields quantised with Dirichlet boundary conditions, such counterterms lead to ambiguities in determining the operator expectation values, and represent 
 a scheme dependence ambiguity in the dual \cite{Bianchi:2001kw,Skenderis:2002wp}. They can generally be fixed by requiring e.g. that the scheme preserves supersymmetry \cite{Bianchi:2001de}.  If the corresponding bulk field is in alternate quantisation, then the finite counterterms lead instead to an ambiguity in determining its source \cite{Papadimitriou:2007sj}. Remember that for  such fields, one first renormalises the action as for standard quantisation, adds the eventual finite counterterms, and only at the end performs the Legendre transform.

\section{The (p)IKKT holographic dictionary}
\label{linearized_dictionary}

In this section we construct the holographic dictionary for IKKT. Since the polarized geometries approach the D-instanton background asymptotically, this study should serve as a holographic dictionary also for pIKKT.  

We start by studying the problem at linear level. 
Expanding the supergravity fields in spherical harmonics on $S^9$ and solving the linearized equations of motion, we determine the physical modes and their radial behavior. We then organize these modes according to their $\mathrm{SO}(10)$ representations and scaling similarity dimensions, and identify the corresponding single-trace operators in the short multiplets of IKKT. The relative normalisation between the bulk operator and its boundary single-trace component is worked out, and shown to lead to a perfect match between the  expectation values  of the single-trace tower of operators $\mathrm{Tr}\!\left(X^{((I_1}\cdots X^{I_\ell))}\right)$ computed via   bulk versus boundary methods.

The spectrum we find exhibits non-trivial degeneracies (for the same $\mathrm{SO}(10)$ quantum numbers and scaling similarity dimension) between single-trace and multi-trace operators; this degeneracy increases with $\ell$. Since multi-trace operators can carry the same quantum numbers as the single-trace ones,  symmetry alone does not fix the dual operator. As discussed in the previous section, the boundary operator dual to the bulk fields should be the single-particle operator defined via its orthogonality to multi-particle ones. At the end of this section, we identify the multi-trace contributions to the operators dual to the lowest even harmonics of this scalar tower.


\subsection{The supergravity spectrum}
\label{Linearized_Analysis}

In this section we discuss the spectrum of supergravity fluctuations on the D-instanton background. As discussed above, we expand all the supergravity fields in harmonics on the nine-sphere, and we linearize and solve their equations of motion.  The detailed Kaluza--Klein reduction is presented in Appendix \ref{KK-Reduction}, here we present the key steps. Since we study all linearized fluctuations, including those of the form fields, we find it more convenient to work in ten dimensions\footnote{We will switch to the fictitious AdS action when studying the scalar sector at higher order in the next section.}. In this case, we will work in the dual frame, for which the action reads 
\begin{align}
    S = \frac 1{2\kappa^2} \int d^{10}x  \sqrt{g} &\left[ e^{-\Phi}\left( R + \frac 5 8 \nabla_\mu \Phi \nabla^\mu \Phi   + \frac 1 2e^{2\Phi} \nabla_\mu \chi \nabla^\mu \chi\right)\right.  \nonumber \\
    &\left. +\frac 1 {12} e^{-\frac{3}{2}\Phi}    \left(H_3\right)^2 -\frac 1 {12} e^{\Phi/2} \left(F_3 \right)^2 - \frac{1}{4\cdot 5!} \left( F_5\right)^2 \right] \ , 
    \label{eq:10d_action}
\end{align}
where
\begin{equation}
    H_3 = dB_2 \ , \qquad  F_3 = dC_2 + \chi H_3 \ , \qquad F_5 = dC_4 + \frac{1}{2} B_2 \wedge dC_2             - \frac{1}{2} C_2 \wedge dB_2 \ .
\end{equation}
The dual frame is particularly useful for the Kaluza--Klein analysis because the nine sphere has constant radius
\begin{equation}
    ds_{\mathrm{dual}}^2 = r_S^2 \left( \frac{dr^2}{r^2} + d\Omega^2_9 \right) \ . 
\end{equation}
We expand around the pure IKKT background. The fields that have a non-trivial background value are the metric and the axi-dilaton. Their expansion thus takes the form  
\be
g_{\mu\nu} = \bar g_{\mu\nu}^{\mathrm{dual}} + h_{\mu\nu} \;, \;\;\;\;\; e^\Phi = e^{\bar \Phi}\left( 1+\varphi \right)\;, \;\;\;\;\; \chi = \bar \chi (1+\eta) \ ,
\ee  
where the background values of the dilaton and axion are given in \eqref{eq:Dinstanton_background}. The remaining fields, $B_{\mu\nu}, C_{\mu\nu}$ and $C^{(4)}_{\mu\nu\rho\s}$ have vanishing background values. Due to this, their equations of motion decouple from the rest, and can be studied separately. We will start by discussing the coupled  gravity-axidilaton sector. 

\subsubsection*{The metric}

The ten-dimensional metric fluctuation decomposes into scalars $h^r_{\ r}$ and $h^{k}_{\ k}$, a vector $h_{ri}$ and a tensor $h_{ij}$ with respect to $SO(10)$ rotations. In turn, as discussed,  one may use the harmonic gauge condition to set to zero the non-transverse part of the vector and tensor modes.  Consequently,  the metric components decompose as 

\be
h_{ij} \, = \, \sum_{\ell \geq 2} W_\ell \, Y^{(\ell)}_{ij} + \frac{1}{9}\, \bar g_{ij} \sum_{\ell \geq 0}  K_\ell Y^{(\ell)} \;, \;\;\;\; h_{ri} = \sum_{\ell\geq 1} v_\ell Y_i^{(\ell)} \;,\;\;\;\;\;h^r_{\ r} = \sum_{\ell \geq 0} H_\ell Y^{(\ell)} \ . 
\ee
One then performs a TT decomposition of Einstein's equations on the $S^9$, and subsequently expands them in the corresponding spherical harmonics. Denote the linearized Einstein's equations as $E_{\mu\nu} = 0$.  As explained in the previous section, each component of these equations needs to vanish independently, as each is proportional to a different irrep of $SO(10)$.

The TT part of $E_{ij}$ (proportional to $Y^\ell_{ij}$) and the transverse part of $E_{ri}$   (proportional to $Y^\ell_{i}$) only involve the corresponding metric component. Their vanishing  implies that

\begin{equation}
    r^2W''_\ell(r) +9rW'_\ell(r) -\ell(\ell+8) W_\ell(r) = 0 \ , \qquad \ell \geq 2 \ , 
    \label{eq:symmetric_traceless_KK}
\end{equation}

\begin{equation}
    (\ell(\ell+8)-9) v_\ell=0 \ , \qquad \ell \geq 1 \ , 
    \label{eq:vector_fluctuations}
\end{equation}
where, to obtain the second equation, we used the gauge condition $\bar \nabla^i h_{ri}=0$. The first equation has solution
\begin{equation}
    W_\ell(r) =  c_\ell^{(1)} r^{\ell} +c_\ell^{(2)} r^{-\ell -8} \ . 
    \label{eq:metric_fluctuation}
\end{equation}
As explained in section \ref{sec:KK_reduction_overview}, this is compatible with 
\begin{equation}
    \Delta^{W}_\ell = \frac{\ell +8 }{3} \ . 
\end{equation}
These physical modes are dual to operators in the IKKT BPS multiplet that transform in the $\mathrm{SO}(10)$ representation given by the Young tableau in Fig. \ref{young:tensor}.

As for the vector fluctuations,  eq. \eqref{eq:vector_fluctuations} implies $v_\ell = 0$ if $\ell \geq 2$, while it imposes no constraint on $v$ if $\ell = 1$. 
We will analyze this case separately in Sec. \ref{residual_diffeos}. It turns out that $v_1(r)$ is a one-dimensional gauge field associated to the $\mathrm{SO}(10)$ isometries of $ S^9$, which can always be set to zero, i.e. it is always pure gauge.

\subsubsection*{The scalar sector}

The remaining two scalar components of the metric, $h^r_{\ r} ( \leftrightarrow H_\ell)$ and $h^k_{\ k}( \leftrightarrow K_\ell)$ couple non-trivially to the axidilaton perturbations, so one needs to solve the coupled system. In this section, we present the main steps. The detailed computation is performed in Appendix \ref{KK-Reduction}. To start,
one additionally decomposes the axidilaton perturbations as 

\be
\varphi = \sum_{\ell\geq 0} \Phi_{\ell} Y^{(\ell)}\;, \;\;\;\;\;\eta = \sum_{\ell\geq 0} N_\ell Y^{(\ell)} \ .
\ee
These scalar perturbations are not independent. For $\ell\geq 2$, the traceless part of the $(ij)$ Einstein equations contains a term proportional to the traceless part of $\bar\nabla_i\bar\nabla_j Y^{(\ell)}$. Its coefficient must vanish independently of the other harmonic components, yielding the linear constraint valid for $\ell \geq 2$
\begin{equation}
    \Phi_\ell - \frac{7}{18}K_\ell - \frac{1}{2}H_\ell = 0 \ .
    \label{eq:ell_2_constraint}
\end{equation}
Similarly, the $(i\, r)$ component of Einstein's equations contains a term proportional to $\bar \nabla_i Y^{(\ell)}$, which also has to vanish. This constraint fixes the axion fluctuation for $\ell \geq 1$. 
\begin{equation}
    N_\ell = \frac 1 9 r K'_\ell - \frac 3 4 \Phi_\ell - \frac 1 4 r \Phi_\ell' - H_\ell \ . 
\end{equation}
We can therefore express $N_\ell$ and $H_\ell$ in terms of $K_\ell$ and $\Phi_\ell$. Imposing these constraints simultaneously, the sphere trace of Einstein's equation vanishes identically. Substituting then both into the dilaton equation and $(rr)$ Einstein equation, we obtain a coupled, homogeneous, second order system for $\Phi_\ell$ and $K_\ell$. As shown in the appendix,  this system can be reduced to a quartic  differential equation for $\Phi_\ell$, given by
\begin{equation}
\left(r\partial_r-\ell+8\right)
\left(r\partial_r+\ell+16\right)
\left(r\partial_r-\ell-8\right)
\left(r\partial_r+\ell\right)
\Phi_\ell(r)=0 \ ,
\end{equation}
from which the falloffs of the four independent solutions can be trivially read off. The two pairs of radial behaviors, $(r^{-\ell},r^{\ell-8})$ and $(r^{\ell+8},r^{-\ell-16})$, correspond to scalar towers of scaling similarity dimensions
\begin{equation}
   \Delta_\ell^{(+)}=\frac \ell 3 \ , \qquad  \Delta_\ell^{(-)}=\frac{16+\ell}{3}\ , 
\end{equation}
respectively. At $\ell=4$, the exponents of the first tower coincide, and the two independent solutions are $r^{-4}$ and $r^{-4}\log(r/r_S)$. Let us now parametrize, for the $\ell \neq 4$ case, 
\begin{equation}
    \Phi_\ell(r) = A_\ell r^{\ell-8} + B_\ell r^{-\ell} + C_\ell r^{\ell + 8} + D_\ell r^{-\ell -16} \ . 
    \label{eq:KK_dilaton}
\end{equation}
The other scalar fluctuations are written in terms of the integration constants $A_\ell$, $B_\ell$, $C_\ell$ and $D_\ell$ as
\begin{equation}
    K_\ell(r) = \frac{9\ell^2+27\ell}{4\ell^2-20\ell+128} A_\ell \, r^{\ell- 8} + \frac 9 4 B_\ell \, r^{-\ell} + \frac 9 4 C_\ell \, r^{\ell+8} + \frac{9\ell^2+117\ell +360}{4\ell^2+84\ell+544}D_\ell \, r^{-\ell-16} \ , 
\end{equation}
\begin{equation}
    H_\ell(r) = \frac{\ell^2-61\ell+256}{4(\ell^2-5\ell+32)}A_\ell \, r^{ \ell-8}+\frac 1 4 B_\ell \, r^{-\ell} + \frac 1 4 C_\ell \,  r^{\ell+8}+\frac{\ell (\ell+77)+808}{4\ell (\ell+21)+544}D_\ell \, r^{-\ell-16} \ , 
\end{equation}
\begin{equation}
    N_\ell(r) = \frac{(\ell-8) (\ell+3) }{\ell(\ell-5) +32}A_\ell \, r^{\ell-8} -B_\ell \, r^{-\ell} -C_\ell \, r^{ \ell+8}+\frac{(\ell+5) (\ell+16) }{\ell (\ell+21)+136}D_\ell \, r^{-\ell - 16} \ . 
    \label{eq:KK axion}
\end{equation}
There is an additional condition that we have not used, which is the axion equation of motion. One can check that the solutions above satisfy it. The $\ell = 4$ case is special, since the solution is logarithmic, as already mentioned. We present the solutions in this case in appendix \ref{KK-Reduction}.

The two scalar towers are dual to two families of operators. At each $\ell$, both families transform in the rank-$\ell$ symmetric traceless representation of $\mathrm{SO}(10)$ shown in Fig.~\ref{young:symmetric_traceless}. This analysis applies for $\ell\geq 2$. For $\ell=0,1$, the traceless part of $\bar\nabla_i\bar\nabla_jY^{(\ell)}$ vanishes identically, so the $ij$ Einstein equations no longer imply the constraint \eqref{eq:ell_2_constraint}. For these harmonics, our gauge conditions still allow coordinate transformations that shift the scalar fluctuations. In the next subsection, we use this freedom to remove the pure gauge solutions and identify the remaining physical modes.

\subsubsection*{Residual diffeomorphisms}
\label{residual_diffeos}

In general, when fixing a gauge, one needs to take into account the possibility of
 residual diffeomorphisms.  In our case, these correspond to non-trivial diffeomorphisms, $\xi$, for which the induced metric perturbation $\mathcal{L}_\xi \bar g$ satisfies the gauge conditions  \eqref{eq:gauge_condition_1} and \eqref{eq:gauge_condition_2} 

 \begin{equation}
   \bar \nabla^i \left( \mathcal L_\xi \bar g \right)_{ri} = 0  \; , \;\;\;\;\;  \bar \nabla^i \left[ \left( \mathcal L_\xi \bar g \right)_{ij}  - \frac 1 9 \bar g_{ij} \left( \mathcal L_\xi \bar g\right)^{k}_{\ k}  \right]= 0 \ .
   \label{eq:residual_diffeo}
\end{equation}
  Let us study them in detail.  We can decompose $\xi$ as
\begin{equation}
    \xi_r = R_\ell(r) Y^{(\ell)} \;, \;\;\;\;\;
    \xi_i = L_\ell(r) \bar \nabla_i Y^{(\ell)} + V_\ell(r) Y_{i}^{(\ell)} \ . 
\end{equation}
The first condition in \eqref{eq:residual_diffeo}  sets $R_\ell = -L_\ell'$ as $\ell \geq 1$, and leaves $V_\ell$ unconstrained. As $\ell = 0$, $R_0$ is an arbitrary function, and $L_0$ does not appear since $\bar \nabla_i Y^{(0)} = 0$. The second condition 
gives instead
\begin{equation}
    (\ell (\ell+8) - 9) L_\ell(r) = 0 \ , \qquad  (\ell (\ell+8) - 9) V_\ell(r) = 0 \ . 
\end{equation}
For any $\ell \geq 2$, this constrains $V_\ell$ and $L_\ell$ to be zero. This implies that residual diffeomorphisms only have $\ell = 0 $ and $\ell = 1$ components:  

\be
\xi_r = R_0(r) Y^{(0)}- L_1'(r) Y^{(1)}  \;, \;\;\;\;\;\; \xi_i =L_1(r) \bar \nabla_i Y^{(1)} + V_1(r) Y_i^{(1)} \ ,
\label{eq:residual vector}
\ee
where $R_0, L_1$ and $V_1$ are thus far arbitrary functions of the radial coordinate.

The $V_1$ contribution is related to the isometries of $ S^9$, as the $Y_i^{(1)}$ are in fact Killing vectors of the nine-sphere. Under the action of this diffeomorphism, the surviving harmonic coefficient, $v_1$, of the $h_{ri}$ metric perturbations shifts as 

\be
v_1 (r) \r v_1 (r) + V_1'(r) \ ,
\ee
showing this diffeomorphism generates a gauge transformation from the lower-dimensional point of view. It is natural to gauge fix the $1d$ gauge field $v_1$ to zero, case in which this residual diffeomorphism reduces to $V_1 = const.$ transformations, which simply correspond
to global $\mathrm{SO}(10)$ rotations. 

One can similarly show that the $L_1$ term in \eqref{eq:residual vector} shifts the component $K_1$ in the metric decomposition by a term proportional to it. It can thus be used to set $K_1=0$, with no remaining gauge freedom from this term. In this gauge, one can use the $(ri)$ and $(rr)$ components of Einstein's equations and the axion equations of motion to see that only two radial powers solve these equations: $r^{-17}$ and $r^{9}$.

As $\ell = 0$, the $ir$ and traceless $ij$ Einstein equations impose neither of the two constraints used for $\ell\geq2$, because both $\bar\nabla_i Y^{(0)}$ and $\bar\nabla_i \bar \nabla_j Y^{(0)}$ vanish. We can then choose $R_0$ to set $\Phi_0 = 0$. We use once more the $(ri)$ and $(rr)$ components of Einstein's equations and the axion equations of motion in this gauge to find
\be
    \Phi_0(r) = 0 \;, \;\;\;\;\;
    K_0(r) = A r^8 + B r^{-16} + k \ ,
    \ee
    \be
    H_0(r) = A r^8 - \frac{19}{5} B r^{-16} + \frac{k}{9}  \;, \;\;\;\;\;
    N_0(r) = r_S^8 \eta_{\mathrm c} r^{-8}  + \frac{12}{5} B r^{-16} \ , 
\ee
where $A$, $B$, $k$, and $\eta_c$ are integration constants. A nonzero $k$ shifts the D-instanton charge away from its background value. To keep the charge fixed, we therefore set $k = 0$. The constant $\eta_c$ is the asymptotic value of the axi-dilaton, $\eta_c = \lim_{r\to \infty}\left( \chi  - e^{-\Phi} \right)  $. It therefore just amounts to a constant shift to the DBI action, and we can set it to zero. 

We thus found that for $\ell = 0, 1$, only one tower of operators survives, which is related to the scaling similarity dimensions 
\begin{equation}
    \Delta_{\ell = 0}^{(-)} = \frac{16}{3} \ , \qquad \Delta_{\ell=1}^{(-)} = \frac{17}{3} \ . 
\end{equation}

\subsubsection*{Two-forms}  

\begin{figure}[!ht]
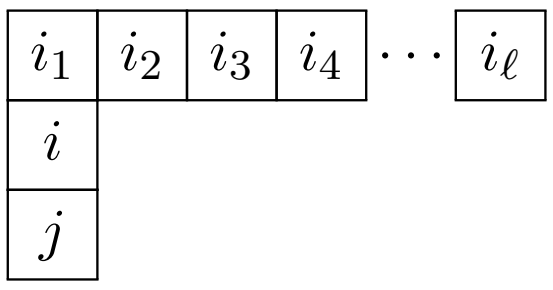

\centering
\begin{ytableau}
    i_1 & i_2 & i_3 & i_4 &\none[\cdots] & i_\ell \\
    i \\
    j
\end{ytableau}
\caption{\small Young tableau of the $\mathrm{SO}(10)$ representation carried by the transverse two-form harmonics $Y_{[ij]}^{(\ell)}$ on $S^9$, with $\ell\geq 1$.}
\label{young:two-form}
\end{figure}

Consider the Kalb--Ramond $B$-field $B_{\mu\nu}$ and the Ramond--Ramond two-form field $C_{\mu\nu}$. We impose the following gauge conditions
\begin{equation}
    \bar \nabla ^i B_{ri} = \bar \nabla^i B_{ij} = 0 \ , 
\end{equation}
\begin{equation}
    \bar \nabla^i C_{ri} = \bar \nabla^i C_{ij} = 0 \ . 
\end{equation}
One can see from the $(ri)$ components of the $B$-$C$ linearised equations of motion that $B_{ri} = C_{ri} = 0$. 
We now expand $B_{ij}$ and $C_{ij}$ in two-form harmonics
\begin{equation}
     B_{ij} = \sum_{\ell\geq 1} \beta_{\ell}(r) Y_{[ij]}^{(\ell)} \ , \qquad C_{ij} = \sum_{\ell} \alpha_{\ell}(r) Y_{[ij]}^{(\ell)} \ ,    
\end{equation}
which are transverse, $\bar \nabla^i Y_{[ij]}^{(\ell)} = 0$, and antisymmetric in the $(ij)$ indices. The corresponding $\mathrm{SO}(10)$ representation is depicted in Fig. \ref{young:two-form}.

\noindent The equations of motion for the modes $\alpha_\ell$ and $\beta_\ell$ are

\begin{equation}
    r^2 \alpha_{\ell}'' + 5 r \alpha_{\ell}' -(\ell(\ell+8)+12)\alpha_{\ell} = 0 \ , 
    \label{eq:beta}
\end{equation}
\vskip-2mm
\be
     \frac{r_S^2}{r^4} \bigg[ r^2\alpha_{\ell}''-3r \alpha_{\ell}' -(\ell(\ell+8)+12)\alpha_{\ell} \bigg] +\frac{r^4}{r_S^6} \bigg[  r^2 \beta_{\ell}''+5r\beta_{\ell}' -(\ell(\ell+8)+12) \beta_{\ell}\bigg] \ = \ 0 \ , 
    \label{eq:alpha}
\ee
which are again in the form of an Euler equation. The solutions read

\begin{equation}
    \alpha_{\ell}(r) = a_\ell r^{-\ell-6} + b_\ell r^{\ell+2} \ , 
\end{equation}

\begin{equation}
    \beta_{\ell}(r) = c_\ell \, r^{-\ell-6} + d_\ell \, r^{\ell+2}  - a_\ell \, r_S^8 \, \frac{\ell+6}{2(\ell+8)} \, r^{-\ell-14}  - b_\ell \, r_S^8 \, \frac{\ell+2}{2\ell} \, r^{\ell-6} \ , 
\end{equation}
and are valid as $\ell \geq 1$. $a_\ell$, $b_\ell$, $c_\ell$, $d_\ell$ are integration constants. These radial powers correspond to two towers of operators with scaling similarity dimensions
\begin{equation}
    \Delta_{\ell,\mathrm{BC}}^{(+)} = \frac{\ell+4}{3} \ , \qquad \Delta_{\ell,\mathrm{BC}}^{(-)} = \frac{\ell+12}{3} \ , \qquad
    \ell \geq 1 \ .
\end{equation}

\subsubsection*{Four-form} 

Let us conclude with the Ramond--Ramond four-form $C_4$. Similarly to before, we impose the transverse gauge
\begin{equation}
    \bar \nabla_i C_4^{ijkl} = 0 \ , \qquad \bar \nabla_i C_4^{ijkr} = 0 \ . 
\end{equation}
We find $C_4^{ijkr} = 0$. We now expand in transverse four-form spherical harmonics,

\begin{equation}
    C_{4,  ijkl} = \sum_{\ell\geq 1} \gamma_\ell(r) Y^{(\ell)}_{[ijkl]} \ . 
\end{equation}
The linearized equations of motion are solved by 
\begin{equation}
    \gamma_\ell(r) = \zeta_\ell \, r^{\ell+4} \, + \xi_\ell \ r^{-\ell - 4} \ ,  
    \label{eq:four_form_powers}
\end{equation}
where $\zeta_\ell$ and $\xi_\ell$ are integration constants. 
This is compatible with 
\begin{equation}
    \Delta_{\ell, C_4} = \frac{\ell + 8}{3} \ . 
\end{equation}
We also need to impose the self-duality condition on the field-strength $F_5$. At linear order, this amounts to imposing a self-duality condition on $dC_4$, which reads 
\begin{equation}
    \star_{10} \, dC_4 = -i\, dC_4 \ . 
 \end{equation}
 This translates into a statement about spherical harmonics. One finds that the two radial solutions in Eq. \eqref{eq:four_form_powers} need to be multiplied by different linear combinations of spherical harmonics, which have opposite eigenvalues under the operator $\star_9 d_9$, where $\star_9$ and $d_9$ are the Hodge star and the exterior derivative on the $S^9$, respectively. In particular, we define $Y_\pm ^{(\ell)}$ such that
 
 \begin{equation}
     \star_9\, d_9 \, Y_{\pm}^{(\ell)} = \pm \frac{i(\ell + 4)}{r_S} Y^{(\ell)}_{\pm} \ . 
 \end{equation}
 The solution reads 
 
 \begin{equation}
     C_4 = \sum_{\ell \geq 1}\left( \zeta_\ell \, r^{\ell + 4} \, Y_+^{(\ell)} + \xi_\ell \, r^{-\ell - 4} \, Y_-^{(\ell)} \right) \ . 
 \end{equation}

\subsection{The linearized holographic dictionary}
\label{sec:ikkt spectrum from sugra}
In this subsection, we match the linearized perturbations of the D-instanton background to single-trace BPS operators in the matrix model using their $\mathrm{SO}(10)$ representations and scaling similarity dimensions. The single-trace BPS spectrum is described in \cite{Ciceri:2025wpb}. The `primary' operators are the symmetric traceless tensors $T_\ell$ defined in \eqref{eq: symmetric traceless 2}
with Young diagram shown in Fig.~\ref{young:symmetric_traceless}. Acting on these primaries with an even number of IKKT supercharges generates their bosonic descendants. In particular, acting with two supercharges on $T_\ell$ gives operators that transform in the same representation as the transverse two-form harmonics of degree $\ell-1$, shown in Fig.~\ref{young:two-form}. This representation occurs in both towers of two-form perturbations. For example, acting with two supercharges on $T_2$ gives the antisymmetric tensor 
\begin{equation}
    \mathcal O^{IJK} = i\,\mathrm{Tr}\left(X^I[X^J,X^K]\right)  - \frac18\,\mathrm{Tr}\left(\bar\psi\Gamma^{IJK}\psi\right).
\end{equation}
Its representation matches that of the $\ell = 1$ two-form harmonics. To map the supergravity fluctuations to matrix model operators, we compare the asymptotic expansion of the polarized geometries \cite{Komatsu:2024bop} with the deformation of the IKKT action in Eq.~\eqref{eq: pIKKT in massive coordinates}. In particular, the RR two-form potential behaves asymptotically as
\begin{equation}
    C_2 \sim -\frac{i\mu}{6}\,r^3\cos^3\theta\,
    \epsilon_{ijk}\,n^i\,dn^j\wedge dn^k \ ,
\end{equation}
where $n^i$ are the embedding coordinates of the unit $S^2$. The angular dependence is precisely that of the $\mathrm{SO}(3)\times\mathrm{SO}(7)$-invariant two-form harmonic with $\ell=1$. Through the non-Abelian D-instanton action \cite{Myers:1999ps}, this background gives rise to the Myers term in Eq.~\eqref{eq: pIKKT in massive coordinates}. Comparing with the radial solutions obtained above, we therefore identify $\mathcal O^{IJK}$ (schematically denoted as $\mathrm{Tr} \left( F X\right)$) with the two-form mode of scaling similarity dimension $5/3$. Similarly, the $\ell=2$ component of the axidilaton sources the symmetric traceless part of the bosonic mass term in the same equation of scaling similarity dimension $2/3$.

These identifications are consistent with the scaling similarity arguments of \cite{Biggs:2023sqw}. Indeed, as discussed in Sec.~\ref{calculational setup}, the spurion analysis predicts that a nonzero one-point function scales as $\langle\mathcal O_\Delta\rangle_\mu\sim\mu^\Delta$ in the regime described there. For the symmetric traceless operators $\mathrm{Tr} [X^\ell]$, supersymmetric localization yields precisely the expected scaling $\mu^{\ell/3}$.


Since only the scalar and two-form sectors contain two towers  with the same $\mathrm{SO}(10)$ quantum numbers, these identifications complete the linearized matching of bosonic single-trace BPS operators summarized in Table~\ref{tab:IKKT_dictionary}. Notice how, in the bosonic term, the two supersymmetry variations replace one $X$ by $F^{IJ}=i[X^I,X^J]$, and the scaling similarity dimension increases by one, in agreement with the extrapolation to $p=-1$ of the D$p$-brane analysis in \cite{Biggs:2023sqw}. We emphasize that the dictionary presented here is linearized around the D-instanton background and therefore captures neither these $\mu$-dependent corrections nor the multi-trace contributions to single-particle operators. We return to the latter at the end of this section.


\begin{table}[htbp]
\centering
\renewcommand{\arraystretch}{1.35}
\ytableausetup{boxsize=0.72em,centertableaux}

\newcommand{\IKKTdiagram}[1]{%
    \begin{ytableau}
        {} & {} & {} & \none[\scriptscriptstyle\cdots] & {} #1
    \end{ytableau}}
\newcommand{\IKKTop}[2]{%
    \mbox{$\operatorname{Tr}\bigl(#1\bigr)\enspace(\ell\geq #2)$}}

\begin{tabular}{@{}c@{\hspace{1.5em}}l@{\hspace{1.5em}}c@{\hspace{1.5em}}c@{}}
\toprule
$\Delta_\ell$ & Single-trace operator & SUGRA field(s) & $\mathrm{SO}(10)$ irrep. \\
\midrule
$\dfrac{\ell}{3}$
    & \IKKTop{X^\ell}{2}
    & $\varphi,\ \eta,\ h^k{}_{k},\ h^r{}_{r}$
    & \IKKTdiagram{} \\
\addlinespace[0.5em]
$\dfrac{\ell+4}{3}$
    & \IKKTop{F X^\ell}{1}
    & $C_2,\ B_2$
    & \IKKTdiagram{\\ {} \\ {}} \\
\addlinespace[0.5em]
$\dfrac{\ell+8}{3}$
    & \IKKTop{F_{ij}F_{km}X^\ell}{1}
    & $C_4$
    & \IKKTdiagram{\\ {} \\ {} \\ {} \\ {}} \\
\addlinespace[0.5em]
$\dfrac{\ell+8}{3}$
    & \IKKTop{F_{ik}F_j{}^k X^\ell}{2}
    & $h_{ij}^{\mathrm{ST}}$
    & \IKKTdiagram{\\ {} & {}} \\
\addlinespace[0.5em]
$\dfrac{\ell+12}{3}$
    & \IKKTop{F^3 X^\ell}{1}
    & $C_2,\ B_2$
    & \IKKTdiagram{\\ {} \\ {}} \\
\addlinespace[0.5em]
$\dfrac{\ell+16}{3}$
    & \IKKTop{F^4 X^\ell}{0}
    & $\varphi,\ \eta,\ h^k{}_{k},\ h^r{}_{r}$
    & \IKKTdiagram{} \\
\bottomrule
\end{tabular}
\caption{\small Linearized dictionary for bosonic single-trace BPS operators in IKKT. The first row of each Young diagram contains $\ell$ boxes. At $\ell=0$ the diagram is empty. The five-box column denotes the $Y_-^{(\ell)}$ component of the four-form. For each operator we show only the powers of $X$ and of the field strength $F^{IJ}=i[X^I,X^J]$, which arises when two IKKT supercharges act successively on $X$.}
\label{tab:IKKT_dictionary}
\end{table}

\subsection{Matching the holographic one-point functions: linear order}
\label{holographic_vevs}


We now use this dictionary to extract single-trace expectation values from the asymptotic expansion of the polarized geometries. We fix the operator normalization by matching the source deformation to the D-instanton DBI action, and use the quadratic scalar action in the formal $\mathrm{AdS}_{11/3}$ uplift to perform holographic renormalization. The resulting one-point functions are determined by the electrostatic multipoles $q_{\ell+1}$ and, at the level of the linearized dictionary, agree with the matrix model predictions from supersymmetric localization, including their normalization. 


According to the linearized dictionary discussed above, holding $A_\ell \equiv r_S^8J_\ell$ asymptotically fixed\footnote{For convenience, we  rescale the non-normalisable bulk mode $A_\ell$ by a factor of $r_S^8$.} in $\Phi_\ell, K_\ell, H_\ell, N_\ell$ \eqref{eq:KK_dilaton}-\eqref{eq:KK axion} should correspond to turning on a source for the operator $\mathrm{Tr}[ X^\ell]$, up to a normalization constant. Note that one also needs to choose a specific symmetric traceless tensor $S_{I_1 \dots I_\ell}$ of $SO(10)$. Explicitly, the operator is, generically
\begin{equation}
    T_\ell^{(S)} = \mathcal \, S_{I_1\dots I_\ell } \, \mathrm{Tr}\, X^{I_1} \dots X^{I_\ell} \ , \label{eq: symmetric traceless 2}
\end{equation}
where $S_{I_1\dots I_\ell } $ is normalized as $\sum_{{I_1} \dots I_\ell} S_{I_1 \dots I_\ell}^2 = 1$. However, since we will soon work in the polarized IKKT model, $S$ will be chosen as the unique $SO(3) \times SO(7)$ invariant harmonic, whose construction and uniqueness are explained in appendix \ref{app:SO(3)xSO(7)_spherical_harmonics}.  Having made this choice, we drop the representation label `${}^{(S)}$' from $T_\ell$. 

As discussed in section \ref{sec: holo vevs}, since all correlators in the IKKT matrix models are simply numbers, fixing the normalization constant $\mathcal N_\ell$ by some natural prescription is important for making  predictions. We use insights from the DBI action to obtain it. Namely, we require that the DBI action for a D-instanton in the supergravity solution corresponding to the linearized perturbation \eqref{eq:KK_dilaton}-\eqref{eq:KK axion} generates a source term that precisely agrees with the expected deformation $ \mathcal N_\ell J_\ell \mathcal O_\ell$. The term in the DBI action needed for this argument is only the bosonic abelian one,

\begin{equation}
    S_\mathrm{DBI} = \frac{2\pi}{g_s} (e^{-\Phi(x)} - \chi(x)) 
\end{equation}
where $x$ is the coordinate of the D-instanton. The infinitesimal contribution from the source term $A_\ell = r_S^8 J$ in \eqref{eq:KK_dilaton}-\eqref{eq:KK axion} can thus be expressed as
\begin{align}
    \delta S_\mathrm{DBI} =& - \frac{2 \pi}{g_s} e^{-\bar \Phi} (\Phi_\ell + N_\ell) Y^{(\ell)} =\frac{2\pi}{g_s } \frac{2 (\ell-1)(4-\ell)}{\ell^2-5\ell +32} J_\ell \, r^\ell Y^{(\ell)}(\Omega) \ , \qquad \ell \neq 4 \ ,   \nonumber \\[3pt] 
    \delta S_\mathrm{DBI} =& - \frac{2\pi }{g_s}e^{-\bar \Phi} (\Phi_4 + N_4)Y^{(4)}= - \frac{2\pi }{g_s} \frac{3}{28}J_4\, r^4 \, Y^{(4)}  \ , \qquad  \ell = 4 \ . 
\end{align}
The full expressions for  $\Phi_4$ and $N_4$ are given in Eq. \eqref{eq:log_solutions}, and need special treatment because those are logarithmic.

We use the same $S$ harmonics in the supergravity fluctuations, $r^\ell Y_\ell (\Omega) = S_{I_1 \dots I_\ell} x^{I_1} \dots x^{I_\ell}$, and we use that the D-instanton coordinates $x_I$ are related to the Yang-Mills scalars $X_I$ (which have mass-dimension one) by $ x_I = 2 \pi \alpha' X_I$. Comparing with the matrix model deformation $\delta S =\mathcal N_\ell J_\ell \mathcal O_\ell$ thus fixes
\begin{align}
    \mathcal N_\ell  &= \frac{2 \pi}{g_s } (2 \pi \alpha')^\ell \frac{2 (\ell-1)(4-\ell)}{\ell^2-5 \ell + 32} \ , \qquad \ell \neq 4 \ , \nonumber \\[3pt]
    \mathcal N_4 &= -\frac{2\pi }{g_s}\frac{3}{28}(2\pi \alpha')^4 \ , \qquad \ell = 4 \ .  
    \label{eq: normalization of source}
\end{align}
With this normalization fixed, the one-point correlators can be obtained as
\begin{equation}
    \left\langle \mathcal O_\ell \right\rangle_{J_\ell} = -\frac{1}{\mathcal N_\ell} \frac{\partial S_\mathrm{ren}}{\partial J_\ell} \ .
\end{equation}
One thus needs to construct an action for the scalar dual to $\mathcal O_\ell$, fix its overall normalization, and perform holographic renormalization by adding the appropriate counterterms, to resolve $\frac{1}{\mathcal N_\ell} \frac{\partial S_\mathrm{ren}}{\partial J_\ell}$ in terms of boundary data of the solution. 

As explained in section \ref{sec:KK_reduction_overview}, the corresponding action can be constructed perturbatively in the KK modes. In this subsection, we concentrate on the quadratic action (relevant for the linearised dictionary), leaving the discussion of the cubic action to the next subsection.
As we show in appendix \ref{Freund_Rubin}, one can construct a formal quadratic action in $\mathrm{AdS}_{\bar \theta +1}$ that describes the scalar field dual to $\mathcal O_\ell$. We call the dual mode $s_\ell$. As explained in appendix~\ref{Freund_Rubin}, $s_\ell$ is a linear combination of two Kaluza--Klein modes, one arising from the trace of the metric fluctuation along $S^9$ and the other from the eight-form potential introduced by Hodge-dualizing the axion field strength. The action reads 
\begin{align}
    &S^{(2)}_\ell
    = -\frac{A_\ell^s}{4\hat\kappa^2}
    \int_{\mathrm{AdS}_{\bar\theta+1}}
    d^{\bar\theta+1}x\,\sqrt{\bar g_{\mathrm{AdS}}}\,
    \left(
        \bar\nabla_M s_\ell\,\bar\nabla^M s_\ell
        + \frac{\ell(\ell-8)}{r_S^2}\,s_\ell^2
    \right) \, ,
    \qquad \ell\geq 2 \ , \nonumber \\
     &A_\ell^s
    = \frac{2^{13}}{9}\,
      \frac{\ell(\ell-1)(\ell+4)}{\ell+3}\,z_\ell r_S^9 \ , 
      \label{eq:quadratic_action}
\end{align}
where $z_\ell = \int_{ S^9} d\Omega_9\,\bigl(Y^{(\ell)}\bigr)^2$, and $\hat\kappa$
is the gravitational coupling of the formally uplifted space. In appendix~\ref{Freund_Rubin}, we find, at linear level 
\begin{equation}
    s_\ell = \frac{1}{96\ell (\ell+4)} \left[ (\ell + 16)K_\ell + 18N_\ell + \frac 9 4 rN_\ell'\right] \ . 
\end{equation}
As standard in AdS, the resulting one-point function is then proportional to the $z^\Delta = z^{\ell/3} \propto r^{-\ell}$ coefficient of $s_\ell$ which can be seen to be proportional to $B_\ell$ according to \eqref{eq:KK_dilaton}-\eqref{eq:KK axion}.

With the precise prefactor, the result of this analysis is
\begin{align}
     \langle \mathcal O_\ell \rangle_{\mathrm{lin}} \,  = \, \frac{\pi^4 g_s}{(4 \pi \alpha')^\ell (\ell+1)(\ell+2) (\ell+3)} \frac{r_S^8 B_\ell}{\kappa^2} \ , \label{eq: IKKT holographic vevs}
\end{align}
where the subscript `$\mathrm{lin}$' stands for the fact that this is an outcome of the linearized holographic analysis only.
This formula also holds for $\ell=4$, with $B_4$ denoting the coefficient
of the non-logarithmic $r^{-4}$ term in Eq. \eqref{eq:log_solutions}. 


As discussed at length in section \ref{sec: holo vevs}, in the presence of mixing between single- and multitrace operators, the supergravity fields are dual to boundary `single-particle' operators, of the form \eqref{spo}. While supergravity itself only knows about the full expression (for whose evaluation one would need the non-linear KK action up to $\ell^{th}$ order), it is possible to match the supergravity and matrix model results order-by-order if the bulk has independent information about the single-trace expectation values.  In the pIKKT model, to which we now turn, this independent information stems from the identification between the multipole coefficients of the potential $V$ that determines the gravity solution and the expectation values of single-trace matrix model operators. Thus, to check the dictionary to leading order, we simply need to expand the coefficients $B_\ell$ read off from 
the fluctuations of the pIKKT fields away from the D-instanton background
 to linear order in the multipole coefficients $q_{\ell+1}$. As shown in appendix \ref{app: polarized ikkt solution}, the result is
\begin{equation}
    B_\ell = \frac{2^{\frac{\ell + 23}{2}}}{3 \pi^2 r_S^8} (\ell+2)(\ell+3) \sqrt{\frac{(\ell+1)(\ell+4)(\ell+5)(\ell+6)}{15}} \frac{q_{\ell +1}}{\mu^7} \equiv   \hat q_{\ell+1}
    \label{eq:hat_q}
\end{equation}
Note that the normalisable modes $B_\ell$ are simply linear in $q_{\ell+1}$, as expected.  The rescaled multipole moments $\hat q_{\ell+1}$ introduced above, which simply equal the $B_\ell$ at linear order, will turn out to be quite useful in the non-linear analysis. 

Plugging this value into \eqref{eq: IKKT holographic vevs}, we read off the expectation value of the single-trace operators, $T_\ell$,
%
\begin{equation}
    \langle T_\ell \rangle = \frac{2^8}{3 g_s \pi^4 \alpha'^3 \mu^7}\; 2^{-\frac{\ell+3}{2}} \sqrt{\frac{(\ell+4)(\ell+5)(\ell+6)}{15\,(\ell+1)}}\; \frac{q_{\ell+1}}{(2\pi\alpha')^{\ell+1}}  \qquad (\ell \ \text{even}) \ ,
    \label{eq: T_ell vev}
\end{equation}
which, using $SO(3) \times SO(7)$ symmetry, is equivalent to
\begin{equation}
\left\langle \operatorname{Tr}\phi^{\ell}\right\rangle
    =
    \frac{2^8}
    {3g_s\pi^4\alpha'^3\mu^7}
    \frac{q_{\ell+1}}
    {(\ell+1)(2\pi\alpha')^{\ell+1}} \qquad (\ell \ \text{even}) \ ,
\end{equation}
reproducing \eqref{eq: matching multipoles and loc}. Note that this result is a holographic derivation for $\ell =2$, but only a consistency check for $\ell \geq 4$. The non-trivial elements that it verifies are that the asymptotic expansion of the polarized geometries organizes exactly as it should, and that the resulting one-point functions agree with \eqref{eq: matching multipoles and loc} at linear order, with the correct normalization.

\subsection{Holographic one-point functions: quadratic order}

In this section we study the double-trace contributions to the one-point functions of single-particle operators. To this end, we extend our analysis of fluctuations around the D-instanton background to quadratic order, using the general results of \cite{Bastianelli:1999vm} for fluctuations around $\mathrm{AdS}_{d+1}\times S^q$ backgrounds. Our goal is to determine the mixing coefficients $C_{\ell ij}$ defined in \eqref{spo} by computing the holographic one-point functions to quadratic order in the single-trace expectation values obtained from supersymmetric localization. We first work out the case $\ell=4$ in detail and then present the general result for $\ell=i+j$, leaving the details of the computation to appendix~\ref{app:non_linear}.

\subsubsection*{Example: $\ell = 4$}

\label{ell_4}

In this case, the dual single-particle operator only consists of single- and double-trace contributions, and takes the form

\begin{equation}
    \mathcal O_4^{\mathrm{s.p.}} = S_{I_1I_2 I_3 I_4} \, \left( \mathrm{Tr} [X^{I_1}X^{I_2}X^{I_3}X^{I_4}] - \frac{C_{422}}{N} \,\mathrm{Tr}[X^{I_1}X^{I_2}]\, \mathrm{Tr}[X^{I_3} X^{I_4}] \right)  
    \label{eq:O_4_SPO}
\end{equation}
where, as  explained in section \ref{sec: holo vevs}, the mixing coefficient $C_{224}$ is computed by demanding that \eqref{eq:O_4_SPO}  be orthogonal to multi-particle operators, in this case $\O_2^2$. Thus, $C_{224}$ is expected to be proportional to the three-point function of the corresponding single-trace operators in IKKT.

The holographic computation can in principle reproduce the full expectation value of this operator by evaluating the coefficient of  $r^{-\ell}$ (for $\ell=4$) in the corresponding supergravity mode  to second order  in perturbation theory.  The relevant non-linear term comes from cubic interactions between $s_2$ and $s_4$, which are the dual fields to $\mathcal O_2$ and $\mathcal O_4$ according to the linearized dictionary discussed above. By scaling, the one-point function of $\mathcal O^{\mathrm{s.p.}}_4$ will receive contributions from those cubic interactions that contain one power of $s_4$ and two powers of $s_2$. The corresponding formal action in $\mathrm{AdS}_{\bar\theta +1}$ is \cite{Bastianelli:1999vm}
\begin{align}
S^{(3)}_{422} = \frac{\mathcal G_{422}}{2\hat \kappa^2}\, \int_{\mathrm{AdS}_{\bar\theta+1}} &d^{\bar \theta+1}x\,\sqrt{\bar g_{\mathrm{AdS}}}\, \Bigl[
\lambda_{422}\,s_4(\bar\nabla_M \bar \nabla^M s_2)^2
+2\lambda_{224}\,s_2(\bar\nabla_M \bar \nabla^M s_2)(\bar\nabla_M \bar \nabla^M s_4) \nonumber\\
&+2\mu_{422}\,s_4s_2\bar\nabla_M \bar \nabla^M \bar\nabla_N \bar \nabla^Ns_2
+\mu_{224}\,s_2^2\bar\nabla_M \bar \nabla^M \bar\nabla_N \bar \nabla^Ns_4 \nonumber\\
&+2\rho_{422}\,s_4s_2\bar\nabla_M \bar \nabla^M s_2
+\rho_{224}\,s_2^2\bar\nabla_M \bar \nabla^M s_4
+3\sigma_{422}\,s_4s_2^2 \Bigr] \ , 
\label{eq:cubic_action}
\end{align}
where $\mathcal G_{422}$ denotes the overlap between an $\ell =4$ and two $\ell = 2$ harmonics in Eq. \eqref{eq:extremal_overlap_non_normalized}. Using the conventions presented in appendix \ref{app:SO(3)xSO(7)_spherical_harmonics}, one gets $\mathcal G_{422} = \frac{\sqrt{30} \pi^5}{112896}$.  In appendix \ref{app:non_linear} we present the general cubic Lagrangian involving $s_i$, $s_j$, $s_k$, $i = j+k$. 

In the D-instanton case, the couplings take the values in Table \ref{tab:bz422-couplings}. For details on how we obtained them, see appendix \ref{app:non_linear}.

\begin{table}[!ht]
\centering
\setlength{\tabcolsep}{1.2em}
\begin{tabular}{|c|c|c|c|}
\hline
\rule{0pt}{1.5em}
\textbf{Coupling}
    & $\boldsymbol{(4,2,2)}$
    & $\boldsymbol{(2,4,2)}$
    & $\boldsymbol{(2,2,4)}$ \\[0.4em]
\hline
\rule{0pt}{1.6em}
$\lambda_{ijk}$
    & $14\,c_0 r_S^{11}$
    & $29\,c_0 r_S^{11}$
    & $29\,c_0 r_S^{11}$ \\[0.5em]
\hline
\rule{0pt}{1.6em}
$\mu_{ijk}$
    & $-7\,c_0 r_S^{11}$
    & $-7\,c_0 r_S^{11}$
    & $-22\,c_0 r_S^{11}$ \\[0.5em]
\hline
\rule{0pt}{2em}
$\rho_{ijk}$
    & $\dfrac{1033}{2}\,c_0 r_S^9$
    & $\dfrac{1033}{2}\,c_0 r_S^9$
    & $-\dfrac{1807}{2}\,c_0 r_S^9$ \\[0.8em]
\hline
\rule{0pt}{2em}
$\sigma_{ijk}$
    & $-\dfrac{7564}{3}\,c_0 r_S^7$
    & $-\dfrac{7564}{3}\,c_0 r_S^7$
    & $-\dfrac{7564}{3}\,c_0 r_S^7$ \\[0.8em]
\hline
\end{tabular}
\caption{Cubic couplings in the $422$ sector for each ordering of $(i,j,k)$,
with $c_0=2^{20}/4725$. }
\label{tab:bz422-couplings}
\end{table}

To carry out holographic renormalization, we follow \cite{Lee:1998bxa,Skenderis:2006uy,Bastianelli:1999vm} and redefine $s_2$ and $s_4$ in Eq.~\eqref{eq:cubic_action} so that the kinetic terms take their standard quadratic form and there are no derivative interactions in the bulk action at cubic order. More precisely, we let
\begin{equation}
    s_2 = \hat s_2  +\delta s_2 \ , \qquad s_4 =  \hat s_4  +\delta s_4 \ , 
\end{equation}
where $\delta s_2$ and $\delta s_4$ are functions that depend quadratically on $s_2$ and $s_4$ and their derivatives, and then require that the action for $\hat s_{2,4}$  has non-derivative interaction terms only. With this replacement, at cubic order, the quadratic action in Eq. \eqref{eq:quadratic_action} gets shifted by 
\begin{equation}
    A_2^{(s)} \delta s_2 \left(\bar \nabla^2  -m_2^2 \right)\hat s_2  \quad  \mathrm{and} \quad A_4^{(s)} \delta s_4 \left(\bar \nabla^2  -m_4^2 \right)\hat s_4 \ , 
\end{equation}
respectively, where $m_\ell^2 = \ell(\ell-8)/r_S^2$. We can therefore reabsorb in the definition of $\delta s_\ell$ those terms in Eq. \eqref{eq:cubic_action} which are proportional to the linearized equations of motion of $s_2$ and $s_4$, up to total derivatives. The following definitions
\begin{equation}
    \delta s_4 = - \frac{\mathcal G_{422}}{A_4^{(s)}} \left( \rho_{224} \, \hat s_2^2  + \mu_{224} \bar \nabla^2 \left(\hat s_2^2\right) + \mu_{224}m_4^2 \, \hat s_2^2 + 2\lambda_{224}\,  \hat s_2\bar \nabla^2 \hat s_2 \right)  
    \label{eq:delta_s_4}
\ee
\vskip-3mm
\bea
    \delta s_2 & = & - \frac{\mathcal G_{422}}{A_2^{(s)}} \left( 2\rho_{422}\,  \hat s_4 \hat s_2 + 2\mu_{422} \bar \nabla^2 \left( \hat s_4\hat s_2\right) + 2\mu_{422}\, m_2^2 \, \hat s_4\hat s_2  + 2\lambda_{224}m_4^2 \, \hat s_2 \hat s_4 \right. \nonumber \\[2pt]
    &&  \hspace{1cm}\left. +\; \lambda_{422} \hat s_4 \bar \nabla^2 \hat s_2 +
     \lambda_{422} m_2^2 \, \hat s_4\hat s_2\right)  
\eea
remove all the derivative interactions in Eq. \eqref{eq:cubic_action}, leaving a polynomial interaction. The action written in terms of $\hat s_2 $ and $\hat s_4$, up to cubic order, reads 
\begin{align}
    &S^{(\leq 3)}_{224} = - \frac{A_2^{(s)}}{4\hat \kappa^2}\int_{\mathrm {AdS}_{\bar\theta+1}} d^{\bar \theta+1}x \, \sqrt{\bar g_{\mathrm{AdS}}} \,\left(  \bar \nabla_M\, \hat s_2 \bar \nabla^M \hat s_2 +m_2^2\, \hat s_2^2 \right) \nonumber \\
    &- \frac{A_4^{(s)}}{4\hat \kappa^2}\int_{\mathrm {AdS}_{\bar\theta+1}} d^{\bar \theta+1}x \, \sqrt{\bar g_{\mathrm{AdS}}} \,\left(  \bar \nabla_M\, \hat s_4 \bar \nabla^M \hat s_4 +m_4^2\, \hat s_4^2 \right)  + \frac{\mathcal G_{422}\, g_{224}}{2\hat \kappa^2}\int_{\mathrm {AdS}_{\bar\theta+1}} d^{\bar \theta+1}x \sqrt{\bar g_{\mathrm{AdS}}} \, \hat s_2^2 \hat s_4 \ . 
\end{align}
The cubic coupling $ g_{422}$ is 
\begin{equation}
    g_{224} = 3\sigma_{422} +\rho_{224} \, m_4^2  + 2\rho_{422} \, m_2^2 + \mu_{224}\, m_4^4  + 2\mu_{422}\, m_2^4  + 2\lambda_{224}\, m_4^2 m_2^2 + \lambda_{422} m_2^4 \ .  
\end{equation}
Plugging in the values in table \ref{tab:bz422-couplings}, we get $g_{224} = 0$. This is compatible with the statement that extremal correlators of single-particle operators vanish.

\subsubsection*{Holographic renormalization.} 

We can now carry out holographic renormalization. The one-point function is proportional to the coefficient of the nonlogarithmic $z^{4/3}$ term in the asymptotic expansion of $\hat s_4$. By Eq.~\eqref{eq:delta_s_4}, this coefficient receives two contributions: one from the $z^{4/3}$ term in $s_4$ and the other from the square of the coefficient of $z^{2/3}$ in $s_2$.  If we write $\hat s_4 = \hat s^{(0)}_4 \, z^{4/3} + \dots $, $ s_4 =  s_4^{(0)} \, z^{4/3} + \dots $, $s_2 = s_2^{(0)} \, z^{2/3} + \dots $, the exact relation reads 
\begin{equation}
    \hat s_4^{(0)} = s_4^{(0)} - \frac{199\sqrt{30}}{105}\,\left( s_2^{(0)} \right) ^2 
\end{equation}
In terms of modes of the $10d$ supergravity fields, $s_\ell$ are defined as \cite{Bastianelli:1999vm}

\begin{equation}
    s_\ell = \frac{\ell K_\ell+18f_\ell}{96\ell (\ell+4)} \ , \qquad \ell \geq 2 \ . 
\end{equation}
where $K_\ell$ are, as before, the harmonic coefficients in the expansion of $h^k_{\, k}$, while $f_\ell$ are the coefficients in the harmonic expansion of the nine-form field strength, defined in \eqref{eq:harmonic_expansion_f_ell} (in appendix \ref{app: polarized ikkt solution}). Scrutinizing the corresponding asymptotic expansions of the fields, one notices that the coefficient \eqref{eq:f9_asymptotics} of $r^{-\ell} Y^{(\ell)}$ in the expansion of $F_9$ happens to be linear in the $q$'s, whereas that of the trace of the $S^9$ metric has a general polynomial expansion, of order $q^{\ell/2}$. Restricting to quadratic order thus captures the full coefficient for $\ell=4$, but not for higher $\ell$.

Using the explicit expressions in appendix \ref{Freund_Rubin}, we find that the one-point function of the single-particle operator $\mathcal O_4^{\mathrm{SPO}}$ is \footnote{Here we are using that, turning on an infinitesimal source, $s_4$ behaves as $s_4 \sim -\frac {3^{4/3}}{256}\, r_S^{8/3} J_4\, z^{4/3}\log\frac{3z}{r_S}$ (see appendix \ref{Freund_Rubin}). One then needs to add a logarithmic counterterm \cite{Bianchi:2001kw}.}
\begin{align}
    \left\langle \mathcal O_{4}^{\mathrm{SPO}} \right\rangle & = -\frac{1}{\mathcal N_4} \frac{\delta S_{\mathrm{on-shell}}}{\delta J_4}= - \frac{A_4^{(s)}}{2\mathcal N_4\kappa^2}\frac{r_S^{13/3}}{256\, 3^{1/3}} \, \hat s_4^{(0)}  \nonumber \\
    & = \frac{g_s r_s^8}{64\sqrt{30} \, \alpha'^4 \, \kappa^2 P} \left( q_5 - \frac{4q_3^2}{3P}\right) \ .  
    \label{eq: SPO4 vev}
\end{align}
Comparing with Eq. \eqref{eq: T_ell vev} and \eqref{eq:O_4_SPO}, we find 
\begin{equation}
    C_{422} \equiv \frac{N \, \left\langle \mathrm{Tr}\phi^4\,\left(\mathrm{Tr}\bar\phi^2\right)^2 \right\rangle}{\left\langle \left(\mathrm{Tr}\phi^2\right)^2\left(\mathrm{Tr}\bar\phi^2\right)^2 \right\rangle} = \frac{12}{5} \ . \label{eq: prediction C_422}
\end{equation}

\subsubsection*{General case}

Let us now turn to the general case. We write a single-particle operator as 
\begin{align}
    \mathcal O_{\ell}^{s.p}  = S_{I_1I_2\dots I_\ell} \left(\mathrm{Tr}X^{I_1}\dots X^{I_{\ell}} - \frac{1}{N}\sum_{\substack{i+j= \ell \\ i\geq j \geq 2}} C_{\ell i j}\mathrm{Tr} X^{I_1}\dots X^{I_i}\, \mathrm{Tr}X^{I_{i+1}}\dots X^{I_\ell} + \dots \right) \ , 
\end{align}
where the $\dots$ indicate higher trace contributions. In appendix \ref{app:non_linear}, we present the detailed computation of $\left\langle \mathcal O_{\ell}^{\mathrm{SPO}} \right\rangle$ up to $\mathcal O(q^2)$, starting from the cubic Kaluza--Klein Lagrangian in Eq. \eqref{eq:generic_cubic_lagrangian}. We get
\begin{align}
   \left\langle \mathcal O_\ell^{\mathrm{SPO}} \right\rangle = \ & \frac{\pi^4 g_s}{(4\pi\alpha')^\ell(\ell+1)(\ell+2)(\ell+3)}
\frac{r_S^8}{\kappa^2} \nonumber \\
& \times \left(
\hat q_{\ell+1}
-\sum_{\substack{i+j=\ell\\i\geq j\geq 2}}
\frac{(\ell+2)(\ell+3)}
{(1+\delta_{ij})(i+3)(j+3)}
\bar{\mathcal G}_{\ell ij} \hat q_{i+1} \, \hat q_{j+1}
\right)
+\mathcal O(\hat q^3) \ , 
\label{eq:SPO_quadratic_main_text}
\end{align}
where $\hat q_{\ell+1}$ is given by Eq. \eqref{eq:hat_q}, and $\bar{\mathcal G}_{\ell i j}$ indicates the normalized overlap between three $\mathrm{SO}(3)\times \mathrm{SO}(7)$ spherical harmonics, Eq. \eqref{eq:normalized_overlap}. In terms of multipoles, this yields
\begin{align}
\left\langle \mathcal O_\ell^{\mathrm{SPO}} \right\rangle = \ &
\frac{2^8}{3 g_s \pi^4 \alpha'^3 \mu^7}\; 2^{-\frac{\ell+3}{2}} \sqrt{\frac{(\ell+4)(\ell+5)(\ell+6)}{15\,(\ell+1)}}\; \frac{1}{(2\pi\alpha')^{\ell+1}} \nonumber \\
& \times \left(
q_{\ell+1}
-\sum_{\substack{i+j=\ell\\i\geq j\geq 2}}
\frac{(i+2)(j+2)}{6\,(1+\delta_{ij})}\,
\frac{q_{i+1}\, q_{j+1}}{P}
\right)
+\mathcal O(q^3) \ .
\label{eq:SPO_quadratic_main_text_multipole}
\end{align}
Using the single-trace vev in Eq. \eqref{eq: IKKT holographic vevs}, we are able to extract the mixing coefficients 
\begin{equation}
    C_{\ell i j } = \frac{(i+1)(i+2)(j+1)(j+2)}{6(\ell+1)(1+\delta_{ij})} \ , \qquad \ell = i+j \ . 
    \label{eq:Cikj}
\end{equation}
See appendix \ref{app:non_linear} for details on the computation. 

\subsection{Towards a matrix model test of the mixing coefficients}
\label{sec: matrix model tests}

As previously motivated, the $C_{\ell ij}$ coefficients are obtained by requiring that the single-particle operators be `orthogonal' to products of multi-trace operators in the `UV' theory, which is presumably the IKKT model.  As discussed in section \ref{sec: holo vevs}, the best we can do in IKKT is to 
require this orthogonality at the level of correlators, which predicts that
\begin{align}
    \mathcal C_{422} &= N\, \frac{\langle \mathrm{Tr}\, \phi^4\, (\mathrm{Tr}\, \bar\phi^2)^2 \rangle}{\langle (\mathrm{Tr}\, \phi^2)^2\, (\mathrm{Tr}\, \bar\phi^2)^2 \rangle} \ , \qquad
    \mathcal C_{642} = N\, \frac{\langle \mathrm{Tr}\, \phi^6\ \mathrm{Tr}\, \bar\phi^4\, \mathrm{Tr}\, \bar\phi^2 \rangle}{\langle \mathrm{Tr}\, \phi^4\, \mathrm{Tr}\, \phi^2\ \mathrm{Tr}\, \bar\phi^4\, \mathrm{Tr}\, \bar\phi^2 \rangle} \ , \nonumber \\
    \mathcal C_{6222} &= N^2 \left[ \frac{\langle \mathrm{Tr}\, \phi^6\, (\mathrm{Tr}\, \bar\phi^2)^3 \rangle}{\langle (\mathrm{Tr}\, \phi^2)^3\, (\mathrm{Tr}\, \bar\phi^2)^3 \rangle} - \frac{\langle \mathrm{Tr}\, \phi^4\, (\mathrm{Tr}\, \bar\phi^2)^2 \rangle}{\langle (\mathrm{Tr}\, \phi^2)^2\, (\mathrm{Tr}\, \bar\phi^2)^2 \rangle}\ \frac{\langle \mathrm{Tr}\, \phi^6\ \mathrm{Tr}\, \bar\phi^4\, \mathrm{Tr}\, \bar\phi^2 \rangle}{\langle \mathrm{Tr}\, \phi^4\, \mathrm{Tr}\, \phi^2\ \mathrm{Tr}\, \bar\phi^4\, \mathrm{Tr}\, \bar\phi^2 \rangle} \right] \ , \label{eq: MC estimators of C}
\end{align}
in terms of $\phi = X_I + i X_J$ and $\bar \phi = X_I - i X_J$, for any chosen pair $I,J$. Large $N$ factorization was used in order to obtain these expressions. The supergravity analysis discussed above, combined with the discussion of section \ref{sec: constraints on extremal correlators} gives the predictions

\be
\mathcal C_{422} = \frac{12}{5}\;, \;\;\;\;\; \mathcal C_{642} = \frac{60}{7}\;, \;\;\;\;\; \mathcal C_{6222} = -\frac{88}{7}
\ee
These represent highly non-trivial predictions for the IKKT matrix model, for which, to our knowledge, no analytic result beyond the partition function is currently available at large $N$. It would thus be interesting to test this prediction \eqref{eq: prediction C_422} directly with numerical simulations, or motivate it by some analytic method. In this subsection, we try both approaches. We start with numerical simulations of phase-quenched IKKT, and we then discuss a curious analytic continuation of SYM on $S^d$.

\subsubsection*{Numerical simulation of phase-quenched IKKT}
To proceed numerically, one integrates out the quadratic fermions from the matrix integral, reducing the model to
\begin{equation}
    Z_\mathrm{IKKT} = \int [d X_I] \ \mathrm{Pf} \ \mathcal M(X) \ e^{\frac{1}{4} \sum_{I,J} \mathrm{Tr} [X_I, X_J]^2} \ ,
\end{equation}
where $\mathrm{Pf}$ is the Pfaffian operator and $\mathcal M$ is an $X$-dependent matrix of dimension $16 (N^2-1) \times 16 (N^2-1)$ which acts on the $SU(N)$ adjoint and fermionic indices. At this point, one would ideally like to interpret this path integral as a statistical model with probability distribution $p(X) \sim e^{-V(X)}$, with $V\in \mathbb R$, allowing one to use Monte-Carlo methods to sample this Boltzmann distribution. However, as usual in fermionic gauge theories, this model has the so-called `sign problem', meaning that the quantity $\mathrm{Pf} \mathcal M(X)$ has a non-trivial oscillating phase,
\begin{equation}
    \mathrm{Pf} \mathcal M(X) = e^{i \theta(X)} |\mathrm{Pf} \mathcal M(X)| \ .
\end{equation}
A direct approach to the sign-problem is the so-called reweighting method. One defines the `phase-quenched' model, denoted $\mathrm{|IKKT|}$, as
\begin{equation}
    Z_{\mathrm{|IKKT|}} =\int [d X_I] \ |\mathrm{Pf} \ \mathcal M(X)| \ e^{\frac{1}{4} \sum_{I,J} \mathrm{Tr} [X_I, X_J]^2} \ ,
\end{equation}
for which numerical simulations are perfectly reachable. One can then in principle compute any observable of the full IKKT model by reweighting the phase,
\begin{equation}
    \langle f(X) \rangle_\mathrm{IKKT} = \frac{ \langle f(X) e^{i \theta(X)}\rangle_\mathrm{|IKKT|}}{\langle e^{i \theta(X)} \rangle_\mathrm{|IKKT|}} \ .
\end{equation}
The main issue with this approach is that in the case of the large $N$ IKKT model, the phase is wildly fluctuating, and numerical simulations yield a value of $\langle e^{i \theta(X)} \rangle_\mathrm{|IKKT|}$ that is extremely small, with zero as an allowed value within error bars.  Resolving its expectation value to good enough precision would necessitate computational power beyond reach. Alternative methods, such as the complex Langevin method \cite{Anagnostopoulos:2022dak}, or the use of Lefschetz thimbles \cite{Chou:2025moy} are promising, as they immediately get rid of the sign problem. However, they come with other challenges, and it is unclear whether at present, any method exists for computing these coefficients at infinite $N$, with good enough precision in the pure IKKT model.

In this work, we will not aim at such frontier-level numerical simulations. Instead, we study the phase-quenched model, which is a priori different from IKKT, using the Hybrid Monte Carlo code made available in \cite{Martina:2026qxg}. 

The results for $N = 4, \dots, 35$ are shown in figure \ref{fig: C coefficients}. Extrapolating to large $N$ with even powers of $1/N$, the phase-quenched value of $\mathcal C_{422}$ agrees with the IKKT prediction within the uncertainty of the extrapolation, which leaves room for a difference of up to about $1.5\%$. The phase-quenched values of $\mathcal C_{642}$ and $\mathcal C_{6222}$, on the other hand, differ from the IKKT predictions by at least $7\%$ and $11\%$ respectively. If our IKKT predictions are correct, this seems to suggest that higher moments in IKKT become increasingly more sensitive to the Pfaffian phase, while phase-quenching is a good approximation only for $\mathcal C_{422}$.

\begin{figure}[!ht]
    \centering
    \includegraphics{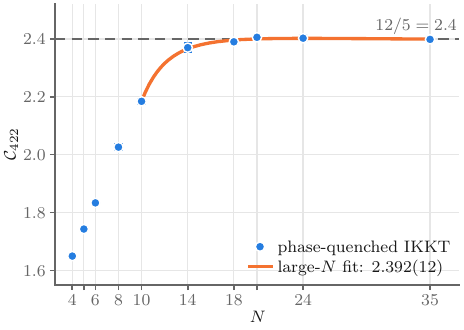}\hfill
    \includegraphics{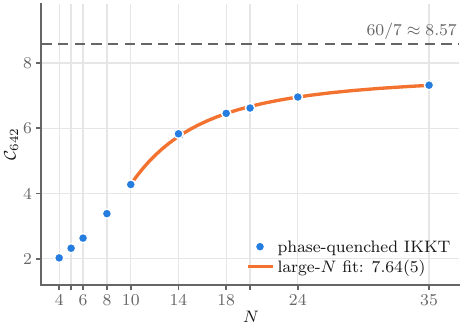}\\[3mm]
    \includegraphics{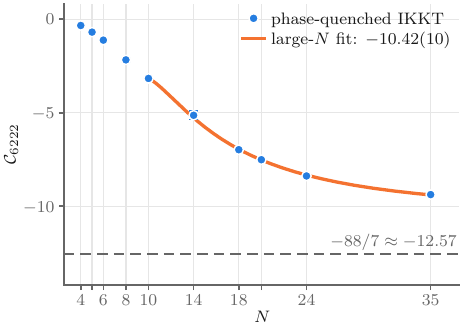}
    \caption{The coefficients $\mathcal C_{422}$, $\mathcal C_{642}$ and $\mathcal C_{6222}$ of \eqref{eq: MC estimators of C} in the phase-quenched IKKT matrix model. The dashed lines are the predictions $12/5$, $60/7$ and $-88/7$, and the curves are fits of $a + c/N^2 + d/N^4$ to the points with $N \geq 10$, whose value $a$ is quoted in each panel.}
    \label{fig: C coefficients}
\end{figure}


\subsubsection*{A curious analytic continuation}
Finally, we note a surprising relationship with the localization result for SYM on $S^d$, analytically continued down to $d \to 0$. The localization of maximal SYM on $S^d$ was performed by \cite{Pestun:2007rz} for $d =4$, and then in \cite{Minahan:2015any} extended to $3 \leq d \leq 7$, both studying the free energy and Wilson loop correlators. Later, it was shown in \cite{Gerchkovitz:2016gxx}, that certain correlators of chiral primary operators of maximal SYM on $S^4$ could be computed using localization, in the case of $d = 4$. Specifically, for a generic multi-trace combination of the chiral primaries,
\begin{equation}
    \mathcal{O}_I = \prod_i \mathrm{Tr} Z^{n_i} \ ,
\end{equation}
where $I$ denotes the collection of $\{n_i\}$, it was shown that
\begin{equation}
    \langle \mathcal O_{I}(n) \bar{\mathcal O}_J(s) \rangle_{S^4} = R^{- \Delta_I - \Delta_J} \langle \hat {\mathcal O}_I \hat {\mathcal O}_J\rangle_\mathrm{loc} \ ,
\end{equation}
where $R$ is the radius of the sphere, $n$ and $s$ denote insertion at the north and south pole, and $\langle \rangle_\mathrm{loc}$ is taken with respect to a localization integral defined over a diagonal matrix $\sigma$, see \eqref{eq:sphere_MM}. The operator $\hat O_I$ is constructed from $\sigma$ in a Gram-Schmidt procedure, $\hat {\mathcal O}_I = \prod_i \mathrm{Tr} \ \sigma^{n_i} + \mathrm{lower}$, where `lower' terms include all single-trace and multi-trace contributions of strictly lower degree in $\sigma$, which are constructed such that $\langle \hat O_I \hat O_J \rangle_\mathrm{loc} = 0$ whenever $I$ and $J$ do not have the same degree.\footnote{Note that this Gram-Schmidt procedure is completely different from the single-particle operator discussed in our paper. It involves only mixtures with operators of \textit{different}, lower degree.} This Gram-Schmidt decomposition is due to operator mixing on the sphere as explained in \cite{Gerchkovitz:2016gxx}.

While such correlation functions were only localized in $d=4$, we now continue this procedure to generic $d$, using the localization integral of \cite{Minahan:2015any}, and the Gram-Schmidt procedure discussed above. Moreover, we take the strong coupling limit where the localization result simplifies, $N \to \infty$, $\lambda_\mathrm{eff} = g_\mathrm{YM}^2 N R^{4-d} \gg 1$ and stay within the window $3 < d <4$. We then evaluate the analog of our mixing coefficients, obtaining
\begin{equation}
    C_{ijk}(d) = N\frac{\langle \mathcal O_i (n) \bar {\mathcal O}_{jk} (s) \rangle_{S^d}}{\langle \mathcal O_{jk} (n) \bar {\mathcal O}_{jk} (s) \rangle_{S^d}} = \frac{1}{(1+\delta_{jk})} \binom{i}{j} \frac{\Gamma\big(j + \frac{6-d}{2}\big)\, \Gamma\big(k + \frac{6-d}{2}\big)}{\Gamma\big(\frac{8-d}{2}\big)\, \Gamma\big(i + \frac{4-d}{2}\big)} \ , \qquad i = j+k \ ,
    \label{eq:sphere_mixing_main}
\end{equation}
where $\mathcal O_{i j} = \mathrm{Tr} Z^i  \mathrm{Tr} Z^j$, $\mathcal O_{i} = \mathrm{Tr} Z^i$. This is derived in appendix \ref{app:sphere}. In the case $d\to4$, it reduces to the known mixing coefficient \cite{Arutyunov:2000ima}. Analytically continuing it down to $d \to 0$, we obtain

\begin{equation}
    C_{ijk}  = \frac{(j+1)(j+2)(k+1)(k+2)}{6\, (i+1)\, (1+\delta_{jk})}  \ , 
\end{equation}
which precisely agrees with what we inferred from matching the quadratic supergravity result with the polarized IKKT expectation values. Note that this method, if trusted, can also be used to compute higher mixing coefficients.

\section{Nonlinear holography in a consistent truncation: the \texorpdfstring{Tr$\,X^2$}{Tr X\textasciicircum 2} sector}
\label{sec: TrX2 truncation}

In the previous section, we presented a holographic analysis of the full tower of Kaluza-Klein modes in a particular $SO(3) \times SO(7)$ - invariant  subsector of the bulk theory, which captured 
the operators Tr$[X^\ell]$ in  the pIKKT matrix model. Since the scaling similarity dimensions of these operators were multiples of the same unit, we encountered important mixing effects between single- and multi-trace operators. While we  found a perfect match between the bulk and the boundary expectation values at the leading order, and  indications that the quadratic order also matches,  computing the expectation value of some high-dimension operator from a  supergravity perspective becomes extremely cumbersome 
at higher orders in perturbation theory. 


In this section, we study instead holographic renormalisation for a  very simple model,  proposed in \cite{Ciceri:2025wpb}, which corresponds to a particular consistent truncation of Euclidean type IIB supergravity  on $S^9$. While this model only captures the lowest bosonic modes of the $\ell=2$ multiplet, dual to  the Tr$[X^2]$ operators in the pure IKKT matrix model, one now has access to their full non-linear interactions from a dimensionally reduced perspective, and can thus find the complete non-linear holographic dictionary in this subsector.

We perform a complete holographic analysis of this model, identifying operator sources and expectation values, using the auxiliary AdS uplift  to  propose natural counterterms to absorb the divergences that arise in holographic renormalisation.  While the expectation values of the Tr$[X^2]$ operators do not suffer from mixing effects - due to their very low dimension - this subsector is still rather interesting from the point of view of holographic renormalisation; in particular, there is the possibility of adding finite counterterms -  which lead to ambiguities in determining the holographic sources\footnote{The  reason that the source, rather than the expectation value, is ambiguous is that the dual  bulk field is in alternate quantisation.}  - that need to be fixed.  

One way to fix these counterterms is to ensure that certain BPS solutions to this model, worked out in \cite{Ciceri:2025wpb}, correspond, as conjectured therein, to `Coulomb branch' solutions of IKKT, in the sense that the holographic sources computed from them 
vanish.  Interestingly enough, we will find that the value of the finite counterterms determined via this method is precisely the one needed to recover the expected holographic sources in a holographic dual to a  subsector of pIKKT, studied in the next section. 

We start in \ref{sec: consisten truncation and uplift} with a brief presentation of the model and of the solutions we would like to concentrate on, and work out the  dimensional uplift to the auxiliary AdS$_{\bar \th+1}$. In \ref{holorenikkt}, we perform the holographic renormalisation of this model, using the uplift to propose a natural set of counterterms. In \ref{sec: CB solutions} we analyse the BPS solutions put forth in \cite{Ciceri:2025wpb} and use them to fix the coefficients of the finite counterterms encountered in the previous subsection.  Finally, in \ref{sec: ward id in ikkt}, we discuss the implementation of the $\mathrm{SO}(10)$ holographic Ward identity at the level of  general solutions of this model.

\subsection{Presentation of the model and its auxiliary AdS uplift}
\label{sec: consisten truncation and uplift}

The one-dimensional model put forth in \cite{Ciceri:2025wpb} results from a consistent truncation  of Euclidean type IIB supergravity on $S^9$ that captures the $\ell=2$ scalar fluctuations on the sphere belonging to the lowest BPS multiplet and their backreaction. It is given by an $SL(10)/SO(10)$ gauged coset sigma model, describing $54$ one-dimensional scalars (represented by  symmetric, positive definite $SL(10)$ matrices $T_{ij}$, with $i,j= \{ 1, \ldots, 10\}$) coupled to $45$ gauge fields $A_{ij} = - A_{ji}$, a scalar $\phi$, as well as  one-dimensional `gravity', represented by an einbein, $e$. The full action is described in detail in \cite{Ciceri:2025wpb}; here our goal is to slightly simplify this model before writing down the action  we will be using for holographic renormalisation of this one-dimensional bulk theory.

\subsubsection*{$SO(10)$ rotations and reduction to the diagonal modes}

Since in $1d$ there is no Einstein term, the role of the $1d$ einbein is to impose a constraint that determines $\phi$ in terms of the other fields.  Likewise, since
in one dimension there is no gauge kinetic term, the main role of the gauge equation of motion is to impose a constraint on the $SO(10)$ matter current, namely that it vanishes 

\be
J_{ij} = (T^{-1})_{ik} D_t T_{kj} -  (T^{-1})_{kj} D_t T_{ki} =0 \ .   \label{mattcurr}
\ee
Above, $t$ is the one-dimensional coordinate and $D_t$ is the covariant derivative with respect to $SO(10)$ gauge rotations. 
The gauge transformations of the matter and gauge  fields are given by  
\be
\d_\l T_{ij} = 2 g \l_{k(i} T_{j)k} \;, \;\;\;\;\; \d_\l A_{ij} = \p_t \l_{ij} + g (\l_{ki} A_{kj} - A_{ki} \lambda_{kj}  ) \ .
\ee
Since the gauge field has no propagating degrees of freedom  we can  gauge-fix it to\footnote{This choice appears natural also from a holographic perspective, as in the dual matrix model, the $SO(10)$ symmetry is not associated to a current.} $A_{ij} =0$.  The residual gauge transformations are global $SO(10)$ rotations, which simply correspond to the $SO(10)$ symmetries of the dual matrix model. The transformation of $T_{ij}$ under this residual symmetry then simply  indicates that it has the expected symmetry transformation property under the global $SO(10)$.

Let us try to understand the solution for $T_{ij}$ in this gauge. Since it is a symmetric positive matrix of unit determinant, $T(t)$ can be decomposed as 

\be
T = R(t) \Lambda(t) R^T(t) \;, \;\;\;\;\; R(t) \in SO(10)  \;, \;\;\;\;\;  \Lambda(t) = \left( \begin{array}{ccc} e^{\varphi_1(t)} & & \\ &\ldots &\\ & & e^{\varphi_{10}(t)}\end{array}\right) \ ,
\ee
where the eigenvalues  of the diagonal matrix $\Lambda$ satisfy the determinant constraint $\sum_i \varphi_i=0$. 

In the gauge $A_{ij} =0$, the gauge constraint \eqref{mattcurr} reduces to 

\be
J = T^{-1} \dot T - \dot T \,   T^{-1}=  R\left(\Lambda^{-1} R^T \dot R \Lambda  + \Lambda R^T \dot R \Lambda^{-1} - 2 R^T \dot R \right) R^T=0 \ ,
\ee
where the term in parentheses evaluates to 

\be
 (e^{\varphi_i-\varphi_j} + e^{\varphi_j-\varphi_i} -2) (R^T \dot R)_{ij} = 4 \sinh^2 \frac{\varphi_i -\varphi_j}{2}  (R^T \dot R)_{ij}  =0 \ .
\ee
If the values of the diagonal terms are non-degenerate, then one immediately concludes that $\dot R =0$. The general solution to the model in this gauge is then given by the general solution for the diagonal modes (discussed in detail below), conjugated by an arbitrary global $SO(10)$ rotation. One may check this conclusion continues to hold in the case that some eigenvalues are degenerate\footnote{In that case, $R^T \dot R$ is a block-diagonal antisymmetric matrix, with  the general solution for $R(t)$ given by a global $SO(10)$ rotation of some other, generally time-dependent, block-diagonal orthogonal matrix.  It is nonetheless easy to see that the latter cancels from the expression for $T$, since $\Lambda(t)$ is proportional to the identity in the corresponding blocks.  }. 


Consequently, only  nine of the $54$ scalar modes described by the truncation of \cite{Ciceri:2025wpb} - namely, the nine independent diagonal terms of $\Lambda(t)$ - have non-trivial dynamics. 
For most of this section, we will be concentrating on these modes, by taking $T$ to be diagonal. However, note that the remaining components do correspond to non-trivial operators in the theory  (more precisely, to Tr$[X^i X^j]$ for $i\neq j$) and the special structure of the solutions we worked  out is a consequence of the Ward identities we discuss in section \ref{sec: ward id in ikkt}. 


Let us now turn to  discussing holographic renormalisation for the diagonal modes.


\subsubsection*{The truncation and action for the diagonal modes}

We start from the  consistent truncation of \cite{Ciceri:2025wpb}. 
Gauge-fixing the one-dimensional gauge fields to zero and keeping only the diagonal modes of the scalars in order 
%
to simplify the resulting formulae,  the metric and type IIB dilaton are given by 

\be
ds_{10}^2 = e^{9\phi} \D \, e^2 dt^2 + g^{-2} e^{\phi-\varphi_i}  d\mu_i d\mu_i  \;, \;\;\;\; e^\Phi = e^{-4\phi} \D^{-1} \;, \;\;\;\; \D = e^{\varphi_i} \mu_i^2 \ , \label{cictrunc}
\ee
where $\phi, \varphi_i, e$ are only functions of $t$ and $\mu_i$ are the embedding coordinates for the $S^9$, $\mu_i \mu^i=1$. The $10d$ axion is also turned on. 
 Reducing the type IIB equations of motion on $S^9$ using this Ansatz leads to the following one-dimensional equations of motion for $\phi$ and the scalar fields $\varphi_i$ 

\be
40 \dot\phi^2 = \sum_i \dot{\varphi}_i^2 - 2 g^2 e^2 e^{8\phi} V_0 (\varphi_i)\;, \;\;\;\;e^{-1} \p_t (e^{-1} \dot \varphi_i) = g^2  e^{8\phi} \p_{\varphi_i} V_0 - \frac{g^2}{5}  e^{8\phi} V_0 (\varphi_i) \ , \label{1deom}
\ee
where the scalar potential is given by 
\be
V_0 = 2 \sum_k e^{2\varphi_k} - \left(\sum_k e^{\varphi_k}\right)^2 \;\;\;\;\mbox{with} \;\;\;\; \sum_i \varphi_i =0 \ . \label{eq: CS potential}
\ee
Note that $\phi$ is fully determined by the matter fields. Using \eqref{1deom} one can also show that
\be
5 e^{-1}\p_t(e^{-1} \dot\phi) = -g^2 e^{8\phi} V_0 (\varphi) \ .
\ee These equations can be derived from the one-dimensional action  

\be
S = \frac{\mathrm{vol} (S^9)}{2 \kappa^2 g^9} \int dt \left( 10\, e^{-1} \dot\phi^2 - \frac{1}{4} \, e^{-1} \dot \varphi_i^2-\frac{1}{2} g^2 e\, e^{8\phi} V_0(\varphi_i) + \l \sum_i \varphi_i \right) \ ,
\ee
where $\l$ is a Lagrange multiplier and the prefactor is derived from the dimensional reduction of the $10d$ action. Note that on-shell, the Lagrangian becomes a total derivative,  $5 \p_t (e^{-1} \dot \phi)$.

\subsubsection*{The auxiliary AdS uplift}

For the purposes of holographic renormalisation, it is rather useful to perform the uplift to the auxiliary spacetime  \eqref{fadsuplift}. Plugging in the solution \eqref{cictrunc},  we find 
\bea
d\hat s^2 & = & 
e^{\frac{\Phi}{4}}  \left(e^{9\phi} \D d\tau^2 + \frac{1}{g^2}\sum_i e^{\phi-\varphi_i} d\mu_i^2\right)  + e^{-\frac{2\Phi}{\bar \th}} \sum_a d\eta_a^2 \nonumber\\
&=&\D^{3/4}  \left(  e^{8\phi} d\tau^2 + e^{3\phi} \sum_a d\eta_a^2\right) + \frac{ \D^{-\frac{1}{4}}}{g^2} \sum_{i=1}^{10} e^{-\varphi_i} d\mu_i^2 \ , 
\eea
where we introduced $d\tau=e dt$ and set $\bar \th=8/3$. Nicely enough, this splits into a $\bar \th+1$ - dimensional spacetime with coordinates $\tau, \eta_a$, and a deformed $S^9$ upon which the consistent truncation is performed. 

The pure D-instanton background corresponds to $\varphi_i =0$, case in which $e^\Phi= e^{-4\phi} = \frac{r_S^8}{r^8}$.  Comparing with \eqref{fadsbck} and \eqref{eq:uplifted_solution}, we can identify 

\be
g = \frac{1}{r_S} \;, \;\;\;\; \; \tau = \frac{r_S^9}{8 r^8} \;, \;\;\;\;\; z= \frac{(8g\tau)^{\frac{3}{8}}}{3g} \;, \;\;\;\;\;  \frac{\mathrm{vol}(S^9)}{2\kappa^2 g^9} = \frac{\pi N}{4 g_s} \, r_S \ . \label{defz}
\ee
The parameter $g$ thus sets the radius of the $S^9$, while $1/(3g)$ is the radius of the auxiliary $AdS_{\bar\th +1}$. 
The linearised perturbations around this background correspond precisely to the pair of modes $A_{\ell}, B_\ell$ discussed in section \ref{Linearized_Analysis}, for $\ell=2$. Note that there are $54$ such pairs, corresponding to the number of independent components of the scalar $Y^{(\ell=2)}$ harmonics on the $S^9$. 
 One may be puzzled by the fact that $(A_\ell, B_\ell)$ represent perturbations of the conformal factor of the sphere only (coupled with some other scalar modes),  whereas \eqref{cictrunc} appears to exhibit a genuine deformation of the geometry of the $S^9$.

 In fact, one may show that the metric \eqref{cictrunc}, expanded to linear order around the pure D-instanton background,  is diffeomorphic to one where the only modification is in the conformal factor of the $S^9$. We write down this diffeomorphism explicitly for the special case of $SO(3) \times SO(7)$ - invariant perturbations later in this section.  Such a diffeomorphism does not exist at non-linear level, so the backreaction of the $\ell=2$ modes does generically change the Weyl curvature of the $S^9$
 , as can be seen from a simple representation theory argument. 

 Back to the non-linear solutions, it is in fact easy to check that 
%
the one-dimensional equations of motion \eqref{1deom} can be obtained from the $\bar \th+1 =11/3$ - dimensional action   
%
\be
S =  \frac{1}{2 \kappa_\eta^2}  \int d^{\bar \th} \eta \, d\tau  \sqrt{g} \left(R - \frac{1}{4} \sum_i \p_\mu \varphi_i \p^\mu \varphi_i - \frac{g^2}{2} V_0 (\varphi) + \l \sum_i \varphi_i\right) \ , \label{sfaked}
\ee
where 
\be
 \frac{1}{2 \kappa_\eta^2} \equiv  \frac{\mathrm{vol}(S^9) }{2 \kappa^2  g^9  V_\eta}= \frac{\pi N r_S}{4  g_s V_\eta} \ ,
 \label{eq: action normalization}
\ee
upon plugging in the $\bar \th+1$ - dimensional metric Ansatz\footnote{For future reference, the associated Christoffel symbols are $\G^\tau_{\tau\tau} = 4 \dot \phi, \G^a_{\tau b} = \frac{3}{2} \dot \phi \, \d^a_b$ and $\G^\tau_{ab} = - \frac{3}{2} e^{-5\phi} \dot \phi \, \d_{ab}$.  
The Ricci tensor components and Ricci scalar computed from this metric are 
\be
R_{\tau\tau} = - 4 \ddot \phi +10\dot\phi^2 \;, \;\;\;\;\;  R_{aa} = - \frac{3}{2} \ddot\phi e^{-5\phi} \;, \;\;\;\;\; R = e^{-8\phi} (10\dot\phi^2-8\ddot\phi) \ ,
\ee
implying that $G_{\tau\tau} = 5\dot \phi^2$ and $G_{ab} = 5(\ddot \phi/2 - \dot \phi^2) e^{-5\phi} \d_{ab}$. 
} 

\be
ds_{\bar \th+1}^2 = e^{8\phi} d\tau^2 + e^{3\phi} \sum_a d\eta_a^2 \ .
\ee
As we will see, this action will be extremely useful in computing the on-shell action variation and the counterterms needed in holographic   renormalisation, to which we now turn.

\subsection{Holographic renormalisation  \label{holorenikkt}}

We are now ready to perform holographic renormalisation of this model,  following the standard steps  reviewed in section \ref{sec: holo vevs}.

\subsubsection*{The solutions}

The coupled equations of motion for $\phi, \varphi_i$ are given in \eqref{1deom}. 
To simplify them, we   gauge fix the einbein to one. We then expand 

\be
\phi = \phi^{(0)}+\phi^{(1)}+\phi^{(2)}+\phi^{(3)}+\ldots \;,\;\; \;\;\;\;\;  
\varphi_i = \varphi_i^{(1)}+  \varphi_i^{(2)}+  \varphi_i^{(3)}+  \ldots \ ,
\ee
where the perturbative order refers to the powers of the linearised matter field coefficients that appear.  According to  the analysis of the previous section,  the operators dual to the fields $\varphi_i$ have a scaling similarity  dimension  of $2/3$, which  suggests that one needs to perform the perturbative analysis up to fourth order in order to capture all finite contributions to the action (given the `effective boundary dimension' of 8/3). However, we can slightly simplify the computation and only need the explicit solution to lower order.

\bigskip

\noindent \emph{Zeroth order}

\vskip1mm

\noindent If no matter fields are turned on, $\varphi_i=0$,  then $e^\Phi = e^{-4\phi}$  and $\phi$ is fully determined by the equation
\be
4 \dot \phi^2 = \ddot \phi = - \frac{g^2}{5} e^{8\phi} (2 D-D^2) = 16 g^2 e^{8\phi} \;, \;\;\;\;\; D=10 \ ,
\ee
with solution 
%
%
\be
e^{\phi^{(0)}} = \left(\frac{1}{8g \tau}\right)^{1/4} \ ,   
\label{solphi0}
\ee
where a  constant of integration has been used to fix the origin of $\tau$, which corresponds to asymptotic infinity of the D-instanton spacetime.  In terms of $r$, the solution is $e^{\phi^{(0)}} = \left(\frac{r}{r_S}\right)^2 $.




\bigskip

\noindent \emph{First order}

\vskip1mm

\noindent  Next, we consider matter field perturbations around this background, more specifically the configurations described by \eqref{cictrunc}. It makes sense to treat the matter fields $\varphi_i$ perturbatively. At linear order, we find
\be
 \ddot \varphi_i + 12 g^2 e^{8\phi} \varphi_i = \ddot \varphi_i + \frac{3\varphi_i}{16 \tau^2} =0 \ ,
 \ee 
with solution
\be
\varphi_i =  a_i \tau^{1/4} + b_i  \tau^{3/4} \ , \label{varphi1}
\ee
with $\sum_i a_i=\sum_i b_i=0$.  In terms of the Fefferman-Graham radial coordinate $z \sim \tau^{3/8}$, these solutions behave as
\be
\varphi_i = a_i z^{2/3} + b_i z^2 \ , 
\ee
and thus correspond to dimension $\D=2/3$ in alternate quantization. 

Since the potential $V_0 (\varphi)$ is unchanged to first order in the matter fields, $\phi$ still obeys the unperturbed equations. While one could, in principle,  turn on the integration constant that shifts the origin of $\tau$ at this order, its interpretation would be that of turning on
%
 an irrelevant deformation that brings one back to the undecoupled solution. Indeed, a shift $\tau \r \tau+c$ would induce a shift in the dilaton, $\Phi \propto \ln \tau$ that takes the form  $ \d \Phi  \sim c/\tau \sim c\,  z^{-8/3}$, whose holographic  interpretation is that of a source for a dimension $16/3$ operator that is an $SO(10)$ scalar. 
The corresponding operator can be found  on the last line of table \ref{tab:IKKT_dictionary}. 
 We will not further discuss this interesting deformation, but the readers can consult e.g. \cite{Guan:2026sjw}. 
 Consequently, the first-order correction $\phi^{(1)}$ in the expansion of the field $\phi$ is zero. 
 

%

\bigskip

\noindent \emph{Second order and higher }

\vskip1mm

 \noindent At higher order, one simply needs to expand $V_0$ in powers of $\varphi$, taking care to impose the constraint $\sum_i \varphi_i =0$ only after taking  eventual derivatives. 

The solution for $\phi^{(2)}$ is fully determined by $\varphi^{(1)}$, and reads 
\be
\phi^{(2)} =- \frac{1}{80} \left( \frac{2}{3} \sum_k a_k^2 \tau^{1/2} + \frac{3}{2} \sum_k a_k b_k \tau + \frac{6}{5} \sum_k b_k^2 \tau^{3/2}\right) \ .  \label{phi2}
\ee
Up to cubic order, the  equations of motion for $\varphi_i$ read
\be
\ddot \varphi_i +  g^2 e^{8\phi} \left(12 \varphi_i  + 2 \varphi_i^2 - \frac{1}{5} \sum_k \varphi_k^2 - 2 \varphi_i^3 + \varphi_i \sum_k \varphi_k^2 + \frac{1}{5} \sum_k \varphi_k^3 +\ldots\right) =0 \ .
\ee
One can check they do  respect the summing constraint on $\varphi_i$. 
%
%
%
To solve for $\varphi_i^{(2)} $, one may still use the undeformed solution \eqref{solphi0} for $\phi$, since the corrections to $\phi$ are quadratic in $\varphi$ 
\be
\varphi_i^{(2)} = \frac{1}{2} \left(a_i^2 - \frac{1}{10} \sum_k a_k^2 \right) \tau^{1/2} +\O(\tau) \ ,
\label{solvarphi2ndo}
\ee
where we dropped the terms whose $\tau$ dependence is such that their contribution to the action variation at $\tau=0$ vanishes. We also find that $\varphi_i^{(3)}\sim \O(\tau^{5/4})$, 
%
as the potential leading term proportional to $a_i^3 \tau^{3/4}$  cancels from the right-hand-side of its equation of motion. This also implies there is no logarithmic term in the solution to this order. 
One may also go on to compute $\phi^{(3)}, \phi^{(4)}$. Their leading behaviour as $\tau\r 0$ is
\be
 \phi^{(3)} =  - \frac{1}{105} \sum_k a_k^3 \tau^{3/4} + \O(\tau^{5/4}) \;, \;\;\;\;\;  \phi^{(4)} = -\frac{1}{320 }  \left[ \tau \sum_k a_k^4 - \frac{\tau}{9} \left(\sum_k a_k^2\right)^2 + \O(\tau^{>1})\right] \ .
\ee
%
The reason to only write down their leading terms is that only they can  possibly contribute to the on-shell action ($\propto \dot \phi$), as all the rest vanish as $\tau \r 0$. 

\subsubsection*{Holographic renormalisation}

The next step in the holographic renormalisation program is 
to compute the on-shell action. The simplest is to note that  

\be
\begin{aligned}
S_{on-shell} &\propto\! \int_{\tau_\e}^\infty\!\! d\tau \left[ 10 \dot \phi^2 - \frac{1}{4} \sum_i \dot \varphi_i^2 -\frac{1}{2} g^2 e^{8\phi}V_0(\varphi)\right]  = -\! \int_{\tau_\e}^\infty\!\!  d\tau  g^2 e^{8\phi} V_0(\varphi) \\
&= 5 \! \int_{\tau_\e}^\infty\!\!   d\tau \ddot \phi = 5 \left. \dot \phi\right|_{\tau=\tau_\e}^\infty \ ,
\end{aligned}
\label{sonshev}
\ee
upon using the constraint equations. Above, $\tau_\e$ is a cutoff near the boundary at $\tau=0$, used to regulate the divergences of the action. 
The above expression is nonetheless problematic, as it requires information about the behaviour of $\phi$ in the deep interior, where the dilaton diverges and the classical analysis is untrustworthy. 

A better way to proceed is  to compute the variation of the on-shell action, which  by definition is given by a boundary term only, and can thus be evaluated in the region where classical gravity is trustworthy\footnote{As explained in section \ref{calculational setup}, we will be placing a cutoff at large, but not arbitrarily large distances, so that the stringy region \eqref{graddil} near the boundary is avoided.}. 
The easiest way to evaluate this is through the variation of 
 the $\bar \th+1$-dimensional on-shell action \eqref{sfaked} 

\be
\d S_{on-shell} =  \frac{1}{2\kappa_\eta^2}\int d^{\bar\th} \eta  \sqrt{\g} \left[ ( K_{ab} - K \g_{ab}) \d \g^{ab} - \frac{1}{2} n^\mu \p_\mu \varphi_i \d \varphi_i\right] \ , \label{fadsactvar}
\ee 
where $n^\mu = - e^{-4\phi} \p_\tau$ 
is the unit outward pointing normal to the boundary at $\tau=\tau_\e$, while $\g_{ab} = e^{3\phi} \d_{ab}$ is the induced metric. The extrinsic curvature is 

\be
K_{ab} = \frac{1}{2} n^\mu \p_\mu \g_{ab} = - \frac{3}{2} \dot \phi e^{-4\phi} \g_{ab} \;, \;\;\;\; K = - 4 \dot \phi \, e^{-4\phi} \;, \;\;\;\;\; \sqrt{\g} = e^{4\phi} \ .
\ee
For the solutions we  study, we generally take $\d \g^{ab} = - 3 \d\phi \g^{ab}$. However, we do expect a divergence associated with the zeroth order background, for which $\d\phi=0$. This leading divergence can be read off from the $\tau_\e$ contribution to the on-shell action \eqref{sonshev}, or computed using the fictitious $\bar \th+1$ - dimensional action on the pure D-instanton background

\be
2 \kappa_\eta^2\, S = \int d^{\bar\th} \eta d\tau (10 \dot\phi^2 - 8 \ddot \phi + 40 g^2  e^{8\phi} ) + 2 \int d^{\bar\th} \eta K \sqrt{\g} = V_\eta \int_{\tau_\e} d\tau \left(- \frac{3}{4\tau^2} \right) + \frac{2 V_\eta}{\tau_\e}  =  \frac{5}{4\tau_\e} V_\eta \ .
\ee
Clearly, the only way that one may capture this term via a variation is by varying $V_\eta$, the volume of the auxiliary boundary dimensions. 
%
This divergence  can be easily cancelled via the standard boundary cosmological constant counterterm 

\be
2 \kappa_\eta^2\, S_{ct}^{(1)} = - \frac{5}{4} \cdot 8 g \int d^{\bar\th} \eta \sqrt{\g} =  - \frac{5}{4} \cdot 8 g  \, V_\eta\, e^{4\phi} \ . \label{sct1}
\ee
While the form of this counterterm could have been deduced from scaling in ten dimensions, the auxiliary  AdS construction leads to particularly natural rules for building it (covariance and locality of the uplifted action).

Another advantage of computing the action variation, as opposed to  the on-shell action, is that one only needs the solution for $\phi$ up to second order, rather than fourth. 
The variation of the full on-shell action (i.e., including the matter fields) plus the above counterterm is

\be
\d (S_{on-shell}+S_{ct}^{(1)})  =\frac{1}{2 \kappa_\eta^2} \int d^{\bar\th} \eta \left[ -20 (2 g e^{4\phi} + \dot \phi)  \d \phi + \frac{1}{2} \sum_i \dot \varphi_i \d \varphi_i \right] \ , \label{actvarct1}
\ee
obtained by setting  $\d \g^{ab} = - 3 \d \phi \g^{ab}$ in \eqref{fadsactvar}, the subtlety regarding the leading divergence having been taken care of.  Note that the first term only starts contributing at cubic order, since $\d\phi$ starts at second order, while the zeroth order part of its coefficient vanishes.  

Evaluating \eqref{actvarct1} at quadratic order,  
the non-vanishing contributions to the action are 

\be
\d (S_{on-shell}+S_{ct}^{(1)}) = \frac{V_\eta}{8\cdot 2 \kappa_\eta^2} \left( \frac{\sum_i a_i \d a_i}{\sqrt{\tau_\e}} + 3 b\cdot \d a + a \cdot \d b \right) \ ,
\ee
which is both infinite and does not have a good variational principle. 
As usual, this is resolved by holographic renormalisation.   Adding the counterterm 

\be
 S_{ct}^{(2)} = - \frac{g}{2\cdot 2 \kappa_\eta^2} \int d^{\bar\th} \eta \sqrt{\g} \sum_i \varphi_i^2 \ ,
 \label{sct2}
\ee
we can solve both problems, obtaining 

\be
\d ( S_{on-shell} + S_{ct}^{(1+2)} ) = \frac{V_\eta}{4\cdot 2 \kappa_\eta^2} b \cdot \d a \ .
\ee
However, this is not the end of the story, because there are additional divergences and finite terms  arising from higher orders in perturbation theory. As indicated, in principle  we need to work up to quartic order.
We find an additional divergence at cubic order, which can be 
 absorbed via a counterterm of the form  
\be
S_{ct}^{(3)} =- \frac{ g}{6\cdot 2 \kappa_\eta^2} \int d^{\bar\th} \eta \sqrt{\g} \left(  \sum_i \varphi_i^3 - \frac{3}{10}\sum_i \varphi_i \sum_k \varphi_k^2\right) \ . \label{sct3}
\ee
Even though the second term is zero upon using the sum constraint on $\varphi_i$, it does contribute to the action variation\footnote{In  a Lagrangian of the form \eqref{sfaked}, its effect on $\p_{\varphi_i} V$  corresponds to a boundary shift in the Lagrange multiplier,  whose value is fixed by the requirement that $\sum_i \p_{\varphi_i} V=0 $.}. While adding it already renders the variation of the action finite, note 
that one may also add finite counterterms to the action, which take the generic form 
\be
S_{ct}^{finite} = \frac{g}{2\cdot 2 \kappa_\eta^2}\int d^{\bar\th} \eta \sqrt{\g} \left(\g_1 \sum_i \varphi_i^4 + \g_2 \sum_i  \varphi_i^2 \sum_j \varphi_j^2  +\g_3 \sum_i \varphi_i \sum_j \varphi_j^3\right) \ . \label{sctfinikkt}
\ee
Requiring, as before, that $\sum_i  \p_{\varphi_i}  S_{ct}^{finite} =0$ fixes $\g_3 = - 4 \g_1/10$. The full holographically renormalised action is given by 

\be
S_{ren} = S_{on-shell} + S_{ct}^{(1)} + S_{ct}^{(2)} + S_{ct}^{(3)} + S_{ct}^{finite} \ ,
\ee
and the final formula we obtain for its variation is
%
\be
\d S_{ren} = \frac{V_\eta}{4 \cdot 2 \kappa_\eta^2} \sum_i  \left(  b_i  + \left(\g_1 - \frac{1}{4}\right) a_i^3 + \left(\g_2 + \frac{1}{24}\right) a_i \sum_k a_k^2 +  \frac{1 -4 \g_1}{40} \sum_k a_k^3 \right) \d a_i \ . \label{dsrenikkt}
\ee
Had the fields been in standard quantisation, this would have been the end result of our analysis, with $a_i$ interpreted as the sources for the dual operators, and     $\d S_{ren}/\d a_i$ as their expectation values.   However, since our analysis in section \ref{sec:ikkt spectrum from sugra} showed that the bulk fields dual to the operators Tr$[X^2]$ are in alternate quantisation, we need to perform a Legendre transform  to find the holographic data. Defining
 the renormalised momentum
\be
\pi^{ren}_i = \frac{1}{2} \dot \varphi_i - g  \left[\varphi_i + \frac{1}{2} \left(\varphi_i^2 - \frac{1}{10} \sum_k \varphi_k^2 \right)\right] \sqrt{\g} + 2 g \left[\g_1 \left(\varphi_i^3 - \frac{1}{10} \sum_k \varphi_k^3 \right)+\g_2 \varphi_i \sum_k \varphi_k^2\right] \sqrt{\g} \ , 
\ee
whose leading behaviour is represented by the term in parentheses  in \eqref{dsrenikkt} times $\frac14 \tau^{-1/4} $. To go to alternate quantisation we simply  perform a Legendre transform 

\be
S_{alt. \, q.} = S_{ren} -  \frac{1}{2 \kappa_\eta^2} \int d^{\bar \th} \eta \,  \varphi_i\cdot \pi^{ren}_i \ .
\ee
The variation of the transformed action reads
\be
\d S_{alt. \, q.} = - \frac{1}{2 \kappa_\eta^2}  \int d^{\bar \th} \eta\,   \varphi_i \,  \d \pi_i^{ren} \ .  
\ee
In alternate quantisation, the leading term in the asymptotic expansion of the field, $a_i$, is interpreted as the dual expectation value, whereas the shifted subleading term 

\be
j_i= - \frac{V_\eta}{4 \cdot 2 \kappa_\eta^2} \left[ b_i  + \left(\g_1 - \frac{1}{4}\right) a_i^3 + \left(\g_2 + \frac{1}{24}\right) a_i \sum_k a_k^2 +  \frac{1-4\g_1}{40}\sum_k a_k^3  \right] \label{sourcesikkt}
\ee 
represents the `renormalised' source, corresponding to the leading term  in $\pi_i^{ren} =  - \frac{2 \kappa_\eta^2}{V_\eta} j_i  \frac{1}{\tau^{\frac{1}{4}} }+\ldots$. 

\noindent Contrary to standard quantisation, we note that in 
 alternate quantisation the operator expectation values are unambiguous, as the finite counterterms only affect the source. 


%
%

As reviewed in section \ref{sec: holo vevs}, choosing different coefficients $\g_{1,2}$ for  the finite counterterms \eqref{sctfinikkt} represents different choices of scheme in holographic renormalisation. In principle, supersymmetry is expected to fix them; in practice, it is simpler to fix them from  
%
additional information implied by supersymmetry.   In the following subsection, we will also use an indirect method to fix them, namely by interpreting  certain BPS solutions \cite{Ciceri:2025wpb} to the equations of motion as `Coulomb branch' solutions
, taken to mean that  no sources are  turned on.

\subsubsection*{Particularisation to $SO(3) \times SO(7)$ - invariant solutions}

In view of future applications to the pIKKT background, it is interesting to particularise the above results to  $SO(3) \times SO(7)$ solutions. In this subtruncation, there is a single matter field, denoted $x$, such that  seven of the $\varphi_i$ equal $-3 x$, and the remaining three, $7 x$. The sum constraint is obviously satisfied. 

The scalar potential \eqref{eq: CS potential} simplifies to 
\be
V_0(x) = - 35 e^{-6x} - 42 e^{4x} -3 e^{14 x} \ .
 \ee
We define $a$ and $b$ to be the two independent coefficients that parametrise the linearised solution to the equations of motion 
\be
x^{(1)} = a \,  \tau^{1/4} + b \, \tau^{3/4} \ . \label{eq: x lin field expansion}
\ee
Note that any expression involving $\sum_i \varphi_i^2$ will turn into the corresponding expression in terms of $x$, multiplied by  a factor of $210$,  one involving $ \sum_i \varphi_i^3$ will involve a factor of $840$, and one involving $\sum_i \varphi_i^4$ - 7770. This allows one to immediately find the counterterms, and to write down the value of the holographic source 
\begin{align}
\begin{split}
j & = - \frac{V_\eta}{4 \cdot 2 \kappa_\eta^2} \left[ b + 9 \left(\g_1 - \frac{1}{4}\right) a^3 + 210 \left(\g_2 +\frac{1}{24}\right) a^3- \frac{1-4\g_1}{40} 280 a^3\right] \\ & =  - \frac{V_\eta}{4 \cdot 2 \kappa_\eta^2} \left[ b + \left(37 \g_1 +210 \g_2 - \frac{1}{2}\right) a^3 \right] \ .
\end{split}
\end{align}

\noindent At the end of the next subsection, we will propose particular values for the counterterms $\g_{1,2}$. 


\subsubsection*{Normalisation of the sources and comparison with section \ref{holographic_vevs}}

The above analysis holds in the truncated one-dimensional model of \cite{Ciceri:2025wpb}. In order to be able to map the expectation value ($\propto a$) of the operators described by the truncation to quantities that can be matched to matrix model expectation values we need, as before, to fix the normalisation factor between the one-dimensional source $j$ and the one derived from supergravity, $J_2 = g^8 A_2$.  We will be working at linearised level, so we can drop the non-linear corrections to the source $j \propto-b$.

Our first task is to identify the coefficients $a,b$ in the expansion \eqref{eq: x lin field expansion} of the truncated field $x$ with the modes appearing in the supergravity analysis of section \ref{Linearized_Analysis}, which were denoted $(A_2, B_2)$. We particularize our discussion to $SO(3) \times SO(7)$ - invariant perturbations. 

Plugging in the field $x$ into the truncation Ansatz \eqref{cictrunc}, we find that to linear order, the dilaton reads\footnote{$Y^{(2)}$ is the properly normalised $SO(3) \times SO(7)$ - invariant spherical harmonic defined in \ref{app:SO(3)xSO(7)_spherical_harmonics}.}
\begin{equation}
    e^\Phi = \frac{r_S^8}{r^8}\left(1-
    \hat Y^{(2)}(\theta)\,x\right) \ , \qquad
   \hat  Y^{(2)}(\theta) \equiv 7\cos^2\theta-3\sin^2\theta= \sqrt{210}\, Y^{(2)}  \ ,
\end{equation}
while the Einstein-frame metric describes a squashed $S^9$
\be
\begin{aligned}
    ds_E^2 ={}& \left(1+
    \hat Y^{(2)}x\right)dr^2
     + r^2\Big[\left(1-x\left(7\sin^2\theta-3\cos^2\theta\right)\right)d\theta^2 \\
    &+ \left(1-7x\right)\cos^2\theta\,d\Omega_2^2
    + \left(1+3x\right)\sin^2\theta\,d\Omega_6^2\Big] \ . 
\end{aligned}
\ee
To compare with the modes used in section \ref{Linearized_Analysis}, we need to transform the metric to 
 de Donder gauge, in which those perturbations were written. This can be achieved
  with the infinitesimal change of coordinates 
\begin{equation}
    r \;\to\; r\left[1+\frac{1 
    }{2}\,\hat Y^{(2)}(\theta)\left(a\,\tau^{1/4}+3b\,\tau^{3/4}\right)\right] , \qquad
    \theta \;\to\; \theta - \frac52\left(a\,\tau^{1/4}+b\,\tau^{3/4}\right)\sin 2\theta \ ,
\end{equation}
which makes the $S^9$ round, up to a conformal factor in which only $b$ enters. 
The dilaton becomes
\begin{equation}
    e^\Phi = \frac{r_S^8}{r^8}\left[1-
    \hat Y^{(2)}(\theta)\left(5a\,\tau^{1/4}+13\,b\,\tau^{3/4}\right)\right] \ .
\end{equation}
It can also be verified that the corresponding axion, and dual-frame metric, all organize as expected from the linearized dictionary of section \ref{Linearized_Analysis}.
Using $\tau^{1/4} = \left(8g^9\right)^{-1/4} r^{-2}$ and reinstating the properly normalised harmonic, this identifies $(B_2, J_2 =  g^8 A_2  )$ from \eqref{eq:KK_dilaton} with $(a,b)$,
\begin{equation}
    B_2 = -5\sqrt{210}\,\left(8g^9\right)^{-1/4} a \ , \qquad
    J_2 = -13\sqrt{210}\;g^8\left(8g^9\right)^{-3/4}\, b \ . \label{eq: identifying a with b}
\end{equation}
We can now check that this identification is consistent with the renormalised  on-shell action that we obtained  above.  Using \eqref{dsrenikkt} and performing the Legendre transform, the variation of  the action in alternate quantisation is, to leading order  ($\mathrm{vol}\,S^9 = \pi^5/12$)

\begin{equation}
    \delta S_\mathrm{ren} = -\frac{\mathrm{vol}\,S^9}{2\kappa^2 g^9}\;\frac{105}{2}\;a\,\delta b  = - \frac{\pi^5}{780\,\kappa^2}\;r_S^8 B_2 \, \d J_2 \ ,  
\end{equation}
in perfect agreement with the previously-found relation 
 \eqref{eq: IKKT holographic vevs} at $\ell=2$.

\subsection{Analysis of the  BPS solutions}
\label{sec: CB solutions}

While the model studied in this section is bosonic, it can be embedded into a supersymmetric $1d$ supergravity action, also constructed in \cite{Ciceri:2025wpb}.  This action has BPS solutions that fully fit inside the bosonic truncation.  From a ten-dimensional perspective, these solutions correspond to smeared D-instanton configurations. In this subsection, we analyse these  BPS solutions in detail, both from a geometric and a holographic perspective. 

\subsubsection*{The solutions}

The one-dimensional solutions of interest were written down in \cite{Ciceri:2025wpb}, and read 

\be
e^{\varphi_i} = \frac{e^\phi}{\tilde \tau + c_i} \;, \;\;\;\;\;\;\p_\tau \tilde \tau = - 2 g e^{5\phi} \ ,
\label{cbbps}
\ee
where, as before,  $\tau$ is the time coordinate associated to unit einbein, and $\phi$ is determined from  the sum  constraint on the $ \varphi_i $.  They are parametrised by nine independent constants, as one of the $c_i$ can always be absorbed into a shift of $\tilde \tau$.  Note that $\tilde \tau +c_i \geq 0, \; \forall i$, as required by the reality of the solution.

Plugging \eqref{cbbps} into the consistent truncation Ansatz \eqref{cictrunc}, one finds that the Einstein frame metric is flat.  As remarked in \cite{Ciceri:2025wpb},  the coordinate transformation

\be
\mu_i = g \, e^{\frac{\varphi_i-\phi}{2}} \mathrm{x}_i
\ee
turns the metric into the standard $\mathbb{R}^{10}$ one $ds^2=d\mathrm{x}_i d\mathrm{x}^i$, while the axidilaton reads

\be
e^{-\Phi} = - \mathcal{X} =  g^2 e^{3\phi} \sum_i e^{2\varphi_i} \mathrm{x}_i \mathrm{x}_i \ .
\ee
%
%
Using \eqref{cbbps}, the embedding coordinate constraint $\sum_i \mu_i^2=1$ turns into 

\be
\sum_i \frac{ \mathrm{x}_i \mathrm{x}_i}{\tilde \tau +c_i} =  \frac{1}{g^2} = r_S^2 \ . \label{xctr}
\ee
This equation can be understood as determining the parameter $\tilde \tau$ in terms of the $\mathbb{R}^{10}$ coordinates.  Note that
when all the $c_i$ are equal, $\tilde \tau =g^2 r^2$ up to a shift and the solution  reduces to the pure D-instanton solution \eqref{eq:Dinstanton_background}.

Using \eqref{xctr}, one can show that the solution for the dilaton, which may be rewritten as

\be
e^\Phi = \left[g^2 \sqrt{\prod_i (\tilde \tau+c_i)} \sum_i \frac{\mathrm{x}_i^2}{(\tilde \tau +c_i)^2}\right]^{-1} \ , 
\ee
satisfies the Laplace equation in $\mathbb{R}^{10}$, $\sum_i \frac{\p^2}{\p \mathrm{x}_i^2} e^\Phi =0$.  Therefore, these solutions correspond to (likely singular) continuous distributions of D-instantons.  In the following, we show that the sources of this harmonic function  are localised in a compact subregion of space, implying that the solutions are analogous to the standard `Coulomb branch' solutions encountered for higher-dimensional $Dp$-branes.

\subsubsection*{D-instanton source analysis}

Let us fix the freedom in shifting $\tilde \tau$ by  choosing $\min_i c_i =0 $, so that the range of $\tilde \tau $ is $(0, \infty)$. 
%
Moreover, let $m$  be the multiplicity of this minimum, i.e. the number of $i$ for which  $c_i = 0$. 

Let us now  understand the shape  of the $\tilde \tau=0$ surface  where the solution ends. 
%
Denote by $x_\perp = (x_1, \dots, x_m)$ the coordinates along the directions of $c_{i=1,\dots,m} = 0$, and $x^{||}_i = (x_{m+1}, \dots, x_{10})$ the other directions. Let us also define $n = 10 -m$, the number of `parallel' directions. Clearly, $x_\perp^2 \r 0$ as $\tilde \tau \r 0$, as implied by \eqref{xctr}. The $x_\perp^2=0$ locus is parametrised by the $x_{||}$ directions, hence the name. 

To understand the shape of this surface, one may rewrite \eqref{xctr} near $\tilde \tau \approx 0$ as 

\be
\sum_{i=m+1}^{10} \frac{\mathrm{x}_{||}^i \mathrm{x}_{||}^i}{c_i} = r_S^2 - \frac{x_\perp^2}{\tilde\tau} \leq r_S^2 \ , \label{parreg}
\ee
corresponding to squashed balls along $\mathbb R^n$. 
The source for these solutions is defined as 
\begin{equation}
    \Box \, e^\Phi =  -\rho(x) \ , \label{eq: gauss law on dilaton}
\end{equation}
and, according to the above analysis, needs to be localised inside the region \eqref{parreg}, with 
 $\rho(x) = \rho(x_{||}) \delta^{(m)}(x_\perp)$. To find the density $\rho(x_{||})$, one can integrate \eqref{eq: gauss law on dilaton} over a small ball in the perpendicular directions centered around $x_{||} \in \mathbb R^n$. This gives

\begin{equation}
    \rho(x_{||}) = \begin{dcases}
        \frac{2 r_S^2\, \Omega_{m-1}}{\prod_i \sqrt{c_i}} \left( \frac{m}{2} -1 \right) D(x_{||})^{\frac{m}{2}-2} \Theta(D(x_{||})) & m \geq 3 \\
        \frac{4 \pi r_S^2}{\prod_i \sqrt{c_i}} \delta(D(x_{||})) & m =2 \\
        \frac{4 r_S^2}{\prod_i \sqrt{c_i}} \left( -\frac{1}{2}  D(x_{||})^{-3/2} \Theta(D(x_{||})) + D^{-1/2} \delta(D(x_{||}))\right) & m =1
    \end{dcases} \ ,
\end{equation}
where
\begin{equation}
    D(x_{||}) = r_S^2 - \sum_{i=m+1}^{10} \frac{\mathrm{x}_{||}^i \mathrm{x}_{||}^i}{c_i} \ ,  
\end{equation}
and $\Omega_{m-1} = \frac{2 \pi^{m/2}}{\Gamma(m/2)}$ is the volume of the unit $S^{m-1}$. Note for $m=2$ the source is supported on an ellipsoidal ring of size $r_S$. 
The density is positive only when $m \geq 2$. Hence, the smallest value of the $c_i$ needs to be at least doubly degenerate in order for the solution to be physical.

The behaviour of the dilaton near $\tilde\tau \sim 0$ is $e^\Phi \sim \tilde \tau^{1-\frac{m}{2}}$. For $m=2$, the power of $\tilde\tau$ drops out and the dilaton stays finite as $\tilde\tau \to 0$, with $e^\Phi|_{\tilde\tau=0} \propto 1/D(\mathrm{x}_{||})$. It diverges only on the shell $D(\mathrm{x}_{||})=0$.  We thus see that for all the positive density solutions, the supergravity approximation does break down near the source. 


\paragraph{Gubser criterion} 

We can reach the same conclusion  about which solutions are physically acceptable by applying the so-called `Gubser' criterion \cite{Gubser:2000nd} which aims at delineating the `good' from the `bad' singularities. A singularity is acceptable if the full theory is expected to resolve it. For example, the positive-density solutions discussed above are acceptable within string theory, since they come from a collection of D-instantons where the supergravity description fails, as expected. On the other hand, a bad singularity has no such physical interpretation. A typical example is the negative-mass Schwarzschild solution, which must be excluded since otherwise the energy would be unbounded from below. While these examples are only qualitative, Gubser proposed a quantitative criterion for gravitational systems coupled to scalar fields with a potential $V_0$. A singularity can only be acceptable if $V_0$, evaluated on the solution, remains bounded above as the singularity is approached. This criterion proved to work well, in the sense that in every tested system, the unphysical solutions were ruled out, while the physical ones obeyed the criterion. 

We now check whether this criterion works as expected for the solutions discussed above. When approaching the source $\tilde \tau \to 0$, we obtain
\begin{equation}
    V_0(\varphi) \sim \left\{
    \begin{aligned}
        & -m (m-2) \Big( \prod_i c_i \Big)^{1/5}\,\tilde \tau ^{\frac{m}{5}-2}
            && \xrightarrow{\;\tilde \tau \to 0\;} \; -\infty && \qquad m \geq 3 \\[1.5ex]
        & -4 \Big( \prod_i c_i \Big)^{1/5} \Big( \sum_i \frac{1}{c_i} \Big)\, \tilde \tau^{-3/5}
            && \xrightarrow{\;\tilde \tau \to 0\;} \; -\infty && \qquad m = 2 \\[1.5ex]
        & \Big( \prod_i c_i \Big)^{1/5}\, \tilde \tau^{-9/5}
            && \xrightarrow{\;\tilde \tau \to 0\;} \; +\infty && \qquad m = 1
    \end{aligned}
    \right.
\end{equation}
The $m = 1$ case is the only one whose potential is not bounded above. Hence, according to the criterion, this solution is not physical. This agrees with our previous observation that it had a negative density. Moreover, this structure is rather similar to the Coulomb branch solutions of $\mathcal N = 4$ SYM that can be fit inside the gauged $5d$ supergravity consistent truncation \cite{Freedman:1999gk}. There, the solutions are also organized in terms of degeneracy $m$, and they 
also have an $m=1$ negative density, an $m=2$ thin shell, and $m \geq 3$ ball-supported positive density. Moreover, Gubser explicitly checked in that case ($\sigma_5$ in his eq. (20) corresponds to $m=1$) \cite{Gubser:2000nd}, that the criterion was violated. Hence,  the behaviour of the smeared D-instanton solutions is  in very close analogy. 

However, as previously mentioned, even though the $m \geq 2$ solutions are physically acceptable within string theory, it is unclear how they can be described from a matrix model dual. In section \ref{sec: analysis of pIKKT BPS CS sol}, we describe a local minimum of polarized IKKT whose supergravity dual approaches a Coulomb branch (with $m=7$) in the $\mu \to 0$ limit. Similar considerations may exist for the other solutions.







\subsubsection*{Holographic interpretation}

Let us now move on to understanding the holographic interpretation of these solutions, by reading off the dual operator sources and expectation values from their asymptotics. Since the previous analysis shows that these likely correspond to `Coulomb branch' solutions, with sources localised in the deep interior, we expect that the holographic sources be zero.
As advertised, this will allow us to fix the finite counterterms that arose in our analysis in section \ref{holorenikkt}.

Since the BPS solutions \eqref{cbbps} are parametrised by a single constant for each field, it is clear they correspond to the solutions studied in section \ref{holorenikkt} for some particular relation between $a_i$ and $b_i$. 
To find this relation, one needs to rewrite \eqref{cbbps} in terms of the same time coordinate $\tau$ as \eqref{varphi1}.  The relation between   $\tilde \tau$ and $\tau$ is fixed by  the second equation in \eqref{cbbps}

\be
\p_\tau \tilde \tau = -2 g \sqrt{\prod_i (\tilde \tau +c_i)} \ .
\ee
Note that, asymptotically, $\tilde \tau \sim \tau^{-1/4}$. Solving the above equation 
 in an expansion around $\tau=0$, one finds 
%
%
%
%
\begin{equation}
\frac{1}{\tilde{\tau}}
= (8g\tau)^{\frac{1}{4}} \left[ 1 + 
\frac{s_1}{10} (8g\tau)^{\frac{1}{4}}
+\left(
\frac{s_2}{12}-\frac{11s_1^2}{400}
\right)(8g\tau)^{\frac{1}{2}}
+\left(
\frac{s_3}{14}
-\frac{17s_1s_2}{420}
+\frac{149s_1^3}{14000}
\right)(8g\tau)^{\frac{3}{4}}
+\ldots \right] \ ,
\end{equation}
where 
\be
s_1 = \sum_i c_i\;, \;\;\;\;\; s_2 = \sum_{i<j} c_i c_j \;, \;\;\;\;\; s_3 = \sum_{i<j<k} c_i c_j c_k \ .
\ee
To find the values of $a_i, b_i$ that correspond to the $c_i$, we expand the scalar field solutions \eqref{cbbps} 

\be
e^{\varphi_i} = \frac{(\prod_k (\tilde \tau + c_k))^{\frac{1}{10}}}{\tilde \tau + c_i}
\ee
in terms of $\tau$, using the map above, and then compare with the non-linear solution found in section \ref{holorenikkt}. We
find  the two solutions match, as expected, provided we identify
%

\be
a_i = \left(\frac{s_1}{10} -  c_i\right) (8g)^{\frac{1}{4}} \;, \;\;\;\;\;\; b_i = \left( - \frac{c_i^3}{3} + \frac{s_1 c_i^2}{10}- \frac{s_2 c_i}{12} + \frac{11 s_1^2 c_i}{400} - \frac{43 s_1 s_2}{600} + \frac{247 s_1^3}{12000} + \frac{s_3}{10}  \right) (8g)^{\frac{3}{4}} \ . 
\ee
At this point, it is useful to rewrite $s_2,s_3$ in terms of sums of powers of the $c_i$ as 
\be
s_2 = \frac{1}{2} \left( \bigl(\sum_i c_i\bigr)^2 - \sum_i c_i^2\right) \;, \;\;\;\;\; s_3 = \frac{1}{6}  \left( \bigl(\sum_i c_i\bigr)^3 - 3 \sum_i c_i \, \sum_j c_j^2 +2 \sum_i c_i^3\right) \ .
\ee
Using this, it is easy to check that $a_i, b_i$ satisfy the summing constraint $\sum_i a_i = \sum_i b_i =0$. One may also entirely rewrite the $b_i$ for these solutions in terms of the $a_i$

\be
b_i = 
\frac{a_i^3}{3}  - \frac{a_i }{24} \sum_k a_k^2 - \frac{1}{30} \sum_k a_k^3 \ . 
\ee
Plugging this into \eqref{sourcesikkt} and requiring that the holographic sources vanish, $j_i =0$,  as expected from the Coulomb branch interpretation of these solutions, fixes the coefficients of the finite counterterms to be 
\be
\g_1 = - \frac{1}{12} \;, \;\;\;\;\; \g_2 = 0 \label{finitectcb}
\ee


\subsection{Constraints from the \texorpdfstring{$\mathrm{SO}(10)$}{SO(10)} `Ward identity'}
\label{sec: ward id in ikkt}

For most of this section, we have focussed our attention on diagonal scalar coset matrices $T_{ij}$, as all the non-trivial dynamics of the model is concentrated there. In this section, we would like to comment on the holographic interpretation of general solutions of the model.  According to our discussion in section \ref{sec: consisten truncation and uplift}, in the gauge $A_{ij} =0$ that is natural for holography, these take the form 
\be
T(\tau) = R_0\,  \Lambda (\tau) R_0^T \ ,
\ee
where $R_0$ is a constant $SO(10)$ matrix.  Plugging in the asymptotic expansion of the diagonal matrix $\Lambda(\tau)$, we find 

\be
T(\tau) = I + A \, \tau^{\frac{1}{4}} +  \left( A^2 - \frac{1}{20} \mathrm{Tr}[A^2]\right) \tau^{\frac{1}{2}} + \left( B + \frac{2}{3} A^3 - \frac{1}{20} A\,  \mathrm{Tr}[A^2]\right) \tau^{\frac{3}{4}}  +\ldots \ ,
\ee
where the matrices $A, B$ are defined as 

\be
A = R_0 \left( \begin{array}{ccc} a_1\; \; & & \\ &\ldots &\\ & & \;\; a_{10}\end{array}\right) R_0^T \;, \;\;\;\;\;\;\; B =  R_0 \left( \begin{array}{ccc} b_1\; \; & & \\ &\ldots &\\ & & \;\; b_{10}\end{array}\right) R_0^T \ .
\ee
Thus, the asymptotic coefficients representing sources and expectation values of the dual operators Tr$[X^i X^j]$ are not free, but rather satisfy 

\be
[A,B] =0 \ . \label{ctrab}
\ee
The main goal of this subsection is to point out,  following previous observations of \cite{Ciceri:2026bpf} for pIKKT, that this constraint is nothing but the matrix model manifestation of the $SO(10)$ Ward identity. Indeed, consider adding to the IKKT action the deformation  

\be
S_\mathrm{IKKT} \r S_\mathrm{IKKT} + J_{ij} \mathrm{Tr} [X^i X^j] \ ,
\ee
where $J^{ij}$ are the matrix analogues of the $j_i$ in \eqref{sourcesikkt}, determined by the analogous relation  in terms of  $A,B$. Such a deformation breaks, in general, the $SO(10)$ symmetry of IKKT. Acting  with a general $SO(10)$ transformation on the deformed action yields the constraint 

\be
J^{ij} \l_{k(i} \langle \O^k{}_{j)} \rangle  =0 \,,
\ee
for any infinitesimal $SO(10)$ transformation parametrized by the antisymmetric tensor $\lambda_{ij}$. Equivalently,  
\be
J_{k[i} \langle \O^k{}_{j]}\rangle=0\;, \;\;\;\;\; \forall \; i,j \ .
\ee
Rewriting this in matrix notation and using the holographic map, one recovers precisely the constraint \eqref{ctrab}. Note that, as is usual in holography, the holographic Ward identity is implemented directly via an asymptotic analysis, in the sense that the behaviour of the solution in the interior (i.e., the particular relation between the $a_i$ and the $b_i$) is not needed in order to establish it. 


It may be interesting to remark that in higher dimensions, the variation of the action under the global $SO(10)$ rotation would have also contained a term proportional to the divergence of the $SO(10)$ current. The Ward identity would have then expressed the failure of its conservation in the presence of the deformations. Since in zero dimensions such a Noether current does not exist, one is led to a constraint among the expectation values of the symmetry-breaking operators. 

\section{Truncation including the polarisation term} 
\label{sec: polarisation truncation}


In order to make contact with pIKKT, it would be nice to have a truncation where the Myers term responsible for the polarisation (and the associated mass terms) are present. The one-dimensional maximal supergravity constructed in \cite{Ciceri:2025wpb} provides such a model, being the supersymmetric completion of the Tr$X^2$ subsector studied in the previous section. 

The only drawback of this more general model is that it is not known how to obtain it as a consistent truncation from $10d$; instead,  it is only known how to uplift its   $SO(3) \times SO(7)$  - invariant BPS solutions to maximally supersymmetric solutions of type IIB supergravity \cite{Bobev:2018ugk,Bobev:2024gqg,Ciceri:2026hxr}.  In practice, this means that -   
%
while we will be perfectly  able to perform holographic renormalisation using this model - it may be hard to translate the results of the corresponding one-dimensional calculations to $10d$ variables for the case of non-BPS observables.  Since our main goal will be to study the holographic interpretation of the  $SO(3) \times SO(7)$ - invariant supersymmetric solutions of pIKKT, this model will perfectly suffice for our purposes.


Thus, the one-dimensional model analysed in this section corresponds to a bosonic truncation of the general Lagrangian written down in \cite{Ciceri:2025wpb} that is required to preserve  $SO(3) \times SO(7)$ symmetry; this leads to significant simplifications.
The operators described are the   $SO(3) \times SO(7)$ - invariant $\mathcal O_2 = \mathrm{Tr} X^2$ operator and $\mathcal O_\mathrm{pol} = \mathrm{Tr} (FX)$ in the language of table \ref{tab:IKKT_dictionary}. 
%
These operators are precisely those responsible for the mass deformation \eqref{eq: pIKKT in massive coordinates}, and hence capture the polarized IKKT model. 

We perform holographic renormalisation in this model, using again the auxiliary AdS as a guide for writing the necessary counterterms. We find a new finite counterterm that leads to an additional ambiguity in the source for $\mathcal O_2$ and in the expectation value of $\mathcal O_\mathrm{pol}$.  We then turn to the holographic analysis of BPS solutions of this model, which correspond to particular supersymmetric minima of pIKKT. We show this expected holographic interpretation entirely fixes the finite counterterms, and the one that already arose in the previous section must have precisely the value predicted by the analysis of the smeared D-instanton solutions.



We also work out the electrostatic configuration corresponding to this BPS solution, read off its matrix model interpretation, and discuss the regime where the supergravity analysis is valid.
Finally, following our discussion in section \ref{sec: holo vevs} we show how we can use this solution to impose constraints on the extremal couplings in IKKT. 



\subsection{Presentation of the model and its auxiliary AdS uplift}

The model for which we will be studying holographic renormalisation has been put forth in \cite{Ciceri:2025maa}.  It corresponds to a truncation of the one-dimensional `supergravity' Lagrangian that describes the full lowest BPS multiplet to an $SO(3) \times SO(7)$ invariant bosonic subsector. In terms of the truncation previously studied, one takes $\varphi_{i=1,\dots,3}=7x$ three times, and $\varphi_{p=4,\dots,10} = -3x$ the remaining seven times, which represent the supergravity dual of the matrix model operator $\mathrm{Tr} [X^2]$. 
One additionally includes an `axion', namely a field $y$ dual to the operator $\mathcal O_\mathrm{pol}$ introduced above, which contains the Myers term together with its fermionic partner.
In the full model, the two fields are related via supersymmetry. 

The corresponding  Lagrangian  reads
%
%

\be
\mathcal{L} = \frac{10}{e} \dot\phi^2 - \frac{105}{2 e} \dot x^2 - \frac{1}{2 e}  e^{-2\phi-21 x} \dot y^2 - \frac{e}{2} g^2 e^{8\phi}  V_0(x) + \frac{3e}{2} g^2 e^{6\phi-7x} y^2 \ ,
\ee
where 
the potential $V_0$ is the particularization of \eqref{eq: CS potential} to this situation 

\be
V_0(x) = - 35 e^{-6x} - 42 e^{4x} -3 e^{14 x} \ .
\ee
%
The equations of motion obtained by varying with respect to $e, \phi, x, y$ are
\be
10\dot\phi^2 - \frac{105}{2} \dot x^2 - \frac{1}{2} e^{-2\phi -21 x} \dot y^2 + \frac{1}{2} e^2 g^2 e^{8\phi} V_0(x) - \frac{3}{2} e^2 g^2 e^{6\phi-7 x} y^2=0 \ , \label{eqphid}
\ee

\begin{equation*}
20 \, \p_t(e^{-1} \dot \phi) = e^{-1} e^{-2\phi-21 x} \dot y^2 - 4 e g^2 V_0(x) e^{8\phi} + 9 e g^2 e^{6\phi-7 x} y^2 \ ,
\end{equation*}

\begin{equation*}
105\, \p_t (e^{-1} \dot x) =  -\frac{21}{2 e} e^{-2\phi-21 x} \dot y^2 + \frac{1}{2} e g^2 e^{8\phi} \p_x V_0(x) + \frac{21}{2} e g^2 e^{6\phi-7x} y^2 \ ,
\end{equation*}

\begin{equation*}
\p_t (e^{-1} e^{-2\phi-21 x} \dot y) = - 3 e g^2 e^{6\phi-7 x} y \ .
\end{equation*}
We will henceforth set the one-dimensional einbein $e=1$, and denote the corresponding radial coordinate $\tau$, as before.   

In order to perform holographic renormalisation, it is useful to work out the dimensional uplift to the auxiliary fictitious AdS. It is not hard to see that the one-dimensional equations above can be obtained  as the equations of motion for Einstein gravity coupled to matter fields in $\bar \th+1$ dimensions, with metric given by 

\be
ds^2 = e^{8\phi} d\tau^2 + e^{3\phi} \sum_a d\eta_a^2 \ , \label{eq: trunc uplift metric}
\ee
where $\phi$ only depends on $\tau$.  Our Ansatz for the $\th+1$ - dimensional  action takes the form 

\be
S_{aAdS} = \frac{1}{2 \kappa_\eta^2} \int d\tau d^{\bar\th} \eta \,\sqrt{g} \left(  R - \frac{105}{2} \p_\mu x \p^\mu x - \frac{g^2}{2} V_0(x) - \frac{\g(x)}{2 (p+1)!} (F^I_{p+1})^2 -\frac{ (m^2 \g)(x) }{2\, p!} (A_p^I)^2\right) \ , \label{fadsactA}
\ee
where $\kappa_\eta^2$ is the normalization prefactor given in \eqref{eq: action normalization}.
The first three terms are the particularisation of \eqref{sfaked} to the $SO(3) \times SO(7)$ invariant truncation. 
 $A^I_p$ are $p$-form fields, $F_{p+1}^I$ their field strengths, with the degree of the form to be determined by matching the $\phi$ dependence of the one-dimensional action. The couplings $\g(x)$ and $m^2(x)$ can in principle depend on the scalars, but not on $\phi$. 
The Ansatz for these $p$-forms is, rather formally\footnote{Note such an Ansatz implies that $A^I_{a \ldots} A^I_b{}^{\ldots} \propto \d_{a,b}$, where the $\ldots$ represent $p-1$ contracted indices. }
\be
A_p^I= y(\tau) \, d\eta_{\mu_1} \wedge \ldots d \eta_{\mu_p} \ , \label{eq: fract p form}
\ee
for  some choice of $p$  coordinates among the $\bar \th$ ones. The index `$I$' runs over all ways to choose these $p$ coordinates $I = \{\mu_1 , \dots, \mu_p\}$, for a total of  $C_{\bar \th}^p= \frac{\G(\bar \th+1)}{\G(p+1) \G(\bar \th-p+1)}$ possibilities. 
%
%
%
Note this Ansatz implies that

\be
(A_p^I)^2 = e^{-3 p \phi} p! C_{\bar \th}^p y^2 \;, \;\;\;\;\; (F_{p+1}^I)^2 = (p+1)! C_{\bar \th}^p e^{-8\phi-3p\phi} \dot y^2 \ . 
\ee
%
The equations of motion derived from the above action, with the Ans\"{a}tze \eqref{eq: trunc uplift metric} and \eqref{eq: fract p form}, match perfectly 
the one-dimensional equations \eqref{eqphid} for 

\be
 p=\frac{2}{3} \;, \;\;\;\;\; \g=  \frac{e^{-21 x}}{C_{\bar \th}^p} \;, \;\;\;\;\; m^2 \g = -  \frac{3 g^2 e^{-7 x}}{ C_{\bar \th}^p} \ .
\ee
This is, of course, an absolutely formal match, and all expressions involving $A_p$ are obtained by performing the calculations for integer $\bar \th, p$ and then continuing the results to the fractional values we found. The fact that we formally find a `fractional $p$-form' is not surprising, given that the corresponding supergravity field involves the three-form fields in type IIB, for which we already found the dimensional uplift would require such terms.   



%

It is also interesting to note that around the $x=0$ background, the square of the mass of the field is $m_A^2 = - 3 g^2$. Using the value of the auxiliary AdS radius given in \eqref{eq:uplifted_solution} with the replacement \eqref{defz},   
the general formula for the dimension of a $p$-form field in AdS$_{d+1}$ yields

\be
\D = \frac{d}{2}\pm \sqrt{\left(\frac{d}{2}-p\right)^2 + m_A^2  \ell^2} = \frac{5}{3} \ ,
\ee
as expected from the scaling dimension obtained in table \ref{tab:IKKT_dictionary}. 

\subsection{Holographic renormalisation}

One can then proceed to the holographic analysis of this model, following the steps reviewed in the previous section.  We study the perturbative solutions to \eqref{eqphid} around the background $x=y=0$ and $\phi^{(0)}$ given by \eqref{solphi0}. 



We start from the equation of motion for $y$ 
\be
\ddot y - 2 \dot \phi \dot y - 21 \dot x \dot y + 3 g^2 e^{8\phi+14 x} y=0 \ .
\ee
At linear order around the background $e^{4\phi^{(0)}} = 1/(8 g \tau)$ the  perturbative solution is
%
%
%
%
%

\be
y^{(1)}= \a \tau^{1/8} + \b \tau^{3/8} \;, \;\;\;\;\; x^{(1)}= a \tau^{1/4} + b \tau^{3/4} \ .
\ee
Translating to the holographic $z$ coordinate \eqref{defz}, the falloffs of $y$ are  $z$ and, respectively, $z^{1/3}$. These  can be written as $z^{\D-p}$ and $z^{\bar \th-\D-p}$ for $p=2/3$ and $\Delta=5/3$, assuming standard quantisation. The holographic interpretation of the $x$ solution has already been discussed in the previous section, in a more general case. 

Including the boundary cosmological constant counterterm \eqref{sct1}, the variation of the on-shell action  \eqref{fadsactA} reads 
%
\be
\d ( S_{on-shell} + S_{ct}^{(1)} ) = \frac{1}{2 \kappa_\eta^2} \int d^{\bar\th} \eta \left[ -20(\dot \phi + 2 g e^{4\phi})\,\d\phi + 105 \, \dot x \d x + e^{-21 x-2\phi} \dot y \d y  \right] \ .
\ee
One immediately notes this action has divergences proportional to $\tau^{-1/2} a\d a$ and $\tau^{-1/4} \a \d \a$ that need to be subtracted via the appropriate counterterms, as well as the $\tau^{-1/4} a^2 \d a$ divergence encountered previously, which appears at non-linear order.  The counterterms needed to absorb the $x$-only related divergences are obtained by particularizing the expressions \eqref{sct2} and \eqref{sct3} to the $SO(3) \times SO(7)$ - invariant case

\be
S_{ct}^{(2)} = -\frac{105g}{2 \kappa_\eta^2} \int d^{\bar\th} \eta \sqrt{\g} \, x^2 \;, \;\;\;\;\;\;\; S_{ct}^{(3)} = -\frac{140 g}{2 \kappa_\eta^2} \int d^{\bar\th} \eta \sqrt{\g} \, x^3 \ . 
\ee
As for the leading divergence associated with $y$, one adds a mass counterterm for the massive $p$-form field 
\be
S_{ct}^{(A)} = - \frac{g}{2 p! C_{\bar \th}^p} \frac{1}{2 \kappa_\eta^2}\int d^{\bar\th} \eta \sqrt{\g} (A_p^I)^2 = - \frac{g}{2}\,  \frac{V_\eta}{2 \kappa_\eta^2}  \,e^{2\phi} y^2 \ .
\ee
To evaluate the action variation including the finite terms, we will need the leading solutions for the fields up to second order
\be
\phi^{(2)}= -\frac{7}{4} a^2 \tau^{1/2 } + \O(\tau^{3/4}) \;, \;\;\;\;\; x^{(2)} = 2 a^2 \tau^{1/2} + \O(\tau)\;, \;\;\;\;\; y^{(2)} = \O(\tau^{5/8}) \ ,
\ee
where the first two can also be obtained by particularising \eqref{phi2} and \eqref{solvarphi2ndo}, and we note the latter does not have the possibly expected subleading power of $\tau^{3/8}$, as it would lead to a logarithmic solution. 



Upon adding the counterterms, the variation of the action reads 

\be
\d (S_{on-shell}+ S_{ct}) = \frac{105}{2} \frac{V_\eta}{2 \kappa_\eta^2} \left(b - \frac{a^3}{2}\right) \d a  + \sqrt{\frac{g}{2}} \frac{V_\eta}{2 \kappa_\eta^2} \left(\b - \frac{21 \a a}{2} \right) \d \a \ , 
\ee
%
which, for $\a=0$, precisely agrees with \eqref{dsrenikkt}. Note that there are also two possible finite counterterms
\be
S_{finite}= \frac{g}{2 \kappa_\eta^2} \int d^{\bar\th} \eta \sqrt{\g} (\g_x x^4 + \frac{1}{p! C_{\bar \th}^p} \g_A\,  x (A_p^I)^2) = \frac{V_\eta}{2 \kappa_\eta^2} \left( \g_x\, g  \, e^{4\phi} x^4 + \g_A \, g  \, e^{2\phi} y^2 x \right) \ ,
\ee
whose contribution to the action variation is 
\be
\d S_{finite} = \frac{V_\eta}{2 \kappa_\eta^2} \left( \frac{1}{2} a^3 \gamma_x \delta a+\frac{\alpha 
  \gamma_A  \sqrt{g} (\alpha  \delta a+2 a \delta \alpha )}{2
   \sqrt{2}} \right) \ .
\ee
Note that, in terms of the previously-introduced finite counterterm coefficients $\g_{1,2}$, we have 

\be
\g_x = 105 (37 \g_1 +210 \g_2)
\ee
The resulting renormalized on-shell action has variation
\begin{equation}
    \delta S_\mathrm{ren} = \frac{V_\eta}{2 \kappa_\eta^2} (\pi_a \delta a + \pi_\alpha \delta \alpha) \ 
\end{equation}
with 
\be
\pi_a = \frac{105 b}{2} - \frac{105 a^3}{4} + \frac{\g_x}{2} a^3 + \frac{\a^2 \g_A}{2} \sqrt{\frac{g}{2}}\;, \;\;\;\; \pi_\a = \left(\b  - \frac{21}{2} \a a  + a \a \g_A\right)  \sqrt{\frac{g}{2}} \ . \label{holos}
\ee
The coefficient $\pi_\alpha$ is proportional to the expectation value of the operator dual to $y$, denoted $\mathcal O_\mathrm{pol}$, up to the ambiguous finite counterterm and the $\alpha$ source normalization that we will fix using the 10d uplift in the next subsection. On the other hand, as previously discussed, the field $x$ dual to $\mathcal O_2$ is in alternate quantization. Hence, one needs to perform the Legendre transform,
\begin{equation}
    \delta S_\mathrm{alt.q.} = \frac{V_\eta}{2 \kappa_\eta^2} (-a\delta \pi_a + \pi_\alpha \delta \alpha) \ , \label{eq: alt q in pol cs}
\end{equation}
and $\pi_a$ becomes the source of $\mathcal O_2$, which has some ambiguity due to the finite counterterm. The renormalized on-shell action constructed above corresponds to sourcing the IKKT model as
\begin{equation}
    \delta S_\mathrm{ren} = -\mathcal N_2 \langle \mathcal O_2 \rangle \delta J - \frac{1}{g_\mathrm{YM}^2} \langle \mathcal O_\mathrm{pol} \rangle \delta \mu, \label{eq: S_ren = generating functional in the polarized truncation}
\end{equation}
where $\mathcal{N}_2$ is the normalization derived in \eqref{eq: normalization of source}, and the minus sign is due to \eqref{eq: GKPW holo dico}. The relation between $J$ and $\pi_a$ can be inferred from the linearized analysis of the previous section \eqref{eq: identifying a with b}, yielding
\begin{equation}
    J = -13\sqrt{210}\;g^8\left(8g^9\right)^{-3/4}\,\frac{2}{105}\,\pi_a \ , \label{eq: J to pi_a}
\end{equation}
while the relation between $\alpha$ and $\mu$ will be derived below.

\subsection{Analysis of the truncated BPS solution}
\label{sec: analysis of pIKKT BPS CS sol}
As we already mentioned, it is not known how to uplift a general solution of this model to a ten-dimensional configuration. However, the uplift is known in the case of BPS solutions of this model, where it corresponds to a continuation to $p=-1$ 
of the solutions found  in \cite{Bobev:2018ugk,Bobev:2024gqg}.

The BPS solutions are presented in terms of three new variables 

\be
X\equiv e^{10x} \;, \;\;\;\;\;\; Y \equiv y e^{-\phi- \frac{x}{2}} \;, \;\;\;\;\;  e^{\eta/7} \equiv e^{\phi+\frac{x}{2}} \ .
\ee
Setting the fermion variations to zero in the full model yields a set of linear differential equations for $X(\tau),Y(\tau),\eta(\tau)$ as  non-linear functions of the others\footnote{More precisely, 
\be
\begin{gathered}
\frac{dY}{dX}
=
-\frac{Y(7X^2+Y^2+8X+9)}
{2X\left(2(1-X)(X+3)+Y^2\right)}
\;, \;\;\;\;\;
\frac{d\eta}{dX}
=
\frac{7\left((X+3)^2+Y^2\right)}
{2X\left(2(1-X)(X+3)+Y^2\right)}\;, \\[1mm]
\frac{dX}{dt}
=
g\,e\,e^{4\eta/7}
\frac{
\sqrt{X}\left(2(X-1)(X+3)-Y^2\right)
}{
\sqrt{(3+X)^2+Y^2} 
} \ .
\end{gathered}
\label{bpseqns}
\ee}, spelled out in \cite{Ciceri:2026hxr}. The authors also note that the combination 
\be
 \frac{8 g^2 e^{\eta/7} Y}{\sqrt{(1-X)(3+X)^2-X Y^2}}  \equiv \frac{\mu}{L} \label{exprmucs}
\ee
is constant for the BPS solutions. We have introduced a factor of a dimensionful scale, $L$, with respect to the notation of \cite{Ciceri:2026hxr}, in order to make this equation dimensionally correct for $\mu$ representing the usual pIKKT mass term.

Plugging in the asymptotic expansion of the fields derived in the previous subsection and requiring that the first few terms in the $\tau$ expansion have vanishing coefficients  sets 
\be
\b = 6 a \a \;, \;\;\;\;\; b= \frac{43}{12}  a^3- \frac{\sqrt{2 g}}{80} \alpha ^2  \;, \;\;\;\;\; \frac{\mu}{L} = \frac{2 g^2 \a}{\sqrt{-10 a}} \ ,  \label{relcoeffbps}
\ee
with reality of $\mu / L$ requiring $a,b <0$. We checked these ensure constancy also at higher orders.


Matching the asymptotic form of the RR two-form given in \cite{Ciceri:2026hxr} to \eqref{eq: C_2 asymptotically} also fixes the relation between $\a$ and $\mu$ to be 
%
\be
\a = \frac{\mu}{2^{5/8} g^{7/8}} \ .
\label{eq: alpha to mu}
\ee

\subsubsection*{Holographic interpretation }

We now have completely fixed the normalization relating $\alpha, \pi_a$, to the matrix model sources $\mu$ and $J$ defined in \eqref{eq: S_ren = generating functional in the polarized truncation}. Moreover, we know that the sources of this BPS solution are those of the polarized IKKT model. Hence, what appears on the right-hand-side of \eqref{eq: S_ren = generating functional in the polarized truncation} should be
\begin{equation}
    \delta S_\mathrm{ren} =- \delta S_\mathrm{pIKKT} = \frac{-1}{g_\mathrm{YM}^2}\left( \langle\mathcal O_\mathrm{pol} \rangle\,\delta \mu + \frac{\sqrt{210}}{320}\,\langle \mathcal O_2\rangle\,\delta(\mu^2) \right) ,
\end{equation}
where $\mathcal O_2$ is the rank-2 symmetric traceless $SO(3) \times SO(7)$ scalar harmonic defined in \eqref{eq: symmetric traceless 2}, explicitly,
\begin{equation}
    \mathcal O_2 = \sqrt{\frac{21}{10}} \mathrm{Tr} \left(\frac{1}{3}\sum_{i=1}^3 X_i^2 - \frac{1}{7} \sum_{p=4}^{10} X_p^2\right) \ ,
\end{equation}
whereas $\mathcal{O}_\mathrm{pol}$ is the supergravity field responsible for the leading Myers term deformation,
\begin{equation}
    \mathcal O_\mathrm{pol} = \mathrm{Tr} \left(\frac{i}{3} \sum_{i,j,k=1}^3\epsilon_{ijk} X_i X_j X_k - \frac{1}{8} \bar \psi \Gamma^{123} \psi +\frac{\mu}{20} \sum_{I=1}^{10} X_I^2\right) \ , 
\end{equation}
and has been supplemented by its fermionic partner, and by the Myers term required by the $\mu$-deformed supersymmetry.

Comparing \eqref{holos}, \eqref{eq: S_ren = generating functional in the polarized truncation}, \eqref{eq: J to pi_a} and using \eqref{eq: alpha to mu} thus imposes
\begin{equation}
    \mu^2 = -\frac{8}{21}\,\gamma_A\,\mu^2 - 2^{19/4}\, g^{5/4}\left[\,5\,b - \left(\frac52 - \frac{\gamma_x}{21}\right)a^3\,\right] .
\end{equation}
Using the relations \eqref{relcoeffbps} then gives
\begin{equation}
    \mu^2 = \mu^2\left[\,1 - \frac{8}{21}\,\gamma_A - \frac{2^{19/4}}{21}\left(\gamma_x + \frac{1295}{4}\right)\frac{g^{5/4}\,a^3}{\mu^2}\,\right] .
\end{equation}
Since this must hold independently of the free mode $a$, it fixes both
\begin{equation}
     \gamma_A = 0, \qquad \gamma_x = - \frac{1295}{4} \ .
\end{equation}
Note that the value of $\gamma_x$ agrees with the values of the counterterms \eqref{finitectcb} fixed from the analysis of the `Coulomb branch' solutions  of the previous section.

With the source normalization and finite counterterms fixed, we can now read off the expectation values. It is convenient to parametrise the free mode $a$ in terms of $L$ using \eqref{relcoeffbps} 
\begin{equation}
    a = - \frac{2^{3/4}}{10}\, g^{9/4} L^2 \ .
\end{equation}
Using \eqref{eq: S_ren = generating functional in the polarized truncation} and the source relations discussed above, we find

\be
    \langle \mathcal O_2 \rangle = \frac{\sqrt{210}}{80}\;N \left(\frac{L}{2\pi\alpha'}\right)^2 \;, \;\;\;\;\;
    \langle \mathcal O_\mathrm{pol} \rangle = -\frac{9}{320}\;N \mu \left(\frac{L}{2\pi\alpha'}\right)^2 
\ee
so that $\langle \mathcal O_\mathrm{pol} \rangle = -\frac{9\mu}{4\sqrt{210}}\,\langle \mathcal O_2 \rangle$, as required by a supersymmetric Ward identity \cite{Ciceri:2026bpf}.

\subsubsection*{Global analysis of the solution}

Since this is a BPS solution, it should fall into the class of solutions studied in \cite{Komatsu:2024bop}. The authors in \cite{Ciceri:2026hxr} have indeed given the formula for the associated potential $V (\rho, z)$\footnote{Our parametrization is related to \cite{Ciceri:2026hxr} (CS) upon identifying $(\rho_\mathrm{CS},z_\mathrm{CS}) =  (\rho,z) / L$, $V_\mathrm{CS} = V/L^4$, $\mu_\mathrm{CS} = \mu/L$, such that $\rho,z$ have dimension length and $\mu$ has dimension mass. Note that this transformation leaves invariant \eqref{eq:sugra_solution}. Also note that we have changed the sign with respect to their convention. This will be important for the positivity of $e^\Phi$.} 

\be
V= \frac{
-\mu^4 \cos\theta\, e^{3\eta/7}Y
\left[2(X+1)\cos(2\theta)+X-1\right]
}{
64 g^2 X^{3/2}\sqrt{(3+X)^2+Y^2}
} \ ,
\ee
where the coordinate $\th$ is defined via its relation to the cylindrical coordinates $\rho, z $, which read 
%
\begin{equation}
\rho = L\, \tilde r \sin\theta \,, \qquad
z = L \sqrt{\tilde r^2 + 1}\, \cos\theta \,, \qquad
\tilde r=  \frac{\sqrt{X}
\sqrt{(3+X)^2+Y^2}}{\sqrt{(X+3)^2(1-X)-X Y^2}} \ , \label{ellipticpar}
\end{equation}
%
and $X,Y$ are  functions of the coordinate $\tau$ only, which are determined via the BPS equations.  
%

One is thus led to an elliptical parametrisation of $\mathbb{R}^4$, whose radial coordinate provides a natural way to parametrize the one-dimensional solutions.  Using \eqref{ellipticpar} to solve for $Y$ in terms of $\tilde r, X (\tilde r)$ and then plugging the solution into the BPS equations \eqref{bpseqns}, one finds\footnote{The relation between $\tilde r$ and $\tau$ is fixed by 
$
\frac{d\tilde r}{d\tau} = 
- g\, e^{4 \eta/7} \sqrt{\tilde r^2+1} 
$} 





\be
e^{\eta/7} = 
\frac{\mu}{8 g^2 L}
\sqrt{8\tilde r^3\left(\tilde r -\sqrt{\tilde{r}^2+1} \right)+4 \tilde r^2-1+\left(\frac{8 g^4 L^3}{\mu}\right)^2 \, \tilde r^3\sqrt{\tilde{r}^2+1}} \ ,
\ee

\be
X(\tilde r) = \frac{8\tilde r^3\left(\tilde r -\sqrt{\tilde{r}^2+1} \right)+4 \tilde r^2-1+\left(\frac{8 g^4 L^3}{\mu}\right)^2 \, \tilde r^3\sqrt{\tilde{r}^2+1}}
{8\tilde r\left(\tilde r^3 -(\tilde{r}^2+1)^{3/2} \right)+12 \tilde r^2+3+\left(\frac{8 g^4 L^3}{\mu}\right)^2 \, \tilde r\,(\tilde{r}^2+1)^{3/2}} \;,
\ee
\be
Y(\tilde r)^2 = \frac{(X+3)^2 \left(\tilde r^2 - X (\tilde r^2+1)\right)}{\left(\tilde r^2+1\right) X} \;,
\ee
where the one integration constant was fixed by the requirement that the solution become asymptotically $\mathbb{R}^{10}$ in the standard coordinates ($e^{\eta/7} \r  g^2 L^2 \tilde r^2$). The potential $V$ takes the form 
\begin{equation}
    V(\tilde r, \theta) = f_1 (\tilde r) U_1(\cos \theta) + f_3 (\tilde r) U_3 (\cos \theta) \ , \label{eq: potential V in terms of f1 f3}
\end{equation}
where $f_{1,3}$ are harmonic functions on $\mathbb{R}^4$, in elliptical parametrisation, and $U_{1,3}$ are elliptical spherical harmonics, still given by Chebyshev polynomials. Their explicit form is 
\bea
    f_1 (\tilde r) &= & \frac{\mu^7}{2^{16} g^8 L^3}
      \left( \left(\frac{8 g^4 L^3}{\mu}\right)^2 \sqrt{\tilde r^2+1} + 4 D_1(\tilde r) \right) \ , \\
    f_3 (\tilde r) &=& - \frac{\mu^7}{2^{16} g^8 L^3}
      \left( \left(\frac{8 g^4 L^3}{\mu}\right)^2 (2\tilde r^2+1) \sqrt{\tilde r^2+1} + 2 D_3(\tilde r) \right) ,
      \label{eq: radial profiles CS solution}
\eea
where
\be
    D_1(\tilde r) \equiv \frac{2 \tilde r^2+1}{\tilde r} - 2 \sqrt{\tilde r^2 +1} \sim \frac{1}{4 \tilde r^3} \;, \;\;\;\;\;
    D_3(\tilde r) \equiv \frac{8 \tilde r^4+8 \tilde r^2+1}{\tilde r} - 4(2 \tilde r^2 +1) \sqrt{\tilde r^2 +1} \sim \frac{1}{16 \tilde r^5} \,.
\ee
\noindent Note that while the denominator of $X$ is always positive, the numerator can vanish, in which case $X \to 0, Y \to \infty$, and that leads to a divergent dilaton. To study the behaviour near this zero, it is useful to introduce a new quantity, $\tilde \xi$ via\footnote{Note that this parameter is invariant under scaling similarity, $L \to \gamma^{-1/3} L$, $\mu \to \gamma^{-1} \mu$, hence playing the same role as the $\xi$ parameter introduced in \eqref{eq: xi definition}. Thus, holding $\tilde \xi$ fixed in the gravity solution, the expectation values have the expected scaling \eqref{eq: spurious vev} with $\mu$.} 

\be
\left( \frac{8 L^3 g^4}{\mu}\right)^2 \equiv \frac{(1-\tilde \xi)^3}{\tilde \xi^3}\, (1+3\tilde \xi) \ , \label{eq: tilde xi definition}
\ee
in terms of which the solution stops at the largest zero of the numerator, $\tilde r \geq \tilde r_\mathrm{min}$ where
\begin{equation}
    \tilde r_\mathrm{min} = \frac{\tilde \xi}{\sqrt{1- \tilde \xi^2}} \ .
\end{equation}
%
%
Since $D_1$ and $D_3$ vanish at large $\tilde r$, the potential precisely takes the expected asymptotic form \eqref{eq: potential V} in terms of the cylindrical coordinates \eqref{ellipticpar}, and can be re-written as originating from a source in the $4d$ electrostatic problem as depicted in figure \ref{fig:CS-disks-solution}. Indeed, $V$ can be written as

\begin{equation}
    V = \frac{\mu^5}{2^7} (\rho^2 z - z^3 + \frac{3}{4} L^2 z) + \frac{1}{4 \pi^2} \int_U d^3 x' d z' \frac{\sigma(z')}{|\vec x - \vec x'|^2 + (z-z')^2} \ , \label{eq: axionfull V in part1 form}
\end{equation}
where
\begin{equation}
    \sigma(z') = \frac{12 P}{ \pi^2 a^3 b^3} z' \ , \qquad
    P = \frac{\pi^2 \mu^7}{2^{14}g^8} = \frac{3 \pi^5 \mu^7 \alpha'^4 g_s N}{2^7} \ , 
\end{equation}
and $U$ is precisely the region behind the blow-up of the dilaton $U = \{ \tilde r , \tilde r < \tilde r_0 \}$, which is a filled-in ellipse 
\begin{equation}
    U = \left\{\rho^2 +\tilde \xi^2 z^2 \leq L^2 \tilde r_\mathrm{min}^2 \right\}\,.
\end{equation}
\begin{figure}
    \centering
\begin{tikzpicture}[>={Stealth[length=2.4mm]}, line cap=round, line join=round]

  \pgfmathsetmacro{\L}{2.6}        
  \pgfmathsetmacro{\rz}{1.6}       
  \pgfmathsetmacro{\a}{\L*\rz}
  \pgfmathsetmacro{\b}{\L*sqrt(\rz*\rz+1)}
  \pgfmathsetmacro{\zs}{0.55*\b}
  \pgfmathsetmacro{\rhos}{\a*sqrt(1-\zs*\zs/(\b*\b))}

  \path[fill=blue!6]
    (0,0) -- (\a,0) arc[start angle=0, end angle=90, x radius=\a, y radius=\b] -- cycle;
  \path[pattern={Lines[angle=45, distance=7pt, line width=0.5pt]}, pattern color=blue!45!black]
    (0,0) -- (\a,0) arc[start angle=0, end angle=90, x radius=\a, y radius=\b] -- cycle;

  \draw[very thick, blue!45!black]
    (\a,0) arc[start angle=0, end angle=90, x radius=\a, y radius=\b];

  \draw[->, thick] (-0.35,0) -- (\a+1.4,0) node[below right] {$\rho$};
  \draw[->, thick] (0,-0.35) -- (0,\b+1.1) node[above left]  {$z$};

  \draw[line width=1.6pt, red!70!black] (0,\zs) -- (\rhos,\zs);
  \fill[red!70!black] (\rhos,\zs) circle[radius=1.6pt];
  \node[right=3pt, red!70!black] at (\rhos,\zs) {$\rho_0(z_s)$};
  \draw[thick] (0.09,\zs) -- (-0.09,\zs) node[left] {$z_s$};

  \draw[thick] (\a,0.09) -- (\a,-0.09) node[below] {$L\tilde r_\mathrm{min}$};
  \draw[thick] (0.09,\b) -- (-0.09,\b) node[left]  {$\frac{L\tilde r_\mathrm{min}}{\tilde \xi}$};

\end{tikzpicture}
\caption{Electrostatic charge configuration for the Ciceri-Samtleben solution. The red segment is one ball of the continuum, at height $z_s$ and of radius $\rho_0(z_s)$.}
\label{fig:CS-disks-solution}
\end{figure}
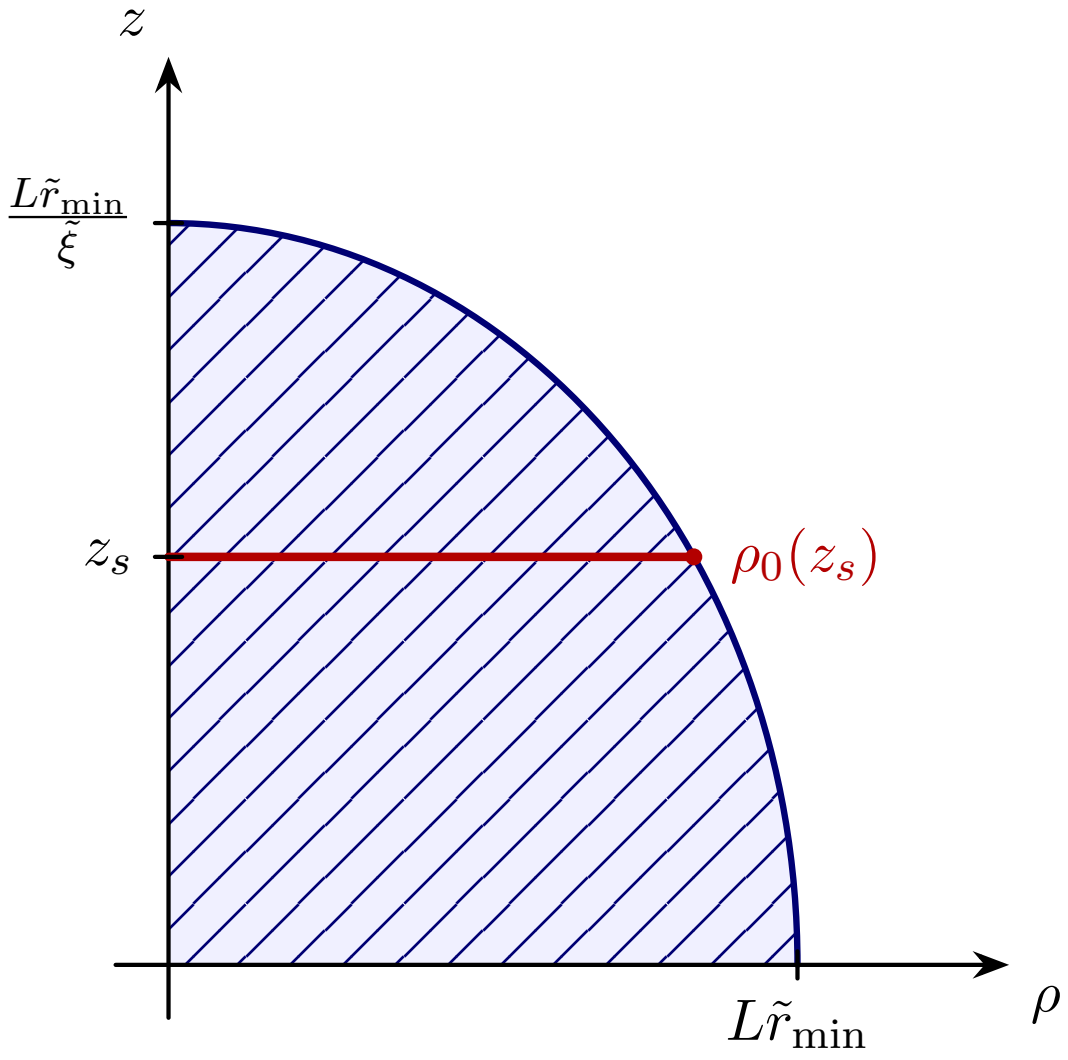
Note in particular that at fixed $z$, the electrostatic source extends up to $\rho < \rho_\mathrm{0}(z)$ with
\begin{equation}
    \rho_\mathrm{0}(z) = L \,  \tilde r_\mathrm{min} \sqrt{1- \tilde \xi^2 \frac{z^2}{L^2 \tilde r_\mathrm{min}^2}} \ .
\end{equation}
Hence, this configuration can be interpreted in the language of \cite{Komatsu:2024bop} as placing a continuum of balls along the $z$-axis. On each band $z\in[z_s, z_s+dz_s]$, with $z_s< \frac{L \tilde r_\mathrm{min}}{\tilde \xi}$, the electrostatic charge $dQ_s$ of that thin stack of balls is given by
\begin{equation}
    d Q_s = \sigma(z_s) d z_s \int_{|x|<\rho_0(z_s)} d^3x = \frac{16 \tilde \xi^3P}{\pi L^2 \tilde r_\mathrm{min}^2} \frac{z_s}{L \tilde r_\mathrm{min}} \left(1-\tilde \xi^2 \frac{z_s^2}{L^2 \tilde r_\mathrm{min}^2} \right)^{3/2} dz_s \ .
\end{equation}

\subsubsection*{Matrix model interpretation} 

According to \cite{Komatsu:2024bop} each auxiliary electrostatic configuration in the gravitational description maps to some local minimum of the dual pIKKT matrix model. In the dual matrix model theory, one should interpret $z_s$ as the dimension $N_s$ of a given irreducible representation appearing in the minimum, and $Q_s$ as the multiplicity $n_s$, i.e. the number of times this irrep appears. Using this dictionary, one concludes that the dual matrix vacuum of this solution corresponds to placing irreducible representations with a size in-between $N_s$ and $N_s + dN_s$, and the number of such irreps, $dn_s$, is given by
\begin{equation}
    dn_s = \frac{32 N N_s}{\pi N_\mathrm{max}^3} \left(1- \frac{N_s^2}{N_\mathrm{max}^2}\right)^{3/2} dN_s \ , \label{eq: multiplicity distribution}
\end{equation}

\begin{equation}
    N_\mathrm{max} = \frac{8}{3 \pi \mu \alpha'} \frac{L \tilde r_\mathrm{min}}{\tilde \xi} \ .
\end{equation}
In particular, $\sum_s n_s N_s$ becomes $\int dn_s N_s = N$ as expected. Note that this is a well-defined local minimum in the infinite $N, N_s$ limit.

\subsubsection*{Regime of validity}
As previously discussed, approaching the ellipse $\tilde r \to \tilde r_\mathrm{min}$ leads to a divergent dilaton, hence this solution is singular in the deep interior. However, if one stays at a distance away from the ellipse, with a fixed ratio $s^2 =(\rho^2 + \tilde \xi^2 z^2)/ L^2 > \tilde r_\mathrm{min}^2$, then one obtains that
\begin{equation}
    g_s e^\Phi = \frac{\lambda^{2/3}}{N} \hat F(\tilde \xi, s), \qquad \alpha' \mathcal R_s = \lambda^{-1/6} \hat R(\tilde \xi,s) \ ,
\end{equation}
for some functions $\hat F, \hat R$ of $s$ and $\tilde \xi$, which are finite for any $s>\tilde r_\mathrm{min}$ and $\tilde \xi \in (0,1)$. This implies that supergravity is valid as long as 
\begin{equation}
    1 \ll \lambda^{2/3}  \ll N ,  \qquad \frac{\rho^2 + \tilde \xi^2 z^2}{L^2} \ \text{fixed},\ \  \tilde \xi \ \text{fixed} \ .
\end{equation}
Now let us discuss the region far away from the disks. Note that at fixed $\tilde\xi$, using \eqref{eq: tilde xi definition} and the relation $g^{-8} = 3072 \pi^6 \alpha'^6 \lambda \mu^4$, one has $L \sim \mu \alpha' \lambda^{1/6}$. One is thus insensitive to the mass-deformation for $r \gg \mu \alpha' \lambda^{1/6}$, and goes to the IKKT asymptotics which become stringy at $r \sim \mu \alpha' \lambda^{1/4}$ as previously mentioned. Hence, the situation is exactly like the one described on the left of figure \ref{fig: pikkt sugra regions}.

\subsubsection*{The limiting cases}
Let us now discuss the $L \to \infty$ and $L \to 0$ limits (with all other parameters held fixed). The $L \to 0$ limit makes all expectation values vanish. In this limit, only the background potential survives in $V$. This is the ``pure polarization'' limit. On the other hand, in the $L \to \infty$ limit, the ellipse becomes infinitely elongated along the $z$-axis. This limit is equivalent to $\mu \to 0$ at fixed $L$, and the solution becomes a Coulomb branch solution. More precisely, it becomes a Coulomb branch solution with degeneracy $m = 7$ with $c_p = 0$ for seven directions, and $c_{i=1,2,3} = g^2 L^2$ for the remaining three directions, which is a `good' solution according to the Gubser criterion discussed in section \ref{sec: CB solutions}.

\subsection{Constraints on extremal correlators from electrostatic multipoles} 
\label{sec: constraints on extremal correlators}

As explained in section \ref{pIKKT}, the electrostatic potential encodes the expectation values of single-trace operators in the theory, which can be read off from the multipole expansion of $V$.  At the same time, since the matrix model minimum described above only turns on the supergravity fields inside a consistent truncation containing $\O_{2}$ and $\mathcal O_\mathrm{pol}$ only,  the expectation values of the single-particle operators $\O_4$ and higher need to vanish.  Using \eqref{spo}, this leads to constraints on the extremal coefficients that enter their expression in terms of single-trace operators, as explained in section \ref{sec: holo vevs}. Note that there can be no contamination from $\mathcal O_\mathrm{pol}$, or from any of its cousins $\mathrm{Tr}(F X^k)$, inside $\O_\ell$. Indeed, according to the spectrum of table \ref{tab:IKKT_dictionary}, the only way to reach the symmetric traceless representation with $\ell$ boxes at scaling dimension $\Delta = \ell/3$ is by taking products of $\mathrm{Tr}\, X^{\ell_i}$ such that $\sum_i \ell_i = \ell$. Any other combination would come with a higher total scaling dimension. In the following, we first read off the expectation values of the single-trace operators in this particular minimum from $V$, and then derive the above-mentioned constraints.

Given a potential $V(\rho,z) = V_\mathrm{bg}(\rho,z) + V_\mathrm{charge}(\rho,z)$, where $V_\mathrm{charge} \to 0$ asymptotically comes from charged disk configurations, the easiest way to derive the multipole expansion is to evaluate \eqref{eq: multipole expansion of V} on the $z$-axis at large enough $z$, for which we have
\begin{equation}
    V_\mathrm{charge}(0,z) = \frac{1}{4 \pi^2} \sum_{k\geq 0} \frac{2k+2}{z^{2k+3}} q_{2k+1} \ .
\end{equation}
Now using \eqref{eq: potential V in terms of f1 f3}, being careful about the coordinate change, we find that
\begin{equation}
    V_\mathrm{charge}(0,z) = \frac{4 P}{\pi^2 L^3} \left( \frac{z- \sqrt{z^2 - L^2}}{L} \right)^3 \ .
\end{equation}
Comparing the two, one has that
\begin{equation}
    q_{2k+1} = \frac{6 (2k+1)!!}{2^k (k+3)!} P L^{2k} \ .
\end{equation}
On the other hand, in a very close analogy to the discussion of supersymmetric localization and fixed $\xi$ regime discussed in section \ref{pIKKT}, one can analyse the local minimum \eqref{eq: multiplicity distribution} in the fixed $\tilde \xi$, large $N, \lambda$ regime, obtaining
\begin{equation}
    \langle \mathrm{Tr} \phi^{2k} \rangle = N \frac{6 (2k-1)!!}{2^k (k+3)!} \left( \frac{L}{2 \pi \alpha'} \right)^{2k} \ . \label{eq: vevs in axionful solution}
\end{equation}
This provides yet another verification of the holographic relation \eqref{eq: matching multipoles and loc} in this setup.

We now impose that single-particle operators outside of the consistent truncation have vanishing expectation values. According to \eqref{eq:O_4_SPO}, the single-particle operators are expressed in terms of single-trace operators as
\begin{equation}
\begin{aligned}
    \mathcal O_\ell = S_{I_1 \dots I_\ell} \Big( & \mathrm{Tr} [X^{I_1} \cdots X^{I_\ell}] \\
    & - \sum_{\ell_1 + \dots + \ell_n = \ell} N^{-n+1} C_{\ell\, \ell_1 \dots \ell_n}\, \mathrm{Tr} [X^{I_1} \cdots X^{I_{\ell_1}}] \cdots \mathrm{Tr} [X^{I_{\ell - \ell_n + 1}} \cdots X^{I_\ell}] \Big) \ ,
\end{aligned}
\label{eq:O_ell_SPO}
\end{equation}
where the sum runs over (non-equivalent) partitions with $n \geq 2$ and $\ell_i \geq 2$. Using large $N$ factorization and $SO(3) \times SO(7)$ symmetry, $\langle \mathcal O_\ell \rangle$ is proportional to the same expression with every trace replaced by $\langle \mathrm{Tr}\, \phi^{\ell_i} \rangle$. Imposing that it vanishes for $\ell = 2k \geq 4$, the dependence on $L$ drops out and one finds one linear relation for each $k\geq 2$,
\begin{equation}
    \nu_k = \sum_{n \geq 2} \sum_{\substack{k_1 + \dots + k_n = k \\ k_1 \geq \dots \geq k_n \geq 1}} C_{2k\, 2k_1 \dots 2k_n}\; \nu_{k_1} \cdots \nu_{k_n} \ , \qquad
    \nu_k \equiv \frac{6 (2k-1)!!}{2^k(k+3)!} \ . \label{eq: constraints on mixing coefficients}
\end{equation}
For the first few $\ell$'s, this gives
\begin{align}
    \ell = 4: & \qquad C_{422} = \frac{12}{5} \ , \nonumber \\
    \ell = 6: & \qquad 12 \, C_{642} + 5 \, C_{6222} = 40 \nonumber \\[3pt]
    \ell = 8: & \qquad 200  C_{862} + 144  C_{844} + 60 C_{8422} + 25  C_{82222} = 800  \nonumber
\end{align}
The first agrees with section \ref{ell_4} while the second, with $C_{642} = \frac{60}{7}$, predicts $C_{6222} = - \frac{88}{7}$. From $\ell=8$ onward, apart from the above constraint, our analysis combined with the quadratic analysis of section \ref{ell_4} is insufficient to fix any of the coefficients, one would need to go to higher non-linear order.

\section{Discussion}
\label{sec:discussion}



In this work, we have established the full holographic dictionary for supergravity modes in asymptotically D-instanton backgrounds, and tested it using the polarized IKKT matrix model. Scaling similarity  has proved to be a very useful tool to organize the holographic dictionary and  to carry out holographic renormalization. 
%
Using a formal uplift to $\mathrm{AdS}_{\bar\theta+1}\times S^9$ that turns the scaling similarity transformations into isometries, the holographic renormalisation procedure and needed counterterms were identical to the ones used in AdS. 

The main precision test we performed was to match the holographic one-point functions of a tower of supergravity modes
to the expectation values of their dual matrix model operators. Since the corresponding operator dimensions are integer multiples of a common unit,  as is common in maximally supersymmetric, top-down examples of AdS/CFT, the operators dual to supergravity modes are single-particle operators, which correspond to an admixture of single- and multitrace operators. We matched the leading, single-trace term in this expansion and showed how to  account for operator mixing at
quadratic order by performing the non-linear 
Kaluza--Klein reduction. We matched the lowest mixing coefficients with numerical simulations in pure IKKT; the remaining infinite set of double-trace mixing coefficients constitute predictions for the three-point couplings of the theory describing the IKKT model, or  of an appropriately defined massless limit of pIKKT.



We additionally developed and tested the holographic dictionary in two non-linear truncations of the supergravity theory. The main issue we had to handle was the appearance of finite counterterms, which led to ambiguities in determining the source for an operator, and the expectation value of another. We fixed these counterterms using a `Coulomb branch' interpretation for a set of smeared D-instanton solutions dual to IKKT and the holographic interpretation of certain truncated BPS solutions in pIKKT; the answers we found in these two setups were consistent with each other.


Below, we discuss some possible future directions.
\paragraph{Higher-point supergravity correlators}

A natural extension of our analysis is the computation of connected higher-point correlators in (p)IKKT. Two-, three- and four-point correlators of the operators in the $\ell=2$ multiplet were recently studied in \cite{VanRaamsdonk:2026mwq}. In our setup, such correlators are already accessible in the consistent truncations studied in sections \ref{sec: TrX2 truncation} and \ref{sec: polarisation truncation}, since we have developed the full non-linear holographic dictionary for these setups. However, the corresponding ten-dimensional geometries are somewhat singular in the interior, and it is not clear whether an unambiguous boundary condition in the IR can be imposed.


Another approach, relevant for understanding correlations of supersymmetric operators,  is to deform the electrostatic problem that defines the supergravity solutions. Recall that these are determined by a potential $V$ solving \eqref{eq: electrostatic problem}, which contains a background term $V_{\mathrm{bg}}$, a cubic harmonic polynomial that accounts for the mass deformation. One could add to $V_{\mathrm{bg}}$ a higher harmonic polynomial, which also satisfies \eqref{eq: electrostatic problem}, such as the quintic 
\begin{equation}
    V_{\mathrm{bg}}(\rho,z)
    \longrightarrow V_{\mathrm{bg}}(\rho,z)
    +\varepsilon \left(z^5-\frac{10}{3}\rho^2z^3+\rho^4z\right) \, ,
\end{equation}
and then track down, using the smoothness conditions in the interior, the change in the asymptotic multipole coefficients $q_{\ell+1}$.  Using the known map \eqref{eq:sugra_solution} between $V$ and the supergravity background, one could also read off the two-point correlator(s) of the operator(s) turned on by this deformation. It is an interesting question how to map this seemingly\footnote{While harmonicity of $V$ already implies that the background satisfies the Killing spinor equation locally, one still needs to check that the boundary conditions do not break supersymmetry.} supersymmetric problem to a matrix model calculation, given that
 the eigenvalue density of the localized matrix integral and the charge density of the electrostatic problem obey the same equation \cite{Komatsu:2024ydh}.  

\paragraph{Massive string modes correlators} Throughout this work, we have focused on operators dual to supergravity modes, for which a notion of generalized scaling dimension emerges in the large-$N$, strong-coupling limit. In this regime, their correlation functions exhibit a power-law dependence on the 't Hooft coupling. Indeed, differentiating Eq.~\eqref{eq: scaling similar gen functional} with respect to two independent sources, we find that, at fixed $\xi$ and $g_{\mathrm{YM}}^2N$,
\begin{equation}
    \langle \mathcal O_{\Delta}\mathcal O_{\Delta}\rangle_c \, \sim\, \mu^{2\Delta-\bar\theta} \, \sim  \, \lambda^{\frac{\bar\theta-2\Delta}{4}} \ ,
\end{equation}
where we used $\lambda=g_{\mathrm{YM}}^2N/\mu^4$. 

For D$p$-brane geometries with $p=0,1,2$, scaling similarity implies a power-law dependence of two-point functions on the separation between the insertion points \cite{Sekino:1999av,Sekino:2000mg}. By contrast,  massive string modes do not appear to correspond to scaling operators, and the two-point functions of the dual operators are instead expected to exhibit an exponential decay with  the separation \cite{Asano:2003xp, Asano:2004jd, Biggs:2023sqw}. Following the
discussion in \cite{Biggs:2023sqw}, one finds that  in the supergravity regime,  the two-point function of an operator dual to a massive string state of mass $m$ and zero spin  behaves as\footnote{Note the power of the exponent differs by a factor of $2$ from the one computed at large spin in \cite{Asano:2003xp,Asano:2004jd}. For $p=-1$, one can recover this behavior by performing a large-spin expansion of the solution in Eq.~\eqref{eq:string_mode}. In the regime $1\ll m(3r_S^2z)^{1/3}\ll J$, the two independent solutions acquire exponential factors of the form $\exp\left[\pm m^2(3r_S^2z)^{2/3}/(4J)\right]$. Assuming that the two contributions are comparable at $z\sim\mu^{-1}$, one then obtains an exponential suppression with an exponent proportional to $m^2\alpha'\lambda^{1/6}/J$, in agreement with the formal extrapolation of the large-spin result to $p=-1$ upon setting $|x|\sim\mu^{-1}$.


}
\begin{equation}
    \langle \mathcal O_m(x)\mathcal O_m(0)\rangle
    \sim \exp\left(
    -C_p\,m\sqrt{\alpha'}
    \left(g_{\mathrm{YM}}^2N\right)^{\frac{1}{2(5-p)}}
    |x|^{\frac{3-p}{2(5-p)}}
    \right)
    \label{eq:stringy_2pf}
\end{equation}
at large $g_{\mathrm{YM}}^2N$ and fixed separation, for some numerical constant $C_p$. For $p=-1$, there is no notion of separation $|x|$.  Nevertheless, the polarization parameter $\mu$ introduces a scale that allows one to make a similar estimate.  Indeed, in the D-instanton background, the equation of motion for a string mode of mass $m$ and angular momentum $J$ along the nine-sphere admits the general solution
\begin{equation}
    \Psi_{J,m}(z)=z^{4/3}\left[
    A\,I_{J+4}\left(m(3r_S^2z)^{1/3}\right)
    +B\,K_{J+4}\left(m(3r_S^2z)^{1/3}\right)
    \right] \ ,
    \label{eq:string_mode}
\end{equation}
where $I_\nu$ and $K_\nu$ are the modified Bessel functions of the first and second kind, respectively, and $A$ and $B$ are integration constants. For $J=0$, in the supergravity regime defined by Eq.~\eqref{graddil}, the argument of the modified Bessel functions is large, $m(3r_S^2z)^{1/3}\gg 1$, and the solution takes the semiclassical form
\begin{equation}
    \Psi_{0,m}(z) \, \sim \, z^{7/6}
     A\, e^{m(3r_S^2z)^{1/3}}
    + z^{7/6} B\, e^{-m(3r_S^2z)^{1/3}}
     \ ,
     \label{eq:string_mode_semiclassical}
\end{equation}
where we have absorbed the $z$-independent prefactors into the integration constants. Notice that the exponent coincides with the classical Euclidean action of a particle of mass $m$ propagating radially from the boundary at $z=0$ to $z$ in the string-frame D-instanton background. Assuming that the two contributions are comparable at the crossover between the IKKT supergravity region and the pIKKT interior (see Fig.~\ref{fig: pikkt sugra regions}), one obtains,
at fixed $\xi$\footnote{In the trivial vacuum, the crossover to the pIKKT interior occurs at the tip of the disk, $z\sim\mu^{-1}\lambda^{-1/10}$ (see Fig.~\ref{fig: pikkt sugra regions}). Applying the same matching prescription at this scale, one obtains an exponential suppression of the response coefficient $A/B$ with an exponent proportional to $m\sqrt{\alpha'}\,\lambda^{1/20}$.}
\begin{equation}
    \frac AB \sim
    \exp\left(-\tilde C(\xi)\,m\sqrt{\alpha'}\,\lambda^{1/12}\right)
    \ ,
    \label{eq:pikkt_string_response}
\end{equation}
for some function of $\xi$, $\tilde C(\xi)$. Interestingly, this is precisely the behaviour obtained by formally extrapolating Eq.~\eqref{eq:stringy_2pf} to $p=-1$ and setting $|x|\sim\mu^{-1}$. This suggests that the response coefficient $A/B$ captures the leading exponential behaviour of the connected two-point function of the corresponding stringy operators in pIKKT. Similarly to the numerical studies of BFSS \cite{Hanada:2009ne,Hanada:2011fq}, it would be interesting to test whether connected two-point functions of operators dual to massive string modes in pIKKT exhibit the exponential suppression suggested by Eq.~\eqref{eq:pikkt_string_response}.

\paragraph{Testing the mixing coefficients}
By matching the supergravity one-point functions at quadratic order with polarized IKKT, we obtained constraints on the mixing coefficients of the single-particle operators. The ratios in \eqref{eq: MC estimators of C} provide a direct test of our predictions in the IKKT model. As shown in Fig.~\ref{fig: C coefficients}, the phase-quenched result for $C_{422}$ agrees with the prediction $12/5$ of \eqref{eq: prediction C_422} within the uncertainty of the large-$N$ extrapolation. For $C_{642}$ and $C_{6222}$, the discrepancies are at least $7\%$ and $11\%$, respectively. It would be interesting to determine whether including the phase of the Pfaffian accounts for these differences. On the analytic side, a surprising observation is that continuing the sphere localisation result in \eqref{eq:sphere_mixing_main} to $d=0$ reproduces \eqref{eq:Cikj} for all $\ell=i+j$.  

The interpretation of our predictions becomes more delicate for higher moments. In IKKT, convergence is guaranteed for insertions of total degree below fourteen \cite{Austing:2001pk}. For example, Eq.~\eqref{eq:Cikj} gives $C_{844}=25/3$, although both correlators entering the ratio have degree sixteen. When the individual correlators diverge, it remains to be understood whether their ratio has a regulator-independent limit or whether the holographic calculation selects a particular regularisation. There may exist a prescription for taking the $\mu\to0$ limit of these ratios in pIKKT that reproduces our holographic predictions. This limit is, however, subtle, as is already apparent from the discontinuity of the partition function at $\mu=0$
\cite{Komatsu:2024ydh}.


\paragraph{Understanding the radial hierarchy in pIKKT} While the pIKKT model does not appear to possess a notion of time or of energy scale, a somewhat surprising feature of its dual gravitational background is the presence of a clear radial hierarchy, virtually identical to that of holographic RG flows. With respect to this hierarchy, the pIKKT mass deformation behaves as a relevant deformation, growing towards  the `IR' (the interior) and vanishing in the `UV' (the asymptotic region). It would be very interesting to understand  the matrix model origin 
of this hierarchy and, in particular, whether the `UV' limit is indeed pure IKKT, as we have loosely assumed throughout this article, or corresponds to a more subtle zero-mass limit of pIKKT. 
It would also be interesting to understand whether there exists a notion of scaling similarity intrinsic to the zero-mass limit.



\paragraph{The interpretation of gravitational saddles}
In this article, we have been computing and matching holographic observables in particular geometries, associated to particular minima of the pIKKT potential. As shown in \cite{Hartnoll:2025ecj}, none of these gravitational saddles dominates the pIKKT integral in the strong coupling regime of interest, so a valid question is: what does the matching of observables in a particular saddle mean?

For supersymmetric observables, the answer could be the following. The localisation formula \eqref{eq: localization result} organises them as a sum over representations $\mathcal R$, each corresponding to a minimum \eqref{eq: local minima of pikkt} of the potential and to a choice of boundary conditions in the gravitational problem \cite{Komatsu:2024bop,Komatsu:2024ydh}. The gravitational answer then needs to be organised as a sum over on-shell configurations, which is rather natural for a gravitational path integral. It may well be that one could prove, perhaps using localisation directly in the bulk, that the gravitational computation also organises itself into such a sum.

One may expect this organisation to remain true for non-protected observables. At large $N$, the matrix integral would still be a sum over saddles with different exponential weights, each multiplied by its own series in $1/N^2$. Formally, one could then still isolate the contribution of a given saddle, by isolating the corresponding subleading term in this transseries. However, this is not doable numerically, since such a term is exponentially small compared to the contribution of the dominant saddle. Hence, one would like to define the matrix integral locally around a given saddle. Such a definition makes sense only if the saddle becomes metastable at large $N$. This question will be addressed in forthcoming work \cite{metastability_paper}. Preliminary results for the trivial vacuum suggest that, at large $N$ and strong 't Hooft coupling, it is metastable, and thus one may hope that the model can be reasonably localized around this minimum.

\paragraph{BFSS and BMN}
Finally, we expect the analysis of this paper to extend to the BMN matrix model \cite{Berenstein:2002jq}, the mass deformation of BFSS \cite{Banks:1996vh}. The correspondence between the electrostatic description of the Lin--Maldacena geometries \cite{Lin:2005nh} and supersymmetric localisation in a given BMN vacuum is already well understood \cite{Asano:2014vba,Asano:2014eca}. Repeating the steps that led to Eq.~\eqref{eq:Cikj} would give the mixing coefficients in this setting, which could then be compared with the analytic continuation of Eq.~\eqref{eq:sphere_mixing_main} to $d=1$.  
For example, this continuation gives $C_{422}=7/3$. It would be interesting to see whether the agreement found at $d=0$ persists, and to test the resulting coefficients with numerical simulations of BFSS similar to those performed here for IKKT.










\acknowledgments

We thank Iosif Bena, Nikolay Bobev, Hynek Paul, Henning Samtleben and Sasha Zhiboedov for helpful discussions and especially  Jo\~{a}o Penedones for initial collaboration on this project. This work was supported by the Swiss National Science Foundation through the project 200020\_197160 and through the National Centre of Competence in Research SwissMAP.

\medskip

\noindent This paper has been entirely conceived and written by humans. While AI was used to speed up calculations, all computations have been checked manually. We acknowledge that AI had the creative idea of the analytic continuation of SYM on $S^d$ discussed in section \ref{sec: matrix model tests}.

\appendix 

\section{Polarized IKKT}
\subsection{The dual supergravity solution}
\label{app: polarized ikkt solution}
In the Einstein frame, the solution reads\footnote{Compared to \cite{Komatsu:2024bop}, we use $\chi_\mathrm{here} = -i\, \chi_\mathrm{there}$ and $(B_2)_\mathrm{here} = -i\, (B_2)_\mathrm{there}$, while $C_2$, $F_3$ and all the other fields are unchanged. }
\begin{equation}
\begin{split}
    ds^2 &= \frac{8}{\mu^{\frac{5}{2}}}\left( \frac{1}{3^3}\frac{ \Delta \dot{V}}{ (-V'') }\right)^{1/4}\left[ \frac{(-V'')}{ \dot{V}} (d\rho^2+dz^2)+3 \rho  d\Omega_6^2 +  \frac{\rho (-V'') \dot{V}}{\Delta} d\Omega_2^2 \right], \\
    e^{\Phi} &=  -\mu^3\frac{3 \dot{V}+\rho V'' }{\rho \sqrt{3 \Delta \dot{V}(-V'')}}, \\
     \chi &= -\frac{1}{\mu^3}\frac{3 \dot{V}(V'+\rho \dot{V}')+\rho V' V''}{3 \dot{V} + \rho V''}, \\
     H_3 &= d B_2, \qquad B_2 = \frac{8i}{3\mu} \left(z - \frac{\rho \dot{V} \dot{V}'}{\Delta} \right) \omega_2, \\
    F_3 &= d C_2 +\chi H_3, \qquad C_2 = i \frac{8}{3\mu^4}\left(V - \rho \frac{\dot{V}}{\Delta} \left(V' \dot{V}'+3 \dot{V}(-V'') \right) \right)\omega_2, \\
    \Delta &\equiv 3 \dot{V}V''+\rho(\dot{V}'^2+V''^2),
\end{split}
\label{eq:sugra_solution}
\end{equation}
where $V$ is a sum over the background potential, plus contributions from the charge densities on the balls, and $\omega_2$ is the volume form on the unit $S^2$. The potential can be expanded asymptotically as
\begin{gather}
    V(\rho,z) = V_\mathrm{bg}(\rho,z) +\frac{1}{2 \pi^2} \frac{z P}{(z^2+\rho^2)^2} + \frac{1}{4 \pi^2} \sum_{k=1}^\infty \frac{U_{2k+1}(\cos \theta)}{r^{2k+3}} q_{2k+1} \ , \label{eq: potential V} \\
     V_\mathrm{bg}(\rho,z) =\frac{\mu^5}{2^7}(z \rho^2 - z^3) - \eta \ \mu^3 z \ , \nonumber
\end{gather}
where $U_{2k+1}$ are Chebyshev polynomials of the second kind, as we show in the next appendix \ref{app: polarized ikkt multipoles}, and $\eta$ is a free parameter that does not affect the physical gauge-invariant observables. Charge quantization fixes
\begin{equation}
    P = \frac{3 \pi^5 \mu^7 \alpha'^4 g_s}{2^7} N \ .
\end{equation}

Below, we give explicit asymptotic expansions of the fields, up to the relative $1/r^6$ order. We use the unique $\mathrm{SO}(3) \times \mathrm{SO}(7)$ invariant rank-$2 k$ scalar $\mathrm{SO}(10)$ harmonics denoted $Y_{2k}$, which are defined in appendix \ref{app:SO(3)xSO(7)_spherical_harmonics}. Also, note that in the $\mu \to 0$ limit, $q_{2k+1} / P \to 0$, and one recovers the IKKT asymptotic background.
\paragraph{Dilaton.}
\begin{equation}
\begin{aligned}
e^\Phi &={} \frac{384\pi^3g_sN\alpha^{\prime 4}}{r^8}\Biggl\{1 + \frac{1}{r^{2}}\,\frac{4\sqrt{210}\,Y^{(2)} q_{3}}{3 P} + \frac{1}{r^{4}}\,\frac{28\sqrt{30}\,Y^{(4)} q_{5}}{P} \\
&\quad + \frac{1}{r^{6}}\Bigl[- \pi^{3} N \alpha'^{4} g_{s} \mu^{2}\Bigl(\frac{48}{5} + \frac{21\sqrt{210}}{5}\,Y^{(2)}\Bigr) + \frac{96\sqrt{77}\,Y^{(6)} q_{7}}{P}\Bigr]+\mathcal O(r^{-8})\Biggr\}.
\label{eq: asymptotics of the pikkt dilaton}
\end{aligned}
\end{equation}
\paragraph{Axion.}
\begin{equation}
\begin{aligned}
\chi &={} \frac{r^8}{384\pi^3g_sN\alpha^{\prime 4}}\Biggl\{1 - \frac{1}{r^{2}}\,\frac{4\sqrt{210}\,Y^{(2)} q_{3}}{3 P} \\
&\quad + \frac{1}{r^{4}}\Bigl[\frac{56 q_{3}^{2}}{9 P^{2}}  + \frac{128\sqrt{210}\,Y^{(2)} q_{3}^{2}}{63 P^{2}}  + \sqrt{30}\,Y^{(4)} \left(- \frac{28 q_{5}}{P} + \frac{400 q_{3}^{2}}{9 P^{2}}\right)\Bigr] \\
&\quad + \frac{1}{r^{6}}\Bigl[- \frac{256 q_{3}^{3}}{27 P^{3}}  + \sqrt{210}\,Y^{(2)} \left(3 \pi^{3} N \alpha'^{4} g_{s} \mu^{2} + \frac{100 q_{3} q_{5}}{7 P^{2}} - \frac{1432 q_{3}^{3}}{63 P^{3}}\right) \\
&\quad  + \sqrt{30}\,Y^{(4)} \left(\frac{1024 q_{3} q_{5}}{9 P^{2}} - \frac{12800 q_{3}^{3}}{81 P^{3}}\right) \\
&\quad + \sqrt{77}\,Y^{(6)} \left(- \frac{96 q_{7}}{P} + \frac{1120 q_{3} q_{5}}{3 P^{2}} - \frac{8000 q_{3}^{3}}{27 P^{3}}\right)\Bigr]+\mathcal O(r^{-8})\Biggr\}.
\end{aligned}
\end{equation}
For the non-linear analysis, it is useful to study the fluctuation of the dualized axion restricted on the sphere
\begin{equation}
    \left( F_9 \right) _{S^9} = 8 r_S^8 \, \omega_9\, \left( 1+ f_9 \right) \ . 
    \label{eq:F9_perturbation}
\end{equation}
We find
\begin{align}
f_9={}&
\frac{1}{r^2}
\frac{5\sqrt{210}\,Y^{(2)}q_3}{3P}
+\frac{1}{r^4}
\frac{42\sqrt{30}\,Y^{(4)}q_5}{P}
\nonumber \\
&+\frac{1}{r^6}
\Biggl[
\frac{168\sqrt{77}\,Y^{(6)}q_7}{P}
-\frac{96P}{5\pi^2\mu^5}
\left(56+17\sqrt{210}\,Y^{(2)}\right)
\Biggr]
+\mathcal O(r^{-8}) \ .
\label{eq:f9_asymptotics}
\end{align}
\paragraph{Einstein-frame metric.}
\begin{equation}
\begin{aligned}
d s_E^2 &={} (d r^2+r^2d\theta^2)\Biggl\{1 + \frac{\pi^{3} N \alpha'^{4} g_{s} \mu^{2}}{r^{6}}\Bigl(\frac{42}{5} + \frac{9\sqrt{210}}{5}\,Y^{(2)}\Bigr)+\mathcal O(r^{-8})\Biggr\} \\
&\quad +r^2\cos^2\theta\,\dd\Omega_2^2\Biggl\{1 - \frac{\pi^{3} N \alpha'^{4} g_{s} \mu^{2}}{r^{6}}\Bigl(\frac{93}{5} + \frac{36\sqrt{210}}{5}\,Y^{(2)}\Bigr)+\mathcal O(r^{-8})\Biggr\} \\
&\quad +r^2\sin^2\theta\,\dd\Omega_6^2\Biggl\{1 + \frac{\pi^{3} N \alpha'^{4} g_{s} \mu^{2}}{r^{6}}\Bigl(\frac{21}{5} + \frac{12\sqrt{210}}{5}\,Y^{(2)}\Bigr)+\mathcal O(r^{-8})\Biggr\}.
\end{aligned}
\end{equation}
It is convenient to write also the dual-frame metric: 
\begin{equation}
\begin{aligned}
\frac{ds_{\mathrm{dual}}^2}{r_S^2}
={}& \left(\frac{dr^2}{r^2}+d\Omega_9^2\right) \Biggl\{ 1+\frac{1}{r^2}\frac{\sqrt{210}\,Y^{(2)}q_3}{3P} +\frac{1}{r^4}
\left(
\frac{7\sqrt{30}\,Y^{(4)}q_5}{P}
-\frac{35\,\bigl(Y^{(2)}\bigr)^2q_3^2}{P^2}
\right)
\\
&+\frac{1}{r^6}
\left(
\frac{24\sqrt{77}\,Y^{(6)}q_7}{P}
-\frac{210\sqrt{7}\,Y^{(2)}Y^{(4)}q_3q_5}{P^2}
+\frac{245\sqrt{210}\,\bigl(Y^{(2)}\bigr)^3q_3^3}{9P^3}
\right)
\Biggr\}
\\
&+\frac{\pi^3N\alpha'^4g_s\mu^2}{r^6}
\Biggl[
\left(6+\frac{3\sqrt{210}}{4}\,Y^{(2)}\right)
\left(\frac{dr^2}{r^2}+d\theta^2\right)
-\left(21+\frac{33\sqrt{210}}{4}\,Y^{(2)}\right)
\cos^2\theta\,d\Omega_2^2
\\
&\qquad
+\left(\frac95+\frac{27\sqrt{210}}{20}\,Y^{(2)}\right)
\sin^2\theta\,d\Omega_6^2
\Biggr]
+\mathcal O(r^{-8}) \ .
\end{aligned}
\end{equation}
We then have 
\begin{align}
    h^{k}_{\ k} &= \frac{3\sqrt{210}\,Y^{(2)}q_3}{P}\frac 1{r^2} + \left( \frac{63\sqrt{30}\, Y^{(4)} q_5}{P} - \frac{315\,\bigl(Y^{(2)}\bigr)^2q_3^2}{P^2} \right) \frac 1 {r^4} \nonumber \\
    & + \left(\frac{216\sqrt{77}\,Y^{(6)} q_7}{P} - \frac{1890\sqrt{7}\,Y^{(2)}Y^{(4)}q_3q_5}{P^2} + \frac{245\sqrt{210}\, \bigl(Y^{(2)}\bigr)^3q_3^3}{P^3} \right) \frac 1{r^6} \nonumber \\
    & -\left( \frac{126}{5}  + \frac{153\sqrt{210}}{20}\,Y^{(2)}\right) \frac{\pi^3N\alpha'^4 g_s\mu^2 }{r^6} + \mathcal O\left(r^{-8} \right) \ . 
    \label{eq:trace_dual_frame_asymptotics}
\end{align}

\paragraph{NSNS two-form.} With $\omega_2$ the volume form of the unit $S^2$,
\begin{equation}
\begin{aligned}
B_2 &={} \frac{192\, i\, \pi^3g_sN\alpha^{\prime4}\mu}{r^5}\,\cos^3\theta\;\omega_2\,\Biggl\{1 + \frac{1}{r^{2}}\,\frac{2 q_{3}}{3 P}\left(20\cos^2\theta-7\right) \\
&\quad + \frac{1}{r^{4}}\,\frac{8 q_{5}}{3 P}\left(42\cos^4\theta-33\cos^2\theta+5\right) + \frac{1}{r^{6}}\Bigl[- \frac{15\, \pi^{3} N \alpha'^{4} g_{s} \mu^{2}}{2}\left(12\cos^2\theta-1\right) \\
&\quad + \frac{6 q_{7}}{P}\left(128\cos^6\theta-160\cos^4\theta+56\cos^2\theta-5\right)\Bigr]+\mathcal O(r^{-8})\Biggr\}.
\end{aligned}
\end{equation}
\paragraph{RR two-form.}
\begin{equation}
C_2=-\frac{i\mu r^3}{3}\,\cos^3\theta\;\omega_2
 \left\{1-\frac{3\,\pi^3N\alpha'^4g_s\mu^2}{2\,r^6}
                 \left(1+60\cos^2\theta\right)+\mathcal O(r^{-8})\right\}. \label{eq: C_2 asymptotically}
\end{equation}

\vspace{1cm} 

\paragraph{Perturbative analysis in $q_{\ell+1}$ up to quadratic order.}

Let us first prove Eq. \eqref{eq:hat_q}. We start from 
\begin{equation}
    V(r, \theta) = V_{\mathrm{bg}}(r, \theta) + \frac{1}{4\pi^2} \sum_{k=0}^{\infty} \frac{U_{2k+1}(\cos\theta)}{r^{2k+3}} q_{2k+1} \ ,
\end{equation}
where $q_1 = P$. Let us study the numerator of the dilaton expression in Eq. \eqref{eq:sugra_solution}. We have 
\begin{equation}
    3\dot V + \rho V'' = - \rho^3 \left( \frac 1\rho \partial_\rho \right)^2 V \ ,  
\end{equation}
where we used that $V$ satisfies the Laplace equation in four dimensions. Notice how $\left( \frac 1 \rho \partial_\rho\right)^2 V_{\mathrm{bg}} = 0 $. To extract the vev coefficient $B_\ell$, it is enough to determine the coefficient of $\cos^\ell\theta$ at order $r^{-\ell}$ in the asymptotic expansion of $\varphi$. The key observation is that, at this order, corrections to the background value of the denominator in Eq.~\eqref{eq:sugra_solution} contribute only to lower powers of $\cos\theta$. We can therefore evaluate the denominator directly on $V_{\mathrm{bg}}$. The asymptotic expansion of the dilaton contains
\begin{equation}
   e^{\Phi} \,  \supset  \, \frac {q_{2k+1}}{4\pi^2}\frac{\mu^3}{\rho\sqrt{3 \Delta(V_{\mathrm{bg}})\dot V_{\mathrm{bg}}(-V''_{\mathrm{bg}})}} \rho^3 \left( \frac 1 \rho \partial_\rho\right)^2 \frac{2^{2k+1}\cos^{2k+1}\theta}{(\rho^2+z^2)^{k+3/2}}  \ , 
\end{equation}
where we used that the highest power in $U_{2k+1}(\cos\theta)$ is $2^{2k+1}\cos^{2k+1}\theta$. This gives 
\begin{equation}
    e^\Phi \supset
    \frac{2^{2k+14}(k+1)(2k+3)}{3\pi^2\mu^7}
    \frac{q_{2k+1}}{r^{2k+8}}\cos^{2k}\theta \ .
\end{equation}
One can extract then 
\begin{equation}
    B_\ell =
    \frac{2^{\ell/2}(\ell+2)(\ell+3)}{6}
    \sqrt{\frac{(\ell+1)(\ell+4)(\ell+5)(\ell+6)}{120}}
    \frac{q_{\ell+1}}{P} \ ,
    \label{eq:B_ell_appendix}
\end{equation}
where we normalized spherical harmonics as presented in appendix \ref{app:SO(3)xSO(7)_spherical_harmonics}.

One can also verify that the Einstein frame trace $\bar g^{ij}_E \, h_{E\  ij}$ does not contain terms proportional to $\cos^\ell \theta \, r^{-\ell}$. Therefore, to obtain the relevant coefficients of the dual-frame trace, it is enough to expand the Weyl factor $e^{\bar \Phi/4}(1+\varphi)^{1/4}$. The relevant term is  
\begin{equation}
    h^{k}_{\ k} \, \supset \, \frac 9 4 \hat q_{\ell+1}\,  r^{-\ell} Y^{(\ell)} - \frac{27}{32} r^{-\ell}\sum_{i +  j = \ell} \hat q_{i+1}\, \hat q_{j+1}\,  \, Y^{(i)} Y^{(j)} \ ,  
\end{equation}
where the rescaled multipole moments $\hat q_{\ell+1}$, defined in Eq.~\eqref{eq:hat_q}, are the natural expansion parameters. As discussed in Sec.~\ref{holographic_vevs}, they coincide with the corresponding asymptotic coefficients $B_\ell$ at linear order. 
Up to quadratic order in the multipoles, we obtain the following asymptotic behavior 
\begin{equation}
    K_\ell \, \supset\,  r^{-\ell}\left( \frac 9 4 \hat q_{\ell+1} - \frac{27}{32} \sum_{i+j= \ell} \bar{\mathcal G}_{\ell ij} \, \hat q_{i+1} \hat q_{j+1} \right) \ , \qquad \bar{\mathcal G}_{\ell ij} = \frac{\int d\Omega_9\, Y^{(\ell)}Y^{(i)}Y^{(j)}}{\int d\Omega_9\,Y^{(\ell)}Y^{(\ell)} } \ . 
\end{equation}
Interestingly, also $f_9$ does not receive quadratic contributions from the multipoles. Writing 
\begin{equation}
    f_9 = \sum_{\ell \geq 0} f_\ell\,  Y^{(\ell)} \ ,
    \label{eq:harmonic_expansion_f_ell}
\end{equation}
one gets
\begin{equation}
    f_\ell \, \supset \,  r^{-\ell}\,  \frac{\ell+ 8}{8}  \hat q_{\ell+1} \ . 
\end{equation}

\subsection{Electrostatic multipoles and supersymmetric localization}
\label{app: polarized ikkt multipoles}
In this appendix, we derive the relation between gravity multipoles $q_{2k+1}$ and protected observables computable by localization $\langle \mathrm{Tr} \phi^{2k}\rangle$.

\paragraph{Multipoles in gravity:}
In gravity, the potential $V$ is written as
\begin{equation}
    V(\rho,z) = V_\mathrm{bg} (\rho,z) + V_\mathrm{charge}(\rho,z) \ ,
\end{equation}
where
\begin{equation}
    V_\mathrm{bg}(\rho,z) = \frac{\mu^5}{2^7} (z \rho^2 - z^3)
\end{equation}
is a chosen harmonic background potential, needed for producing the 3-form flux responsible for the Myers term, and $V_\mathrm{charge}$ is the potential caused by the charge distribution on the disks. 
Recalling that $V$ solves a Laplace problem in $\mathbb R^4$, the relation between charge density and its induced potential at position $\vec y \in \mathbb R^4 $ takes the form
\begin{equation}
    V_\mathrm{charge}(\vec y) =  \frac{1}{4 \pi^2} \int d^4 \vec y' \frac{\sigma(\vec y')}{|\vec y - \vec y'|^2} \ .
\end{equation}
We now want to do two things: First, we obtain a large $|\vec y| = r$ expansion in multipoles, and second, we make use of the fact that our charge density $\sigma$ has cylindrical symmetry, meaning that it only depends on $y_4 = z$ and $\sum_{i=1}^3|y_i|^2 = \rho^2$. For the first part, we use that the large $y$ expansion can be organized using the relation
\begin{equation}
    \frac{1}{|\vec y - \vec y'|^2} = \sum_{n=0}^\infty \frac{r'^n}{r^{n+2}} U_n (\cos \gamma) \ ,
\end{equation}
where $\gamma$ is the angle between the 4d vectors $\vec y$ and $\vec y'$, $r = |\vec y| = \sqrt{\rho^2 + z^2}$, whereas $U_n$ is a Chebyshev polynomial of the second kind. We thus obtain
\begin{equation}
    V_\mathrm{charge}(\vec y) = \frac{1}{4 \pi^2} \sum_{n=0}^\infty \frac{1}{r^{n+2}} \int d^4 \vec y' r'^n U_n(\cos \gamma) \sigma(\vec y') \ . \label{eq: expansion not yet SO(3) symmetric}
\end{equation}
Now we turn to the second part, making use of cylindrical symmetry. We parameterize $\vec y = (z, \rho \hat n) = (r \cos \theta,r \sin \theta \vec n)$ where $\vec n$ is a unit vector in $\mathbb R^3$ living on $S^2$. Then, it is straightforward to see that
\begin{equation}
    \cos \gamma = \frac{\vec y \cdot \vec y'}{r r'} = \cos \theta \cos \theta' + \sin \theta \sin \theta' \hat n \cdot \hat n' \ .
\end{equation}
We now reduce expression \eqref{eq: expansion not yet SO(3) symmetric} using $\int d^4 \vec y' = \int d z' \int d \rho' \rho'^2 \int d \hat n '$. Because of cylindrical symmetry, the only quantity depending on $\hat n'$ is $U_n(\cos \gamma)$. The integral can be performed exactly,
\begin{equation}
    \int_{S_2} d \hat n' U_n (\cos \theta \cos \theta' + \sin \theta \sin \theta' \hat n \cdot \hat n') = \frac{4 \pi}{n+1} U_n(\cos \theta) U_n(\cos \theta') \ .
\end{equation}
Moreover, note that the density corresponding to the charge configuration of figure \ref{eq: saddle-geometry map} takes the form
\begin{equation}
    \sigma(\rho,z) = \sum_s (\delta(z-z_s) - \delta(z+z_s)) \sigma_s(\rho) \ ,
\end{equation}
where the second term takes into account the image disk, needed for the ground plane condition $V(\rho,0) = 0$. Altogether, one thus obtains
\begin{equation}
\begin{aligned}
    V_\mathrm{charge}(\vec y) ={}& \frac{1}{\pi} \sum_{n=0}^\infty \frac{U_n(\cos \theta)}{r^{n+2}} \frac{1}{n+1} \\
    &\times \sum_s \left(\int_0^{\rho_s} d \rho' \rho'^2 (\rho'^2 + z_s'^2)^{n/2} \sigma(\rho') U_n\left(\frac{z_s}{\sqrt{\rho'^2 + z_s'^2}}\right) - (z_s \to - z_s)\right) \ .
\end{aligned}
\end{equation}
Using
\begin{equation}
    U_n(x) - U_n(-x) = (1 - (-1)^n) U_n(x) \ ,
\end{equation}
the image charge kills all even terms in the sum, leaving only $n = 2k +1$ terms. Moreover, we can use the identity
\begin{equation}
    \rho'(\rho'^2 + z_s'^2)^{(2k+1)/2} U_{2k+1} \left( \frac{z_s}{\sqrt{z_s^2 + \rho'^2}} \right) = \mathrm{Im}(z_s + i \rho')^{2k+2}
\end{equation}
to reduce everything to
\begin{align}
\begin{split}
    V_\mathrm{charge}(\rho, z) & = \frac{1}{\pi} \sum_{k=0}^\infty \frac{U_{2k+1}(\cos \theta)}{r^{2k+3}} \frac{1}{k+1} \sum_s \int_0^{\rho_s} d \rho' \rho' \mathrm{Im}(z_s + i \rho')^{2k+2} \sigma(\rho') \\ & \equiv \frac{1}{4 \pi^2} \sum_{k=0}^\infty \frac{U_{2k+1}(\cos \theta)}{r^{2k+3}} q_{2k+1} \ , \label{eq: multipole expansion of V}
\end{split}
\end{align}
where the second line is the definition of multipoles in \cite{Komatsu:2024bop}. We thus identify
\begin{equation}
    q_{2k+1} = \frac{4 \pi}{k+1}\sum_s \int_0^{\rho_s} d \rho' \rho' \mathrm{Im}(z_s + i \rho')^{2k+2} \sigma(\rho') \ . 
\end{equation}
On the other hand, as discussed in \cite{Komatsu:2024ydh}, it is useful to introduce $f_s'(\rho) = - 2 \pi \rho \sigma_s(\rho)$. Recalling that $\sigma_s$ measures the charge density on a spherical $S^2$ slice of the 3d ball, the interpretation of $f$ is that it instead measures the charge density on a planar slice \cite{Komatsu:2024ydh}. Integration by parts then yields 
\begin{equation}
    q_{2k+1} = 4 \sum_s \int_0^{\rho_s} d \rho  \ \mathrm{Re} (z_s + i \rho)^{2k+1} f_s(\rho) \ .
\end{equation}

\paragraph{Localization expectation values}
Using the supersymmetric localization method of \cite{Komatsu:2024ydh} and restricting to single-trace monomial operators, the eigenvalue density can be used as 
\begin{align}
\begin{split}
\langle \mathrm{Tr} \phi^{2k} \rangle_\mathcal{R} = \mu^{2k} \sum_s \int d x \rho_s(x) \sum_{j = -{(N_s-1)/2}}^{(N_s-1)/2} \left(\frac{3}{8} j - i x\right)^{2k} \ .
\end{split}
\end{align}
In the fixed $\xi$ regime of classical supergravity, one needs to take $N_s \gg 1$. In this limit, the sum can be replaced by an integral, and the integral can be computed, yielding\footnote{One can show that this applies also to the fixed $N_s$ large $\lambda$ limit.}
\begin{equation}
    \langle \mathrm{Tr} \phi^{2k} \rangle_\mathcal{R} \to \frac{16\mu^{2k}}{3 (2k+1)} \sum_s \int dx\mathrm{Re} \left( \frac{3N_s}{16} + i x \right)^{2k+1}  \rho_s(x) \ . 
\end{equation}

\subsection{Scaling similarity}
\label{app: scaling similar pikkt}

Supersymmetric localization \cite{Komatsu:2024ydh} in the large multiplicity limit $n_s \gg 1$ implies that the generating functional
\begin{equation}
    e^{-W[\mu, J]} \equiv \int [dX_I]\, e^{- (S_\mathrm{pIKKT} + J\, \mathrm{Tr} (\phi^{2k}))}
\end{equation}
is obtained from a saddle-point equation. Namely, $W = \mathrm{min}_b \left(S_\mathrm{eff}[b]\right)$, where one minimizes the effective action of a density $b(u)$
\begin{align}
\begin{split}
    S_\mathrm{eff} [b] = & - \frac{9 \mu^4}{2^{15} g_\mathrm{YM}^2}\, n_s N_s^3 + \frac{3 \mu^4}{2^7 g_\mathrm{YM}^2}\, n_s N_s^3 \int du \ u^2 b(u) \\
    & - \frac{n_s^2}{3 \cdot 64 N_s^2} \int d u\, d v\, \frac{b(u) b(v)}{(u-v)^2}
      - \frac{n_s^2}{3 N_s^2} \int d u\, d v\ b(u) b(v)\, \frac{9-64(u-v)^2}{\left(9+64(u-v)^2\right)^2}  \\
    & + J \mu^{2k}\, n_s N_s^{2k+1} \int du \int_{-1/2}^{1/2}dx\ b(u) \left(\frac{3}{8}x-iu \right)^{2k} \ ,
\end{split}
\end{align}
subject to the constraint $\int du\, b(u) = 1$, and to the boundary condition $b(u_\mathrm{max}) = 0$, which fixes its range. Here, we have approximated the localization kernel, an approximation that is verified, within a limit discussed below, a posteriori. One can factor out an overall $\frac{\mu^4}{g_\mathrm{YM}^2} n_s N_s^3$, leaving only $\xi = \frac{n_s\, g_\mathrm{YM}^2}{\mu^4 N_s^5}$ and $J g_\mathrm{YM}^2\, \mu^{2k-4} N_s^{2k-2}$ as parameters of the minimization problem, so that
\begin{equation}
    W[\mu,J] = \frac{\mu^4}{g_\mathrm{YM}^2}\, n_s N_s^3 \ \mathcal H \left(\xi,\ J g_\mathrm{YM}^2\, \mu^{2k-4} N_s^{2k-2}\right) \ ,
\end{equation}
where $\mathcal H$ is a function fixed by solving the saddle-point equation. This explains in particular why $\xi$ is the natural parameter of the localization result in the original theory $(J=0)$, since it is the only parameter that enters the saddle-point problem non-trivially. One can then consistently check that on this on-shell solution, the approximated kernel becomes equal to the exact kernel in the limit $u_\mathrm{max} \gg 1/N_s$. Since $u_\mathrm{max}$ is fully determined by $\xi\sim \mathcal O(1)$, this gives $N_s \gg 1$ \cite{Komatsu:2024ydh}. Moreover, one needs to make sure that the integrals can be treated by a continuous density. Entropy terms should be negligible. This requires $n_s \gg N_s^2 \log N_s$ at fixed $\xi$. Rewriting both conditions in terms of $N, \lambda,\xi$, this gives
\begin{equation}
    N \gg \lambda^{1/2} \log \lambda \gg 1 \,, \qquad (\xi  \ \ \text{fixed}) \ .
\end{equation}

At non-zero $J$, one can use $N = N_s n_s$ and \eqref{eq: xi definition}, namely $N_s^6 = \frac{N g_\mathrm{YM}^2}{\mu^4\, \xi}$, to rewrite $W$ as\footnote{The function $\mathcal F$ is simply related to $\mathcal H$ via $\mathcal F(\xi, j) = \xi^{-1/3}\; \mathcal H \left(\xi,\ \xi^{-\frac{k-1}{3}}\, j\right)$}
\begin{equation}
    W[\mu, J] = \frac{N^{4/3} \mu^{8/3}}{g_\mathrm{YM}^{4/3}}\ \mathcal F \left(\xi,\ N^{\frac{k-1}{3}}\, g_\mathrm{YM}^{\frac{2k+4}{3}}\, \mu^{\frac{2k-8}{3}} J\right) \ .
\end{equation}
At fixed $N$, $g_\mathrm{YM}$ and $\xi$, this satisfies $W[\gamma^{-1} \mu, \gamma^{-\bar \theta + \Delta} J] = \gamma^{-\bar \theta}\, W[\mu, J]$, in agreement with \eqref{eq: scaling similarity in pikkt}, with
\begin{equation}
    \bar \theta = \frac{8}{3} \,, \qquad \Delta = \frac{2k}{3} \ .
\end{equation}
Differentiating with respect to $J$ at $J = 0$, the one-point functions take the form
\begin{equation}
    \langle \mathrm{Tr}\, \phi^{2k} \rangle = N^{1 + \frac{k}{3}}\, g_\mathrm{YM}^{\frac{2k}{3}}\, \mu^{\frac{2k}{3}}\, f_k(\xi) \ ,
\end{equation}
for some function $f_k$ of $\xi$ only.

\section{Spherical Harmonics}
\label{spherical-harmonics}

\subsection{General properties}

A function on $S^{D-1}$ can be expanded into irreducible representations of $\mathrm{SO}(D)$. In this appendix we briefly summarize the definitions and the properties of spherical harmonics used for the perturbative analysis on the D-instanton background. We focus on the $D = 10$ case. 

Take a scalar function $\phi(r, x^i)$, where $x^i$ are embedding coordinates of the sphere, such that $\sum_i(x^i)^2 = r_S^2$. We can expand it as 
\begin{equation}
    \phi(r, x^i) = \sum_{\ell \geq 0} \phi_\ell(r) \, Y^{(\ell)}(x^i) \ . 
\end{equation}
The function $Y^{(\ell)}$ is called a scalar harmonic. Its explicit form is given by 
\begin{equation}
    Y^{(\ell)}(x^i) = S_{i_1\dots i_\ell} \, x^{i_1}\dots x^{i_\ell} \ , 
\end{equation}
where $S_{i_1\dots i_\ell}$ is a symmetric traceless tensor. Scalar harmonics of given $\ell$ transform in an irreducible representation of $\mathrm{SO}(10)$, corresponding to the Young tableau in Fig. \ref{young:symmetric_traceless}. Spherical harmonics are eigenfunctions of the Laplacian on the sphere: 
\begin{equation}
    \bar \nabla_i \bar \nabla^i Y^{(\ell)} = \frac{-\ell (\ell + 8)}{r_S^2} \, Y^{(\ell)} \ . 
\end{equation}
A vector $A_i$ can be written as a sum of a divergenceless part and the gradient of a scalar 
\begin{equation}
    A_i(r, x^i) = \sum_{\ell\geq 1} a(r) Y^{(\ell)}_i(x^i) +\sum_{\ell\geq1}\bar a(r) \bar \nabla_i Y^{(\ell)}(x^i) \ ,  
\end{equation}
where $\bar \nabla^i Y_i^{(\ell)} = 0$. $Y_i^{(\ell)}$ is called a vector harmonic. Its explicit form is given by 
\begin{equation}
    Y^{(\ell)}_i = S_{i, i_1\dots i_\ell} \, x^{i_1}\dots x^{i_\ell} \ . 
\end{equation}
The coefficients $S_{i, i_1\dots i_\ell}$ need to be antisymmetric under the exchange of $i$  and $i_1$ to ensure that the vector is tangent to the sphere, and totally symmetric and traceless with respect to $i_1 \dots i_\ell$. For these reasons, the corresponding $\mathrm{SO}(10)$ representation is given by the Young tableau in Fig. \ref{young:vector}. We need $\ell \geq 1$ to satisfy these conditions. The eigenvalue of the Laplacian is 
\begin{equation}
    \bar \nabla_k \bar \nabla^k Y^{(\ell)}_i = \frac{-\ell(\ell+8)+1}{r_S^2} Y_i^{(\ell)} \ . 
\end{equation}
If $A_i$ is a gauge field, imposing the gauge condition $\bar \nabla^i A_i = 0$ sets $\bar a(r) = 0$.

A symmetric traceless tensor on $S^9$ can be written as 
\begin{align}
    h_{ij}^{\mathrm{ST}}(r, x^i)   =& \sum_{\ell \geq 2} b(r)Y_{ij}^{(\ell)}(x^i) + \sum_{\ell \geq 2} \bar b(r)  \left( \bar \nabla_iY_{j}^{(\ell)}(x^i)  + \bar \nabla _j Y_i^{(\ell)}(x^i)\right) \nonumber \\
    & + \sum_{\ell \geq 2} \bar{\bar b}(r) \left( \bar \nabla_i \bar \nabla_j - \frac 1 9 \bar g_{ij} \bar \nabla^k \bar \nabla_k\right)Y^{(\ell)}(x^i) \ . 
\end{align}
$Y_{ij}^{(\ell)}$ are tensor harmonics which satisfy the transverse condition  $\bar \nabla^i Y_{ij}^{(\ell)}(x^i) = 0$. Their explicit expression is
\begin{equation}
    Y_{ij}^{(\ell)}(x^i) = S_{ij, i_1\dots i_\ell} \, x^{i_1} \dots x^{i_\ell} \ , 
\end{equation}
where the coefficients $S_{ij, i_1\dots i_\ell}$ are antisymmetric under the exchanges $i \leftrightarrow i_1$ and $j \leftrightarrow i_2$ to make the tensor indices tangent to the sphere, and fully symmetric and traceless with respect to $i_1 \dots i_\ell$. These conditions can be satisfied when $\ell \geq 2$. The corresponding $\mathrm{SO}(10)$ representation can be represented through the Young tableau in Fig. \ref{young:tensor}. The eigenvalue of the Laplacian is 
\begin{equation}
    \bar \nabla_k\bar \nabla^k \, Y_{ij}^{(\ell)} = \frac{-\ell(\ell+8) + 2}{r_S^2} Y_{ij}^{(\ell)} \ . 
\end{equation}
If we impose the transverse gauge $\bar \nabla^i h_{ij}^{\mathrm{ST}} = 0$, $\bar b(r) = 0$ and $\bar{\bar b}(r) = 0$.

A $p$-form can be written as 
\begin{equation}
    A_{i_1\dots i_p}(x^i) = \sum_{\ell \geq 1} \alpha(r) Y_{[i_1\dots i_p]}^{(\ell)}(x^i) + \sum_{\ell \geq 1} \bar \alpha(r) \bar \nabla_{[i_1}Y^{(\ell)}_{[i_2\dots i_p]]} \ , 
\end{equation}
where $Y^{(\ell)}_{[i_1\dots i_p]}$ are $p$-form harmonics that satisfy $\bar \nabla^{i_1}Y_{[i_1\dotsi i_p]}^{(\ell)} = 0$. Their explicit form is 
\begin{equation}
    Y^{(\ell)}_{[i_1\dots i_p]} (x^i) = S_{i_1\dots i_p , j_1\dots j_\ell} \, x^{j_1}\dots x^{j_\ell} \ . 
\end{equation}
The coefficients $S_{i_1\dots i_p , j_1\dots j_\ell}$ are antisymmetric under the exchange of $i_1$ with any of the indices $j_1 \dots j_\ell$, and totally symmetric and traceless with respect to $j_1 \dots j_\ell$. The eigenvalue of the Laplacian is 
\begin{equation}
    \bar \nabla_k \bar \nabla^k Y^{(\ell)}_{[i_1\dots i_p]} = \frac{-\ell(\ell+8) + p}{r_S^2} \, Y_{[i_1\dots i_p]}^{(\ell)} \ . 
\end{equation}
The gauge condition $\bar \nabla^{i_1}A_{i_1\dots i_p} = 0$ sets $\bar \alpha(r) = 0$.

\subsection{\texorpdfstring{$\mathrm{SO}(3)\times \mathrm{SO}(7)$}{SO(3)\texttimes SO(7)} invariant spherical harmonics}
\label{app:SO(3)xSO(7)_spherical_harmonics}

For the pIKKT analysis, we are interested in scalar spherical harmonics on $S^9$ invariant under $\mathrm{SO}(3)\times\mathrm{SO}(7)$. It is therefore convenient to decompose the embedding space as $\mathbb R^{10}=\mathbb R^3\oplus\mathbb R^7$ and parametrize the embedding coordinates as
\begin{equation}
    x^a = r_S\cos\theta\,n^a \ , \qquad
    x^\alpha = r_S\sin\theta\,m^\alpha \ ,
\end{equation}
where $n^a$ and $m^\alpha$ are unit vectors on $S^2$ and $S^6$, respectively, and $0\leq\theta\leq\pi/2$. The metric on the nine-sphere reads
\begin{equation}
    ds^2_{S^9} = r_S^2\left(
    d\theta^2 + \cos^2\theta\,d\Omega_2^2
    + \sin^2\theta\,d\Omega_6^2
    \right) \ .
\end{equation}
In what follows, we will set $r_S=1$. An invariant scalar harmonic can only depend on $\theta$. Moreover, since the only independent invariants constructed from the embedding coordinates are $x^a x^a$ and $x^\alpha x^\alpha$, invariant scalar harmonics exist only for even $\ell$.

The eigenvalue equation for the spherical Laplacian reduces to
\begin{equation}
    \frac{1}{\sin^6\theta\cos^2\theta}
    \frac{d}{d\theta}\left(
    \sin^6\theta\cos^2\theta
    \frac{dY^{(\ell)}}{d\theta}
    \right)
    = -\ell(\ell+8)Y^{(\ell)} \ .
\end{equation}
Upon setting $x=\cos 2\theta$, we obtain
\begin{equation}
    (1-x^2)\frac{d^2Y^{(\ell)}}{dx^2}
    -(2+5x)\frac{dY^{(\ell)}}{dx}
    +\frac{\ell(\ell+8)}{4}Y^{(\ell)} = 0 \ .
\end{equation}
This is the Jacobi differential equation, whose regular solutions are given, up to an overall normalization, by the Jacobi polynomials
\begin{equation}
    Y^{(2m)}(\theta) \, \propto \,  
    P_m^{(5/2,1/2)}(\cos 2\theta) \ ,
    \qquad m=0,1,2,\dots \ .
\end{equation}
There is therefore a unique invariant scalar harmonic for each even $\ell$, up to normalization.

It will be useful to write the explicit expression of the Jacobi polynomials \cite{Gradshteyn:2007}
\begin{equation}
    P_m^{(\alpha, \beta)}(x) = \frac 1{2^m} \sum_{n=0}^m \binom{m+\alpha}{n}\binom{m+\beta}{m-n}(x-1)^{m-n}(x+1)^{n} \ . 
\end{equation}
From this, it is immediate to see that the coefficient multiplying the highest power of $\cos\theta$, namely $\cos^{2m}\theta$, is 
\begin{equation}
    \sum_{n=0}^{m} \binom{m+\alpha}{n}\binom{m+\beta}{m-n}=  \frac{(2m+\alpha + \beta)!}{m!\, (m+\alpha + \beta)!}  \ . 
\end{equation}

\paragraph{Normalization.}
We write the scalar spherical harmonics as
\begin{equation}
    Y^{(\ell)}(\Omega)
    = S_{I_1\dots I_\ell}\,
    \hat x^{I_1}\dots\hat x^{I_\ell} \ ,
    \qquad \hat x^I \equiv \frac{x^I}{r_S} \ ,
\end{equation}
where $S_{I_1\dots I_\ell}$ is a symmetric traceless tensor, normalized such that
\begin{equation}
    S_{I_1\dots I_\ell}S^{I_1\dots I_\ell}=1 \ .
\end{equation}
This gives 
\begin{equation}
    z_\ell \equiv \int_{S^9} d\Omega_9\,
    \left(Y^{(\ell)}\right)^2
    = \frac{\pi^5\,\ell!}{2^{\ell-1}(\ell+4)!} \ .
    \label{eq:scalar_harmonic_normalization}
\end{equation}
In general, if we integrate over $S^9$ a function of $\theta$, say $f(\theta)$, we have
\begin{equation}
    \int d\Omega_9 \ f(\theta)= \mathrm{Vol}\left(S^2\right) \mathrm{Vol}\left( S^6\right) \int_0^{\pi/2} d\theta\sin^6\theta \cos^2\theta \, f(\theta) \ ,
\end{equation}
where 
\begin{equation}
    \mathrm{Vol}\left(S^2\right) = 4\pi \ , \qquad \mathrm{Vol}\left( S^6\right) = \frac{16\pi^3}{15} \ .  
\end{equation}

Using the orthogonality relation for Jacobi polynomials \cite{Gradshteyn:2007} (set $x = \cos(2\theta)$), 
\begin{align}
    &\int_{-1}^{1}dx\,(1-x)^\alpha(1+x)^\beta
    P_m^{(\alpha,\beta)}(x)P_n^{(\alpha,\beta)}(x)
    \nonumber \\
    &\qquad =
    \frac{2^{\alpha+\beta+1}}{2m+\alpha+\beta+1}
    \frac{\Gamma(m+\alpha+1)\Gamma(m+\beta+1)}
    {m!\,\Gamma(m+\alpha+\beta+1)}
    \,\delta_{mn} \ ,
\end{align}

we obtain
\begin{equation}
    Y^{(2m)}(\theta)
    =
    m!\sqrt{
    \frac{\Gamma(m+4)\,\Gamma(7/2)}
    {(2m+1)\,\Gamma(2m+4)\,\Gamma(m+7/2)}
    }\,P_{m}^{(5/2, 1/2)}(\cos 2\theta) \ ,
    \label{eq:normalized_invariant_harmonics}
\end{equation}
where we have chosen the overall sign such that $Y^{(2m)}(0)>0$.

For example, at $\ell=2$, the most general invariant symmetric
tensor takes the form
\begin{equation}
    S_{IJ} = \mathrm{diag}
    \left(A\,\mathbf{1}_3,B\,\mathbf{1}_7\right) \ .
\end{equation}
Tracelessness and normalization require, respectively, $3A+7B = 0$, and $3A^2 +7B^2 = 1$.  Choosing $A>0$, we find
\begin{equation}
    Y^{(2)}(\theta)
    = S_{IJ}\hat x^I\hat x^J
    = \frac{7\cos^2\theta-3\sin^2\theta}{\sqrt{210}} \ , 
\end{equation}
in agreement with Eq.~\eqref{eq:normalized_invariant_harmonics}.

To conclude, let us compute 
\begin{equation}
    \bar{\mathcal G}_{\ell ij} \equiv \frac{\int d\Omega_9\, Y^{(\ell)}Y^{(i)}Y^{(j)}}{\int d\Omega_9\,Y^{(\ell)}Y^{(\ell)} } \ , 
    \label{eq:normalized_overlap}
\end{equation}
in the extremal case, $\ell = i + j$. It is enough to compare the highest degree in  $\cos\theta$ (which is $2\ell$) in both $Y^{(\ell)}Y^{(\ell)}$ and $Y^{(\ell)} Y^{(i)}Y^{(j)}$. One has
\begin{equation}
    Y^{(\ell)}Y^{(\ell)} = \frac{\Gamma(\ell/2+4)\Gamma(7/2)}{(\ell+1)\Gamma(\ell+4)\Gamma(\ell/2+7/2)} \left[\frac{(\ell + 3)!}{(\ell/2+3)!}\right]^2\, \cos^{2\ell}\theta + \dots \ , 
\end{equation}
\begin{align}
    &Y^{(\ell)}Y^{(i)}Y^{(j)} = \sqrt{\frac{\Gamma(\ell/2+4)\Gamma(7/2)}{(\ell+1)\Gamma(\ell+4)\Gamma(\ell/2+7/2)} }\sqrt{\frac{\Gamma(i/2+4)\Gamma(7/2)}{(i+1)\Gamma(i+4)\Gamma(i/2+7/2)} } \nonumber \\
    &\times\sqrt{\frac{\Gamma(j/2+4)\Gamma(7/2)}{(j+1)\Gamma(j+4)\Gamma(j/2+7/2)} } \frac{(\ell+3)!}{(\ell/2+3)!} \frac{(i+3)!}{(i/2+3)!} \frac{(j+3)!}{(j/2+3)!} \, \cos^{2\ell} \theta + \dots  \ . 
\end{align}
Taking the ratio and using the duplication formula $\Gamma(x) \Gamma\left( x+ \frac 1 2\right) = 2^{1-2x} \sqrt{\pi} \, \Gamma(2x) $, we get 
\begin{equation}
    \bar{\mathcal G}_{\ell ij}
    =
    \sqrt{
    \frac{120(\ell+1)(\ell+4)(\ell+5)(\ell+6)}
    {(i+1)(i+4)(i+5)(i+6)(j+1)(j+4)(j+5)(j+6)}
    } \ , \qquad \ell=i+j \ .
    \label{eq:extremal_overlap}
\end{equation}
Let us now prove an identity which will be useful later. Recall that
\begin{equation}
    Y^{(\ell)} = S_{I_1\dots I_\ell} \, x^{I_1}\dots x^{I_\ell} \ . 
\end{equation}
We then have
\begin{equation}
    \bar{\mathcal G}_{\ell i j} = \frac{S_{I_1\dots I_\ell}\,  S_{J_1\dots J_i}\, S_{K_{1}\dots K_{j}}  \int d\Omega_9 \, x^{I_1}\dots x^{I_\ell}\, x^{J_1}\dots x^{J_i}\, x^{K_1} \dots x^{K_j} }{S_{I_{1}\dots I_\ell}\, S_{J_{1} \dots J_\ell} \int d\Omega_9 \, x^{I_1}\dots x^{I_\ell}\, x^{J_1}\dots x^{J_\ell}} \ . 
\end{equation}
By $\mathrm{SO(10)}$ invariance, 
\begin{equation}
    \int d\Omega_{9} \, x^{I_1}\dots x^{I_{2\ell}} \, \propto \, \sum_{\mathrm{pairings}} \delta^{I_1I_2} \dots \delta^{I_{2\ell-1}I_{2\ell}} \ , 
\end{equation}
where the proportionality factor depends only on the number of $x$'s inserted in the integral. Since $\ell=i+j$, both integrals contain $2\ell$ factors of $x$, and the proportionality factors cancel in the ratio. Using the normalization $S_{I_1\dots I_\ell}S^{I_1\dots I_\ell}=1$ and the tracelessness of $S_{I_1\dots I_\ell}$, we obtain
\begin{equation}
    \bar{\mathcal G}_{\ell ij}
    = S_{I_1\dots I_\ell} S^{I_1\dots I_i}
    S^{I_{i+1}\dots I_\ell} \ ,
    \qquad \ell=i+j \ .
    \label{eq:crucial_identity}
\end{equation}

\section{Kaluza--Klein reductions}

\subsection{KK reduction of the \texorpdfstring{$10d$}{10d} dual frame action}
\label{KK-Reduction}
In this appendix, we present the details of the linearized analysis of perturbations on the D-instanton background. We start from the metric and axi-dilaton sector. The action in dual-frame reads:
\begin{align}
    S = \frac 1{2\kappa^2} \int d^{10}x  \sqrt{g} \, e^{-\Phi}\left( R + \frac 5 8 \nabla_\mu \Phi \nabla^\mu \Phi   + \frac 1 2e^{2\Phi} \nabla_\mu \chi \nabla^\mu \chi\right) \ . 
    \label{eq:dual_frame_appendix}
\end{align}
We can set $B_2 = C_2 = C_4 = 0$ because at linear level, they do not contribute to the metric and axi-dilaton sector, since their background value is zero. The axion, dilaton, and metric equations of motion are, respectively 
\begin{equation}
\nabla_\mu\!\left(e^{\Phi} \nabla^\mu \chi \right) = 0 ,
\end{equation}
\begin{equation}
-e^{-\Phi} R -\frac 5 8 e^{-\Phi} \nabla_\mu \Phi \nabla^\mu \Phi -\frac 5 4  \nabla_\mu \left( e^{-\Phi} \nabla^\mu \Phi\right) + \frac 1 2e^\Phi \nabla_\mu \chi \nabla^\mu \chi = 0 \ ,  
\end{equation}
\begin{align}
&0 \, = \, 
e^{-\Phi}\left(R_{\mu\nu} - \frac{1}{2} g_{\mu\nu} R \right)
+ \left(g_{\mu\nu} \nabla^2 - \nabla_\mu \nabla_\nu \right) e^{-\Phi} \nonumber \\
&+ \frac{5}{8} e^{-\Phi}
\left(\nabla_\mu \Phi \nabla_\nu \Phi - \frac{1}{2} g_{\mu\nu} (\nabla\Phi)^2 \right) + \frac 1 2 e^{\Phi}
\left(\nabla_\mu \chi \nabla_\nu \chi - \frac{1}{2} g_{\mu\nu} (\nabla\chi)^2 \right) \ .
\end{align}
We now expand around the D-instanton background:
\begin{equation}
g_{\mu\nu}=\bar g_{\mu\nu}+h_{\mu\nu} \ ,\qquad 
\Phi=\Phi_0+\varphi \ ,\qquad 
\chi=\chi_0(1+\eta) \ ,
\end{equation}
with
\begin{equation}
e^{\bar \Phi}=\frac{C}{r^8},\qquad 
\bar \chi=\frac{r^8}{C}=e^{-\bar \Phi},\qquad 
d\bar s^2=\bar g_{\mu\nu}dx^\mu dx^\nu
=C^{1/4}\left(\frac{dr^2}{r^2}+d\Omega_9^2\right) \ , 
\end{equation}
and we expand in spherical harmonics 
\begin{equation*}
    h^r{}_{r} = \sum_{\ell\geq 0} H_\ell(r)\,Y^{(\ell)} \ , \qquad
    h^k{}_{k} = \sum_{\ell\geq 0} K_\ell(r)\,Y^{(\ell)} \ , \qquad
    \varphi = \sum_{\ell\geq 0} \Phi_\ell(r)\,Y^{(\ell)} \ ,
\end{equation*}
\begin{equation}
    \eta = \sum_{\ell\geq 0} N_\ell(r)\,Y^{(\ell)} \ , \qquad
    h_{ri} = \sum_{\ell\geq 1} v_\ell(r)\,Y_i^{(\ell)} \ , \qquad
    h_{ij} - \tfrac{1}{9}\bar g_{ij}h^k{}_{k}
    = \sum_{\ell\geq 2} W_\ell(r)\,Y_{ij}^{(\ell)} \ .
\end{equation}
For the definition of spherical harmonics, see appendix \ref{spherical-harmonics}.

The linearized metric equations of motion are
\begin{align}
&0= \, e^{-\bar \Phi} \left[  -\varphi \left( \bar R_{\mu\nu}-\frac 1 2 \bar g_{\mu\nu} \bar R\right) + \delta R_{\mu\nu} -\frac 1 2 h_{\mu\nu} \bar R-  \frac 1 2 \bar g_{\mu\nu} \delta R \right] \nonumber \\
&+ h_{\mu\nu} \bar g^{\rho\sigma}\bar \nabla_\rho \bar \nabla_\sigma e^{-\bar \Phi} - \bar g_{\mu\nu} h^{\rho\sigma} \bar \nabla_\rho \bar \nabla_\sigma e^{-\bar \Phi} - \bar g_{\mu\nu} \bar g^{ \rho\sigma}\bar \nabla_\rho \bar \nabla_\sigma \left( \varphi e^{-\bar \Phi} \right)  \nonumber \\
&- \bar g_{\mu\nu} \bar g^{\rho\sigma} \delta\Gamma ^{\lambda}_{\ \rho \sigma} \bar \nabla_{\lambda} e^{-\bar \Phi}+\bar \nabla_{\mu} \bar \nabla_\nu \left( \varphi e^{-\bar \Phi} \right) + \delta\Gamma^{\lambda}_{\ \mu \nu} \bar \nabla_\lambda e^{-\bar \Phi} \nonumber \\
&+\frac 5 8 e^{-\bar \Phi}\left[ -\varphi \left( \bar \nabla _\mu \bar \Phi \bar \nabla_\nu \bar\Phi -\frac 1 2 \bar g_{\mu\nu} \bar g^{\rho\sigma} \bar \nabla_\rho \bar \Phi \bar \nabla_\sigma \bar \Phi  \right) - \bar g_{\mu\nu} \bar g^{\rho\sigma} \bar \nabla_\rho \varphi \bar \nabla_\sigma \bar \Phi \right. \nonumber \\ 
&\left. + \bar \nabla_\mu \varphi \bar \nabla_\nu \bar \Phi + \bar \nabla_\mu \bar \Phi \bar \nabla_\nu\varphi -\frac 1 2 h_{\mu\nu} \bar g^{\rho\sigma}\bar \nabla_\rho \bar \Phi \bar \nabla_\sigma \bar \Phi + \frac 1 2 \bar g_{\mu\nu} h^{\rho\sigma} \bar \nabla_\rho \bar \Phi \bar \nabla_{\sigma} \bar \Phi \right]  \nonumber \\
&+\frac 1 2 e^{\bar \Phi} \left[ (\varphi + 2\eta)\left(\bar \nabla_\mu \bar \chi \bar \nabla_\nu \bar \chi - \frac{1}{2} \bar g_{\mu\nu} \bar g^{\rho \sigma} \bar \nabla _\rho \bar \chi \bar \nabla_\sigma \bar \chi \right) - \bar g_{\mu\nu} \bar g^{\rho\sigma}\, \bar \chi \, \bar \nabla_{\rho} \eta \bar \nabla_{\sigma} \bar \chi  \right. \nonumber \\
& \left.+ \bar \chi \, \bar \nabla_\mu \eta \bar \nabla _\nu \bar \chi + \bar \chi \, \bar \nabla _\mu \bar \chi \bar \nabla_\nu \eta - \frac 1 2 h_{\mu\nu} \bar g^{\rho\sigma} \bar \nabla_\rho \bar \chi \bar \nabla_{\sigma} \bar \chi + \frac 1 2  \bar g_{\mu\nu} h^{\rho\sigma} \bar \nabla_\rho \bar  \chi \bar \nabla_\sigma \bar \chi  \right] \ , 
\label{eq:linearized_EE}
\end{align}
where the barred objects are related to the background, and 
\begin{equation}
    \delta \Gamma^{\lambda}_{\ \mu\nu} = \frac 1 2 \bar g^{\lambda \sigma} \left( \bar \nabla_\mu h_{\sigma \nu} + \bar \nabla_\nu h_{\sigma \mu} - \bar \nabla_\sigma h_{\mu\nu}\right) \ ,  
\end{equation} 
\begin{equation}
    \delta R_{\mu\nu} = \frac 1 2 \left( \bar \nabla^{\alpha }\bar \nabla_\mu h_{\alpha \nu} + \bar \nabla^{\alpha }\bar \nabla_\nu h_{\alpha \mu} - \bar \nabla_{\mu} \bar \nabla_\nu h^{\alpha}_{\ \alpha} - \bar \nabla^{\alpha}\bar \nabla_{\alpha} h_{\mu\nu}\right) \ ,    
\end{equation}
\begin{equation}
     \delta R = \bar g^{\mu\nu} \delta R_{\mu\nu} - h^{\mu\nu} \bar R_{\mu\nu} \ . 
\end{equation}

\subsection*{Tensor modes}

We start with tensor modes, studying the symmetric traceless projection of Eq. \eqref{eq:linearized_EE}. We get

\begin{align}
&0 \, = \, 
\frac{r^8}{2C^{5/4}} \left(  2 - 9r\partial_r - r^2\partial_r^2   - C^{1/4}\, \bar \nabla^{k} \bar \nabla_k\right) h_{ij}^{\mathrm{ST}} \nonumber\\
&+  \frac{r^9}{C^{5/4}}  \left(   \bar \nabla _i            \left(8h_{jr} + r\, \bar \nabla_rh_{jr}\right) \right)^{\mathrm{ST}} +   \frac{r^8}{C} \left(     \bar \nabla_i \bar \nabla_j         \left(      \varphi - \frac{7}{18}h^k{}_{k}                  - \frac12 h^r{}_{r}     \right) \right)^{\mathrm{ST}} \, ,
\end{align}
where $\mathrm{ST}$ denotes the symmetric-traceless projection on the $ij$ indices. The equation decomposes as follows:
\begin{equation}
    0 = E_{ij}^{\mathrm {ST}} \, + \, \left( \bar \nabla_{i}V_{j}\right)^{\mathrm{ST}} \, + \, \left( \bar \nabla_i \bar \nabla_j s \right)^{\mathrm{ST}} \ ,  
\end{equation}
where $V_i$ and $s$ are a vector and a scalar on $ S^9$, respectively. As explained in the main text, we adopt the gauge conditions 
\begin{align}
    & \bar \nabla^{i} \left( h_{ij} - \frac 1 9 \bar g_{ij} h^{k}_{\ k} \right) = 0 \ , \qquad \bar \nabla^{i}h_{ri} = 0 \ . 
\end{align}
This allows us to expand in spherical harmonics as follows
\begin{align}
    E_{ij}^{\mathrm{ST}} &= \sum_\ell E_{\ell} \,  Y_{ij}^{(\ell)} \ , \nonumber \\
    \left( \bar \nabla_iV_{j}\right) ^{\mathrm{ST}} &= \sum_\ell V_\ell \, \left( \bar \nabla_i \, Y_j^{(\ell)}\right)^{\mathrm{ST}} \ , \nonumber \\
    \left( \bar \nabla_i \bar \nabla_j s \right)^{\mathrm{ST}} &= \sum_\ell s_\ell \left( \bar \nabla_i \bar \nabla_j \, Y^{(\ell)} \right)^{\mathrm{ST}} \ . 
    \label{eq:decomposition}
\end{align}
Spherical harmonics are all orthogonal to each other under $\mathrm{L}_2( S^{9})$. This means that $E_\ell$, $V_\ell$, and $s_\ell$ in Eq. \eqref{eq:decomposition} need to vanish independently. These three conditions become, respectively 

\begin{equation}
    E_\ell = -\frac{r^8}{2C^{5/4}} \left[r^2 W_\ell'' + 9r W_\ell' - \ell(\ell+8)W_\ell\right] = 0   \ , \qquad \ell \geq 2 \ , 
    \label{eq:con1}
\end{equation}
\begin{equation}
    V_\ell = \frac{r^9}{C^{5/4}}   \left(r v_\ell' + 9v_\ell\right) = 0  \ , \qquad \ell \geq 2 \ , 
    \label{eq:con2}
\end{equation}
\begin{equation}
    s_\ell = \frac{r^8}{C}  \left(\Phi_\ell - \frac{7}{18}K_\ell - \frac 12 H_\ell\right) = 0   \ , \qquad \ell \geq 2 \ .
    \label{eq:con3}
\end{equation}
Eq. \eqref{eq:con1} implies Eq. \eqref{eq:symmetric_traceless_KK}.

\subsection*{Vector modes}

Let us now consider the $ir$ components of Einstein's equations in Eq. \eqref{eq:linearized_EE}. As before, we can split them as the sum of a genuine vector and the sphere covariant derivative of a scalar. This is
\begin{equation}
    -\frac{r^8}{2C} \bar \nabla^{k}\bar \nabla_k h_{ir} -\frac{4r^8}{C^{5/4}} h_{ir} = 0 \ ,
\end{equation}
and
\begin{equation}
    -\frac{4r^8}{9C} \bar \nabla_i \partial_r h^k{}_{k}  +\frac{3r^7}{C} \bar \nabla_i \varphi  +\frac{r^8}{C} \bar \nabla_i \partial_r \varphi   +\frac{4r^7}{C} \bar \nabla_i h^r{}_{r}    +\frac{4r^7}{C} \bar \nabla_i \eta = 0 \ .
    \label{eq:ir_constraint}
\end{equation}
Written in terms of Kaluza--Klein modes
\begin{equation}
(\ell(\ell+8)-9)v_\ell = 0
    \ , \qquad \ell \geq 1 \ ,
\end{equation}
\begin{equation}
    -\frac{4}{9}r K_\ell'  + 3\Phi_\ell + r\Phi_\ell'   + 4H_\ell + 4N_\ell = 0
    \ , \qquad \ell \geq 1 \ .
    \label{eq:con_ir}
\end{equation}

\subsection*{Scalar modes}

To get more equations for the scalar modes, we can use the axion and dilaton equations of motion, the $rr$ component of Einstein's equations, and the sphere trace of Einstein's equations. 
\begin{enumerate}
    \item \emph{Linearized axion equation of motion.} 
    \begin{align}
    0 = \frac{r^2}{C^{1/4}} \partial_r^2 \eta   + \frac{9r}{C^{1/4}} \partial_r \eta  + \bar \nabla^{k} \bar \nabla_k \eta + \frac{8r}{C^{1/4}} \partial_r \varphi   - \frac{4r}{C^{1/4}} \partial_r h^r{}_{r}  + \frac{4r}{C^{1/4}} \partial_r h^k{}_{k} \ .
\end{align}
Written in terms of Kaluza--Klein modes: 
\begin{equation}
    r^2 N_\ell'' + 9r N_\ell' - \ell(\ell+8)N_\ell    + 8r\Phi_\ell' - 4rH_\ell' + 4rK_\ell' = 0     \ , \qquad \ell \geq 0 \ .
    \label{eq:axion_eq_KK}
\end{equation}

    \item \emph{Linearized dilaton equation of motion.}
\begin{align}
0 ={}& \frac{64r^8}{C^{5/4}}\varphi +\frac{8r^9}{C^{5/4}}\partial_r\eta+\frac{64r^8}{C^{5/4}}\eta-\frac{45r^9}{4C^{5/4}}\partial_r\varphi-\frac{5r^{10}}{4C^{5/4}}\partial_r^2\varphi-\frac{5r^8}{4C}\bar \nabla_i\bar \nabla^{i}\varphi \nonumber\\
&+\frac{r^8} {C}\bar \nabla_i \bar \nabla^{i}h^r{}_{r} +\frac{8r^8}{9C}\bar\nabla_i\bar \nabla ^{i}h^k{}_{k} +\frac{r^{10}}{C^{5/4}}\partial_r^2 h^k{}_{k} +\frac{6r^9}{C^{5/4}}\partial_r h^k{}_{k} -\frac{5r^9}{C^{5/4}}\partial_r h^r{}_{r} \nonumber \\
&+\frac{8r^8}{C^{5/4}}h^k{}_{k} -\frac{72r^8}{C^{5/4}}h^r{}_{r} \ .
\end{align}
Written in terms of Kaluza--Klein modes: 
\begin{align}
&0 =
-\frac{5}{4}r^2\Phi_\ell'' -\frac{45}{4}r\Phi_\ell' +\left(64+\frac{5}{4}\ell(\ell+8)\right)\Phi_\ell +8rN_\ell'+64N_\ell
\nonumber\\
&+r^2K_\ell''+6rK_\ell' +\left(8-\frac{8}{9}\ell(\ell+8)\right)K_\ell -5rH_\ell'-\left(72+\ell(\ell+8)\right)H_\ell \ , \qquad \ell\geq 0 \ .
\label{eq:dilaton_eq_KK}
\end{align}
    
    \item  \emph{Linearized Einstein's equations, $rr$ component.}
\begin{align}
0  ={}  & \frac{32r^6}{C}\,\varphi-\frac{r^6}{C^{3/4}}\bar \nabla^{i} \bar \nabla_i\varphi-\frac{5r^7}{C}\partial_r\varphi+\frac{4r^7}{C}\partial_r\eta+\frac{32r^6}{C}\eta \nonumber \\
 &+\frac{4r^6}{9C^{3/4}}\bar \nabla^{i}\bar \nabla_i h^k{}_{k}+\frac{4r^7}{C}\partial_r h^k{}_{k}+\frac{4r^6}{C}h^k{}_{k}-\frac{36r^6}{C}h^r{}_{r} \ .
\end{align}
Written in terms of Kaluza--Klein modes:
\begin{align}
0 ={}& \left(32+\ell(\ell+8)\right)\Phi_\ell -5r\Phi_\ell' +4rN_\ell'+ \nonumber \\  
&32N_\ell +4rK_\ell' +\left(4-\frac{4}{9}\ell(\ell+8)\right)K_\ell -36H_\ell \ , \qquad \ell\geq 0 \ .
\label{eq:rr_metric_eq_KK}
\end{align}

\item \emph{Sphere trace of linearized Einstein's equations.} 

\begin{align}
0 ={}& -\frac{288r^8}{C^{5/4}}\varphi-\frac{108r^9}{C^{5/4}}\partial_r\varphi-\frac{9r^{10}}{C^{5/4}}\partial_r^2\varphi-\frac{8r^8}{C}\bar\nabla_i \bar \nabla^{i}\varphi \nonumber\\
&+\frac{4r^8}{C}\bar \nabla_i\bar \nabla ^{i}h^r{}_{r}+\frac{28r^8}{9C}\bar \nabla_i \bar\nabla^{i}h^k{}_{k}+\frac{4r^{10}}{C^{5/4}}\partial_r^2 h^k{}_{k}+\frac{36r^9}{C^{5/4}}\partial_r h^k{}_{k}-\frac{36r^9}{C^{5/4}}\partial_r h^r{}_{r}\nonumber\\
&+\frac{28r^8}{C^{5/4}}h^k{}_{k}-\frac{252r^8}{C^{5/4}}h^r{}_{r}-\frac{36r^9}{C^{5/4}}\partial_r\eta-\frac{288r^8}{C^{5/4}}\eta \ .
\end{align}
Written in terms of Kaluza--Klein modes:
\begin{align}
&0 = -9r^2\Phi_\ell''-108r\Phi_\ell' +\left(8\ell(\ell+8)-288\right)\Phi_\ell -36rN_\ell'-288N_\ell +4r^2K_\ell''+36rK_\ell'\nonumber\\ 
&+\left(28-\frac{28}{9}\ell(\ell+8)\right)K_\ell-36rH_\ell'-\left(252+4\ell(\ell+8)\right)H_\ell \ , \qquad \ell\geq 0 \ .
\label{eq:ii_metric_eq_KK}
\end{align}
    
\end{enumerate}

For $\ell\geq 2$, we use the constraints \eqref{eq:con3} and \eqref{eq:con_ir} to express $H_\ell$ and $N_\ell$ in terms of $K_\ell$ and $\Phi_\ell$. If we substitute them into the dilaton equation Eq. \eqref{eq:dilaton_eq_KK} and $(rr)$ Einstein equation Eq. \eqref{eq:rr_metric_eq_KK} we obtain, respectively 
\begin{align}
     68r^2 K_\ell'' + 868r K_\ell' + \left(4096 - 4\ell(\ell+8)\right) K_\ell    &- 117r^2 \Phi_\ell'' - 2205r \Phi_\ell'  - \left(9216 + 27\ell(\ell+8)\right) \Phi_\ell = 0 \ , \nonumber \\
    4r^2 K_\ell'' + 100r K_\ell' + \left(512 - 4\ell(\ell+8)\right) K_\ell  &- 9r^2 \Phi_\ell'' - 225r\Phi_\ell'  + \left(9\ell(\ell+8) - 1152\right) \Phi_\ell = 0 \ .
    \label{eq:scalar_equations}
\end{align}
In the second equation, the same differential operator acts both on $\Phi_\ell$ and $K_\ell$. In fact, we can rewrite it as
\begin{equation}
    \left[ r^2 \partial_r^2 + 25 r\partial_r + 128 - \ell(\ell + 8)\right]\, \left( 4K_\ell - 9\Phi_\ell\right) = 0 \ .
    \label{eq:operator_D}
\end{equation}
Let us call this differential operator $\mathcal D_\ell$, such that $\mathcal D_\ell K_\ell = \frac 9 4 \mathcal D_\ell\Phi$. Acting with $\mathcal D_\ell$ on the first equation in Eq. \eqref{eq:scalar_equations} gives us a quartic differential equation for $\Phi_\ell$, that reads 
\begin{equation}
    (r\partial_r +\ell) (r\partial_r-\ell - 8) (r\partial_r -\ell + 8) (r\partial_r + \ell +16)\Phi_\ell = 0 \ .  
\end{equation}
For $\ell\geq 2$ and $\ell\neq 4$, the general solution is
\begin{equation}
    \Phi_\ell(r)  = A_\ell r^{\ell-8} + B_\ell r^{-\ell}    + C_\ell r^{\ell+8} + D_\ell r^{-\ell-16} \ ,
    \label{eq:KK_dilaton_appendix}
\end{equation}
as found in the main text. At $\ell=4$, the first two powers coincide and are replaced by $r^{-4}$ and $r^{-4}\log(r/r_S)$. Substituting $\Phi_\ell$ into Eq.~\eqref{eq:operator_D} gives a second-order equation for $K_\ell$, whose two integration constants are fixed by the remaining equation in \eqref{eq:scalar_equations}. The constraints \eqref{eq:con3} and \eqref{eq:con_ir} then determine $H_\ell$ and $N_\ell$. We get
\begin{equation}
    K_\ell = \frac{9\ell^2+27\ell}{4\ell^2-20\ell+128} A_\ell \, r^{\ell- 8} + \frac 9 4 B_\ell \, r^{-\ell} + \frac 9 4 C_\ell \, r^{\ell+8} + \frac{9\ell^2+117\ell +360}{4\ell^2+84\ell+544}D_\ell \, r^{-\ell-16} \ , 
\end{equation}
\begin{equation}
    H_\ell = \frac{\ell^2-61\ell+256}{4(\ell^2-5\ell+32)}A_\ell \, r^{ \ell-8}+\frac 1 4 B_\ell \, r^{-\ell} + \frac 1 4 C_\ell \,  r^{\ell+8}+\frac{\ell (\ell+77)+808}{4\ell (\ell+21)+544}D_\ell \, r^{-\ell-16} \ , 
\end{equation}
\begin{equation}
    N_\ell = \frac{(\ell-8) (\ell+3) }{\ell(\ell-5) +32}A_\ell \, r^{\ell-8} -B_\ell \, r^{-\ell} -C_\ell \, r^{\ell+8}+\frac{(\ell+5) (\ell+16) }{\ell (\ell+21)+136}D_\ell \, r^{-\ell - 16} \ ,  
\end{equation}
for $\ell \geq 2$, $\ell \neq 4$. If $\ell = 4$, the solutions read 
\begin{align}
\Phi_4 &= A_4 r^{-4}\log\frac{r}{r_S} + B_4 r^{-4}  + C_4 r^{12}  + D_4 r^{-20} \ , \nonumber \\
K_4 &= \frac94 A_4 r^{-4}\log\frac{r}{r_S}  + \frac94 B_4 r^{-4}  + \frac{9}{28} A_4 r^{-4} + \frac94 C_4 r^{12} + \frac{243}{236} D_4 r^{-20} \ , \nonumber \\
H_4 &= \frac14 A_4 r^{-4}\log\frac{r}{r_S}   + \frac14 B_4 r^{-4}   - \frac14 A_4 r^{-4}  + \frac14 C_4 r^{12}  + \frac{283}{236} D_4 r^{-20} \ , \nonumber \\
N_4 &= -A_4 r^{-4}\log\frac{r}{r_S} - B_4 r^{-4} + \frac{3}{28} A_4 r^{-4} - C_4 r^{12} + \frac{45}{59} D_4 r^{-20} \ .
\label{eq:log_solutions}
\end{align}

One can see that the solutions above also satisfy the axion equation \eqref{eq:axion_eq_KK}. This completes the determination of the solutions to the classical equations of motion as $\ell \geq 2 $. The $\ell = 0 , 1$ cases are discussed in the main text in Sec. \ref{linearized_dictionary}, when studying residual diffeomorphisms. 

\subsection*{Two-forms}

Let us study linearized perturbations of $B_2$ and $C_2$, whose background is vanishing. We start from the dual-frame action involving $B_2$ and $C_2$:  
\begin{equation}
    S_{F, H} =   \frac 1{2\kappa^2} \int d^{10}x \sqrt{g} \left( \frac 1 {12} e^{-\frac{3}{2}\Phi}    \left(H_3 \right)^2 -\frac 1 {12} e^{\frac{\Phi}{2}} \left(F_3 \right)^2  \right) \ ,  
\end{equation}
where 
\begin{equation}
    H_3 = dB_2 \ , \qquad  F_3 = dC_2 + \chi H_3 \ .
\end{equation}
The equations of motion read 
\begin{equation}
    \nabla_\mu \left( e^{\Phi/2} F^{\mu\nu\rho}\right) = 0 \ ,  
\end{equation}
\begin{equation}
    \nabla_\mu \left( e^{-\frac 32 \Phi}H^{\mu\nu\rho} - e^{\Phi/2} \chi F^{\mu\nu\rho} \right) = 0 \ . 
\end{equation}
We impose the following gauge condition
\begin{equation}
    \bar \nabla ^i B_{ri} = \bar \nabla^i B_{ij} = 0 \ , 
\end{equation}
\begin{equation}
    \bar \nabla^i C_{ri} = \bar \nabla^i C_{ij} = 0 \ .
\end{equation}
The linearized $ri$ equations of motion are 
\begin{equation}
    e^{\bar\Phi/2} \left(\bar \nabla_k\bar \nabla^k - \frac 8{C^{1/4}}\right) C^{ri} + e^{-\bar \Phi/2}\left(\bar \nabla_k\bar \nabla^k - \frac 8{C^{1/4}}\right)B^{ri} = 0\ ,  
\end{equation} 
and 
\begin{equation}
    \left( \bar \nabla_k \bar \nabla^k-\frac{8}{C^{1/4}}\right) C^{ri} = 0 \ . 
\end{equation}
These imply $B_{ri} = C_{ri} = 0$. 

The linearized $ij$ equations of motion are 
\begin{align}
    &e^{\bar \Phi/2} \left( \bar \nabla_k \bar \nabla^k -\frac{14}{C^{1/4}} \right) C^{ij} + e^{-\bar \Phi/2} \left( \bar \nabla_k \bar \nabla^k-\frac {14}{C^{1/4}}\right)B^{ij}  \nonumber \\
    &+ \frac{1}{C^{1/4}}\left(r^2 \partial_r +r\right)\left( e^{\bar \Phi/2} \partial_r C^{ij} +e^{-\bar \Phi/2} \partial_r B^{ij}\right) = 0 \ ,   
\end{align}
\begin{align}
    & e^{-\bar \Phi/2} \left( \bar \nabla_k\bar \nabla^k -\frac{14}{C^{1/4}}\right)C^{ij} +
    \frac 1{C^{1/4}}\left( r^2\partial_r +r\right) \left( e^{-\bar \Phi/2}\partial_rC^{ij} \right) = 0 \ . 
\end{align}
As written also in the main text, we now expand $B_{ij}$ and $C_{ij}$ in two-form harmonics
\begin{equation}
     B_{ij} = \sum_{\ell\geq 1} \beta_{\ell}(r) Y_{[ij]}^{(\ell)} \ , \qquad C_{ij} = \sum_{\ell} \alpha_{\ell}(r) Y_{[ij]}^{(\ell)} \ . \end{equation}
The equations of motion for $\alpha_\ell$ and $\beta_\ell$ reduce to Eqs. \eqref{eq:beta} and \eqref{eq:alpha}. 

\subsection*{Four-form}

Let us now consider $F_5$, whose background is also zero. At linearized level, we write 
\begin{equation}
    \bar \nabla_\mu \bar \nabla^{[\mu} C^{\nu\rho\sigma \tau ]} = 0 \ . 
\end{equation}
Similarly to before, we impose the transverse gauge
\begin{equation}
    \bar \nabla_i C^{ijkl} = 0 \ , \qquad \bar \nabla_i C^{ijkr} = 0 \ . 
\end{equation}
The $rijk$ components of the equations of motion are 
\begin{equation}
    \left( \bar \nabla_m\bar \nabla^m   - \frac{18}{C^{1/4}}\right) C^{rijk} = 0 \ , 
\end{equation}
which imply $C^{rijk} = 0$. The $ijkl$ equations of motion read instead 
\begin{equation}
    \frac 1{C^{1/4}} \left( r \partial_r +r^2 \partial_r^2 \right) C^{ijkl} + \left( \bar \nabla_m\bar \nabla^m-\frac{20}{C^{1/4}}\right)C^{ijkl} = 0 \ .     
    \end{equation}
Expanding in four-form spherical harmonics 
\begin{equation}
    C_{ijkl} = \sum_\ell \gamma_\ell(r) Y^{(\ell)}_{[ijkl]} , 
\end{equation}
we obtain  
\begin{equation}
   r^2 \partial_r^2 \gamma_\ell + r\partial_r\gamma_\ell - (\ell(\ell+8)+16)\gamma_\ell = 0 \ .  
\end{equation}
This equation is solved by \eqref{eq:four_form_powers}.

\subsection{Scalar fluctuations in Freund--Rubin backgrounds}
\label{Freund_Rubin}

This section is a review of \cite{DeWolfe:2001nz, Bastianelli:1999vm}. We discuss scalar fluctuations on general Freund--Rubin backgrounds, which are $\mathrm{AdS}_{d+1}\times S^{q}$ solutions of Einstein gravity coupled to a $(q-1)$-form potential. This is precisely what we find in the formal uplift of the metric, dilaton and axion sector (Eq. \eqref{eq:FR}). This allows us to diagonalize the linearized equations of motion, and to write down an action in $\mathrm{AdS}_{d+1}$ for Kaluza--Klein fluctuations. We will then be able to perform holographic renormalization, analytically continuing at the end of the computation to $d = \frac {8}{3}$. Let us start with the following action
\begin{equation}
    S = \frac 1{2\kappa^2} \int d^Dx \sqrt{g} \, \left( R  - \frac 1 {2\, q!} F_q^2\right) \ , 
\end{equation}
\begin{equation}
    F_q = dA_{q-1} \ . 
\end{equation}
As already explained, this action supports a solution of the type 
\begin{equation}
    ds^2 = ds^2_{\mathrm{AdS}_{d+1}} + ds^2_{ S^q} \ . 
\end{equation}
Let us call $\alpha \, , \, \beta\, , \,  \cdots  $ the indices on $S^q$ and $\mu \, , \, \nu\, , \,  \cdots  $ the indices on $\mathrm{AdS}_{d+1}$. We have 
\begin{align}
    R_{\mu\nu} &= - \frac{d}{L^2} g_{\mu\nu} \ , \nonumber \\
    R_{\alpha \beta} &= \frac{q-1}{r_S^2}g_{\alpha \beta} \ . 
\end{align}
The background field strength is 
\begin{equation}
    F_q = c\, \mathrm{vol}_{\mathbb{S}^9} \ . 
\end{equation}
We have 
\begin{align}
    c^2 &= \frac{2(D-2)(q-1)}{d\, r_S^2} \ ,  \\
    L &=  \frac{d}{q-1}r_S\ . 
\end{align}
Notice how substituting $d = 8/3$, $q = 9$, $r_S^2 = C^{1/4}$, we get 
\begin{equation}
    L^2 = \frac{C^{1/4}}{9} \ , 
\end{equation}
as in \eqref{eq:uplifted_solution}. Let us adopt the conventions of \cite{DeWolfe:2001nz} and let us define the linearized fluctuations 
\begin{equation}
     \delta g_{\mu\nu} \equiv h_{\mu\nu} = H_{\mu\nu} - \frac{1}{d-1} g_{\mu\nu} \, h^{\alpha}_{\, \alpha} \ , 
\end{equation}
\begin{equation}
    \delta g_{\mu\alpha} \equiv h_{\mu\alpha} \ , \qquad \delta g_{\alpha \beta} \equiv h_{\alpha \beta} \ , 
\end{equation}
\begin{equation}
    \delta A_{q-1} = a_{q-1} \ . 
\end{equation}
Let us focus on the scalar sector, and let us write 
\begin{equation}
    H^{\mu}_{\, \mu}(x, y) = \sum_\ell H_\ell(x) Y^\ell(y) \ , 
\end{equation}
\begin{equation}
    h^{\alpha}_{\, \alpha}(x, y) = \sum_\ell \pi_\ell(x)Y^\ell(y) \ , 
\end{equation}
\begin{equation}
    a_{\beta_1 \dots \beta_{q-1}} = \sum_\ell b_\ell(x) \bar \epsilon^{\, \alpha}_{\ \  \beta_1\dots\beta_{q-1}} \nabla_\alpha Y^\ell(y) \ . 
\end{equation}
Here, $\bar\epsilon_{\alpha_1\dots\alpha_q}$ is the volume form on $S^q$ associated with the background metric $\bar g_{\alpha\beta}$, and its first index is raised with $\bar g^{\alpha\beta}$.

We get the following equations
\begin{align}
    &\left[ \left( \nabla_\mu\nabla^\mu  + \nabla_\alpha \nabla^\alpha - \frac{2(q-1)^2}{r_S^2} \right)\pi_\ell(x) \right.\nonumber \\
    &\left.+ \nabla_\alpha \nabla^\alpha \left( H_\ell(x) - \frac{2(D-2)}{q(d-1)}\pi_\ell(x)\right) + \frac{2qd}{D-2}\nabla_\alpha \nabla^\alpha \, c\, b_\ell(x)  \right] Y^\ell(y) = 0 \ , 
\end{align}
\begin{equation}
   \left( H_\ell(x)  - \frac{2(D-2)}{q(d-1)}\pi_\ell(x)\right)\nabla_{(\alpha}\nabla_{\beta)} Y^\ell = 0  \ ,
   \label{eq:constraint}
\end{equation}
\begin{equation}
   \nabla_\alpha \left(\nabla_\mu\nabla^\mu b_\ell(x) + \nabla_\beta \nabla^\beta b_\ell (x) + \frac c 2 H_\ell(x)  -\frac{cd}{d-1}\pi_\ell(x)\right)Y^\ell(y) = 0 \ .  
\end{equation}
We can use Eq. \eqref{eq:constraint} to eliminate $H_\ell(x)$. Also use that 
\begin{equation}
    \nabla_\alpha \nabla^\alpha Y^\ell (y) \, = \, - \frac{\lambda _\ell}{r_S^2} \, Y^{\ell}(y) \ , 
\end{equation}
where 
\begin{equation}
    \lambda_\ell  = \ell(\ell + q-1) \ . 
\end{equation}

We get 
\begin{equation}
    \Box_{\mathrm{AdS}}\,\pi_\ell = \frac{\lambda_\ell+2(q-1)^2}{r_S^2}\pi_\ell  \, + \, \frac{2qd\lambda_\ell \, c}{(D-2)r_S^2} \, b_\ell \ , 
\end{equation}
\begin{equation}
    \Box_{\mathrm{AdS}}\,b_\ell = \frac{\lambda_\ell}{r_S^2}b_\ell + \frac{(q-1)c}{q} \, \pi_\ell \ . 
\end{equation}
The mass matrix is 
\begin{equation}
    M^2 = \begin{pmatrix}
        \frac{\lambda_\ell + 2(q-1)^2}{r_S^2} \ & \frac{2qd\lambda_\ell \, c}{(D-2)r_S^2} \ \\
        \frac{(q-1)\, c}{q} \ & \frac{\lambda_\ell}{r_S^2}
    \end{pmatrix} \ , 
\end{equation}
whose eigenvalues are 
\begin{align}
    m^2_{-} &= \frac{(\ell+q-1) (\ell+2 q-2)}{r_S^2} \ , \nonumber \\
    m_+^2 &= \frac{\ell (\ell-q+1)}{r_S^2} \ . 
    \label{eq:eigenmasses}
\end{align}
The two eigenvectors of the mass matrix are
\begin{equation}
    V_- = \begin{pmatrix}
        \frac{2q(q+\ell -1)}{r_S^2c} \\
        1
    \end{pmatrix} \ , \qquad V_+ = \begin{pmatrix}
        -\frac{2\ell q}{r_S^2 c} \\
        1
    \end{pmatrix} \ .
\end{equation}
We then define the diagonal fields, following the conventions of \cite{Bastianelli:1999vm}, as 
\begin{equation}
    s_\ell
    =
    \frac{1}{q+2\ell-1}
    \left[
        \frac{\pi_\ell}{2qd}
        -
        \frac{\ell+q-1}{cr_S^2d}\,b_\ell
    \right] \ , 
\end{equation}

\begin{equation}
    t_\ell
    =
    \frac{1}{q+2\ell-1}
    \left[
        \frac{\pi_\ell}{2qd}
        +
        \frac{\ell}{cr_S^2d}\,b_\ell
    \right] \ .
\end{equation}
It will be useful to also write $s_\ell$ as $t_\ell$ vanishes: 
\begin{equation}
    s_\ell = \frac{\pi_\ell}{2\ell \, q\, d} \ . 
\end{equation}
Following \cite{Bastianelli:1999vm}, the quadratic action reads 
\begin{equation}
    S_s^{(2)} = -\frac{1}{2\kappa^2} \int d^{d+1}y \sum_\ell \sqrt{g_{\mathrm{AdS}}} \, A_\ell^s\left( \frac 1 2 \nabla_\mu s_\ell \nabla^\mu s_\ell + \frac 1 2 m_+^2 s_\ell^2\right) \ ,  
\end{equation}
\begin{equation}
     S_t^{(2)} = -\frac{1}{2\kappa^2} \int d^{d+1}y \sum_\ell \sqrt{g_{\mathrm{AdS}}} \, A_\ell^t\left( \frac 1 2 \nabla_\mu t_\ell \nabla^\mu t_\ell + \frac 1 2 m_-^2 t_\ell^2\right) \ ,  
\end{equation}
where 
\begin{equation}
    A_\ell^s = \frac{2 \ell(\ell-1)  d^2 (q-1) (2 \ell+q-1) (d+q-1)}{\ell d+q-1}z_\ell \, r_S^q \ , 
    \label{eq:AdS_action_normalization}
\end{equation}
\begin{equation}
    A_\ell^t = \frac{2(d+q-1)(q-1)d^2(\ell+q-1)(\ell+q)(2\ell +q-1)}{d\ell + (q-1)(d-1)}z_\ell r_S^q \ , 
\end{equation}
where 
\begin{equation}
    z_\ell = \int d\Omega_q \, Y_\ell Y_\ell \ . 
\end{equation}
In terms of the ten dimensional fields $N_\ell$ and $K_\ell$ defined in appendix \ref{KK-Reduction}, one has at the linear level
\begin{equation}
    b_\ell = - \frac{8r_S}{\ell(\ell+8)} \left(N_\ell + \frac r 8 N_\ell' + \frac 8 9 K_\ell \right) \ , \qquad \ell \geq 2 \ , 
\end{equation}
and 
\begin{equation}
    \pi_\ell = K_\ell \ . 
\end{equation}
We therefore have, as $d = 8/3$ and $q = 9$
\begin{equation}
    s_\ell = \frac{1}{96\ell (\ell+4)} \left( (\ell+16) K_\ell + 18N_\ell + \frac 9 4 r N_\ell' \right)  \ , \qquad \ell \geq 2 \ .
    \label{eq:s_ell}
\end{equation}
Let us study the eigenmasses $m_\mp^2$. We write 
\begin{equation}
    \Delta_\mp = \frac d 2 + \sqrt{\frac{d^2}{4} +m^2L^2} \ . 
\end{equation}
We find as $q = 9$, $r_S^2 = C^{1/4}$, $L^2 = C^{1/4}/9$, 
\begin{equation}
    \Delta_+(\ell) = \frac{\ell}{3} \ , \qquad \ell \geq 2 \ ,
\end{equation}
\begin{equation}
    \Delta_-(\ell) = \frac{\ell + 16}{3} \ , \qquad \ell \geq 0 \ .  
\end{equation}
Notice how $\ell = 0, 1$ make $A_\ell^s$ vanish. This is why $s_0$ and $s_1$ are not physical fluctuations, and $\Delta_+(\ell)$ starts from $\ell = 2$. This is in agreement with what we found in section \ref{Linearized_Analysis}.

\subsubsection*{pIKKT asymptotic vev coefficients}

Let us write $s_\ell = s_\ell^{(0)} z^{\ell/3} + \dots$ at small $z$, where we singled out the vev mode. In pIKKT, $s_\ell^{(0)}$ can be computed studying the asymptotic behavior of the solutions, written in appendix \ref{app: polarized ikkt solution}. We have 
\begin{equation}
    s_{2}^{(0)} = \frac{3 \sqrt[6]{3} \sqrt{35} \,  q_3}{16 \sqrt{2} P \, r_s^{8/3}} \ , 
\end{equation}
\begin{equation}
    s_{4}^{(0)} = \frac{3 \sqrt{\frac{5}{2}} 3^{5/6} \left(168 P q_5-25 q_3^2\right)}{256 P^2 r_s^{16/3}} \ , 
\end{equation}
\begin{equation}
    s_{6}^{(0)} = \frac{\sqrt{77} \left(864 P^2 q_7-378 P q_3 q_5+175 q_3^3\right)}{128 P^3 r_s^8} \ , 
\end{equation}
etc.

\subsection{Non-linear analysis: general KK modes}
\label{app:non_linear}

Let us study the general case, in which the modes $s_i$, $s_j$, $s_k$ interact among themselves, and $i = j+k$. The cubic Lagrangian reads 
\begin{align}
\mathcal L^{(3)}_{ijk}
=&\frac{2\mathcal G_{ijk}}{1+\delta_{jk}}
\Bigl[\lambda_{ijk}\,s_i
(\bar\nabla_M\bar\nabla^M s_j)
(\bar\nabla_N\bar\nabla^N s_k)
+\lambda_{jik}\,s_j
(\bar\nabla_M\bar\nabla^M s_i)
(\bar\nabla_N\bar\nabla^N s_k)
\nonumber \\
&+\lambda_{kij}\,s_k
(\bar\nabla_M\bar\nabla^M s_i)
(\bar\nabla_N\bar\nabla^N s_j) +\mu_{jki}\,s_js_k
\bar\nabla_M\bar\nabla^M\bar\nabla_N\bar\nabla^N s_i
\nonumber \\
&+\mu_{ikj}\,s_is_k
\bar\nabla_M\bar\nabla^M\bar\nabla_N\bar\nabla^N s_j+\mu_{ijk}\,s_is_j
\bar\nabla_M\bar\nabla^M\bar\nabla_N\bar\nabla^N s_k
\nonumber \\
&+\rho_{jki}\,s_js_k\bar\nabla_M\bar\nabla^M s_i+\rho_{ikj}\,s_is_k\bar\nabla_M\bar\nabla^M s_j +\rho_{ijk}\,s_is_j\bar\nabla_M\bar\nabla^M s_k+3\sigma_{ijk}\,s_is_js_k
\Bigr] \ , 
\label{eq:generic_cubic_lagrangian}
\end{align}
where 
\begin{equation}
    \mathcal G_{ijk} = \int d\Omega_9 \, Y^{(i)} Y^{(j)}Y^{(k)} \ , 
    \label{eq:extremal_overlap_non_normalized}
\end{equation}
and the couplings are 
\begin{align}
\lambda_{ijk}
&= \frac{65536(4+j+k)r_S^{11}}{27(3+j)(3+k)}
\left((j-1)j+(k-1)k\right) \ , \\[1em]
\lambda_{jik}
&= \frac{65536(4+j+k)r_S^{11}}{27(3+j)(3+k)(3+j+k)}
\Bigl[
j^3+j^2(2+k)
\nonumber \\
&\qquad +2(k-1)k(3+k)+j(-3+k+2k^2)
\Bigr] \ , \\[1em]
\lambda_{kij}
&= \frac{65536(4+j+k)r_S^{11}}{27(3+j)(3+k)(3+j+k)}
\Bigl[
2j^3+2j^2(2+k)
\nonumber \\
&\qquad +(k-1)k(3+k)+j(-6+k+k^2)
\Bigr] \ ,
\end{align}

\begin{align}
\mu_{ijk}
&= -\frac{65536(k-1)k(4+j+k)r_S^{11}}{27(3+j)(3+k)} \ , \\[1em]
\mu_{ikj}
&= -\frac{65536(j-1)j(4+j+k)r_S^{11}}{27(3+j)(3+k)} \ , \\[1em]
\mu_{jki}
&= -\frac{65536(4+j+k)r_S^{11}}{27(3+j)(3+k)(3+j+k)}
\Bigl[
j^3+j^2(2+k)
\nonumber \\
&\qquad +j(k-1)(3+k)+(k-1)k(3+k)
\Bigr] \ ,
\end{align}

\begin{align}
\rho_{ijk}
&= \frac{32768j\,r_S^9}{27(3+j)(3+k)(3+j+k)}
\Bigl[
-4(j-8)(j-1)j(3+j)(4+j)
\nonumber \\
&\qquad
+\bigl(-384+j(-3+j(248+(23-12j)j))\bigr)k
+\bigl(221+j(220+(50-9j)j)\bigr)k^2
\nonumber \\
&\qquad
+2(3+j)(24+j)k^3+(19+3j)k^4
\Bigr] \ , \\[1em]
\rho_{ikj}
&= \frac{32768k\,r_S^9}{27(3+j)(3+k)(3+j+k)}
\Bigl[
-4(k-8)(k-1)k(3+k)(4+k)
\nonumber \\
&\qquad
+2j^3(3+k)(24+k)+j^4(19+3k)
+j^2\bigl(221+k(220+(50-9k)k)\bigr)
\nonumber \\
&\qquad
+j\bigl(-384+k(-3+k(248+(23-12k)k))\bigr)
\Bigr] \ , \\[1em]
\rho_{jki}
&= -\frac{32768jk\,r_S^9}{27(3+j)(3+k)(3+j+k)}
\Bigl[
j^3(17+9k)+2j^2(3+k)(34+9k)
\nonumber \\
&\qquad
+(k-1)\bigl(576+17k(13+k)\bigr)
+j\bigl(355+k(488+k(122+9k))\bigr)
\Bigr] \ ,
\end{align}

\begin{align}
\sigma_{ijk}
&= \frac{65536jk(j+k)r_S^7}{81(3+j)(3+k)(3+j+k)}
\Bigl[
-(k-32)(k-8)(k-1)(3+k)
\nonumber \\
&\qquad
+j^4(-1+7k)+j^3(38+26k+24k^2)
+j^2\bigl(-173+3k(-82+k(21+8k))\bigr)
\nonumber \\
&\qquad
+j\bigl(-632+k(-1221+k(-246+k(26+7k)))\bigr)
\Bigr] \ .
\end{align}
The factor $2/(1+\delta_{jk})$ in Eq. \eqref{eq:generic_cubic_lagrangian} accounts for the multiplicity of the terms obtained by summing over inequivalent permutations
of the three Kaluza--Klein modes. The cubic couplings satisfy the symmetry relations $\lambda_{ijk}=\lambda_{ikj}$, $\mu_{ijk}=\mu_{jik}$ and $\rho_{ijk}=\rho_{jik}$, while $\sigma_{ijk}$ is completely symmetric under permutations of its indices.

In the general case, the needed field redefinition is 
\begin{align}
\hat s_i = s_i
+\frac{2\mathcal G_{ijk}}{(1+\delta_{jk})A_i^{(s)}}
\Bigl[
&\rho_{jki}\,s_js_k
+\mu_{jki}\,\bar\nabla_M\bar\nabla^M(s_js_k)
+\mu_{jki}\,m_i^2\,s_js_k
\nonumber \\
&+\lambda_{jik}\,s_j\bar\nabla_M\bar\nabla^M s_k +\lambda_{kij}\,s_k\bar\nabla_M\bar\nabla^M s_j
\Bigr]+O(s^3)\ ,
\label{eq:general_field_redefinition}
\end{align}
where $m_\ell^2 = \frac{\ell(\ell-8)}{r_s^2}$. Writing $s_\ell = s_\ell^{(0)}z^{\ell/3}+\dots$, one gets 
\begin{align}
    \hat s_\ell^{(0)} &= s^{(0)}_\ell + \frac{2\mathcal C_{\ell ij}}{(1+\delta_{ij})A_\ell^{(s)}} \left[ \rho_{i j \ell } + \frac{2\ell(\ell-8)}{r_s^2} \mu_{ ij\ell} + \frac{j(j-8)}{r_s^2}\lambda_{i\ell j} + \frac{i(i-8)}{r_s^2}\lambda_{j\ell i }\right]s_i^{(0)}s_j^{(0)} \ . 
\end{align}
The expression in the square brackets simplifies drastically once we substitute the explicit expressions for the couplings. We get 
\begin{equation}
    \hat s_\ell^{(0)} = s_\ell^{(0)} + \frac{8 ij\bar{\mathcal C}_{\ell i j}}{1+\delta_{ij}} \left(\frac{1}{\ell+4} - \frac{8(\ell+2)(\ell+3)}{3\ell(i+3)(j+3)} \right) s_i^{(0)}s_j^{(0)} \ , 
\end{equation}
where $\bar{\mathcal G}_{\ell i j }$ is in Eq. \eqref{eq:extremal_overlap}. One should then include the sum over those modes that satisfy $\ell = i+j$, $i\geq j$. We then have 
\begin{equation}
    \hat s_\ell^{(0)} = s_\ell^{(0)} + \sum_{\substack{i+j=\ell\\i\geq j\geq 2}} \frac{8 ij\bar{\mathcal C}_{\ell i j}}{1+\delta_{ij}} \left(\frac{1}{\ell+4} - \frac{8(\ell+2)(\ell+3)}{3\ell(i+3)(j+3)} \right) s_i^{(0)}s_j^{(0)} \ . 
    \label{eq:C110}
\end{equation}
Substituting the pIKKT asymptotics discussed in appendix \ref{app: polarized ikkt solution}, we have
\begin{align}
    s_\ell^{(0)} = \left( \frac{3}{r_S^4}\right)^{\ell/3} \left(\frac{3}{64\ell}\hat q_{\ell+1} - \frac{9}{1024  (\ell+4)} \sum_{i+j = \ell} \bar{\mathcal G}_{\ell ij} \hat q_{i+1} \, \hat q_{j+1} \right)  + \mathcal O\left( B^3\right) \ , 
\end{align}
where $B_\ell$ is in Eq. \eqref{eq:B_ell_appendix}. We can then write, using Eq. \eqref{eq:C110} 
\begin{equation}
    \hat s_\ell^{(0)}
    = \left(\frac{3}{r_S^4}\right)^{\ell/3}
    \frac{3}{64\ell}
    \left(
    \hat q_{\ell+1}
    -\sum_{\substack{i+j=\ell \\ i\geq j\geq 2}}
    \frac{(\ell+2)(\ell+3)}
    {(1+\delta_{ij})(i+3)(j+3)}
    \bar{\mathcal G}_{\ell ij}\,  \hat q_{i+1}\, \hat q_{j+1}
    \right)
    +\mathcal O(B^3) \ .
\end{equation}
We then obtain the following SPO vev
\begin{align}
   & \left\langle \mathcal O_\ell^{\mathrm{SPO}} \right\rangle
    = 
    \frac{64\ell\,\pi^4 g_s}
    {3(4\pi\alpha')^\ell(\ell+1)(\ell+2)(\ell+3)}
    \frac{r_S^8}{\kappa^2}
    \left(\frac{r_S^4}{3}\right)^{\ell/3}
    \hat s_\ell^{(0)} \nonumber \\
    &= \frac{\pi^4 g_s}{(4\pi\alpha')^\ell(\ell+1)(\ell+2)(\ell+3)}
\frac{r_S^8}{\kappa^2}
\left(
\hat q_{\ell+1}
-\sum_{\substack{i+j=\ell\\i\geq j\geq 2}}
\frac{(\ell+2)(\ell+3)}
{(1+\delta_{ij})(i+3)(j+3)}
\bar{\mathcal G}_{\ell ij} \hat q_{i+1} \hat q_{j+1}
\right)
+\mathcal O(\hat q^3) \ .
\label{eq:SPO_quadratic}
\end{align}
At quadratic order in the number of traces, the vev of a single-particle operator can be written as 
\begin{equation}
   \left\langle  \mathcal O^{\mathrm{SPO}}_{\ell} \right\rangle = \langle T_\ell \rangle - \frac 1 N\sum_{\substack{i+j = \ell \\ i\geq j \geq 2}} C_{\ell i j}
S_{I_1\dots I_\ell} \left \langle \mathrm{Tr} X^{I_1} \dots X^{I_i}\,  \mathrm{Tr} X^{I_{i+1}} \dots X^{I_\ell}\right \rangle + \mathcal O(T^3) \ . 
\end{equation}
At large $N$, one has 
\begin{equation}
    S_{I_1\dots I_\ell} \left \langle \mathrm{Tr} X^{I_1} \dots X^{I_i}\,  \mathrm{Tr} X^{I_{i+1}} \dots X^{I_\ell}\right \rangle = S_{I_1\dots I_\ell}\,  S^{I_1\dots I_i}\, S^{I_{i+1}\dots I_{\ell}} \langle T_i\rangle \langle T_j\rangle \ ,  
\end{equation}
where $\ell - i = j$ and we used $\mathrm{SO}(3)\times \mathrm{SO}(7)$ invariance. Then, using the identity \eqref{eq:crucial_identity}, we get 
\begin{equation}
     \left\langle  \mathcal O^{\mathrm{SPO}}_{\ell} \right\rangle = \langle T_\ell \rangle - \frac 1 N\sum_{\substack{i+j = \ell \\ i\geq j \geq 2}} C_{\ell i j} \bar{\mathcal G}_{\ell i j} \, \langle T_i \rangle \langle T_j \rangle + \mathcal O(T^3) \ . 
\end{equation}
Using the single-trace vev in Eq. \eqref{eq: IKKT holographic vevs} and comparing with Eq. \eqref{eq:SPO_quadratic}, we get 
\begin{equation}
    C_{ijk} = \frac{(j+1)(j+2)(k+1)(k+2)}{6(i+1)(1+\delta_{jk})} \ . 
\end{equation}




\section{Mixing coefficients from SYM on \texorpdfstring{$S^d$}{S\textasciicircum d}}
\label{app:sphere}

In this appendix we present a field theory computation of the mixing coefficients $C_{ijk}$ with $i=j+k$, based on supersymmetric localization of maximally supersymmetric Yang--Mills theory on $S^d$ and on its analytic continuation in $d$. The result, eq.~\eqref{eq:Cijk_generic_d}, reduces to the known value of $\mathcal N=4$ SYM at $d=4$ and to the supergravity result of appendix~\ref{app:non_linear} at $d=0$.

\subsection*{The matrix model}
We consider maximally supersymmetric $SU(N)$ Yang--Mills theory on a sphere of radius $R$,
\begin{equation}
    S = \frac{N}{\lambda} \int_{S^d} d^d x \, \sqrt{g}\ \mathrm{Tr} \Big( \frac{1}{2} F_{MN} F^{MN} + \dots \Big) \ , \qquad \lambda = g_\mathrm{YM}^2 N \ ,
\end{equation}
where the dots stand for the remaining fields and for the couplings of order $1/R$ and $1/R^2$ that are required by supersymmetry on the sphere. Since $\lambda$ has mass dimension $4-d$, the only dimensionless coupling is
\begin{equation}
    \lambda_\mathrm{eff} = \lambda\, R^{4-d} \ .
\end{equation}
For $d<4$ and fixed $\lambda$, the theory on a large sphere is strongly coupled.

The partition function localizes \cite{Pestun:2007rz,Minahan:2015any} onto constant configurations of one scalar field, whose eigenvalues in units of $1/R$ we denote by $\sigma_a$. Dropping instanton contributions, which play no role at large $N$,
\begin{equation}
    \mathcal Z = \int \prod_{a=1}^N d\sigma_a \ \delta\Big(\sum_a \sigma_a\Big) \prod_{a<b} \mu_d(\sigma_a - \sigma_b) \ \exp \bigg( - \frac{N}{\lambda_\mathrm{eff}} \, \frac{8 \pi^{\frac{d+1}{2}}}{\Gamma\big(\frac{d-3}{2}\big)} \sum_a \sigma_a^2 \bigg) \ , \label{eq:sphere_MM}
\end{equation}
where the one-loop determinant, which includes the Vandermonde factor, is
\begin{equation}
    \mu_d(x) = \prod_{n=0}^\infty \left[ \frac{n^2 + x^2}{(n+d-3)^2 + x^2} \right]^{\frac{\Gamma(n+d-3)}{\Gamma(n+1) \Gamma(d-3)}} \ . \label{eq:mu_d}
\end{equation}
For non-integer $d$ this expression is the proposal of \cite{Minahan:2015any}. At $d=4$ it reduces to $\mu_4(x) = x^2$, so that \eqref{eq:sphere_MM} is the Gaussian matrix model of \cite{Pestun:2007rz}. At $d=0$ the product truncates,
\begin{equation}
    \mu_0(x) = \frac{x^4 (x^2+4)^6}{(x^2+1)^6 (x^2+9)^2} \ , \label{eq:mu_0}
\end{equation}
and the Gaussian weight becomes $\exp\big(-\frac{6N}{\lambda_\mathrm{eff}} \sum_a \sigma_a^2\big)$. In what follows, $\langle \cdots \rangle_\mathrm{loc}$ denotes an average over the eigenvalues with the measure \eqref{eq:sphere_MM}, and $\mathrm{Tr}\, \sigma^n \equiv \sum_a \sigma_a^n$.

\subsection*{Correlation functions of chiral operators}

Let $Z$ be a complex scalar of the theory, the analogue of the protected combination $\phi$ of section~\ref{pIKKT}. As in the main text, we consider the multi-trace operators
\begin{equation}
    \mathcal O_I = \prod_i \mathrm{Tr}\, Z^{n_i} \ , \qquad I = \{ n_i \} \ , \qquad |I| \equiv \sum_i n_i \ ,
\end{equation}
where $|I|$ is the degree of the operator, and we write $\mathcal O_i = \mathrm{Tr}\, Z^i$ and $\mathcal O_{jk} = \mathrm{Tr}\, Z^j\, \mathrm{Tr}\, Z^k$. To each of them we associate the polynomial $\prod_i \mathrm{Tr}\, \sigma^{n_i}$ in the eigenvalues, and its orthogonalization with respect to all the polynomials of lower degree,
\begin{equation}
\begin{aligned}
    \hat{\mathcal O}_I & = \prod_i \mathrm{Tr}\, \sigma^{n_i} - \sum_{|J| < |I|} c_{IJ} \prod_{j} \mathrm{Tr}\, \sigma^{m_j} \ , \\
    \Big\langle \hat{\mathcal O}_I \ \prod_j \mathrm{Tr}\, \sigma^{m_j} \Big\rangle_\mathrm{loc} & = 0 \qquad \text{for all } J = \{m_j\} \text{ with } |J| < |I| \ ,
\end{aligned} \label{eq:GS}
\end{equation}
where $J$ runs over all the collections of lower degree, including the empty one, which corresponds to the identity. For instance, $\hat{\mathcal O}_2 = \mathrm{Tr}\, \sigma^2 - \langle \mathrm{Tr}\, \sigma^2 \rangle_\mathrm{loc}$. Polynomials of the same degree are not orthogonalized against each other, and nothing is normalized. As a consequence, $\langle \hat{\mathcal O}_I \, \hat{\mathcal O}_J \rangle_\mathrm{loc} = 0$ whenever $|I| \neq |J|$.

For $d=4$, the correlation functions of $\mathcal O_I$ inserted at the north pole with $\bar{\mathcal O}_J$ inserted at the south pole are given by \cite{Gerchkovitz:2016gxx}
\begin{equation}
    \big\langle \mathcal O_I (n) \ \bar{\mathcal O}_J (s) \big\rangle_{S^d} = R^{-|I| - |J|} \ \big\langle \hat{\mathcal O}_I \ \hat{\mathcal O}_J \big\rangle_\mathrm{loc} \ , \label{eq:sphere_insertions}
\end{equation}
where the orthogonalization accounts for the mixing of operators on the sphere. For $d \neq 4$ we take \eqref{eq:sphere_insertions} as the definition of the observables that we study.

The analogue on the sphere of the mixing coefficients \eqref{eq: MC estimators of C} is
\begin{equation}
    C_{ijk}(d) \equiv N \, \frac{ \big\langle \mathcal O_i (n) \ \bar{\mathcal O}_{jk} (s) \big\rangle_{S^d} }{ \big\langle \mathcal O_{jk} (n) \ \bar{\mathcal O}_{jk} (s) \big\rangle_{S^d} } = \frac{ N \, \big\langle \hat{\mathcal O}_i \ \hat{\mathcal O}_j \ \hat{\mathcal O}_k \big\rangle_\mathrm{loc} }{ (1 + \delta_{jk}) \, \big\langle \hat{\mathcal O}_j \ \hat{\mathcal O}_j \big\rangle_\mathrm{loc} \, \big\langle \hat{\mathcal O}_k \ \hat{\mathcal O}_k \big\rangle_\mathrm{loc} } \ , \qquad i = j+k \ , \label{eq:Cijk_def}
\end{equation}
where the second equality holds at leading order at large $N$ and uses large $N$ factorization, by which $\hat{\mathcal O}_{jk}$ can be replaced by $\hat{\mathcal O}_j\, \hat{\mathcal O}_k$. Only orthogonalized single-trace polynomials appear on the right-hand side, and the radius drops out.

\subsection*{Generic $d$ and the continuation to $d=0$}

For $d \neq 4$ the matrix model depends non-trivially on $\lambda_\mathrm{eff}$, and we consider the limit
\begin{equation}
    N \to \infty \quad \text{at fixed } \lambda_\mathrm{eff} \ , \qquad \text{followed by} \qquad \lambda_\mathrm{eff} \to \infty \ . \label{eq:sphere_limit}
\end{equation}
For $d<4$ this is the limit of a large sphere at fixed $\lambda$. We apply the procedure of the previous subsection and compute $C_{ijk}$ from \eqref{eq:Cijk_def}. 

\paragraph{Planar saddle point.} We first take $3<d<4$ and set
\begin{equation}
    \nu \equiv \frac{4-d}{2} \ .
\end{equation}
At strong coupling the eigenvalues spread over a range much larger than one, where
\begin{equation}
    \log \mu_d (x) \simeq - c_d \, |x|^{-2\nu} \ , \qquad c_d = 2 (d-3)\, \Gamma(4-d) \sin \frac{\pi(d-3)}{2} \ ,
\end{equation}
up to an $x$-independent constant. Introducing sources for the single-trace polynomials, the planar free energy is the minimum over unit-normalized densities $\rho$ of
\begin{equation}
    \mathcal F[\rho] = \int dx \, \rho(x) \, W(x) + \frac{c_d}{2} \int dx \, dy \ \frac{\rho(x) \rho(y)}{|x-y|^{2\nu}} \ , \qquad W(x) = \sum_{k \geq 2} \epsilon_k \, x^k \ , \label{eq:planar_functional}
\end{equation}
where $\epsilon_2 = \frac{8 \pi^{(d+1)/2}}{\Gamma(\frac{d-3}{2})\, \lambda_\mathrm{eff}}$ and $\epsilon_{k>2} = 0$ in the theory of interest. Connected correlators follow from
\begin{equation}
    \big\langle \mathrm{Tr}\, \sigma^{k_1} \cdots \mathrm{Tr}\, \sigma^{k_n} \big\rangle_c = (-1)^{n+1} N^{2-n} \ \partial_{\epsilon_{k_1}} \cdots \partial_{\epsilon_{k_n}} \, \mathcal F_\mathrm{min} \ . \label{eq:cumulants}
\end{equation}
The minimization problem is solved using the identity
\begin{equation}
    \int_{-1}^1 dy' \ \frac{(1-y'^2)^{\nu - \frac12} \, C_n^{(\nu)}(y')}{|y - y'|^{2 \nu}} = \frac{\pi}{\cos \pi \nu} \, C_n^{(\nu)}(1) \, C_n^{(\nu)}(y) \ , \qquad |y|<1 \ , \label{eq:Riesz_Gegenbauer}
\end{equation}
where $C_n^{(\nu)}$ are the Gegenbauer polynomials. For the quadratic potential, the density is supported on $[-b,b]$ with
\begin{equation}
    \rho(x) \propto \big( b^2 - x^2 \big)^{\nu + \frac12} = \big( b^2 - x^2 \big)^{\frac{5-d}{2}} \ , \qquad b \propto \epsilon_2^{-\frac{1}{2\nu+2}} \propto \lambda_\mathrm{eff}^{\frac{1}{6-d}} \ , \label{eq:sphere_density}
\end{equation}
as found in \cite{Minahan:2015any,Bobev:2019bvq}.

\paragraph{Two-point functions.} By \eqref{eq:Riesz_Gegenbauer}, a source $\delta W = \epsilon \, C_n^{(\nu)}(x/b)$ with $n \geq 1$ induces $\delta \rho \propto - \epsilon\, (b^2-x^2)^{\nu-\frac12}\, C_n^{(\nu)}(x/b) / C_n^{(\nu)}(1)$. The two-point functions are therefore diagonal in the basis
\begin{equation}
    G_n \equiv \mathrm{Tr}\, C_n^{(\nu)}(\sigma/b) \ , \qquad \langle G_m \, G_n \rangle_c = \frac{\mathcal K}{n+\nu}\, \delta_{mn} \ , \qquad \mathcal K = \frac{2 \nu^2 (\nu+1)}{\epsilon_2 \, b^2} \ , \label{eq:G_two_point}
\end{equation}
where the value of $\mathcal K$ follows from $\langle \mathrm{Tr}\, \sigma^2 \ \mathrm{Tr}\, \sigma^2 \rangle_c = - \partial_{\epsilon_2} \int \rho\, x^2$ and \eqref{eq:sphere_density}. Since \eqref{eq:GS} only involves two-point functions, the orthogonalized single-trace polynomials are the monic Gegenbauer polynomials,
\begin{equation}
    \hat{\mathcal O}_n = \frac{n! \ b^n}{2^n \, (\nu)_n} \, \big( G_n - \langle G_n \rangle_\mathrm{loc} \big) \ , \label{eq:GS_Gegenbauer}
\end{equation}
with $(\nu)_n = \Gamma(\nu+n)/\Gamma(\nu)$. 

\paragraph{Three-point functions.} At fixed support the minimization of \eqref{eq:planar_functional} is a linear problem, so that the free energy is quadratic in the sources. Third derivatives in \eqref{eq:cumulants} therefore arise only from the displacement of the endpoints of the support. To compute them, we add two sources to the quadratic potential. Using $C_2^{(\nu)}(y) = 2\nu(\nu+1) y^2 - \nu$ and dropping a constant, we write
\begin{equation}
    W(x) = \frac{\epsilon_2\, b^2}{2\nu(\nu+1)} \Big[ C_2^{(\nu)}(x/b) + \eta_i\, C_i^{(\nu)}(x/b) + \eta_j\, C_j^{(\nu)}(x/b) \Big] \ , \label{eq:W_sources}
\end{equation}
where $b$ is the endpoint at $\eta_i = \eta_j = 0$ and $\eta_i, \eta_j$ are small. With this normalization, a derivative with respect to $\eta_i$ inserts $- N \frac{\nu}{\mathcal K}\, G_i$.

Consider first even $i$ and $j$, for which the support remains symmetric, $[-b(1+u), b(1+u)]$, with $u$ to be determined. In terms of $y = x/(b(1+u))$, every polynomial in \eqref{eq:W_sources} has argument $(1+u)y$, which we expand as
\begin{equation}
\begin{aligned}
    C_m^{(\nu)}\big((1+u) y\big) & = C_m^{(\nu)}(y) + u \sum_{n} a_{mn}\, C_n^{(\nu)}(y) + O(u^2) \ , \\
    a_{mn} & = \begin{cases} m & n = m \ , \\ 2(n+\nu) & n = m-2, m-4, \dots \ , \\ 0 & \text{otherwise} \ , \end{cases}
\end{aligned} \label{eq:Gegenbauer_rescaling}
\end{equation}
which follows from $y\, \partial_y C_m^{(\nu)} = \sum_n a_{mn} C_n^{(\nu)}$. By \eqref{eq:Riesz_Gegenbauer}, each term $C_n^{(\nu)}(y)$ of the potential with $n \geq 1$ is compensated by a term proportional to $C_n^{(\nu)}(y)/C_n^{(\nu)}(1)$ in the density, so that
\begin{equation}
\begin{aligned}
    \rho(x)\, dx = \frac{(1-y^2)^{\nu - \frac12}}{h_0} \bigg\{ & 1 - (1+u)^{2\nu+2}\, \frac{C_2^{(\nu)}(y)}{C_2^{(\nu)}(1)} \\
    & - (1+u)^{2\nu} \sum_{m = i,j} \eta_m \bigg[ \frac{C_m^{(\nu)}(y)}{C_m^{(\nu)}(1)} + u \sum_{n \geq 1} a_{mn}\, \frac{C_n^{(\nu)}(y)}{C_n^{(\nu)}(1)} \bigg] \bigg\}\, dy \ ,
\end{aligned} \label{eq:deformed_density}
\end{equation}
up to terms of order $\eta\, u^2$, with $h_0 = \int_{-1}^1 dy\, (1-y^2)^{\nu - \frac12}$. The overall factors are fixed by the normalization of $\rho$ and by the definition of $b$. At $u = \eta = 0$ the curly bracket is proportional to $1-y^2$, which reproduces \eqref{eq:sphere_density}.

The displacement $u$ is fixed by requiring that the density still vanishes as $(1-y^2)^{\nu+\frac12}$ at the endpoints, namely that the curly bracket in \eqref{eq:deformed_density} vanishes at $y = 1$. Since all the ratios $C_n^{(\nu)}(y)/C_n^{(\nu)}(1)$ are equal to one there, each source displaces the endpoint by the same amount, whatever its degree,
\begin{equation}
    1 - (1+u)^{2\nu+2} - \eta_i - \eta_j + \dots = 0 \qquad \Longrightarrow \qquad u = - \frac{\eta_i + \eta_j}{2(\nu+1)} + O(\eta^2) \ . \label{eq:endpoint_shift}
\end{equation}

Next we compute $\langle G_k \rangle / N = \int dx\, \rho(x)\, C_k^{(\nu)}(x/b)$ from \eqref{eq:deformed_density}, expanding $C_k^{(\nu)}\big((1+u)y\big)$ with \eqref{eq:Gegenbauer_rescaling} and using the orthogonality relation
\begin{equation}
    \frac{1}{h_0} \int_{-1}^1 dy\, (1-y^2)^{\nu - \frac12} \, \frac{C_n^{(\nu)}(y)}{C_n^{(\nu)}(1)}\, C_m^{(\nu)}(y) = \frac{\nu}{n+\nu}\, \delta_{mn} \ , \qquad n \geq 1 \ .
\end{equation}
Treating $u$ and the sources as independent for the moment, one finds
\begin{equation}
    \frac{\langle G_k \rangle}{N} = \frac{\langle G_k \rangle}{N} \bigg|_{u = \eta = 0} - \frac{\nu}{k+\nu} \big( \eta_i\, \delta_{ik} + \eta_j\, \delta_{jk} \big) - 2\nu\, (\eta_i + \eta_j)\, u - 2\nu(\nu+1)\, u^2 + \dots \ . \label{eq:G_k_expansion}
\end{equation}
The term linear in the sources reproduces \eqref{eq:G_two_point}. There is no term linear in $u$, because at $\eta = 0$ a displacement of the endpoints changes the density only at second order. 
%

Inserting \eqref{eq:endpoint_shift} in \eqref{eq:G_k_expansion}, the terms of second order in the sources combine into
\begin{equation}
    - 2\nu\, (\eta_i + \eta_j)\, u - 2\nu(\nu+1)\, u^2 = \frac{\nu}{2(\nu+1)}\, (\eta_i + \eta_j)^2 \qquad \Longrightarrow \qquad \partial_{\eta_i} \partial_{\eta_j} \frac{\langle G_k \rangle}{N} = \frac{\nu}{\nu+1} \ ,
\end{equation}
independently of $i$, $j$ and $k$. Restoring the normalization of the sources, we conclude that the three-point functions of the $G_n$ are all equal,
\begin{equation}
    \langle G_i \, G_j \, G_k \rangle_c = \frac{1}{N} \, \frac{\mathcal K^2}{\nu (\nu+1)} \ . \label{eq:G_three_point}
\end{equation}

\paragraph{Result.} Inserting \eqref{eq:G_two_point}, \eqref{eq:GS_Gegenbauer} and \eqref{eq:G_three_point} in \eqref{eq:Cijk_def}, the dependence on $b$, and hence on $\lambda_\mathrm{eff}$ and $R$, drops out for $i=j+k$, and
\begin{equation}
    C_{ijk}(d) = \frac{1}{1+\delta_{jk}} \binom{i}{j} \frac{\Gamma(\nu+j+1) \, \Gamma(\nu+k+1)}{\Gamma(\nu+2) \, \Gamma(\nu+i)} \ , \qquad \nu = \frac{4-d}{2} \ , \quad i = j+k \ . \label{eq:Cijk_generic_d}
\end{equation}
At $d=4$ this reduces to $C_{ijk} = \frac{i}{1+\delta_{jk}}$, which is the mixing coefficient of $\mathcal N=4$ SYM \cite{Arutyunov:2000ima}. Continuing to $d=0$, i.e.\ $\nu = 2$, we obtain
\begin{equation}
    C_{ijk}(0) = \frac{(j+1)(j+2)(k+1)(k+2)}{6\, (i+1)\, (1+\delta_{jk})} \ , \label{eq:Cijk_d0}
\end{equation}
which is precisely the supergravity result of appendix~\ref{app:non_linear}. In particular $C_{422} = \frac{12}{5}$ and $C_{642} = \frac{60}{7}$, as in section~\ref{ell_4}.

\bibliographystyle{JHEP}
\bibliography{refs}

\providecommand{\href}[2]{#2}\begingroup\raggedright\begin{thebibliography}{10}

\bibitem{tHooft:1993dmi}
G.~'t~Hooft, {\it {Dimensional reduction in quantum gravity}},  {\em Conf. Proc. C} {\bf 930308} (1993) 284--296, [\href{http://arxiv.org/abs/gr-qc/9310026}{{\tt gr-qc/9310026}}].

\bibitem{Susskind:1994vu}
L.~Susskind, {\it {The World as a hologram}},  {\em J. Math. Phys.} {\bf 36} (1995) 6377--6396, [\href{http://arxiv.org/abs/hep-th/9409089}{{\tt hep-th/9409089}}].

\bibitem{Maldacena:1997re}
J.~M. Maldacena, {\it {The Large $N$ limit of superconformal field theories and supergravity}},  {\em Adv. Theor. Math. Phys.} {\bf 2} (1998) 231--252, [\href{http://arxiv.org/abs/hep-th/9711200}{{\tt hep-th/9711200}}].

\bibitem{Witten:1998qj}
E.~Witten, {\it {Anti de Sitter space and holography}},  {\em Adv. Theor. Math. Phys.} {\bf 2} (1998) 253--291, [\href{http://arxiv.org/abs/hep-th/9802150}{{\tt hep-th/9802150}}].

\bibitem{Gubser:1998bc}
S.~S. Gubser, I.~R. Klebanov, and A.~M. Polyakov, {\it {Gauge theory correlators from noncritical string theory}},  {\em Phys. Lett. B} {\bf 428} (1998) 105--114, [\href{http://arxiv.org/abs/hep-th/9802109}{{\tt hep-th/9802109}}].

\bibitem{Aharony:1999ti}
O.~Aharony, S.~S. Gubser, J.~M. Maldacena, H.~Ooguri, and Y.~Oz, {\it {Large N field theories, string theory and gravity}},  {\em Phys. Rept.} {\bf 323} (2000) 183--386, [\href{http://arxiv.org/abs/hep-th/9905111}{{\tt hep-th/9905111}}].

\bibitem{Heemskerk:2009pn}
I.~Heemskerk, J.~Penedones, J.~Polchinski, and J.~Sully, {\it {Holography from Conformal Field Theory}},  {\em JHEP} {\bf 10} (2009) 079, [\href{http://arxiv.org/abs/0907.0151}{{\tt arXiv:0907.0151}}].

\bibitem{VanRaamsdonk:2010pw}
M.~Van~Raamsdonk, {\it {Building up spacetime with quantum entanglement}},  {\em Gen. Rel. Grav.} {\bf 42} (2010) 2323--2329, [\href{http://arxiv.org/abs/1005.3035}{{\tt arXiv:1005.3035}}].

\bibitem{El-Showk:2011yvt}
S.~El-Showk and K.~Papadodimas, {\it {Emergent Spacetime and Holographic CFTs}},  {\em JHEP} {\bf 10} (2012) 106, [\href{http://arxiv.org/abs/1101.4163}{{\tt arXiv:1101.4163}}].

\bibitem{Berenstein:2005aa}
D.~Berenstein, {\it {Large N BPS states and emergent quantum gravity}},  {\em JHEP} {\bf 01} (2006) 125, [\href{http://arxiv.org/abs/hep-th/0507203}{{\tt hep-th/0507203}}].

\bibitem{Itzhaki:1998dd}
N.~Itzhaki, J.~M. Maldacena, J.~Sonnenschein, and S.~Yankielowicz, {\it {Supergravity and the large N limit of theories with sixteen supercharges}},  {\em Phys. Rev. D} {\bf 58} (1998) 046004, [\href{http://arxiv.org/abs/hep-th/9802042}{{\tt hep-th/9802042}}].

\bibitem{Banks:1996vh}
T.~Banks, W.~Fischler, S.~H. Shenker, and L.~Susskind, {\it {M theory as a matrix model: A conjecture}},  {\em Phys. Rev. D} {\bf 55} (1997) 5112--5128, [\href{http://arxiv.org/abs/hep-th/9610043}{{\tt hep-th/9610043}}].

\bibitem{Ishibashi:1996xs}
N.~Ishibashi, H.~Kawai, Y.~Kitazawa, and A.~Tsuchiya, {\it {A Large N reduced model as superstring}},  {\em Nucl. Phys. B} {\bf 498} (1997) 467--491, [\href{http://arxiv.org/abs/hep-th/9612115}{{\tt hep-th/9612115}}].

\bibitem{Austing:2001pk}
P.~Austing and J.~F. Wheater, {\it {Convergent Yang-Mills matrix theories}},  {\em JHEP} {\bf 04} (2001) 019, [\href{http://arxiv.org/abs/hep-th/0103159}{{\tt hep-th/0103159}}].

\bibitem{Bonelli:2002mb}
G.~Bonelli, {\it {Matrix strings in pp wave backgrounds from deformed superYang-Mills theory}},  {\em JHEP} {\bf 08} (2002) 022, [\href{http://arxiv.org/abs/hep-th/0205213}{{\tt hep-th/0205213}}].

\bibitem{Komatsu:2024ydh}
S.~Komatsu, A.~Martina, J.~Penedones, A.~Vuignier, and X.~Zhao, {\it {Einstein gravity from a matrix integral. Part II}},  {\em JHEP} {\bf 12} (2025) 030, [\href{http://arxiv.org/abs/2411.18678}{{\tt arXiv:2411.18678}}].

\bibitem{Hartnoll:2024csr}
S.~A. Hartnoll and J.~Liu, {\it {The polarised IKKT matrix model}},  {\em JHEP} {\bf 03} (2025) 060, [\href{http://arxiv.org/abs/2409.18706}{{\tt arXiv:2409.18706}}].

\bibitem{Komatsu:2024bop}
S.~Komatsu, A.~Martina, J.~Penedones, A.~Vuignier, and X.~Zhao, {\it {Einstein gravity from a matrix integral. Part I}},  {\em JHEP} {\bf 12} (2025) 029, [\href{http://arxiv.org/abs/2410.18173}{{\tt arXiv:2410.18173}}].

\bibitem{Wiseman:2008qa}
T.~Wiseman and B.~Withers, {\it {Holographic renormalization for coincident Dp-branes}},  {\em JHEP} {\bf 10} (2008) 037, [\href{http://arxiv.org/abs/0807.0755}{{\tt arXiv:0807.0755}}].

\bibitem{Kanitscheider:2008kd}
I.~Kanitscheider, K.~Skenderis, and M.~Taylor, {\it {Precision holography for non-conformal branes}},  {\em JHEP} {\bf 09} (2008) 094, [\href{http://arxiv.org/abs/0807.3324}{{\tt arXiv:0807.3324}}].

\bibitem{Kanitscheider:2009as}
I.~Kanitscheider and K.~Skenderis, {\it {Universal hydrodynamics of non-conformal branes}},  {\em JHEP} {\bf 04} (2009) 062, [\href{http://arxiv.org/abs/0901.1487}{{\tt arXiv:0901.1487}}].

\bibitem{Biggs:2023sqw}
A.~Biggs and J.~Maldacena, {\it {Scaling similarities and quasinormal modes of D0 black hole solutions}},  {\em JHEP} {\bf 11} (2023) 155, [\href{http://arxiv.org/abs/2303.09974}{{\tt arXiv:2303.09974}}].

\bibitem{Jevicki:1998yr}
A.~Jevicki and T.~Yoneya, {\it {Space-time uncertainty principle and conformal symmetry in D particle dynamics}},  {\em Nucl. Phys. B} {\bf 535} (1998) 335--348, [\href{http://arxiv.org/abs/hep-th/9805069}{{\tt hep-th/9805069}}].

\bibitem{Jevicki:1998ub}
A.~Jevicki, Y.~Kazama, and T.~Yoneya, {\it {Generalized conformal symmetry in D-brane matrix models}},  {\em Phys. Rev. D} {\bf 59} (1999) 066001, [\href{http://arxiv.org/abs/hep-th/9810146}{{\tt hep-th/9810146}}].

\bibitem{Smilga:2008bt}
A.~V. Smilga, {\it {Comments on thermodynamics of supersymmetric matrix models}},  {\em Nucl. Phys. B} {\bf 818} (2009) 101--114, [\href{http://arxiv.org/abs/0812.4753}{{\tt arXiv:0812.4753}}].

\bibitem{Wiseman:2013cda}
T.~Wiseman, {\it {On black hole thermodynamics from super Yang-Mills}},  {\em JHEP} {\bf 07} (2013) 101, [\href{http://arxiv.org/abs/1304.3938}{{\tt arXiv:1304.3938}}].

\bibitem{Morita:2013wfa}
T.~Morita, S.~Shiba, T.~Wiseman, and B.~Withers, {\it {Warm p-soup and near extremal black holes}},  {\em Class. Quant. Grav.} {\bf 31} (2014) 085001, [\href{http://arxiv.org/abs/1311.6540}{{\tt arXiv:1311.6540}}].

\bibitem{Myers:1999ps}
R.~C. Myers, {\it {Dielectric branes}},  {\em JHEP} {\bf 12} (1999) 022, [\href{http://arxiv.org/abs/hep-th/9910053}{{\tt hep-th/9910053}}].

\bibitem{Krauth:1998yu}
W.~Krauth and M.~Staudacher, {\it {Finite Yang-Mills integrals}},  {\em Phys. Lett. B} {\bf 435} (1998) 350--355, [\href{http://arxiv.org/abs/hep-th/9804199}{{\tt hep-th/9804199}}].

\bibitem{Green:1997tn}
M.~B. Green and M.~Gutperle, {\it {D Particle bound states and the D instanton measure}},  {\em JHEP} {\bf 01} (1998) 005, [\href{http://arxiv.org/abs/hep-th/9711107}{{\tt hep-th/9711107}}].

\bibitem{Austing:2001bd}
P.~Austing and J.~F. Wheater, {\it {The Convergence of Yang-Mills integrals}},  {\em JHEP} {\bf 02} (2001) 028, [\href{http://arxiv.org/abs/hep-th/0101071}{{\tt hep-th/0101071}}].

\bibitem{Lin:2014wka}
Y.-H. Lin and X.~Yin, {\it {On the Ground State Wave Function of Matrix Theory}},  {\em JHEP} {\bf 11} (2015) 027, [\href{http://arxiv.org/abs/1402.0055}{{\tt arXiv:1402.0055}}].

\bibitem{Gibbons:1995vg}
G.~W. Gibbons, M.~B. Green, and M.~J. Perry, {\it {Instantons and seven-branes in type IIB superstring theory}},  {\em Phys. Lett. B} {\bf 370} (1996) 37--44, [\href{http://arxiv.org/abs/hep-th/9511080}{{\tt hep-th/9511080}}].

\bibitem{Moore:1998et}
G.~W. Moore, N.~Nekrasov, and S.~Shatashvili, {\it {D particle bound states and generalized instantons}},  {\em Commun. Math. Phys.} {\bf 209} (2000) 77--95, [\href{http://arxiv.org/abs/hep-th/9803265}{{\tt hep-th/9803265}}].

\bibitem{Martina:2025kwc}
A.~Martina, {\it {Massive deformations of supersymmetric Yang-Mills matrix models}},  {\em JHEP} {\bf 03} (2026) 250, [\href{http://arxiv.org/abs/2507.17813}{{\tt arXiv:2507.17813}}].

\bibitem{Ciceri:2025maa}
F.~Ciceri and H.~Samtleben, {\it {Holography for the Ishibashi-Kawai-Kitazawa-Tsuchiya Matrix Model}},  {\em Phys. Rev. Lett.} {\bf 135} (2025), no.~6 061601, [\href{http://arxiv.org/abs/2503.08771}{{\tt arXiv:2503.08771}}].

\bibitem{Bena:2015fev}
I.~Bena, M.~Gra{\~n}a, S.~Kuperstein, P.~Ntokos, and M.~Petrini, {\it {Fermionic and bosonic mass deformations of $ \mathcal{N} $ = 4 SYM and their bulk supergravity dual}},  {\em JHEP} {\bf 05} (2016) 149, [\href{http://arxiv.org/abs/1512.00011}{{\tt arXiv:1512.00011}}].

\bibitem{Guglielmetti:2026esc}
M.~Guglielmetti, {\it {A Note on Holographic Renormalization for Polarized IKKT}},  \href{http://arxiv.org/abs/2611.29677}{{\tt arXiv:2611.29677}}.

\bibitem{Najafian:2026wld}
A.~Najafian, M.~Van~Raamsdonk, and A.~Vilar~L{\'o}pez, {\it {Compact holography via polarized IKKT}},  \href{http://arxiv.org/abs/2611.03807}{{\tt arXiv:2611.03807}}.

\bibitem{Sekino:1999av}
Y.~Sekino and T.~Yoneya, {\it {Generalized AdS / CFT correspondence for matrix theory in the large N limit}},  {\em Nucl. Phys. B} {\bf 570} (2000) 174--206, [\href{http://arxiv.org/abs/hep-th/9907029}{{\tt hep-th/9907029}}].

\bibitem{Sekino:2000mg}
Y.~Sekino, {\it {Supercurrents in matrix theory and the generalized AdS / CFT correspondence}},  {\em Nucl. Phys. B} {\bf 602} (2001) 147--171, [\href{http://arxiv.org/abs/hep-th/0011122}{{\tt hep-th/0011122}}].

\bibitem{Asano:2003xp}
M.~Asano, Y.~Sekino, and T.~Yoneya, {\it {PP wave holography for Dp-brane backgrounds}},  {\em Nucl. Phys. B} {\bf 678} (2004) 197--232, [\href{http://arxiv.org/abs/hep-th/0308024}{{\tt hep-th/0308024}}].

\bibitem{Asano:2004jd}
M.~Asano, {\it {Stringy effect of the holographic correspondence for dp-brane backgrounds}},  {\em JHEP} {\bf 12} (2004) 029, [\href{http://arxiv.org/abs/hep-th/0408030}{{\tt hep-th/0408030}}].

\bibitem{Hanada:2009ne}
M.~Hanada, J.~Nishimura, Y.~Sekino, and T.~Yoneya, {\it {Monte Carlo studies of Matrix theory correlation functions}},  {\em Phys. Rev. Lett.} {\bf 104} (2010) 151601, [\href{http://arxiv.org/abs/0911.1623}{{\tt arXiv:0911.1623}}].

\bibitem{Hanada:2011fq}
M.~Hanada, J.~Nishimura, Y.~Sekino, and T.~Yoneya, {\it {Direct test of the gauge-gravity correspondence for Matrix theory correlation functions}},  {\em JHEP} {\bf 12} (2011) 020, [\href{http://arxiv.org/abs/1108.5153}{{\tt arXiv:1108.5153}}].

\bibitem{Boonstra:1997dy}
H.~J. Boonstra, B.~Peeters, and K.~Skenderis, {\it {Duality and asymptotic geometries}},  {\em Phys. Lett. B} {\bf 411} (1997) 59--67, [\href{http://arxiv.org/abs/hep-th/9706192}{{\tt hep-th/9706192}}].

\bibitem{Boonstra:1998mp}
H.~J. Boonstra, K.~Skenderis, and P.~K. Townsend, {\it {The domain wall / QFT correspondence}},  {\em JHEP} {\bf 01} (1999) 003, [\href{http://arxiv.org/abs/hep-th/9807137}{{\tt hep-th/9807137}}].

\bibitem{Bobev:2025idz}
N.~Bobev, G.~Mera~{\'A}lvarez, and H.~Paul, {\it {Correlation functions for non-conformal Dp-brane holography}},  {\em JHEP} {\bf 07} (2025) 137, [\href{http://arxiv.org/abs/2503.18770}{{\tt arXiv:2503.18770}}].

\bibitem{Duff:1989ah}
M.~J. Duff, {\it {The Cosmological Constant Is Possibly Zero, but the Proof Is Probably Wrong}},  {\em Phys. Lett. B} {\bf 226} (1989) 36.

\bibitem{Bastianelli:1999vm}
F.~Bastianelli and R.~Zucchini, {\it {Three point functions for a class of chiral operators in maximally supersymmetric CFT at large N}},  {\em Nucl. Phys. B} {\bf 574} (2000) 107--129, [\href{http://arxiv.org/abs/hep-th/9909179}{{\tt hep-th/9909179}}].

\bibitem{Ciceri:2025wpb}
F.~Ciceri and H.~Samtleben, {\it {Supergravity dual for Ishibashi-Kawai-Kitazawa-Tsuchiya holography}},  {\em Phys. Rev. D} {\bf 113} (2026), no.~4 046001, [\href{http://arxiv.org/abs/2511.23111}{{\tt arXiv:2511.23111}}].

\bibitem{Guan:2026sjw}
X.~Guan, J.~Karlsson, S.~Reymond, and T.~Van~Riet, {\it {The IKKT renormalization group flow is IIB: toward zero-d holography}},  \href{http://arxiv.org/abs/2606.27333}{{\tt arXiv:2606.27333}}.

\bibitem{Maldacena:1999mh}
J.~M. Maldacena and J.~G. Russo, {\it {Large N limit of noncommutative gauge theories}},  {\em JHEP} {\bf 09} (1999) 025, [\href{http://arxiv.org/abs/hep-th/9908134}{{\tt hep-th/9908134}}].

\bibitem{Aharony:1998ub}
O.~Aharony, M.~Berkooz, D.~Kutasov, and N.~Seiberg, {\it {Linear dilatons, NS five-branes and holography}},  {\em JHEP} {\bf 10} (1998) 004, [\href{http://arxiv.org/abs/hep-th/9808149}{{\tt hep-th/9808149}}].

\bibitem{Gross:2000ba}
D.~J. Gross, A.~Hashimoto, and N.~Itzhaki, {\it {Observables of noncommutative gauge theories}},  {\em Adv. Theor. Math. Phys.} {\bf 4} (2000) 893--928, [\href{http://arxiv.org/abs/hep-th/0008075}{{\tt hep-th/0008075}}].

\bibitem{Skenderis:2006uy}
K.~Skenderis and M.~Taylor, {\it {Kaluza-Klein holography}},  {\em JHEP} {\bf 05} (2006) 057, [\href{http://arxiv.org/abs/hep-th/0603016}{{\tt hep-th/0603016}}].

\bibitem{Skenderis:2002wp}
K.~Skenderis, {\it {Lecture notes on holographic renormalization}},  {\em Class. Quant. Grav.} {\bf 19} (2002) 5849--5876, [\href{http://arxiv.org/abs/hep-th/0209067}{{\tt hep-th/0209067}}].

\bibitem{Bianchi:2001kw}
M.~Bianchi, D.~Z. Freedman, and K.~Skenderis, {\it {Holographic renormalization}},  {\em Nucl. Phys. B} {\bf 631} (2002) 159--194, [\href{http://arxiv.org/abs/hep-th/0112119}{{\tt hep-th/0112119}}].

\bibitem{deHaro:2000vlm}
S.~de~Haro, S.~N. Solodukhin, and K.~Skenderis, {\it {Holographic reconstruction of space-time and renormalization in the AdS / CFT correspondence}},  {\em Commun. Math. Phys.} {\bf 217} (2001) 595--622, [\href{http://arxiv.org/abs/hep-th/0002230}{{\tt hep-th/0002230}}].

\bibitem{Lee:1998bxa}
S.~Lee, S.~Minwalla, M.~Rangamani, and N.~Seiberg, {\it {Three point functions of chiral operators in D = 4, N=4 SYM at large N}},  {\em Adv. Theor. Math. Phys.} {\bf 2} (1998) 697--718, [\href{http://arxiv.org/abs/hep-th/9806074}{{\tt hep-th/9806074}}].

\bibitem{Arutyunov:1999fb}
G.~Arutyunov and S.~Frolov, {\it {Scalar quartic couplings in type IIB supergravity on $AdS_5 \times S^5$}},  {\em Nucl. Phys. B} {\bf 579} (2000) 117--176, [\href{http://arxiv.org/abs/hep-th/9912210}{{\tt hep-th/9912210}}].

\bibitem{Arutyunov:2017dti}
G.~Arutyunov, S.~Frolov, R.~Klabbers, and S.~Savin, {\it {Towards 4-point correlation functions of any $\frac{1}{2}$-BPS operators from supergravity}},  {\em JHEP} {\bf 04} (2017) 005, [\href{http://arxiv.org/abs/1701.00998}{{\tt arXiv:1701.00998}}].

\bibitem{DHoker:1999jke}
E.~D'Hoker, D.~Z. Freedman, S.~D. Mathur, A.~Matusis, and L.~Rastelli, {\it {Extremal correlators in the AdS / CFT correspondence}},  \href{http://arxiv.org/abs/hep-th/9908160}{{\tt hep-th/9908160}}.

\bibitem{Arutyunov:2000ima}
G.~Arutyunov and S.~Frolov, {\it {On the correspondence between gravity fields and CFT operators}},  {\em JHEP} {\bf 04} (2000) 017, [\href{http://arxiv.org/abs/hep-th/0003038}{{\tt hep-th/0003038}}].

\bibitem{Papadimitriou:2010as}
I.~Papadimitriou, {\it {Holographic renormalization as a canonical transformation}},  {\em JHEP} {\bf 11} (2010) 014, [\href{http://arxiv.org/abs/1007.4592}{{\tt arXiv:1007.4592}}].

\bibitem{Klebanov:1999tb}
I.~R. Klebanov and E.~Witten, {\it {AdS / CFT correspondence and symmetry breaking}},  {\em Nucl. Phys. B} {\bf 556} (1999) 89--114, [\href{http://arxiv.org/abs/hep-th/9905104}{{\tt hep-th/9905104}}].

\bibitem{Bianchi:2001de}
M.~Bianchi, D.~Z. Freedman, and K.~Skenderis, {\it {How to go with an RG flow}},  {\em JHEP} {\bf 08} (2001) 041, [\href{http://arxiv.org/abs/hep-th/0105276}{{\tt hep-th/0105276}}].

\bibitem{Papadimitriou:2007sj}
I.~Papadimitriou, {\it {Multi-Trace Deformations in AdS/CFT: Exploring the Vacuum Structure of the Deformed CFT}},  {\em JHEP} {\bf 05} (2007) 075, [\href{http://arxiv.org/abs/hep-th/0703152}{{\tt hep-th/0703152}}].

\bibitem{Arutyunov:1999en}
G.~Arutyunov and S.~Frolov, {\it {Some cubic couplings in type IIB supergravity on AdS(5) x S**5 and three point functions in SYM(4) at large N}},  {\em Phys. Rev. D} {\bf 61} (2000) 064009, [\href{http://arxiv.org/abs/hep-th/9907085}{{\tt hep-th/9907085}}].

\bibitem{Rawash:2021pik}
S.~Rawash and D.~Turton, {\it {Supercharged AdS$_{3}$ Holography}},  {\em JHEP} {\bf 07} (2021) 178, [\href{http://arxiv.org/abs/2105.13046}{{\tt arXiv:2105.13046}}].

\bibitem{Aprile:2018efk}
F.~Aprile, J.~Drummond, P.~Heslop, and H.~Paul, {\it {Double-trace spectrum of $N=4$ supersymmetric Yang-Mills theory at strong coupling}},  {\em Phys. Rev. D} {\bf 98} (2018), no.~12 126008, [\href{http://arxiv.org/abs/1802.06889}{{\tt arXiv:1802.06889}}].

\bibitem{Aprile:2019rep}
F.~Aprile, J.~Drummond, P.~Heslop, and H.~Paul, {\it {One-loop amplitudes in AdS$_{5}\times S^{5}$ supergravity from $\mathcal{N}=4$ SYM at strong coupling}},  {\em JHEP} {\bf 03} (2020) 190, [\href{http://arxiv.org/abs/1912.01047}{{\tt arXiv:1912.01047}}].

\bibitem{Aprile:2020uxk}
F.~Aprile, J.~M. Drummond, P.~Heslop, H.~Paul, F.~Sanfilippo, M.~Santagata, and A.~Stewart, {\it {Single particle operators and their correlators in free $\mathcal{N}=4$ SYM}},  {\em JHEP} {\bf 11} (2020) 072, [\href{http://arxiv.org/abs/2007.09395}{{\tt arXiv:2007.09395}}].

\bibitem{Taylor:2007hs}
M.~Taylor, {\it {Matching of correlators in AdS(3) / CFT(2)}},  {\em JHEP} {\bf 06} (2008) 010, [\href{http://arxiv.org/abs/0709.1838}{{\tt arXiv:0709.1838}}].

\bibitem{Turton:2025svk}
D.~Turton and A.~Tyukov, {\it {Precision holography of AdS$_{5}$ bubbling geometries}},  {\em JHEP} {\bf 07} (2025) 027, [\href{http://arxiv.org/abs/2503.19760}{{\tt arXiv:2503.19760}}].

\bibitem{Anagnostopoulos:2022dak}
K.~N. Anagnostopoulos, T.~Azuma, K.~Hatakeyama, M.~Hirasawa, Y.~Ito, J.~Nishimura, S.~K. Papadoudis, and A.~Tsuchiya, {\it {Progress in the numerical studies of the type IIB matrix model}},  {\em Eur. Phys. J. ST} {\bf 232} (2023), no.~23-24 3681--3695, [\href{http://arxiv.org/abs/2210.17537}{{\tt arXiv:2210.17537}}].

\bibitem{Chou:2025moy}
C.-Y. Chou, J.~Nishimura, and A.~Tripathi, {\it {Inequivalence between the Euclidean and Lorentzian Versions of the Type IIB Matrix Model from Lefschetz Thimble Calculations}},  {\em Phys. Rev. Lett.} {\bf 134} (2025), no.~21 211601, [\href{http://arxiv.org/abs/2501.17798}{{\tt arXiv:2501.17798}}].

\bibitem{Martina:2026qxg}
A.~Martina and H.~Murali, {\it {On the strong coupling limit of Yang-Mills matrix models}},  \href{http://arxiv.org/abs/2607.21593}{{\tt arXiv:2607.21593}}.

\bibitem{Pestun:2007rz}
V.~Pestun, {\it {Localization of gauge theory on a four-sphere and supersymmetric Wilson loops}},  {\em Commun. Math. Phys.} {\bf 313} (2012) 71--129, [\href{http://arxiv.org/abs/0712.2824}{{\tt arXiv:0712.2824}}].

\bibitem{Minahan:2015any}
J.~A. Minahan, {\it {Localizing gauge theories on $S^d$}},  {\em JHEP} {\bf 04} (2016) 152, [\href{http://arxiv.org/abs/1512.06924}{{\tt arXiv:1512.06924}}].

\bibitem{Gerchkovitz:2016gxx}
E.~Gerchkovitz, J.~Gomis, N.~Ishtiaque, A.~Karasik, Z.~Komargodski, and S.~S. Pufu, {\it {Correlation Functions of Coulomb Branch Operators}},  {\em JHEP} {\bf 01} (2017) 103, [\href{http://arxiv.org/abs/1602.05971}{{\tt arXiv:1602.05971}}].

\bibitem{Gubser:2000nd}
S.~S. Gubser, {\it {Curvature singularities: The Good, the bad, and the naked}},  {\em Adv. Theor. Math. Phys.} {\bf 4} (2000) 679--745, [\href{http://arxiv.org/abs/hep-th/0002160}{{\tt hep-th/0002160}}].

\bibitem{Freedman:1999gk}
D.~Z. Freedman, S.~S. Gubser, K.~Pilch, and N.~P. Warner, {\it {Continuous distributions of D3-branes and gauged supergravity}},  {\em JHEP} {\bf 07} (2000) 038, [\href{http://arxiv.org/abs/hep-th/9906194}{{\tt hep-th/9906194}}].

\bibitem{Ciceri:2026bpf}
F.~Ciceri, A.~Proust, and H.~Samtleben, {\it {Polarized IKKT holography: bulk realization of BPS operators}},  \href{http://arxiv.org/abs/2611.27482}{{\tt arXiv:2611.27482}}.

\bibitem{Bobev:2018ugk}
N.~Bobev, P.~Bomans, and F.~F. Gautason, {\it {Spherical Branes}},  {\em JHEP} {\bf 08} (2018) 029, [\href{http://arxiv.org/abs/1805.05338}{{\tt arXiv:1805.05338}}].

\bibitem{Bobev:2024gqg}
N.~Bobev, P.~Bomans, and F.~F. Gautason, {\it {Spherical branes and the BMN matrix quantum mechanics}},  {\em JHEP} {\bf 01} (2025) 170, [\href{http://arxiv.org/abs/2410.21376}{{\tt arXiv:2410.21376}}].

\bibitem{Ciceri:2026hxr}
F.~Ciceri and H.~Samtleben, {\it {The matrix edge of holography}},  {\em PoS} {\bf CORFU2025} (2026) 261, [\href{http://arxiv.org/abs/2604.00355}{{\tt arXiv:2604.00355}}].

\bibitem{VanRaamsdonk:2026mwq}
M.~Van~Raamsdonk and A.~Vilar~L{\'o}pez, {\it {A perturbation theory miracle: brute force tests of holographic duality}},  \href{http://arxiv.org/abs/2612.37800}{{\tt arXiv:2612.37800}}.

\bibitem{Hartnoll:2025ecj}
S.~A. Hartnoll and J.~Liu, {\it {Statistical physics of the polarised IKKT matrix model}},  {\em SciPost Phys.} {\bf 19} (2025), no.~4 099, [\href{http://arxiv.org/abs/2504.06481}{{\tt arXiv:2504.06481}}].

\bibitem{metastability_paper}
A.~Martina, H.~Murali, and J.~Penedones, ``{Stability of holographic saddles in matrix models}.'' In preparation.

\bibitem{Berenstein:2002jq}
D.~E. Berenstein, J.~M. Maldacena, and H.~S. Nastase, {\it {Strings in flat space and pp waves from N=4 superYang-Mills}},  {\em JHEP} {\bf 04} (2002) 013, [\href{http://arxiv.org/abs/hep-th/0202021}{{\tt hep-th/0202021}}].

\bibitem{Lin:2005nh}
H.~Lin and J.~M. Maldacena, {\it {Fivebranes from gauge theory}},  {\em Phys. Rev. D} {\bf 74} (2006) 084014, [\href{http://arxiv.org/abs/hep-th/0509235}{{\tt hep-th/0509235}}].

\bibitem{Asano:2014vba}
Y.~Asano, G.~Ishiki, T.~Okada, and S.~Shimasaki, {\it {Emergent bubbling geometries in the plane wave matrix model}},  {\em JHEP} {\bf 05} (2014) 075, [\href{http://arxiv.org/abs/1401.5079}{{\tt arXiv:1401.5079}}].

\bibitem{Asano:2014eca}
Y.~Asano, G.~Ishiki, and S.~Shimasaki, {\it {Emergent bubbling geometries in gauge theories with SU(2|4) symmetry}},  {\em JHEP} {\bf 09} (2014) 137, [\href{http://arxiv.org/abs/1406.1337}{{\tt arXiv:1406.1337}}].

\bibitem{Gradshteyn:2007}
I.~S. Gradshteyn and I.~M. Ryzhik, {\em {Table of Integrals, Series, and Products}}.
\newblock Academic Press, 7th~ed., 2007.

\bibitem{DeWolfe:2001nz}
O.~DeWolfe, D.~Z. Freedman, S.~S. Gubser, G.~T. Horowitz, and I.~Mitra, {\it {Stability of AdS(p) x M(q) compactifications without supersymmetry}},  {\em Phys. Rev. D} {\bf 65} (2002) 064033, [\href{http://arxiv.org/abs/hep-th/0105047}{{\tt hep-th/0105047}}].

\bibitem{Bobev:2019bvq}
N.~Bobev, P.~Bomans, F.~F. Gautason, J.~A. Minahan, and A.~Nedelin, {\it {Supersymmetric Yang-Mills, Spherical Branes, and Precision Holography}},  {\em JHEP} {\bf 03} (2020) 047, [\href{http://arxiv.org/abs/1910.08555}{{\tt arXiv:1910.08555}}].

\end{thebibliography}\endgroup

\end{document}